\pdfoutput=1
\documentclass[
	affil-it, 
	auth-lg, 
	british, 
	compression, 
	contents, 
	custom-packages={}, 
	references={bigone}, 
]{lib/preprint}

\makecommand{sf}{\mathsf}{{ad,Ad,At,Aut,Bi,Cone,Conv,Diff,DK,Gauge,Lie,Maps,Pair,sgn,Sh,src,Sym,trg}}
\makecommand{fr}{\mathfrak}{{ad,at,aut,bi,diff,gauge}}
\newcommand{\CechG}[1]{\check{\caC}(#1)} 
\newcommand{\CechN}[1]{\check{\scC}(#1)} 
\newcommand{\rmco}{\mathrm{co}}
\newcommand{\rmconv}{\mathrm{conv}}
\begin{document}

	\hypersetup{
		pdftitle = {Higher Connections from Higher Symmetries},
		pdfauthor = {Leron Borsten,Mehran Jalali Farahani,Branislav Jurco,Hyungrok Kim,Jiri Narozny,Christian Saemann,Martin Wolf},
		pdfkeywords = {},
	}

	\date{\today}

	\email{l.borsten@herts.ac.uk,m.jalalifarahani@surrey.ac.uk,branislav.jurco@mff.cuni.cz,h.kim2@herts.ac.uk,narozny@karlin.mff.cuni.cz,c.saemann@hw.ac.uk,m.wolf@surrey.ac.uk}

	\preprint{DMUS--MP--26/05}

	\title{Higher Connections from Higher Symmetries}

	\author[a]{Leron~Borsten\,\orcidlink{0000-0001-9008-7725}\,}
	\author[b]{Mehran~Jalali~Farahani\,\orcidlink{0009-0002-8282-9316}\,}
	\author[c]{Branislav~Jur{\v c}o\,\orcidlink{0000-0001-7782-2326}\,}
	\author[a]{Hyungrok~Kim\,\orcidlink{0000-0001-7909-4510}\,}
	\author[c]{Ji\v{r}\'{i}~N\'{a}ro\v{z}n\'{y}\,\orcidlink{0000-0003-3646-8070}\,}
	\author[d]{Christian~Saemann\,\orcidlink{0000-0002-5273-3359}\,}
	\author[b]{Martin~Wolf\,\orcidlink{0009-0002-8192-3124}\,}

	\affil[a]{Department of Physics, Astronomy, and Mathematics,\\ University of Hertfordshire, Hatfield AL10 9AB, United Kingdom}
	\affil[b]{School of Mathematics and Physics,\\ University of Surrey, Guildford GU2 7XH, United Kingdom}
	\affil[c]{Mathematical Institute, Faculty of Mathematics and Physics,\\ Charles University, Prague 186 75, Czech Republic}
	\affil[d]{Maxwell Institute for Mathematical Sciences, Department of Mathematics,\\ Heriot--Watt University, Edinburgh EH14 4AS, United Kingdom}

	\abstract{Connections on ordinary principal bundles are splittings of the Atiyah sequence, which arises by differentiating the automorphisms of the bundle. We extend this description to higher principal bundles using the explicit language of simplicial principal bundles. In particular, we construct a higher Atiyah sequence, which is exact and, up to quasi-isomorphism, invariant under refinements, equivalences of twisting functions, and strict infinitesimal weak equivalences. Its sections form a general class of higher connections, their curvatures are Maurer--Cartan defects in a convolution algebra, and their gauge transformations close. An important subclass consists of higher connections that fill all infinitesimal bigons and their higher analogues below the top dimension. For principal $2$- and $3$-bundles, these are precisely the fake-flat connections found in the literature, and their gluing relations are derived rather than imposed. General higher connections, however, have additional overlap-curvature components that are not gauge artefacts. This explains the origin of fake flatness while also accommodating the adjusted connections relevant to string and M-theory.}

	\acknowledgements{We are grateful to Urs Schreiber for the idea of obtaining higher Lie algebroids by differentiating higher groups of bisections, which underlies the present construction. We would also like to thank Danny Stevenson for correspondence and discussions during an early stage of the project.}

	\declarations{
		\textbf{Funding.}
		MJF acknowledges support from STFC Consolidated Grant ST/X000656/1, BJ from GA{\v C}R Grant 26-23375S, CS from STFC Consolidated Grant UKRI4228, and MW from STFC Consolidated Grant UKRI4241.\\[5pt]
		\textbf{AI usage statement.}
		The authors used large language models as an aid in developing and checking some of the proofs and calculations, and in improving the clarity of the exposition. They verified every AI-assisted argument, revised the final text, and take full responsibility for the contents of the manuscript.\\[5pt]
		\textbf{Data statement.}
		No additional research data were generated or used beyond those presented and cited in this manuscript.\\[5pt]
		\textbf{Licence statement.}
		For the purpose of open access, the authors have applied a Creative Commons Attribution (CC-BY) licence to any author-accepted manuscript version arising.
	}

	\begin{body}

		\section{Introduction and summary}\label{sec:intro}

		\paragraph{Higher principal bundles.}
		Higher-form gauge potentials arise naturally in mathematical physics, the prototypical example being the Kalb--Ramond $2$-form field of string theory~\cite{Kalb:1974yc}. Globally, such fields are connections on higher or categorified principal bundles: for a principal $n$-bundle, the structure group is replaced by an $n$-group, and a connection consists of local differential forms of degrees $1$ up to~$n$, glued on overlaps by relations involving forms of lower degree. For the $B$-field, $n=2$ and the structure $2$-group is Abelian: the corresponding bundles are the gerbes of~\cite{Giraud:1971,0817647309,Murray:9407015}, whose connections are described by local $1$- and $2$-forms with \v Cech--Deligne gluing relations, and which define the Wess--Zumino term of the Wess--Zumino--Witten model~\cite{Gawedzki:2002se} and underlie the Freed--Witten anomaly~\cite{Freed:1999vc}. A non-Abelian example arises in heterotic supergravity~\cite{Bergshoeff:1989de}: the Green--Schwarz mechanism~\cite{Green:1984sg} requires a (twisted) string structure~\cite{Sati:2008eg,Sati:2009ic,Waldorf:2009uf}, i.e.~a principal $2$-bundle whose structure $2$-group models the string group~\cite{Baez:2005sn}.

		The structure $2$-group of a principal $2$-bundle is often conveniently modelled by a crossed module of Lie groups $(\sfH\xrightarrow{~\sft~}\sfD,\acton)$~\cite{Whitehead:1949aa,Baez:0307200}, with Lie algebras $\frh$ and $\frd$ of $\sfH$ and $\sfD$, and a principal $2$-bundle is described by maps $d_{ab}:U_{ab}\rightarrow\sfD$ and $h_{abc}:U_{abc}\rightarrow\sfH$ on the overlaps of an open cover, where $h_{abc}$ encodes the failure of $d_{ab}$ to satisfy the ordinary cocycle relations:
		\begin{equation}
			\sft(h_{abc})d_{ab}d_{bc}\ =\ d_{ac}~.
		\end{equation}
		A connection consists of local $\frd$-valued $1$-forms $\bmA_a$ and $\frh$-valued $2$-forms $\bmB_a$ on the patches, together with $\frh$-valued $1$-forms $\bmLambda_{ab}$ on double overlaps, which encode the failure of the $\bmA_a$ to satisfy the gluing relation of an ordinary connection:
		\begin{equation}
			\bmA_b\ =\ d_{ab}^{-1}\bmA_ad_{ab}+d_{ab}^{-1}\rmd d_{ab}-\sft(\bmLambda_{ab})~.
		\end{equation}
		The familiar form of the $2$-form curvature is corrected to $\bmF_a=\rmd\bmA_a+\tfrac12[\bmA_a,\bmA_a]-\sft(\bmB_a)$, and there is an additional $3$-form curvature, a covariant form of the curvature of the Kalb--Ramond field: $\bmH_a=\rmd\bmB_a+\bmA_a\acton\bmB_a$. Non-Abelian gerbes and principal $2$-bundles with connections were described in~\cite{Breen:math0106083,Aschieri:2003mw,Wockel:2008aa,Laurent-Gengoux:2005wxa,Saemann:2012uq}, their holonomy and global descriptions were developed in~\cite{Baez:2004in,Schreiber:2008aa,Schreiber:0802.0663,Waldorf:1608.00401,Waldorf:1704.08542}, and the various notions of non-Abelian gerbes and principal $2$-bundles were shown to be equivalent in~\cite{Nikolaus:2011ag}. One categorical level higher, $2$-crossed modules~\cite{Conduche:1984:155} model $3$-groups, and the corresponding principal $3$-bundles, whose connections also contain $3$-form potentials, were studied in~\cite{Jurco:2009px,Saemann:2013pca}; principal $2$- and $3$-bundles are the cases we treat in detail in this paper. For reviews of higher gauge theory, see~\cite{Baez:0511710,Baez:2010ya,Jurco:2019woz,Borsten:2024gox}.

		\paragraph{Applications and fake flatness.}
		Beyond the examples given above, non-Abelian higher connections arise in the tensor hierarchies of gauged supergravity~\cite{deWit:2005hv,Samtleben:2008pe,Borsten:2021ljb}, principal $2$- and $3$-bundles have been proposed as the geometric framework for the non-Abelian self-dual tensor fields of six-dimensional superconformal field theories~\cite{Fiorenza:2012tb,Saemann:2012uq,Saemann:2013pca,Jurco:2016qwv,Saemann:2017zpd,Rist:2020uaa}, and higher-form and higher-group symmetries~\cite{Gaiotto:2014kfa,Cordova:2018cvg} have made higher gauge fields part of the standard toolkit of quantum field theory. A recurrent issue in the non-Abelian case is that the consistency of the usual gauge transformations and gluing relations requires the fake curvature to vanish, which, in many cases, renders the resulting field theories locally Abelian~\cite{Gastel:2018joi,Saemann:2019dsl}. This led to the notion of adjusted connections~\cite{Saemann:2017zpd,Kim:2019owc,Rist:2022hci,Tellez-Dominguez:2023wwr,Fischer:2024vak,Gagliardo:2025oio,Waldorf:2604.24513}, which generalise a related construction of~\cite{Sati:2008eg}. The curvatures and gauge transformations of adjusted connections are modified by an additional datum on the structure group. 

		\paragraph{Connections from symmetries.}
		For an ordinary principal bundle $P\rightarrow M$, connections are splittings of the Atiyah Lie algebroid sequence~\cite{Atiyah:1957}. This sequence can be obtained by differentiating the group of automorphisms of $P$, i.e.~the group of bisections of the Atiyah groupoid~\cite{0521499283,Schmeding:1409.1428}. Taking sections of the Lie algebroids in the Atiyah sequence, one obtains a short exact sequence of Lie algebras of infinitesimal gauge transformations, infinitesimal automorphisms of $P$, and vector fields on $M$; the curvature measures the failure of a splitting to be a morphism of Lie algebras. This description refers only to the symmetries of the bundle. It is therefore natural to derive connections on higher principal bundles from their higher symmetries. The idea of obtaining higher Lie algebroids by differentiating higher groups of bisections is due to Schreiber, cf.~\cite{nLab:bisection,Fiorenza:2013kqa}, and the programme of extending Atiyah's description to higher principal bundles was outlined, without computations, in~\cite{Narozny:2022gat}. This differs from the approach of~\cite{Sati:2008eg,Fiorenza:2010mh,Zucchini:2011aa,Jurco:2016qwv,Zucchini:2017nax}, where connections are $L_\infty$-algebra-valued differential forms built from the higher structure group rather than from the symmetries of the bundle. Symmetries of higher principal bundles have been studied in the form of gauge $2$-groups~\cite{Wockel:2008aa}, of smooth $2$-group extensions describing the symmetries of bundle gerbes~\cite{Bunk:2020rju}, of $L_\infty$-algebras of symmetries of higher prequantum bundles~\cite{Fiorenza:1304.6292}, of Courant algebroids~\cite{Collier:1108.1525,Sheng:1701.00959}, and of Atiyah sequences of principal $2$-bundles over Lie groupoids~\cite{Chatterjee:2021sif}. Moreover, a general definition of higher-form connections in derived differential geometry was recently given in~\cite{Bunk:2026bha}. Explicit computations of higher groups of symmetries and of their differentiation, in particular for non-Abelian structure groups, have, however, been lacking.

		\paragraph{Our approach.}
		In this paper, we carry out this programme in a concrete and explicit form suitable for computations in theoretical physics. We model higher principal bundles by simplicial principal bundles~\cite{BarrattGugenheimMoore:1959,May:book:1967} over the nerve $\CechN{U}$ of the \v Cech groupoid of an open cover, with structure group a simplicial Lie group; by the non-Abelian Dold--Kan correspondence~\cite{Conduche:1984:155,Carrasco:1991:195-235}, this includes crossed modules and $2$-crossed modules. Over the \v Cech nerve of a good cover, every such bundle is isomorphic to a twisted Cartesian product, cf.~\cref{prop:pseudo_section}; this is the smooth analogue of the corresponding statement for simplicial sets~\cite{May:book:1967}. For our purposes, this presentation has three advantages:
		\begin{enumerate}
			\item \emph{Degree-wise triviality.} A twisted Cartesian product is, in each simplicial degree, the product of the base and the structure group, and all information about the gluing of the bundle is contained in the twisting function, which twists the face map $\sff_0$, cf.~\eqref{eq:zero_face_TwCar}. Consequently, automorphisms and infinitesimal automorphisms are described by Lie-group- and Lie-algebra-valued functions on multiple overlaps, together with a diffeomorphism or a vector field on the base, subject to explicit conditions, cf.~\cref{prop:Mayeq,prop:inMayeq}.
			\item \emph{Direct contact with the local description.} Over \v Cech nerves, twisting functions are precisely the non-Abelian \v Cech cocycles, and equivalences of twisting functions are \v Cech coboundaries, cf.~\cref{sec:ordinary_again}, \cref{prop:2-bundle,prop:3-bundle}, and~\cite{Jurco:2005qj,Jurco:2016qwv}. Hence, the components of higher connections, curvatures, and gauge transformations are local differential forms on patches and multiple overlaps, which can be compared directly with the differential cocycles of~\cite{Breen:math0106083,Aschieri:2003mw,Saemann:2013pca,Rist:2022hci,Gagliardo:2025oio}.
			\item \emph{Compatibility with smooth functions.} Since all data are functions on multiple overlaps, functions on $M$ act degree-wise. This makes the $\scC^\infty(M)$-module structure needed for the definition of higher connections manifest, and it allows us to construct lifts of vector fields, and hence to prove exactness of the higher Atiyah sequence, with partitions of unity, cf.~\cref{thm:lifting}.
		\end{enumerate}
		The automorphisms of a simplicial principal bundle form a simplicial group via the internal hom, whose higher simplices are homotopies between automorphisms, homotopies between homotopies, and so on; these are the higher symmetries of the bundle. Differentiating degree-wise, cf.~also~\cite{Severa:2006aa}, with the infinitesimal automorphisms defined algebraically in order to avoid the analytic subtleties of infinite-dimensional Lie groups~\cite{Neeb:1501.06269,Schmeding:1409.1428}, and passing to Moore complexes by the Dold--Kan correspondence for simplicial Lie algebras~\cite{CarrascoCegarra2017,Akca}, we obtain a higher Atiyah sequence of hypercrossed complexes of Lie algebras. We mostly use the underlying differential graded Lie algebras~\cite{quillen1969,Henriques:2006aa,Jurco20122389}, and we define higher connections as $\scC^\infty(M)$-multilinear sections of this sequence and their curvatures as their failure to be $L_\infty$-morphisms.

		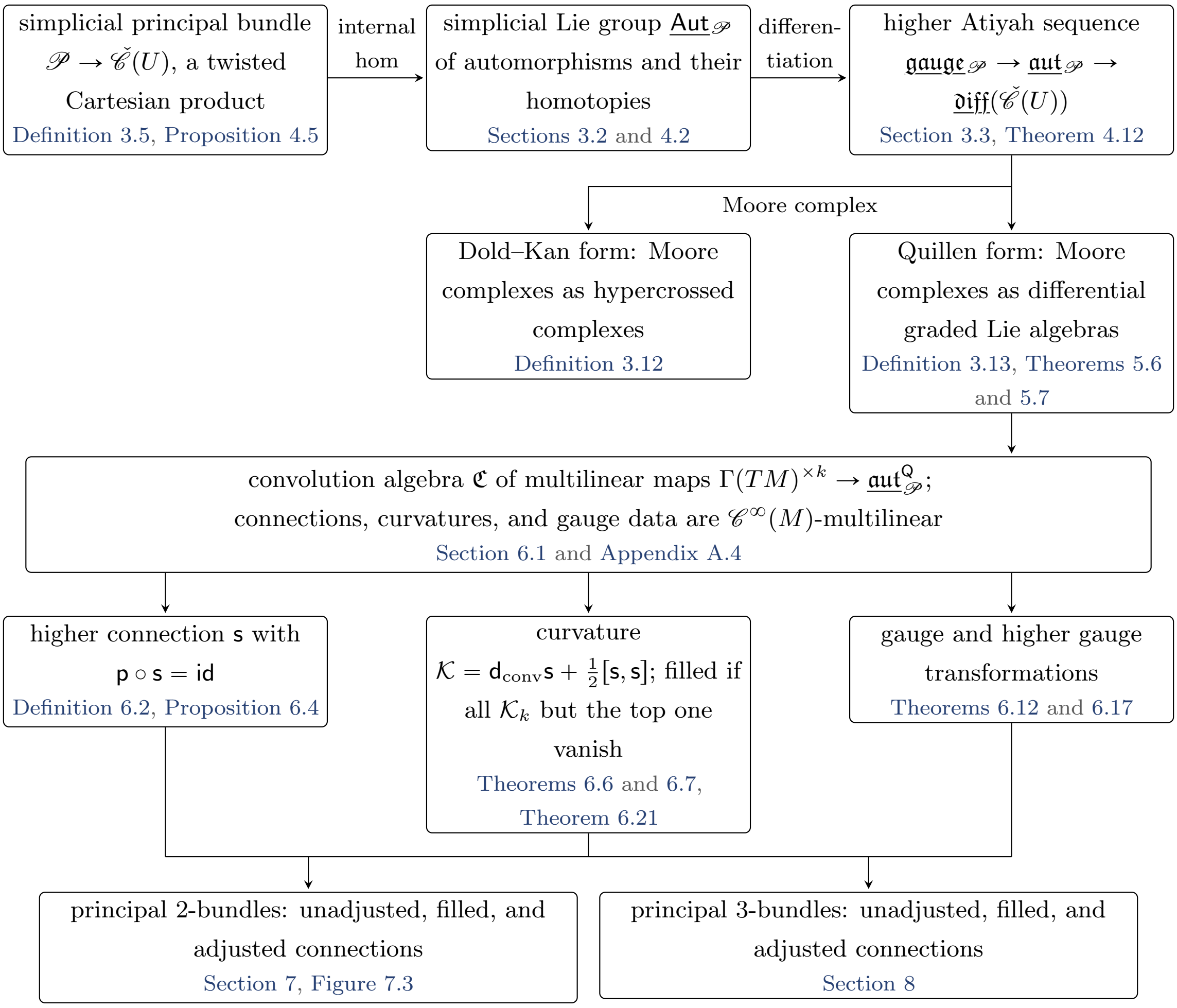
\begin{figure}[!ht]
			\centering
			\begin{tikzpicture}[
				box/.style={draw,rounded corners=2pt,align=flush center,inner sep=3pt,font=\footnotesize,text width=3.95cm},
				lab/.style={font=\scriptsize,align=center},
				ar/.style={->,shorten >=1pt}
			]
				\newcommand{\where}[1]{\par{\scriptsize\color{black!65}#1\par}}
				\node[box,anchor=north] (Aut) at (0,0) {simplicial Lie group $\uline{\sfAut}_\scP$ of automorphisms and their homotopies\where{\cref{ssec:simplicial_Atiyah,ssec:twCart_aut}}};
				\node[box,anchor=north east] (P) at (-3.35,0) {simplicial principal bundle $\scP\rightarrow\CechN{U}$, a twisted Cartesian product\where{\cref{def:simplicial_bundle}, \cref{prop:pseudo_section}}};
				\node[box,anchor=north west] (aut) at (3.35,0) {higher Atiyah sequence $\uline{\frgauge}_\scP\rightarrow\uline{\fraut}_\scP\rightarrow\uline{\frdiff}(\CechN{U})$\where{\cref{ssec:higher_Atiyah}, \cref{thm:lifting}}};
				\draw[ar] (P.east|-Aut.center) -- node[lab,above] {internal\\ hom} (Aut.west|-Aut.center);
				\draw[ar] (Aut.east|-Aut.center) -- node[lab,above] {differen-\\ tiation} (aut.west|-Aut.center);
				\path (aut.south) ++(0,-1.0) coordinate (c2);
				\node[box,anchor=north] (Q) at (aut|-c2) {Quillen form: Moore complexes as differential graded Lie algebras\where{\cref{def:highAtQ}, \cref{thm:invariance,thm:Atiyah_cohomology}}};
				\node[box,anchor=north] (DK) at (Aut|-c2) {Dold--Kan form: Moore complexes as hypercrossed complexes\where{\cref{def:highAtDK}}};
				\path (aut.south) ++(0,-0.4) coordinate (fork);
				\draw (aut.south) -- (fork);
				\draw[ar] (fork) -- (Q.north);
				\draw[ar] (fork) -| node[lab,below,pos=0.25] {Moore complex} (DK.north);
				\path (Q.south) ++(0,-0.55) coordinate (c3);
				\node[box,anchor=north,text width=14.25cm] (conv) at (Aut|-c3) {convolution algebra $\frC$ of multilinear maps $\Gamma(TM)^{\times k}\rightarrow\uline{\fraut}^{\sfQ}_\scP$;\\ connections, curvatures, and gauge data are $\scC^\infty(M)$-multilinear\where{\cref{ssec:higher_connections,ssec:convolution}}};
				\draw[ar] (Q.south) -- (Q.south|-conv.north);
				\path (conv.south) ++(0,-0.55) coordinate (c4);
				\node[box,anchor=north] (s) at (P|-c4) {higher connection $\sfs$ with $\sfp\circ\sfs=\sfid$\where{\cref{def:higher_connection}, \cref{prop:existence}}};
				\node[box,anchor=north] (K) at (Aut|-c4) {curvature $\caK=\sfd_\rmconv\sfs+\tfrac12[\sfs,\sfs]$; filled if all $\caK_k$ but the top one vanish\where{\cref{thm:curvature_local_tensorial,thm:curvature_local}, \cref{thm:filled}}};
				\node[box,anchor=north] (X) at (aut|-c4) {gauge and higher gauge transformations\where{\cref{thm:gauge_general,thm:higher_gauge_gluing}}};
				\draw[ar] (s.north|-conv.south) -- (s.north);
				\draw[ar] (K.north|-conv.south) -- (K.north);
				\draw[ar] (X.north|-conv.south) -- (X.north);
				\path (K.south) ++(0,-0.3) coordinate (bar);
				\draw (s.south) -- (s.south|-bar);
				\draw (K.south) -- (bar);
				\draw (X.south) -- (X.south|-bar);
				\draw (s.south|-bar) -- (X.south|-bar);
				\path (bar) ++(-3.6,-0.45) coordinate (c5l);
				\path (bar) ++(3.6,-0.45) coordinate (c5r);
				\node[box,text width=6.7cm,anchor=north] (two) at (c5l) {principal $2$-bundles: unadjusted, filled, and adjusted connections\where{\cref{sec:2-bund}, \cref{fig:classes}}};
				\node[box,text width=6.7cm,anchor=north] (three) at (c5r) {principal $3$-bundles: unadjusted, filled, and adjusted connections\where{\cref{sec:3-bund}}};
				\draw[ar] (two.north|-bar) -- (two.north);
				\draw[ar] (three.north|-bar) -- (three.north);
			\end{tikzpicture}
			\caption{Structure of the construction. Both forms of the higher Atiyah sequence are obtained from the Moore complexes of the simplicial Lie algebras, endowed with the structure of hypercrossed complexes or of differential graded Lie algebras; higher connections are defined using the latter. The local formulas for principal $2$- and $3$-bundles follow by evaluating the general results on twisted Cartesian products, cf.~\cref{tab:overview}.}\label{fig:roadmap}
		\end{figure}

		\paragraph{Main results.}
		Our main results are as follows; their logical structure is summarised in \cref{fig:roadmap}.
		\begin{enumerate}
			\item \emph{Higher Atiyah sequence.} For twisted Cartesian products over \v Cech nerves, the higher Atiyah sequence is short exact, cf.~\cref{thm:lifting}, invariant up to quasi-isomorphism under refinements of the cover, strict infinitesimal weak equivalences of the structure group, and equivalences of twisting functions, cf.~\cref{thm:invariance}, and its cohomology is given by sections of vector bundles built from the cohomology of the Moore complex of the Lie algebra of the structure group, cf.~\cref{thm:Atiyah_cohomology}.
			\item \emph{Higher connections, curvature, and gauge structure.} Higher connections exist, cf.~\cref{prop:existence}. Their curvature, the Maurer--Cartan defect in a convolution algebra, is tensorial and given by $\rmd\caA+\mu_1(\caA)+\tfrac12[\caA,\caA]$ in terms of the connection form, cf.~\cref{thm:curvature_local_tensorial,thm:curvature_local}, and it encodes all gluing data beyond those of the $1$-form components. The gauge transformations close for all higher connections, cf.~\cref{thm:gauge_general}, and the higher gauge transformations are globular up to terms proportional to the curvature, cf.~\cref{thm:higher_gauge_gluing}.
			\item \emph{Filled connections.} Differentiating to second order identifies the $2$-form potentials as candidate fillers of infinitesimal bigons of automorphisms, cf.~\cref{prop:bigon_K2}, and the higher connections whose curvature vanishes below the top component, which for principal $2$-bundles are precisely those filling all bigons, form a gauge-invariant class, cf.~\cref{thm:filled}.
			\item \emph{Principal $2$-bundles.} Besides the fake curvature and the $3$-form curvature, the curvature has a component $\bmK_{ab}$ on double overlaps, the $2$-form $\delta_{\alpha\beta}$ of~\cite{Breen:math0106083,Aschieri:2003mw}, which encodes the gluing law of the $2$-form potential. This yields three classes of higher connections, cf.~\cref{fig:classes}: the general ones, which correspond to those of~\cite{Breen:math0106083,Aschieri:2003mw}; the unadjusted ones, with $\bmK_{ab}=0$, which are those commonly used in higher gauge theory, e.g.~\cite{Schreiber:0802.0663,Baez:2010ya,Saemann:2012uq,Saemann:2011nb}; and the adjusted ones, which are precisely those of~\cite{Rist:2022hci}, cf.~\cref{thm:adjusted}, and include the string structures of~\cite{Waldorf:2009uf}, the connections combining the Riemannian metric and the Kalb--Ramond field in T-duality~\cite{Kim:2022opr,Kim:2023hqx}, and the higher gauge potentials of the tensor hierarchies of gauged supergravity~\cite{Borsten:2021ljb}. The filled connections are precisely the fake-flat unadjusted ones, so that fake flatness and the usual gluing relations follow from filling bigons, cf.~\cref{thm:filled2}; such connections can, in many cases, be gauged into connections on Abelian gerbes~\cite{Gastel:2018joi,Saemann:2019dsl}. Unadjusted connections are closed under gauge transformations only if the fake curvature acts trivially on overlaps, which gives a gauge-theoretic explanation of fake flatness, cf.~\cref{thm:kappa_gauge}. Adjusted connections are, in general, not preserved by the gauge transformations obtained from the higher Atiyah sequence, but by their modification by terms linear in the fake curvature, which are the linearised adjusted gauge transformations of~\cite{Rist:2022hci}, cf.~\eqref{eq:adjusted_gauge_B}.
			\item \emph{Principal $3$-bundles.} After splitting off a contractible part, cf.~\cref{prop:contraction}, the analogous statements hold. The filled connections are the unadjusted ones with vanishing fake curvature and $3$-form fake curvature, up to a condition that merely fixes a contractible datum, cf.~\cref{thm:filled3}. Unadjusted connections are again closed under gauge transformations only if the fake curvature acts trivially on overlaps, and, for vanishing fake curvature, the $3$-form fake curvature plays the same role for the overlap curvature one degree lower, cf.~\cref{thm:kappa_gauge3}. The reduced data of adjusted connections are precisely the adjusted differential cocycles of~\cite{Gagliardo:2025oio}, cf.~\cref{thm:adjusted3}; they are preserved by the analogous modified gauge transformations, which, on patches and double overlaps, are the linearised adjusted gauge transformations of~\cite{Gagliardo:2025oio}, cf.~\eqref{eq:adjusted_gauge3}. We also obtain the relations on triple and quadruple overlaps not stated explicitly in~\cite{Saemann:2013pca} and the \v Cech coboundary relation for the $\sfL$-valued cocycle component, cf.~\eqref{eq:coboundary_3_ell}.
		\end{enumerate}
		All local data are collected in \cref{sec:overview}, and the recovery of the known local formulas~\cite{Saemann:2013pca,Rist:2022hci,Gagliardo:2025oio} serves as a consistency check of our construction.

		\paragraph{Relation to the derived approach.}
		The approach of~\cite{Bunk:2026bha} starts from the same idea as ours, but is complementary in scope and method. There, the Atiyah $L_\infty$-algebroid of a principal $\infty$-bundle is obtained by formal differentiation of its classifying map into a derived stack, a $p$-form connection is an order-$p$ splitting of it, and the curvature is the obstruction to extending a $p$-form connection to a $(p+1)$-form connection; computations are carried out for higher $\sfU(1)$-bundles. Our approach instead uses a strict and, pointwise, finite-dimensional model: the higher Atiyah sequence consists of Lie-algebra-valued functions on multiple overlaps with differential and brackets in closed form, cf.~\cref{prop:inMayeq}, so that all statements reduce to identities that can be checked by direct computation, for non-Abelian structure groups on the same footing as for Abelian ones. Moreover, our higher connections are arbitrary $\scC^\infty(M)$-multilinear sections rather than order-$p$ splittings. They need not be fake-flat and include the adjusted connections of~\cite{Saemann:2017zpd,Kim:2019owc,Rist:2022hci,Gagliardo:2025oio}, whereas the $p$-form connections of~\cite{Bunk:2026bha} with $p\geq2$ are fake-flat. The price for this explicitness is a dependence on a presentation, i.e.~on an open cover, a simplicial Lie group, and a twisting function; by \cref{thm:invariance}, the higher Atiyah sequence is independent of these choices up to quasi-isomorphism. The relation between the two constructions is left for future work.

		\paragraph{Open questions.}
		Several questions remain open. These include finite counterparts of the gauge parameters of positive arity, finite transformations covering diffeomorphisms of the base, and the resulting moduli spaces of higher connections, together with their independence of the presentation; an intrinsic origin of adjustments and of adjusted gauge transformations; the precise relation to other approaches to higher connections, such as~\cite{Bunk:2026bha,Waldorf:1608.00401,Zucchini:2019rpp,Zucchini:2019pbv}; and examples in which the overlap components of the curvature are essential. Further directions include extensions to more general structure groups and base spaces, such as higher groupoid bundles~\cite{Jurco:2016qwv} and differentiable stacks~\cite{Behrend:0605694}, the relation to higher Chern--Weil theory~\cite{Sati:2008eg,Fiorenza:2010mh} and to higher parallel transport~\cite{Schreiber:2008aa,Kim:2019owc,Zucchini:2019mbz}, the analytic integration of the infinitesimal automorphisms~\cite{Neeb:1501.06269,Schmeding:1409.1428}, and applications in physics, where the higher Atiyah sequence is a natural candidate for the gauge algebra of higher gauge theories and of higher-form and higher-group symmetries~\cite{Gaiotto:2014kfa,Cordova:2018cvg}.

		\paragraph{Organisation of this paper.}
		In \cref{sec:ordinary}, we review ordinary principal bundles from the perspective of their automorphisms. In \cref{sec:higher_gauge}, we introduce simplicial principal bundles and the higher Atiyah sequence. In \cref{sec:concrete}, we show that, over good covers, simplicial principal bundles are twisted Cartesian products, describe their infinitesimal automorphisms explicitly, and prove that the higher Atiyah sequence is short exact. In \cref{sec:invariance}, we show that it is invariant, up to quasi-isomorphism, under changes of the presentation, and determine its cohomology. In \cref{sec:higher_connections}, we define higher connections, their curvatures, and their gauge transformations, show that higher connections exist, and introduce filled connections. \Cref{sec:ordinary_again,sec:2-bund,sec:3-bund} treat ordinary principal bundles, principal $2$-bundles, and principal $3$-bundles, respectively. Conventions and background material on simplicial sets, Moore complexes, the Dold--Kan correspondence for simplicial Lie algebras, and convolution algebras are collected in \cref{sec:appendix}, \cref{sec:overview} contains an overview of the local data of principal $2$- and $3$-bundles, and \cref{sec:coboundary3} collects further explicit formulas for principal $3$-bundles.

		On a first reading, \cref{sec:invariance}, which establishes the invariance of the higher Atiyah sequence under changes of the presentation, and the proofs in \cref{sec:concrete} may be skipped. Readers mainly interested in the explicit formulas for principal $2$- and $3$-bundles may read \cref{sec:higher_connections} and then proceed to \cref{sec:2-bund,sec:3-bund}, using \cref{tab:overview} as a guide to the local data, \cref{tab:signs} for the sign conventions, and \cref{def:terminology2,def:terminology3} for the terminology, and referring back to \cref{sec:concrete} for the description of automorphisms of twisted Cartesian products. In \cref{sec:3-bund}, apart from \cref{prop:aut3,prop:dgLie3}, which summarise the results needed later, \cref{ssec:3-aut} may be skipped on a first reading.

		\begin{remark}\label{rem:manifolds}
			Our notational conventions are summarised at the beginning of \cref{sec:appendix}. Throughout, all manifolds and Lie groups are finite-dimensional unless stated otherwise, and all manifolds are Hausdorff and paracompact, so that they admit smooth partitions of unity. Moreover, all open covers $U=\coprod_aU_a\rightarrow M$ are assumed to be good and non-redundant. Here, $U$ is \uline{good} if all non-empty finite intersections $U_{a_0}\cap\cdots\cap U_{a_p}$ are contractible; in particular, all non-empty patches are connected. It is \uline{non-redundant} if no patch is listed twice, i.e.~if $U_a\neq U_b$ for $a\neq b$; overlaps of distinct patches are not restricted in any way. Goodness ensures that simplicial principal bundles over \v Cech nerves are twisted Cartesian products, cf.~\cref{prop:pseudo_section}, and non-redundancy ensures that the simplicial group of diffeomorphisms of a \v Cech nerve is constant, cf.~\cref{prop:Diff_Cech}. Neither assumption is a restriction, cf.~the discussion following \cref{prop:pseudo_section}, and we drop them only in \cref{sec:invariance}.
		\end{remark}

		\section{Ordinary principal bundles with connection}\label{sec:ordinary}

		In this section, we review connections on principal bundles from the perspective of sections of the Atiyah algebroid sequence. We recall Atiyah groupoids of principal bundles and their Atiyah algebroids as well as their bisections and sections, respectively. This gives us access to the automorphism Lie group of the principal bundle and its Lie algebra. This perspective will be suitable for our intended generalisation to simplicial principal bundles.

		\subsection{Geometric perspective}\label{ssec:Atiyah}

		The description of principal connections as splittings of the Atiyah algebroid sequence goes back to~\cite{Atiyah:1957}; for the general theory and further details, see e.g.~\cite{0521499283}. In the following, let $\sfG$ be a Lie group and $\pi:P\rightarrow M$ a (right) principal $\sfG$-bundle.

		\begin{definition}\label{def:Atiyah_groupoid}
			The \uline{Atiyah Lie groupoid} $\sfAt_P$ of $P$ is the groupoid with manifold of objects $M$ and manifold of morphisms $(P\times P)/\sfG$, i.e.~pairs $(p_1,p_2)$, $p_{1,2}\in P$, modulo the (right) diagonal $\sfG$-action. We denote the class of $(p_1,p_2)$ by $[p_1,p_2]$, and the source and target maps are the projections to $M$ from the second and first factor, respectively, i.e.~$\sfsrc([p_1,p_2])\coloneqq \pi(p_2)$ and $\sftrg([p_1,p_2])\coloneqq \pi(p_1)$. Following~\cite{Jurco:2016qwv}, we compose morphisms from right to left. The composition of composable morphisms, i.e.~morphisms with $\sfsrc([p_1,p_2])=\sftrg([p'_1,p'_2])$, is 
			\begin{equation}
				[p_1,p_2]\circ[p'_1,p'_2]\ \coloneqq\ [p_1,p'_2g]~,
			\end{equation}
			where $g\in\sfG$ is defined by $p_2=p'_1g$. The unit over $x=\pi(p)$ is $[p,p]$, and the inverse is $[p_1,p_2]^{-1}=[p_2,p_1]$.
		\end{definition}

		\paragraph{Adjoint bundle and Atiyah sequence.}
		The Atiyah Lie groupoid has an isotropy subgroupoid formed by the classes $[p_1,p_2]$ with $\pi(p_1)=\pi(p_2)$. This is a Lie group bundle called the \uline{adjoint bundle} $\sfAd_P$. The quotient Lie groupoid\footnote{Recall that the quotient of a groupoid by a wide normal subgroupoid, such as $\sfAd_P$, is a well-defined groupoid.} $\sfAt_P/\sfAd_P$ is $\sfPair(M)$, the \uline{pair Lie groupoid} of $M$. Its morphisms are pairs in $M\times M$, the source and target are the projections to the second and first factor, respectively, and the composition is $(x_1,x_2)\circ(x_2,x_3)\coloneqq(x_1,x_3)$ for all $x_{1,2,3}\in M$. The units are the pairs $(x,x)$, and the inverse of $(x_1,x_2)$ is $(x_2,x_1)$.

		We have the short exact sequence of Lie groupoids
		\begin{subequations}
			\begin{equation}\label{eq:Atseq}
				\sfAd_P\ \longrightarrow\ \sfAt_P\ \longrightarrow\ \sfPair(M)~.
			\end{equation}
			Differentiating the Atiyah groupoid, we obtain the corresponding \uline{Atiyah Lie algebroid} $\frat_P=TP/\sfG$, and~\eqref{eq:Atseq} induces the short exact sequence of Lie algebroids
			\begin{equation}\label{eq:atseq}
				\frad_P\ \longrightarrow\ \frat_P\ \xrightarrow{~\rho~}\ TM~.
			\end{equation}
		\end{subequations}
		Here, $\frad_P$ is the \uline{adjoint vector bundle}, and $\rho$ is called the \uline{anchor map}.

		\paragraph{Principal connections.}
		The following description is equivalent to the usual one in terms of Ehresmann connections.

		\begin{definition}\label{def:principal_connection}
			A \uline{principal connection} $A$ on $P$ is a splitting of the Atiyah algebroid sequence~\eqref{eq:atseq} of vector bundles. If the splitting also respects the Lie algebroid brackets, $A$ is called a \uline{flat connection}.
		\end{definition}

		A splitting can equivalently be given either by a left inverse of the first arrow in~\eqref{eq:atseq}, which amounts to the connection $1$-form of the Ehresmann connection, or by a right inverse of the anchor, which is the horizontal lift of vector fields and defines the horizontal subbundle.

		\subsection{Algebraic perspective}\label{ssec:bisections}

		In the following, let $\caG\coloneqq(\caG_1\multirightarrow{2}\caG_0)$ be a Lie groupoid with source and target $\sfsrc$ and $\sftrg$, let $\sfLie(\caG)$ be its Lie algebroid, and let $\rho=\rmd\sftrg$ be its anchor.

		\paragraph{Lie group of bisections.}
		The analogue of a section for a Lie groupoid is a bisection.
		\begin{definition}\label{def:bis}
			A smooth map $b:\caG_0\rightarrow\caG_1$ such that $\sfsrc\circ b=\sfid$ and such that $\Phi_b\coloneqq\sftrg\circ b$ is a diffeomorphism of $\caG_0$ is called a \uline{bisection} of $\caG$. Bisections form a group $\sfBi\caG$ under the multiplication
			\begin{equation}\label{eq:bisection_product}
				(b_1b_2)(x)\ \coloneqq\ b_1(\Phi_{b_2}(x))\circ b_2(x)~,
			\end{equation}
			where $\circ$ denotes the groupoid multiplication. The unit bisection sends $x\in\caG_0$ to the unit $\sfid_x\in\caG_1$, and the inverse of a bisection $b$ is $b^{-1}(x)\coloneqq(b(\Phi_b^{-1}(x)))^{-1}$.
		\end{definition}
		\noindent Note that $\Phi_{b_1b_2}=\Phi_{b_1}\circ\Phi_{b_2}$, so that $b\mapsto\Phi_b$ is a group homomorphism $\sfBi\caG\rightarrow\sfDiff(\caG_0)$.

		The bisection group $\sfBi\caG$ can be used as a replacement for the groupoid $\caG$. Without going into details, let us mention that if, for example, $\caG_0$ is compact, then $\sfBi\caG$ is a Lie group in the sense of Milnor, in general modelled on an infinite-dimensional space~\cite{Neeb:1501.06269,Schmeding:1409.1428}. Under further assumptions, one can reconstruct the underlying Lie groupoid from the smooth structure of the bisection group, the manifold of units $\caG_0$, and additional data such as the evaluation map~\cite{Schmeding:1506.05415,Schmeding:1506.05587}.

		\paragraph{Lie--Rinehart pair.}
		Bisections are the Lie groupoid analogue of sections of a Lie algebroid. In particular, the Lie algebra $\frbi\caG$ of the bisection Lie group $\sfBi\caG$ is the Lie algebra $\Gamma(\sfLie(\caG))$ of sections of $\sfLie(\caG)$.\footnote{We fix the sign of the bracket on $\frbi\caG\cong\Gamma(\sfLie(\caG))$ such that the anchor $\rho$ is a morphism of Lie algebras into $\Gamma(T\caG_0)$ with the usual bracket of vector fields.} Together with the action on smooth functions $\scC^\infty(\caG_0)$ via the anchor $\rho$, the Lie algebra $\frbi\caG$ forms a Lie--Rinehart algebra corresponding to the Lie algebroid $\sfLie(\caG)$. Recall that a \uline{Lie--Rinehart algebra} over a commutative algebra $\fra$, also called a \uline{Lie--Rinehart pair} $(\fra,\frl)$~\cite{Rinehart:1963}, is a Lie algebra $\frl$ that is also an $\fra$-module, together with an $\fra$-linear morphism of Lie algebras $\rho:\frl\rightarrow\sfDer(\fra)$, the \uline{anchor}, such that
		\begin{equation}\label{eq:LR_Leibniz}
			[X,aY]\ =\ a[X,Y]+\rho(X)(a)\,Y
		\end{equation}
		for all $X,Y\in \frl$ and $a\in \fra$. Lie--Rinehart algebras are the algebraic counterpart of Lie algebroids: the sections of a Lie algebroid over a manifold $M$ form a Lie--Rinehart algebra over $\scC^\infty(M)$. Morphisms of Lie--Rinehart algebras over $\fra$ are $\fra$-linear morphisms of Lie algebras that are compatible with the anchors. Again, the bisection Lie algebra will serve us as a substitute for the Lie algebroid $\sfLie(\caG)$, cf.~\cite{0521499283,Schmeding:1409.1428}.

		\paragraph{Bisections of the Atiyah groupoid.}
		Let us now specialise to the Atiyah groupoid.

		\begin{proposition}\label{prop:biAt}
			Bisections of the Atiyah groupoid $\sfAt_P$ are in one-to-one correspondence with automorphisms of $P$, i.e.~$\sfG$-equivariant diffeomorphisms $\tilde\Phi$ of the total space $P$ covering a diffeomorphism $\Phi$ of the base $M$: $\tilde\Phi(pg)=\tilde\Phi(p)g$ and $\pi\circ\tilde\Phi=\Phi\circ\pi$. With the conventions chosen, this correspondence is a group isomorphism.
		\end{proposition}

		\begin{proof}
			We only sketch the proof. Given an automorphism $\tilde\Phi$, we define the bisection $b_{\tilde\Phi}:M\rightarrow(P\times P)/\sfG$ by $b_{\tilde\Phi}(x)\coloneqq[\tilde\Phi(p),p]$ for any $p\in P$ with $\pi(p)=x$; this is well defined because $[\tilde\Phi(pg),pg]=[\tilde\Phi(p),p]$. Conversely, given a bisection $b(x)=[b_1(x),b_2(x)]$ with $\pi(b_2(x))=x$ and $\pi(b_1(x))=\Phi_b(x)$, we put $\tilde\Phi(p)\coloneqq b_1(x)g$ for $p=b_2(x)g$. The multiplication~\eqref{eq:bisection_product} gives $b_{\tilde\Phi_1}b_{\tilde\Phi_2}=b_{\tilde\Phi_1\circ\tilde\Phi_2}$.
		\end{proof}

		We denote the \uline{group of automorphisms} of $P$ by $\sfAut_P$. Correspondingly, the subgroup of bisections with $\Phi=\sfid$ is the \uline{group of gauge transformations} $\sfGauge_P$, i.e.~the automorphisms of $P$ covering the identity on $M$. We also note that the bisection group of the pair groupoid $\sfPair(M)$ is the diffeomorphism group of $M$.

		\paragraph{Algebraic Atiyah sequence.}
		Corresponding to the sequence~\eqref{eq:Atseq} of Atiyah groupoids, we have the sequence of bisection groups
		\begin{equation}\label{eq:Biseq}
			\sfGauge_P\ \longrightarrow\ \sfAut_P\ \longrightarrow\ \sfDiff(M)~,
		\end{equation}
		which is exact at $\sfGauge_P$ and $\sfAut_P$. The last arrow is, in general, not surjective: its image consists of those diffeomorphisms $\Phi$ for which $\Phi^*P\cong P$, and it contains the identity component. The corresponding sequence of Lie algebras,
		\begin{equation}\label{eq:biseq}
			\frgauge_P\ \longrightarrow\ \fraut_P\ \longrightarrow\ \frdiff(M)~,
		\end{equation}
		is short exact, since every vector field can be lifted, e.g.~using a connection. We note that~\eqref{eq:biseq} is the sequence of sections of the Atiyah algebroid sequence~\eqref{eq:atseq}; in particular, $\fraut_P\cong\Gamma(TP)^\sfG$, the Lie algebra of $\sfG$-invariant vector fields on the total space $P$, i.e.~of vector fields $V$ on $P$ with $(R_g)_*V=V$ for all $g\in\sfG$, where $R_g(p)\coloneqq pg$ is the principal action. Indeed, the flow of a $\sfG$-invariant vector field consists of $\sfG$-equivariant diffeomorphisms of $P$, which map fibres to fibres and hence cover diffeomorphisms of $M$, and the projection of $V$ to a vector field on $M$ is the second arrow in~\eqref{eq:biseq}; equivalently, $\Gamma(TP)^\sfG=\Gamma(TP/\sfG)$ is the Lie algebra of sections of the Atiyah algebroid. Hence, both~\eqref{eq:Atseq} and~\eqref{eq:Biseq} can be used to obtain the infinitesimal exact sequences~\eqref{eq:atseq} and~\eqref{eq:biseq}. Moreover, \eqref{eq:biseq} is a short exact sequence of Lie--Rinehart algebras over $\scC^\infty(M)$: the anchor of $\fraut_P$ is the projection to $\frdiff(M)=\Gamma(TM)$, followed by the action of vector fields on functions, and the anchor of $\frgauge_P$ vanishes.

		\begin{example}\label{ex:bistriv}
			Consider the trivial principal bundle $P=M\times \sfG$ with $\sfG$ acting by right multiplication on the second factor. The morphisms of the Atiyah groupoid can be identified with triples $(x,g,y)$, where $[(x,g_1),(y,g_2)]\mapsto(x,g_1g_2^{-1},y)$, with target $x$ and source $y$, and the composition is $(x,g,y)\circ(y,h,z)=(x,gh,z)$. Hence, a bisection is the same as a pair $(\Phi,g)$, consisting of a diffeomorphism $\Phi$ of $M$ and a smooth map $g:M\rightarrow\sfG$ (an element of the gauge group), via $x\mapsto(\Phi(x),g(x),x)$, and the group structure reads as
			\begin{equation}
				(\Phi_1,g_1)(\Phi_2,g_2)\ =\ \big(\Phi_1\circ\Phi_2,(g_1\circ\Phi_2)\,g_2\big)\,.
			\end{equation}
			Thus, $\sfAut_P\cong\sfBi\sfAt_P$ is a semidirect product of $\sfDiff(M)$ and $\sfMaps(M,\sfG)$, the gauge group of smooth maps $M\rightarrow\sfG$ with pointwise multiplication. In the language of automorphisms of $P$, an automorphism $\tilde\Phi$ is, due to $\sfG$-equivariance, uniquely determined by its values $\tilde\Phi(x,\unit)\eqqcolon(\Phi(x),g(x))$, and these are precisely the data of the corresponding bisection. This is the convention used for twisted Cartesian products in \cref{ssec:twCart_aut}, cf.~\eqref{eq:Aut_product}.

			The corresponding Lie algebra is the semidirect product $\Gamma(TM)\ltimes\sfMaps(M,\frg)$ of the Lie algebra $\Gamma(TM)$ of vector fields on $M$ and the Lie algebra of smooth maps $M\rightarrow\frg$ with the pointwise bracket, where $\frg$ is the Lie algebra of $\sfG$. Identifying $(X,A)$ with the $\sfG$-invariant vector field $(x,g)\mapsto(X(x),-A(x)g)$ on $P$, the commutator of vector fields yields the bracket
			\begin{equation}\label{eq:semidirect_bracket}
				[(X,A),(X',A')]\ \coloneqq\ \big([X,X'],[A,A']+X(A')-X'(A)\big)
			\end{equation}
			for all $X,X'\in\Gamma(TM)$ and $A,A'\in\sfMaps(M,\frg)$, where vector fields act on maps by differentiation.
		\end{example}

		\subsection{Local description}\label{ssec:local_ordinary}

		\paragraph{Geometric perspective.}
		For a non-trivial bundle, we choose local trivialisations $P|_{U_a}\cong U_a\times \sfG$ over an open cover $U=\coprod_aU_a\rightarrow M$, and we denote by $(x,g)_a$ a point in the $a$-th trivialisation. The transition functions $g_{ab}:U_{ab}\coloneqq U_a\cap U_b\rightarrow\sfG$ are defined by $(x,g)_b=(x,g_{ab}(x)g)_a$, so that $g_{ab}g_{bc}=g_{ac}$ on $U_{abc}$. In the local description, we consider diffeomorphisms of $M$ that are compatible with the cover in the following sense.
		\begin{definition}\label{def:Diff_U}
			We denote by $\sfDiff_U(M)$ the group of diffeomorphisms $\Phi$ of $M$ that map patches of the cover bijectively to patches of the cover, i.e.~for which there is a bijective relabelling $a\mapsto\Phi(a)$ of the indices with $\Phi(U_a)=U_{\Phi(a)}$.
		\end{definition}
		\noindent For $\Phi\in\sfDiff_U(M)$, an automorphism covering $\Phi$ is locally given by
		\begin{subequations}
			\begin{equation}
				(x,g)_a\ \mapsto\ \big(\Phi(x),g_a(x)g\big)_{\Phi(a)}
			\end{equation}
			for a collection $g\coloneqq\{g_a\}$ of maps $g_a:U_a\rightarrow\sfG$, and compatibility on overlaps amounts to
			\begin{equation}\label{eq:Bis1}
				g_a(x)\,g_{ab}(x)\ =\ g_{\Phi(a)\Phi(b)}(\Phi(x))\,g_b(x)~.
			\end{equation}
		\end{subequations}
		This equation is the local expression of the fact that every automorphism $\tilde\Phi$ of $P$ covering $\Phi$ factorises over the pullback $\Phi^*P$, as follows from the universal property of the pullback. It says how the local gauge transformations have to glue in order to form, together with the diffeomorphisms in $\sfDiff_U(M)$, the automorphisms of $P$ covering them. Diffeomorphisms of $M$ that do not permute the patches are only captured after passing to a different cover, and we do not consider them in the local description.

		Correspondingly, the Lie algebra $\fraut_P$ has the local description in terms of pairs $(X,A)$ of a vector field $X\in\Gamma(TM)$ and smooth maps $A\coloneqq\{A_a\}$, $A_a:U_a\rightarrow\frg$, satisfying\footnote{In order to keep the notation simple, here and everywhere else we pretend that we are dealing with matrix Lie groups.}
		\begin{equation}\label{eq:bis1}
			A_b\ =\ g_{ab}^{-1}A_ag_{ab}+g_{ab}^{-1}X(g_{ab})~.
		\end{equation}
		This follows by expanding $g_a=\unit+A_a+\cdots$ and $\Phi=\sfid-X+\cdots$ in~\eqref{eq:Bis1}. Here, $X$ is arbitrary: the dual-number point $\sfid-\varepsilon X$, with $\varepsilon^2=0$, acts on the functions on each $U_a$ separately, so that neither relabellings of patches nor the condition $\Phi(U_a)=U_{\Phi(a)}$ arise, and the restriction to $\sfDiff_U(M)$ is not seen by this formal linearisation. The latter can therefore contain more than the velocities of smooth paths of automorphisms covering $\sfDiff_U(M)$: e.g.~for $M=\IR$ covered by $\IR$ and $(0,\infty)$, every element of $\sfDiff_U(M)$ fixes $0$, whereas $X=\partial_x$ is allowed in~\eqref{eq:bis1}. Here and below, Lie algebras of automorphism groups are understood in this formal sense, cf.~\cref{ssec:simplicial_Diff}.

		\begin{remark}\label{rem:pullbackiso}
			Principal bundles $P$ and $P'$ that are isomorphic over the identity are described by cohomologous transition functions; on a common refinement of their trivialising covers,
			\begin{equation}
				g'_{ab}\ =\ g_a^{-1}g_{ab}g_b
				~~~\Longleftrightarrow~~~
				g_ag'_{ab}\ =\ g_{ab}g_b
			\end{equation}
			for some local maps $g_a:U_a\rightarrow\sfG$.
		\end{remark}

		\paragraph{Algebraic perspective.}
		We replace the Atiyah groupoid $\sfAt_P$ by the automorphism group $\sfAut_P$, and the Atiyah Lie algebroid $\frat_P$ by the Lie--Rinehart pair $\fraut_P$. As we have seen, on a patch $U_a$ with $P_a\coloneqq P|_{U_a}\cong U_a\times \sfG$, we have $\Gamma(\frat_{P_a})\cong\fraut_{P_a}=\Gamma(TU_a)\ltimes \sfMaps(U_a,\frg)$. The anchor is the projection onto the first factor, and a $\scC^\infty(U_a)$-linear section $\sfs$ of it is of the form
		\begin{equation}\label{eq:section1}
			\sfs(X)\ =\ \big(X,\bmA_a(X)\big)
		\end{equation}
		with $\bmA_a\in\Omega^1(U_a,\frg)$. Here and throughout, we use the following convention: plain symbols such as $A_a$ denote Lie-algebra-valued smooth functions that are components of infinitesimal automorphisms, and bold symbols such as $\bmA_a$ denote differential forms whose evaluations on vector fields are such components: $\bmA_a(X)=A_a$. The same convention applies to curvatures and, in the later sections, to the higher-form potentials and their curvatures. Gauge parameters and higher gauge parameters are denoted by Greek or lower-case Latin letters, and those that are differential forms are set in bold as well. From~\eqref{eq:bis1}, applied to $\sfs(X)$ with $X(g_{ab})=(\rmd g_{ab})(X)$, it follows that these local sections glue to a $\scC^\infty(M)$-linear section of~\eqref{eq:biseq} if and only if
		\begin{equation}\label{eq:gaugeA}
			\bmA_b\ =\ g_{ab}^{-1}\bmA_ag_{ab}+g_{ab}^{-1}\rmd g_{ab}~,
		\end{equation}
		i.e.~if and only if the $\bmA_a$ are the local connection $1$-forms of a connection on $P$. Hence, we can also define connections on a principal bundle from this algebraic perspective. Note that $\scC^\infty(M)$-linearity of the section $\sfs$ is essential here: a section of~\eqref{eq:biseq} that is not $\scC^\infty(M)$-linear does not, in general, come from a connection.

		\paragraph{Curvature.}
		Using the bracket~\eqref{eq:semidirect_bracket} of $\fraut_{P_a}$, the failure of the section~\eqref{eq:section1} to be a morphism of Lie algebras\footnote{We note that the anchor is automatically preserved because $\rho\circ \sfs=\sfid$.} is
		\begin{subequations}
			\begin{equation}\label{eq:curv1}
				\begin{aligned}
					\big[\sfs(X),\sfs(Y)\big]-\sfs([X,Y])\ &=\ \big[(X,\bmA_a(X)),(Y,\bmA_a(Y))\big]-\big([X,Y],\bmA_a([X,Y])\big)
					\\
					&=\ \big(0,X(\bmA_a(Y))-Y(\bmA_a(X))-\bmA_a([X,Y])+[\bmA_a(X),\bmA_a(Y)]\big)
					\\
					&\eqqcolon\ \big(0,F_a\big)\,.
				\end{aligned}
			\end{equation}
			This is an element of $\fraut_{P_a}$ with vanishing vector field component, and, in accordance with the above convention, its component $F_a=\bmF_a(X,Y)$ 
			is the value on $X$ and $Y$ of the \uline{local curvature $2$-form}
			\begin{equation}\label{eq:curv1a}
				\bmF_a\ \coloneqq\ \rmd\bmA_a+\tfrac12[\bmA_a,\bmA_a]~.
			\end{equation}
		\end{subequations}

		\begin{remark}\label{rem:connection_dg}
			A perhaps more convenient formulation is the following. Consider the differential graded Lie algebra $\Omega^\bullet(\coprod_aU_a,\frg)$ of $\frg$-valued differential forms and its Maurer--Cartan elements, i.e.~elements of degree~$1$ (local $1$-forms) $\bmA_a$ satisfying
			\begin{equation}\label{eq:MC1}
				\rmd\bmA_a+\tfrac12[\bmA_a,\bmA_a]\ =\ 0~.
			\end{equation}
			If, moreover, the $\bmA_a$ satisfy~\eqref{eq:gaugeA}, then we have a flat connection on $P$. The failure of $\bmA_a$ to be a Maurer--Cartan element is locally a $\frg$-valued $2$-form, the curvature~\eqref{eq:curv1a}. The Bianchi identity $\nabla_a\bmF_a\coloneqq\rmd\bmF_a+[\bmA_a,\bmF_a]=0$ and the gluing relation
			\begin{equation}\label{eq:F_gluing1}
				\bmF_b\ =\ g_{ab}^{-1}\bmF_ag_{ab}
			\end{equation}
			of the local curvature $2$-forms are direct consequences of the definition~\eqref{eq:curv1a} and of~\eqref{eq:gaugeA}.

			Note that this perspective is closely related to the one adopted in the $Q$-bundle approach of~\cite{Kotov:2007nr,Gruetzmann:2014ica}; see also~\cite{Cartan:1949aaa,Cartan:1949aab} for related work and, for the higher case,~\cite{Sati:2008eg}.
		\end{remark}

		\begin{remark}
			We have formulated connections using local trivialisations of principal bundles. The reason for this is that this description is most amenable to computations in quantum field theory, a key area of application.
		\end{remark}

		\section{Simplicial principal bundles and their Atiyah sequence}\label{sec:higher_gauge}

		We use simplicial principal bundles to model higher principal bundles~\cite{Jurco:2005qj,Jurco:2016qwv,Schreiber:1207.0249,Bunk:2020wla}, and, in \cref{sec:higher_connections}, we introduce connections on these to model the higher or categorified connections appearing in higher gauge theory~\cite{Baez:0511710,Jurco:2019woz,Borsten:2024gox}. In this section, we first discuss the simplicial groups of diffeomorphisms of simplicial manifolds and their linearisations, in particular for nerves of \v Cech groupoids. We then review the simplicial Atiyah groupoid and the simplicial group of internal automorphisms of a simplicial principal bundle. Differentiating this simplicial group and passing to Moore complexes, we obtain the higher Atiyah sequence, both of hypercrossed complexes and of differential graded Lie algebras; the latter is a central object of this paper.\footnote{For a model-free approach to the higher Atiyah sequence in a higher topos, see~\cite{Narozny:2027aa}.}

		\subsection{Simplicial manifolds and their diffeomorphisms}\label{ssec:simplicial_Diff}

		We first introduce the simplicial group of diffeomorphisms of a simplicial manifold and its formal linearisation, the simplicial Lie algebra of vector fields, cf.~\cref{def:simplicial_Diff,def:diff_simplicial}, and we determine both for nerves of \v Cech groupoids, cf.~\cref{prop:Diff_Cech,prop:diff_Cech}.

		\paragraph{Conventions.}
		We assume that the reader is familiar with the basic notions of the theory of simplicial sets and simplicial manifolds; standard references are~\cite{May:book:1967,Goerss:1999aa,Curtis:1971:107-209,Moore:1955aa,Henriques:2006aa}. Our conventions follow~\cite{Jurco:2016qwv} and are collected in \cref{sec:appendix}; in particular, morphisms are composed from right to left. In the following, let $\scM$ be a simplicial manifold. We denote the face and degeneracy maps by $\sff_i$ and $\sfd_i$, respectively.

		\paragraph{Simplicial diffeomorphisms.}
		The simplicial group of diffeomorphisms of $\scM$ is defined as an internal hom in the simplicial category; see \cref{ssec:inthom}. Recall that $\Delta^q$ denotes the standard simplicial $q$-simplex, and $\Delta_q\in\Delta^q_q$ the non-degenerate simplicial $q$-simplex, cf.~\cref{ssec:simplicial_basics}. Faces and degeneracies of internal homs, i.e.~in the direction of $q$, are denoted by $\sff^\Delta_i$ and $\sfd^\Delta_i$, cf.~\cref{ssec:inthom}.

		\begin{definition}\label{def:simplicial_Diff}
			The \uline{simplicial group of diffeomorphisms} of $\scM$, denoted by $\uline{\sfDiff}(\scM)$, is the collection (for each $q$) of smooth simplicial maps $\Phi:\scM\times\Delta^q\rightarrow\scM$ for which $(x,u)\mapsto(\Phi(x,u),u)$ is a simplicial diffeomorphism of $\scM\times\Delta^q$, i.e.~it is degree-wise smooth in $x$ with an inverse that is also smooth in $x$. The group multiplication is $(\Phi_1\Phi_2)(x,u)\coloneqq\Phi_1(\Phi_2(x,u),u)$, and the simplicial structure in the direction of $q$ is that of the internal hom, $(\sff^\Delta_i\Phi)(x,u)\coloneqq\Phi(x,\phi_iu)$ and $(\sfd^\Delta_i\Phi)(x,u)\coloneqq\Phi(x,\delta_iu)$, cf.~\eqref{eq:inthom_faces}. We write $\sfDiff(\scM)\coloneqq\uline{\sfDiff}(\scM)_0$.
		\end{definition}

		\paragraph{Simplicial vector fields.}
		Formally, we would like to differentiate $\uline{\sfDiff}(\scM)$ degree-wise. Making this precise would require the choice of a topology and a smooth structure on the infinite-dimensional groups involved, cf.~e.g.~\cite{Neeb:1501.06269,Schmeding:1409.1428,Schmeding:1506.05415,Schmeding:1506.05587}. We avoid these issues by linearising formally, using the dual numbers $R_1=\IR[\varepsilon]/(\varepsilon^2)$, cf.~also~\eqref{eq:Weil_algebras} below. Let $X=(X_p(-,u))$ be a collection of vector fields on the $\scM_p$, with $u\in\Delta^q_p$. Then $\Phi^*_u\coloneqq\sfid-\varepsilon X_p(-,u)$ is an automorphism of the $R_1$-algebra $\scC^\infty(\scM_p)\otimes R_1$, and we call $\sfid-\varepsilon X$ an \uline{$R_1$-point} of $\uline{\sfhom}(\scM,\scM)_q$ if it is simplicial when read on pullbacks of functions, i.e.~if
		\begin{equation}\label{eq:R1_simplicial}
			\sff_i^*\circ\Phi^*_{\sff_iu}\ =\ \Phi^*_u\circ\sff_i^*
			\eand
			\sfd_i^*\circ\Phi^*_{\sfd_iu}\ =\ \Phi^*_u\circ\sfd_i^*
		\end{equation}
		for all $i$; since $\sfid-\varepsilon X$ is invertible, it is then also an $R_1$-point of $\uline{\sfDiff}(\scM)_q$. Applying~\eqref{eq:R1_simplicial} to functions $h$ on $\scM_{p-1}$ gives $(X_{p-1}(-,\sff_iu)h)(\sff_ix)=(X_p(-,u)(h\circ\sff_i))(x)$, and similarly for the degeneracy maps. Hence, with the \uline{tangent simplicial manifold} $T\scM$, $(T\scM)_p\coloneqq T\scM_p$, with face and degeneracy maps $T\sff_i$ and $T\sfd_i$ and projection $\pi_{T\scM}:T\scM\rightarrow\scM$, $\sfid-\varepsilon X$ is an $R_1$-point if and only if
		\begin{equation}\label{eq:diff_simplicial}
			T\sff_i\big(X_p(x,u)\big)\ =\ X_{p-1}(\sff_ix,\sff_iu)
			\eand
			T\sfd_i\big(X_p(x,u)\big)\ =\ X_{p+1}(\sfd_ix,\sfd_iu)
		\end{equation}
		for all $i$, i.e.~if and only if $X:\scM\times\Delta^q\rightarrow T\scM$ is a smooth simplicial map with $\pi_{T\scM}\circ X=\pr_\scM$. The conditions for the degeneracy maps do not follow from those for the face maps, since $T\sff_i$ need not be injective. Since brackets of $f$-related vector fields are $f$-related for every smooth map $f$, such collections are closed under the commutator of vector fields for each $u$.
		\begin{definition}\label{def:diff_simplicial}
			The \uline{simplicial Lie algebra of vector fields} $\uline{\frdiff}(\scM)$ has as simplicial $q$-simplices the collections $X$ of vector fields on the $\scM_p$ satisfying~\eqref{eq:diff_simplicial}, with Lie bracket $[X,Y]_p(-,u)\coloneqq[X_p(-,u),Y_p(-,u)]$ and with the simplicial structure in the direction of $q$ given, as in \cref{def:simplicial_Diff}, by $(\sff^\Delta_iX)(x,u)\coloneqq X(x,\phi_iu)$ and $(\sfd^\Delta_iX)(x,u)\coloneqq X(x,\delta_iu)$.
		\end{definition}
		\noindent No condition on the supports of the vector fields is imposed.

		\paragraph{Diffeomorphisms of \v Cech nerves.}
		In most of this paper, $\scM$ is the nerve $\CechN{U}$ of the \v Cech groupoid of an open cover $U=\coprod_aU_a\rightarrow M$ of a manifold $M$, cf.~\cref{ex:Cech}, whose simplicial $p$-simplices are tuples $(x,a_0,\ldots,a_p)$ with $x\in U_{a_0\cdots a_p}\coloneqq U_{a_0}\cap\cdots\cap U_{a_p}$, and whose face and degeneracy maps act only on the labels. Recall from \cref{rem:manifolds} that the patches of $U$ are connected and that no patch is listed twice. As the nerve of a groupoid with at most one morphism between any two objects, $\CechN{U}$ is $1$-coskeletal.
		\begin{proposition}\label{prop:Diff_Cech}
			The simplicial group $\uline{\sfDiff}(\CechN{U})$ is constant, and assigning to an element its underlying diffeomorphism of $M$ yields isomorphisms of groups $\uline{\sfDiff}(\CechN{U})_q\cong\sfDiff_U(M)$ for all $q$. Explicitly, the simplicial $q$-simplices of $\uline{\sfDiff}(\CechN{U})$ are the maps $\Phi(x,a_0,\ldots,a_p,u)=(\Phi(x),\Phi(a_0),\ldots,\Phi(a_p))$ for all $u\in\Delta^q_p$, with $\Phi\in\sfDiff_U(M)$ and its relabelling as in \cref{def:Diff_U}.
		\end{proposition}
		\begin{proof}
			Since a simplicial simplex of $\CechN{U}$ is determined by its vertices, $\Phi\in\uline{\sfDiff}(\CechN{U})_q$ is determined by its values $\Phi((x,a),k)=(\Phi_k(x,a),r_k(x,a))$ at the vertices of $\CechN{U}\times\Delta^q$, with $r_k(x,a)$ a label. The edges $((x,a,b),(k,k))$ and $((x,a,a),(k,l))$ are mapped to simplicial simplices all of whose vertices lie over the same point of $M$, and so $\Phi_k(x,a)=\Phi(x)$ for a diffeomorphism $\Phi$ of $M$, and $r_k(x,a)$ is locally constant in $x$; since the patches are connected, $r_k(x,a)\eqqcolon r_k(a)$ is independent of $x$. Since $(x,a)\mapsto(\Phi(x),r_k(a))$ is a bijection of $\CechN{U}_0=\coprod_aU_a$, the images $\Phi(U_a)$ of the patches with $r_k(a)=b$ are disjoint and open, and they cover $U_b$; since $U_b$ is connected, it is the image of a single patch, and so $\Phi\in\sfDiff_U(M)$. By non-redundancy, $r_k(a)$ is the unique label $b$ with $\Phi(U_a)=U_b$; in particular, it is independent of $k$. Conversely, every $\Phi\in\sfDiff_U(M)$ defines the simplicial map $(x,a_0,\ldots,a_p,u)\mapsto(\Phi(x),\Phi(a_0),\ldots,\Phi(a_p))$, which is a simplicial diffeomorphism with inverse given by $\Phi^{-1}$ and the inverse relabelling. The face and degeneracy maps in the direction of $q$ only change the argument $u$, on which nothing depends, and products correspond to compositions of the underlying diffeomorphisms.
		\end{proof}
		\noindent Without non-redundancy, $r_k$ may depend on $k$, e.g.~for the cover of a point by two copies of itself, and $\uline{\sfDiff}(\CechN{U})$ is not constant. As in \cref{ssec:local_ordinary}, we always work with a fixed presentation.

		\begin{proposition}\label{prop:diff_Cech}
			The simplicial Lie algebra $\uline{\frdiff}(\CechN{U})$ is the constant simplicial Lie algebra $\Gamma(TM)$ of all smooth vector fields on $M$, with the Lie bracket of vector fields. Consequently, its Moore complex is $\Gamma(TM)$, concentrated in degree~$0$, with vanishing differential.
		\end{proposition}
		\begin{proof}
			Since the face and degeneracy maps of $\CechN{U}$ leave the point $x$ unchanged, their tangent maps act as the identity, and an element of $\uline{\frdiff}(\CechN{U})_q$ is a collection of vector fields $X_p(-,a_0,\ldots,a_p,u)$ on the $U_{a_0\cdots a_p}$ with, by~\eqref{eq:diff_simplicial}, $X_p(x,a_0,\ldots,a_p,u)=X_{p-1}(x,\sff_i(a_0,\ldots,a_p),\sff_iu)$, and iterating, the value of $X_p$ at a simplicial $p$-simplex equals the value of $X_0$ at each of its vertices.

			Applied to the simplicial $1$-simplices $((x,a,b),(k,l))$ with $x\in U_{ab}$ and $k\leq l$, this gives $X_0(x,a,k)=X_0(x,b,l)$. Hence, $X_0(x,a,k)=X(x)$ for a smooth vector field $X$ on $M$, independent of the label and of the vertex $k$ of $\Delta^q$, and $X_p(x,a_0,\ldots,a_p,u)=X(x)$ for all $p$. Conversely, every vector field $X$ on $M$ defines such a collection by restriction to the open subsets $U_{a_0\cdots a_p}$, which is compatible with all face and degeneracy maps. Thus, $\uline{\frdiff}(\CechN{U})_q=\Gamma(TM)$ for all $q$, with all face and degeneracy maps in the direction of $q$ the identity, and the bracket is the commutator of vector fields. For a constant simplicial Lie algebra, $\sfM_q=\bigcap_{i=0}^{q-1}\ker\sff_i$ vanishes for $q\geq1$, cf.~\cref{ssec:MooreDK}.
		\end{proof}
		\noindent In contrast to \cref{prop:Diff_Cech}, the cover imposes no restriction infinitesimally, for the same reason as in \cref{ssec:local_ordinary}.

		\subsection{Simplicial Atiyah groupoid}\label{ssec:simplicial_Atiyah}

		We first recall simplicial principal bundles and their simplicial Atiyah groupoids, and we then introduce the simplicial group $\uline{\sfAut}_\scP$ of internal automorphisms, cf.~\cref{def:simplicial_Aut}, whose higher simplices are homotopies between automorphisms and which replaces the group of bisections of the Atiyah groupoid.

		\paragraph{Simplicial principal bundles.}
		In the following, let $\scG$ be a simplicial Lie group and $\scM$ a simplicial manifold.

		\begin{definition}\label{def:simplicial_bundle}
			A \uline{simplicial principal bundle} with structure group $\scG$ is a simplicial map $\pi:\scP\rightarrow\scM$ of simplicial manifolds such that each $\pi_p:\scP_p\rightarrow\scM_p$ is a principal $\scG_p$-bundle and the face and degeneracy maps of $\scP$ are principal bundle morphisms, i.e.~$\sff_i(zg)=\sff_iz\,\sff_ig$ and $\sfd_i(zg)=\sfd_iz\,\sfd_ig$ for all $z\in\scP_p$ and $g\in\scG_p$.
		\end{definition}

		\paragraph{Simplicial Atiyah groupoid.}
		Let $\scP\rightarrow\scM$ be a simplicial principal bundle. We can form degree-wise Atiyah Lie groupoids, and since all maps involved in the construction are compatible with the simplicial structure, we obtain a simplicial Lie groupoid, cf.~\cite{0521499283,Jurco:2005qj}.

		\begin{definition}\label{def:simplicial_Atiyah}
			The collection $(\scP_p\times \scP_p)/\scG_p$ with its degree-wise groupoid structure and the face and degeneracy maps $\sff_i[z_1,z_2]\coloneqq[\sff_iz_1,\sff_iz_2]$ and $\sfd_i[z_1,z_2]\coloneqq[\sfd_iz_1,\sfd_iz_2]$ is called the (simplicial) \uline{Atiyah Lie groupoid} of $\scP$ and denoted by $\sfAt_\scP$.
		\end{definition}
		The morphisms $\sfAt_{\scP,1}$ and the objects $\sfAt_{\scP,0}$ are both simplicial manifolds. In each simplicial degree $p$, we have a Lie groupoid, and all face and degeneracy maps are groupoid morphisms. We keep the notation $\sfsrc$ and $\sftrg$ for the (simplicial) source and target, respectively.

		\paragraph{Simplicial automorphisms.}
		As for diffeomorphisms, cf.~\cref{def:simplicial_Diff}, the simplicial group of automorphisms of $\scP$ is defined as an internal hom in the simplicial category.
		\begin{definition}\label{def:simplicial_Aut}
			The \uline{simplicial group of automorphisms} of $\scP$, denoted by $\uline{\sfAut}_\scP$, is the collection (for each $q$) of smooth simplicial maps $\tilde\Phi:\scP\times\Delta^q\rightarrow\scP$ for which $(z,u)\mapsto(\tilde\Phi(z,u),u)$ is a simplicial diffeomorphism of $\scP\times\Delta^q$, which are equivariant with respect to the $\scG$-action on $\scP$, and which cover an element $\Phi\in\uline{\sfDiff}(\scM)_q$, i.e.~$\pi(\tilde\Phi(z,u))=\Phi(\pi(z),u)$.

			The group multiplication is $(\tilde\Phi_1\tilde\Phi_2)(z,u)\coloneqq\tilde\Phi_1(\tilde\Phi_2(z,u),u)$, and the unit and the inverse are evident. The simplicial structure (in the direction of $q$) on $\uline{\sfAut}_\scP$ is defined as in \cref{def:simplicial_Diff}, cf.~\eqref{eq:inthom_faces}. We write $\sfAut_\scP\coloneqq(\uline{\sfAut}_\scP)_0$ for the group of automorphisms of $\scP$. The \uline{simplicial group of gauge transformations} $\uline{\sfGauge}_\scP$ is the simplicial subgroup of $\uline{\sfAut}_\scP$ of those $\tilde\Phi$ with $\Phi=\sfid$, and we write $\sfGauge_\scP\coloneqq(\uline{\sfGauge}_\scP)_0$.
		\end{definition}

		\begin{remark}\label{rem:why_inthom}
			A simplicial $q$-simplex of $\uline{\sfAut}_\scP$ is a family of automorphisms of $\scP$ parametrised by $u\in\Delta^q$, and the face maps $\sff^\Delta_i$ restrict such a family to the faces of $\Delta^q$, cf.~\cref{ssec:inthom}. Thus, $\uline{\sfAut}_\scP$ models the higher group of symmetries of $\scP$: automorphisms, homotopies between automorphisms, homotopies between homotopies, etc. Its Moore complex, cf.~\cref{ssec:MooreDK}, isolates the new data in each degree: $\sfM_0\uline{\sfAut}_\scP=\sfAut_\scP$, and $\sfM_k\uline{\sfAut}_\scP$ for $k\geq1$ consists of $k$-fold homotopies all of whose faces except the last are trivial, e.g.~for $k=1$, homotopies from an automorphism to the identity. After linearisation, these provide the values of the $(k+1)$-form potentials of a higher connection, cf.~\cref{sec:higher_connections}; without the dependence on $u$, only $1$-form potentials would arise. For ordinary principal bundles, $\uline{\sfAut}_\scP$ is constant in the direction of $q$, cf.~\cref{sec:ordinary_again}, whereas for principal $2$- and $3$-bundles, $\sfM\uline{\sfAut}_\scP$ has length~$1$ and~$2$, respectively, cf.~\cref{prop:finite_Aut,prop:finite_Aut3}. The new data reside on simplicial simplices that are degenerate in the direction of $p$ but non-degenerate in the direction of $q$, such as $((x,a,a),(0,1))$, cf.~\cref{ssec:inthom}. Note that $u$ enters only through automorphisms, not through the bundle itself.
		\end{remark}

		\paragraph{Simplicial automorphisms as simplicial bisections.}
		For completeness, we also present the simplicial group of bisections; it is again defined as an internal hom in the simplicial category.

		\begin{definition}\label{def:simbis}
			Let $\caG$ be a simplicial Lie groupoid. For each $q$, a $q$-simplex of the simplicial group $\uline{\sfBi}\caG$ of \uline{bisections} of $\caG$ is a smooth simplicial map $b:\caG_0\times\Delta^q\rightarrow\caG_1$ such that for each $(x,u)\in\caG_0\times\Delta^q$, we have $\sfsrc(b(x,u))=x$, and $\Phi_b(x,u)\coloneqq\sftrg(b(x,u))$ defines a simplicial diffeomorphism $(x,u)\mapsto(\Phi_b(x,u),u)$ of $\caG_0\times\Delta^q$. The degree-wise group structure is given, as in the ordinary case, by
			\begin{equation}
				(b_1b_2)(x,u)\ \coloneqq\ b_1(\Phi_{b_2}(x,u),u)\circ b_2(x,u)~,
			\end{equation}
			and the unit and the inverse are as in the ordinary case. Together with the simplicial structure in the direction of $q$, defined by $(\sff^\Delta_ib)(x,u)\coloneqq b(x,\phi_iu)$ and $(\sfd^\Delta_ib)(x,u)\coloneqq b(x,\delta_iu)$, this defines the \uline{simplicial Lie group of bisections} $\uline{\sfBi}\caG$.
		\end{definition}

		\begin{proposition}\label{prop:simplicial_biAt}
			The simplicial Lie groups $\uline{\sfBi}\sfAt_\scP$ and $\uline{\sfAut}_\scP$ are isomorphic.
		\end{proposition}

		\begin{proof}
			The proof is completely analogous to that of \cref{prop:biAt}, applied degree-wise and for each $u\in\Delta^q$.
		\end{proof}

		In complete analogy with~\eqref{eq:Atseq} and~\eqref{eq:Biseq}, we have the sequences of simplicial Lie groupoids and simplicial Lie groups
		\begin{subequations}
			\begin{equation}\label{eq:Atseqsim}
				\sfAd_\scP\ \longrightarrow\ \sfAt_\scP\ \longrightarrow\ \sfPair(\scM)
			\end{equation}
			and
			\begin{equation}\label{eq:Biseqsim}
				\uline{\sfGauge}_\scP\ \longrightarrow\ \uline{\sfAut}_\scP\ \longrightarrow\ \uline{\sfDiff}(\scM)~,
			\end{equation}
		\end{subequations}
		respectively; as in the ordinary case, the last arrow in~\eqref{eq:Biseqsim} need not be surjective.

		\subsection{Simplicial and higher Atiyah sequence}\label{ssec:higher_Atiyah}

		We differentiate $\uline{\sfAut}_\scP$ degree-wise and pass to Moore complexes, which yields the higher Atiyah sequence in its Dold--Kan and Quillen forms, cf.~\cref{def:highAtDK,def:highAtQ}.

		\paragraph{Differentiation of the simplicial bisection group.}
		In the case of ordinary principal bundles, both the groupoid sequence~\eqref{eq:Atseq} and the sequence of bisection groups~\eqref{eq:Biseq} could be differentiated to the Atiyah exact sequences~\eqref{eq:atseq} and~\eqref{eq:biseq}, respectively, which both defined the same notion of connection. It is not obvious that this remains true in the simplicial setting. After all, the simplicial structures are different: the one of $\sfAt_\scP$ is determined by the original simplicial structure of $\scP$ (in the direction of $p$), whereas the one of $\uline{\sfAut}_\scP$ comes from the simplicial structure of internal homs (in the direction of $q$). It is the latter that encodes homotopies between automorphisms, cf.~\cref{rem:why_inthom}, and hence the higher-form potentials below.

		We therefore take the bisection groups as our starting point, and work with the sequence~\eqref{eq:Biseqsim} of the simplicial automorphism group $\uline{\sfAut}_\scP$. As for $\uline{\sfDiff}(\scM)$, cf.~\cref{ssec:simplicial_Diff}, we linearise formally.
		\begin{definition}\label{def:aut_simplicial}
			The \uline{simplicial Lie algebra of infinitesimal automorphisms} $\uline{\fraut}_\scP$ has as simplicial $q$-simplices the collections $\tilde X$ of vector fields on the $\scP_p$ satisfying~\eqref{eq:diff_simplicial} with $\scM$ replaced by $\scP$, which are $\scG$-invariant, $\tilde X_p(zg,u)=TR_g(\tilde X_p(z,u))$ for $g\in\scG_p$ with $R_g$ the right action, and which cover an element $X\in\uline{\frdiff}(\scM)_q$, $T\pi(\tilde X_p(z,u))=X_p(\pi(z),u)$; i.e.~$\sfid-\varepsilon\tilde X$ is an $R_1$-point of $(\uline{\sfAut}_\scP)_q$. The Lie bracket and the simplicial structure in the direction of $q$ are as in \cref{def:diff_simplicial}. The projection $\uline{\fraut}_\scP\rightarrow\uline{\frdiff}(\scM)$ maps $\tilde X$ to $X$, and the simplicial Lie algebra $\uline{\frgauge}_\scP$ of \uline{infinitesimal gauge transformations} is its kernel.
		\end{definition}
		\noindent Again, no condition on the supports of the vector fields is imposed. An explicit description of $\uline{\fraut}_\scP$ for the twisted Cartesian products introduced in \cref{sec:twCart} is found in~\cref{prop:inMayeq}. The group-level sequence~\eqref{eq:Biseqsim} serves as motivation only, and no regularity of infinite-dimensional Lie groups is used. We obtain a sequence of simplicial Lie algebras
		\begin{equation}\label{eq:biseqsim}
			\uline{\frgauge}_\scP\ \longrightarrow\ \uline{\fraut}_\scP\ \longrightarrow\ \uline{\frdiff}(\scM)~,
		\end{equation}
		which is exact except possibly at the last place: the first arrow is injective and its image is the kernel of the second, since $\uline{\frgauge}_\scP$ is defined as this kernel. Surjectivity of the second arrow is not automatic; we prove it in \cref{thm:lifting} for twisted Cartesian products over \v Cech nerves $\CechN{U}$, which are the cases considered in the remainder of this paper; in this case, $\uline{\frdiff}(\CechN{U})$ is the constant simplicial Lie algebra $\Gamma(TM)$ of all smooth vector fields on $M$, cf.~\cref{prop:diff_Cech}. For a general simplicial base manifold, exactness of~\eqref{eq:biseqsim} is an assumption. In analogy with $\sfAut_\scP=(\uline{\sfAut}_\scP)_0$ and $\sfGauge_\scP=(\uline{\sfGauge}_\scP)_0$, we write $\fraut_\scP\coloneqq(\uline{\fraut}_\scP)_0$ and $\frgauge_\scP\coloneqq(\uline{\frgauge}_\scP)_0$; these are, formally, the Lie algebras of $\sfAut_\scP$ and $\sfGauge_\scP$, and they are the parts of degree~$0$ of both the Dold--Kan and the Quillen forms introduced below.

		\paragraph{Higher-order differentiation.}
		To capture families of automorphisms depending on several parameters, we shall also use points of $\uline{\sfAut}_\scP$ with values in the Weil algebras
		\begin{equation}\label{eq:Weil_algebras}
			R_k\ \coloneqq\ \IR[\varepsilon_1,\ldots,\varepsilon_k]/(\varepsilon_1^2,\ldots,\varepsilon_k^2)~,
		\end{equation}
		cf.~\cite{KolarMichorSlovak:1993baa}.\footnote{These are loosely related to the perhaps more familiar Weil algebra of an $L_\infty$-algebra $\frg$, i.e.~the Chevalley--Eilenberg algebra of the shifted tangent bundle $T[1]\frg[1]$: both describe infinitesimal thickenings, but the additional directions are odd in the latter, whereas the $\varepsilon_i$ in $R_k$ are even.} For $R_1$, this reproduces the linearisation, whilst for $R_2$, it captures infinitesimal bigons, cf.~\cref{ssec:bigons}.

		\paragraph{Higher Atiyah sequence.}
		We then apply the Dold--Kan functor for simplicial Lie algebras of Carrasco--Cegarra~\cite{CarrascoCegarra2017} to~\eqref{eq:biseqsim}. It sends a simplicial Lie algebra to its Moore complex, endowed with the structure of a hypercrossed complex of Lie algebras, and it is exact on the underlying simplicial vector spaces, cf.~\cref{ssec:MooreDK}. Hence, a short exact sequence~\eqref{eq:biseqsim} yields a short exact sequence of the corresponding hypercrossed complexes of Lie algebras. This is a first higher version of the Atiyah sequence. We decorate the resulting hypercrossed complexes by a superscript $\sfDK$ in order to distinguish them from their simplicial counterparts. Note that the functor is applied in the direction of $q$: the part of $\uline{\fraut}^{\sfDK}_\scP$ in degree~$-k$ is the normalised chain complex of $\uline{\fraut}_\scP$ in degree~$k$, i.e.~the linearisation of $\sfM_k\uline{\sfAut}_\scP$, and so consists of infinitesimal $k$-fold homotopies between automorphisms, cf.~\cref{rem:why_inthom}. The direction $p$ enters only through the compatibility conditions with the face and degeneracy maps of $\scM\times\Delta^q$ that define the simplicial Lie algebras in~\eqref{eq:biseqsim}.

		\begin{definition}\label{def:highAtDK}
			If~\eqref{eq:biseqsim} is short exact, the \uline{(Dold--Kan form of the) higher Atiyah sequence} is the short exact sequence of hypercrossed complexes of Lie algebras
			\begin{equation}\label{eq:bisecdgDK}
				\uline{\frgauge}^{\sfDK}_\scP\ \longrightarrow\ \uline{\fraut}^{\sfDK}_\scP\ \xrightarrow{~\sfp~}\ \uline{\frdiff}^{\sfDK}(\scM)~.
			\end{equation}
		\end{definition}

		We note that hypercrossed complexes of Lie algebras are often less convenient in concrete computations. In particular, we shall need a notion of weak morphisms, which corresponds to particular spans\footnote{Butterflies were introduced for crossed modules of groups in~\cite{Aldrovandi:0808.3627} and for crossed modules of Lie algebras in~\cite{Noohi:0910.1818}; analogues for hypercrossed complexes of greater length have yet to be developed.\label{fn:butterflies}} of hypercrossed complexes. We therefore also introduce the alternative perspective of applying Quillen's functor from simplicial Lie algebras to differential graded Lie algebras~\cite{quillen1969}, cf.~\cref{ssec:MooreDK}, to~\eqref{eq:biseqsim}. This functor is not an equivalence of categories, but it is exact, and it preserves and detects weak equivalences, since the homology of the resulting differential graded Lie algebra is the homotopy of the simplicial Lie algebra; for reduced objects over a field of characteristic zero, it induces an equivalence of homotopy theories~\cite{quillen1969}.
		\begin{definition}\label{def:highAtQ}
			If~\eqref{eq:biseqsim} is short exact, the \uline{(Quillen form of the) higher Atiyah sequence} is the short exact sequence of differential graded Lie algebras
			\begin{equation}\label{eq:bisecdgQ}
				\uline{\frgauge}^{\sfQ}_\scP\ \longrightarrow\ \uline{\fraut}^{\sfQ}_\scP\ \xrightarrow{~\sfp~}\ \uline{\frdiff}^{\sfQ}(\scM)~.
			\end{equation}
		\end{definition}
		\noindent The hypercrossed complexes of Lie algebras and the differential graded Lie algebras have the same underlying graded vector spaces, namely those of the Moore complexes, and their differentials, $\sff_q$ and $(-1)^q\sff_q$ on $\sfM_q$, respectively, agree up to a sign, cf.~\cref{ssec:MooreDK}. We also sometimes refer to the images of the Quillen functor as the differential graded Lie algebras underlying the hypercrossed complexes. For $\scM=\CechN{U}$, \cref{prop:diff_Cech} implies that $\uline{\frdiff}^{\sfDK}(\CechN{U})=\uline{\frdiff}^{\sfQ}(\CechN{U})=\Gamma(TM)$, concentrated in degree~$0$, with vanishing differential and with the Lie bracket of vector fields: both have the Moore complex as their underlying complex, cf.~\cref{ssec:MooreDK}, and in degree~$0$ the bracket of the Quillen form is that of $\uline{\frdiff}(\CechN{U})_0$, since for $q_1=q_2=0$ the only shuffle is the trivial one.

		\paragraph{Action of automorphisms.}
		The simplicial group $\uline{\sfAut}_\scP$ acts degree-wise on the simplicial Lie algebra $\uline{\fraut}_\scP$: a simplicial $q$-simplex $g$ of $\uline{\sfAut}_\scP$, i.e.~a $q$-parameter family of automorphisms, acts on $(\uline{\fraut}_\scP)_q$ by the push-forward $g_*$ of vector fields along $g(-,u)$ for $u\in\Delta^q$. Since $g$ is $\scG$-equivariant and simplicial, $g_*$ is an automorphism of Lie algebras that maps $(\uline{\frgauge}_\scP)_q$ to itself and induces the push-forward along the underlying family of diffeomorphisms on $\uline{\frdiff}(\scM)_q$, and these automorphisms are compatible with the face and degeneracy maps in the direction of $q$, i.e.~$\sff^\Delta_i(g_*a)=(\sff^\Delta_ig)_*(\sff^\Delta_ia)$ and similarly for $\sfd^\Delta_i$. In particular, a vertex $g\in(\uline{\sfAut}_\scP)_0=\sfAut_\scP$ acts on all levels via its degeneracies, i.e.~as a $u$-independent family, and hence by an automorphism of the sequence~\eqref{eq:biseqsim}, which, by functoriality, induces automorphisms of the higher Atiyah sequences~\eqref{eq:bisecdgDK} and~\eqref{eq:bisecdgQ}. For a gauge transformation, i.e.~$g\in\sfGauge_\scP$, these automorphisms are the identity on $\uline{\frdiff}(\scM)$. For an ordinary principal bundle, this is the adjoint action of $\sfGauge_P$ on the sequence~\eqref{eq:biseq} of sections of the Atiyah algebroid sequence. The higher simplices of $\uline{\sfGauge}_\scP$ give rise to homotopies between such automorphisms, cf.~\cref{ssec:gauge_general}.

		\section{Presentation with twisted Cartesian products}\label{sec:concrete}

		In this section, we present simplicial principal bundles over \v Cech nerves of open covers as twisted Cartesian products, describe their infinitesimal automorphisms explicitly, and prove that the higher Atiyah sequence is short exact.

		\subsection{Twisted Cartesian products}\label{sec:twCart}

		We introduce twisted Cartesian products and show, using pseudo-sections, that over good covers they exhaust all simplicial principal bundles, cf.~\cref{prop:pseudo_section}.

		\begin{remark}
			In this paper, we make use of the \v Cech groupoid of an ordinary cover of the base manifold. This can certainly be replaced by a more general surjective submersion at any stage. Although this may be more elegant in some settings, it does not provide any additional generality: every surjective submersion admits local sections, so any presentation over $Y$ with $Y\rightarrow M$ a surjective submersion pulls back to an open cover. A disadvantage of using a general surjective submersion $Y\rightarrow M$ in our discussion would be the additional vector fields on $Y$ that are vertical with respect to $Y\rightarrow M$, which would have to be quotiented out.
		\end{remark}

		\paragraph{Twisted Cartesian products.}
		Let $\scG$ be a simplicial Lie group and $\scM$ a simplicial base manifold. Unless stated otherwise, a principal $\scG$-bundle will henceforth mean a twisted Cartesian product. We use the convention of~\cite{May:book:1967}, in which the face map $\sff_0$ is twisted, except that we turn the left $\scG$-action used there into a right one via $(g,x)\mapsto(x,g^{-1})$, in accordance with \cref{sec:ordinary}.

		\begin{definition}\label{def:tau}
			A collection of smooth maps $\tau:\scM_p\rightarrow\scG_{p-1}$ for $p\geq1$ is called a \uline{twisting function} if it satisfies
			\begin{subequations}\label{eq:tau}
				\begin{align}
					\sff_0\tau(x)\,\tau(\sff_0x)\ &=\ \tau(\sff_1x)~,\label{eq:tauzero}
					\\
					\sff_i\tau(x)\ &=\ \tau(\sff_{i+1}x)
					\efor
					i\ >\ 0~,\label{eq:taunonzero}
					\\
					\sfd_i\tau(x)\ &=\ \tau(\sfd_{i+1}x)
					\efor
					i\ \geq\ 0~,\label{eq:stau}
					\\
					\tau(\sfd_0x)\ &=\ \unit\label{eq:szerotau}
				\end{align}
			\end{subequations}
			for all $x\in\scM_p$.
		\end{definition}

		Over the nerve of a \v Cech groupoid, a twisting function generalises the transition functions of an ordinary principal bundle, as we shall see in~\cref{sec:ordinary_again,sec:2-bund,sec:3-bund}. Equivalently, twisting functions are simplicial maps into the classifying space $\overline{\sfW}\scG$, cf.~\eqref{eq:tau_to_g}.

		\begin{definition}\label{def:twistedCartesian}
			Let $\tau$ be a twisting function. The \uline{twisted Cartesian product} $\scP(\tau)=\scM\times_\tau\scG$ (alternatively, a \uline{principal $\scG$-bundle} $\pi:\scP\rightarrow\scM$) is the simplicial manifold with simplicial simplices
			\begin{equation}
				\scP(\tau)_p\ =\ \scM_p\times\scG_p~,
			\end{equation}
			with $\pi_p$ the projection onto the first factor, and with the face and degeneracy maps
			\begin{subequations}
				\begin{align}
					\sff_i(x,g)\ &=\ (\sff_ix,\sff_ig)
					\efor
					i\ >\ 0~,\label{eq:nonzero_faces_TwCar}
					\\
					\sff_0(x,g)\ &=\ \big(\sff_0x,\tau(x)^{-1}(\sff_0g)\big)\,,\label{eq:zero_face_TwCar}
					\\
					\sfd_i(x,g)\ &=\ (\sfd_ix,\sfd_ig)
					\efor
					i\ \geq\ 0~.
				\end{align}
			\end{subequations}
			The principal (right) $\scG$-action
			\begin{equation}
				\scP(\tau)_p\times\scG_p\ \rightarrow\ \scP(\tau)_p~,~~~
				\big((x,g),g'\big)\ \mapsto\ (x,gg')
			\end{equation}
			and the projection
			\begin{equation}
				\pi_p\,:\,\scP(\tau)_p\ \rightarrow\ \scM_p~,~~~
				(x,g)\ \mapsto\ x
			\end{equation}
			are simplicial maps.
		\end{definition}

		Thus, a twisted Cartesian product is degree-wise trivial, and all information about how the bundle is glued resides in the twisted face map~\eqref{eq:zero_face_TwCar}; the conditions~\eqref{eq:tau} are precisely those that make $\scP(\tau)$ a simplicial manifold. For an ordinary principal bundle over a \v Cech nerve with $\tau(x,a,b)=g_{ab}(x)$, cf.~\cref{sec:ordinary_again}, the faces $\sff_1$ and $\sff_0$ of $((x,a,b),g)$ are $((x,a),g)$ and $((x,b),g_{ab}(x)^{-1}g)$, which reproduces the gluing $(x,g)_b=(x,g_{ab}(x)g)_a$ of \cref{sec:ordinary}; the inverse in~\eqref{eq:zero_face_TwCar} ensures this.

		\paragraph{Equivalences of twisting functions.}
		Isomorphisms of twisted Cartesian products over the identity of $\scM$ correspond to equivalences of twisting functions:

		\begin{definition}\label{def:equivtw}
			Two twisting functions $\tau'$ and $\tau$ are called \uline{equivalent} if there are smooth maps $\psi:\scM_p\rightarrow\scG_p$ such that
			\begin{equation}
				\begin{aligned}
					\tau'(x)\ &=\ \sff_0\psi(x)\,\tau(x)\,\psi(\sff_0x)^{-1}~,
					\\
					\sff_i\psi(x)\ &=\ \psi(\sff_ix)
					\efor
					i\ >\ 0~,
					\\
					\sfd_i\psi(x)\ &=\ \psi(\sfd_ix)
					\efor
					i\ \geq\ 0~.
				\end{aligned}
			\end{equation}
			In this case, $(x,g)\mapsto(x,\psi(x)g)$ is an isomorphism $\scP(\tau)\rightarrow\scP(\tau')$.
		\end{definition}

		\paragraph{Pseudo-sections.}

        Following~\cite{May:book:1967}, a \uline{pseudo-section} of a simplicial principal bundle $\pi:\scP\rightarrow\scM$ is a collection of smooth maps $\sigma:\scM_p\rightarrow\scP_p$ with $\pi_p\circ\sigma=\sfid$ that commute with all degeneracy maps and with the face maps $\sff_i$ for $i>0$. As for simplicial sets~\cite{May:book:1967}, and more generally for simplicial objects in any category with finite limits~\cite{Stevenson:2012ns}, pseudo-sections are the same as isomorphisms with twisted Cartesian products, cf.~\cref{prop:pseudo_section}~\labelcref{prop:pseudo_section:i}. The only new point in the smooth setting is existence. For simplicial sets, pseudo-sections are constructed simplex by simplex~\cite{May:book:1967}; in the smooth setting, this requires local trivialisations, and it fails in general: a non-trivial principal $\sfG$-bundle over $M$, regarded as a constant simplicial principal bundle over the constant simplicial manifold $M$, has no pseudo-section, since in degree~$0$, a pseudo-section is a global section. Over the \v Cech nerves of good covers, however, there is no obstruction.

		\begin{proposition}\label{prop:pseudo_section}
			Let $\scG$ be a simplicial Lie group, $\scM$ a simplicial manifold, and $\pi:\scP\rightarrow\scM$ a simplicial principal bundle with structure group $\scG$, cf.~\cref{def:simplicial_bundle}.
			\begin{enumerate}
				\item\label{prop:pseudo_section:i} If $\sigma$ is a pseudo-section of $\scP$, then the maps $\tau:\scM_p\rightarrow\scG_{p-1}$, $p\geq1$, defined by $\sff_0\sigma(x)=\sigma(\sff_0x)\,\tau(x)^{-1}$, form a twisting function, and $(x,g)\mapsto\sigma(x)g$ is an isomorphism $\scP(\tau)\rightarrow\scP$ of simplicial principal bundles. Another pseudo-section $\sigma'=\sigma\psi$ yields an equivalent twisting function, cf.~\cref{def:equivtw}.
				\item\label{prop:pseudo_section:ii} If $\scM=\CechN{U}$ for a good open cover $U$ of $M$, cf.~\cref{rem:manifolds}, then $\scP$ admits a pseudo-section. In particular, $\scP$ is isomorphic to a twisted Cartesian product.
			\end{enumerate}
		\end{proposition}

        \begin{proof}
            Part~\labelcref{prop:pseudo_section:i} is~\cite{May:book:1967}; in the smooth setting, $\tau$ is smooth because the division maps of the principal bundles $\pi_p$ are, and $(x,g)\mapsto\sigma(x)g$ is a degree-wise isomorphism of principal bundles over the identity. For~\labelcref{prop:pseudo_section:ii}, we follow the inductive construction of~\cite{May:book:1967}. The components $U_{a_0\cdots a_p}$ of $\CechN{U}_p$ are open and closed, and a component is degenerate if and only if $a_i=a_{i+1}$ for some $i$. On degenerate components, $\sigma$ is fixed by the degeneracy condition and the Eilenberg--Zilber lemma. On a non-degenerate component $Y$, which is contractible, we choose a smooth section $z$ of $\scP_p|_Y$. The maps $g_i:Y\rightarrow\scG_{p-1}$ with $\sigma(\sff_iy)=\sff_iz(y)\,g_i(y)$ for $1\leq i\leq p$ then form a horn in $\scG$ missing the face~$0$, by the induction hypothesis and the freeness of the action. Since horn fillers in simplicial groups are given by universal expressions in faces, degeneracies, and the group operations~\cite{May:book:1967}, e.g.~$g=w_1$ with $w_{p+1}\coloneqq\unit$ and $w_r\coloneqq w_{r+1}(\sfd_{r-1}\sff_rw_{r+1})^{-1}\sfd_{r-1}g_r$, there is a smooth filler $g$, and $\sigma\coloneqq zg$ on $Y$ satisfies $\sff_i\sigma=\sigma\circ\sff_i$ for $i>0$.
        \end{proof}

		\noindent This justifies our assumption that all covers are good and non-redundant, cf.~\cref{rem:manifolds}. Every open cover admits a good refinement~\cite{Bott:1982aa}, which becomes non-redundant after removing repeated patches. Hence, a simplicial principal bundle over the \v Cech nerve of an arbitrary open cover becomes a twisted Cartesian product after pulling back to a good, non-redundant refinement, and, by \cref{thm:invariance}, the resulting higher Atiyah sequence is independent of this choice up to quasi-isomorphism.

		\subsection{Automorphisms of twisted Cartesian products}\label{ssec:twCart_aut}

		We describe the automorphisms of a twisted Cartesian product and their infinitesimal counterparts explicitly in terms of group- and Lie-algebra-valued functions on the simplicial base, cf.~\cref{prop:Mayeq,prop:inMayeq}.

		\paragraph{Finite automorphisms.}
		The description of the automorphism group of a twisted Cartesian product $\scP(\tau)$ is very similar to that in \cref{ex:bistriv}. Due to $\scG$-equivariance, an element of $(\uline{\sfAut}_{\scP(\tau)})_q$ is uniquely determined by its action on $(x,\unit,u)\in\scM\times\scG\times\Delta^q$, and we write
		\begin{equation}
			\tilde\Phi(x,g,u)\ =\ \big(\Phi(x,u),\psi(x,u)g\big)\,.
		\end{equation}
		Here, $u\in\Delta^q$ is the homotopy parameter of \cref{rem:why_inthom}: for $q=0$, $(\Phi,\psi)$ is an ordinary automorphism, i.e.~a diffeomorphism $\Phi$ of the base together with a gauge transformation $\psi$, whilst for $q\geq1$, it is a $q$-parameter family of such, i.e.~a $q$-fold homotopy between automorphisms, whose restrictions to the faces of $\Delta^q$ are given by~\eqref{eq:Aut_qfaces} below. 

		Let us briefly consider the compatibility of the simplicial structure maps with $\tilde \Phi(x,g,u)$. For $i=0$,
		\begin{subequations}
			\begin{equation}
				\begin{gathered}
					\sff_0(x,\unit,u)\ =\ (\sff_0x,\tau(x)^{-1},\sff_0u)
					\\
					\ \xmapsto{~\tilde \Phi~}\ 
					\\
					(\Phi(\sff_0x,\sff_0u),\psi(\sff_0x,\sff_0u)\tau(x)^{-1})
					\ =\ \sff_0(\Phi(x,u),\psi(x,u))
					\\
					=\ (\sff_0\Phi(x,u),\tau(\Phi(x,u))^{-1}\sff_0\psi(x,u))~.
				\end{gathered}
			\end{equation}
			For $i>0$,
			\begin{equation}
				\begin{gathered}
					\sff_i(x,\unit,u)\ =\ (\sff_ix,\unit,\sff_iu)
					\\
					\ \xmapsto{~\tilde \Phi~}\ 
					\\
					(\Phi(\sff_ix,\sff_iu),\psi(\sff_ix,\sff_iu))\ =\ (\sff_i\Phi(x,u),\sff_i\psi(x,u))~.
				\end{gathered}
			\end{equation}
			Analogously, for $i\geq0$,
			\begin{equation}
				\begin{gathered}
					\sfd_i(x,\unit,u)\ =\ (\sfd_ix,\unit,\sfd_iu)
					\\
					\ \xmapsto{~\tilde \Phi~}\ 
					\\
					(\Phi(\sfd_ix,\sfd_iu),\psi(\sfd_ix,\sfd_iu))\ =\ (\sfd_i\Phi(x,u),\sfd_i\psi(x,u))~.
				\end{gathered}
			\end{equation}
		\end{subequations}
		We conclude:

		\begin{proposition}\label{prop:Mayeq}
			An element of $(\uline{\sfAut}_{\scP(\tau)})_q$ is a pair of smooth maps $(\Phi,\psi)$ with $\Phi:\scM\times\Delta^q\rightarrow\scM$ and $\psi:\scM\times\Delta^q\rightarrow\scG$ such that $\Phi\in\uline{\sfDiff}(\scM)_q$, i.e.~$\Phi$ is invertible in the sense of \cref{def:simplicial_Diff} and satisfies
			\begin{subequations}
				\begin{align}
					\sff_i\Phi(x,u)\ &=\ \Phi(\sff_ix,\sff_iu)~,\label{eq:facesPhi}
					\\
					\sfd_i\Phi(x,u)\ &=\ \Phi(\sfd_ix,\sfd_iu)~,\label{eq:degPhi}
				\end{align}
			\end{subequations}
			for all $i$, and such that $\psi$ satisfies
			\begin{subequations}\label{eq:Psi}
				\begin{align}
					\tau(\Phi(x,u))\ &=\ \sff_0\psi(x,u)\,\tau(x)\,\psi(\sff_0x,\sff_0u)^{-1}~,\label{eq:zero_facePsi}
					\\
					\sff_i\psi(x,u)\ &=\ \psi(\sff_ix,\sff_iu)
					\efor
					i\ >\ 0~,\label{eq:nonzero_facePsi}
					\\
					\sfd_i\psi(x,u)\ &=\ \psi(\sfd_ix,\sfd_iu)
					\efor
					i\ \geq\ 0~.\label{eq:degPsi}
				\end{align}
			\end{subequations}
			The multiplication is degree-wise (in the simplicial degree~$p$) that of a semidirect
			product of $\uline{\sfDiff}(\scM)$ and $\uline{\sfMaps}(\scM,\scG)$ (with pointwise multiplication).\footnote{The
			points are now pairs $(x,u)\in\scM_p\times\Delta^q_p$.}
			Writing $(\Phi,\sfid)$ for the simplicial diffeomorphism $(x,u)\mapsto(\Phi(x,u),u)$ of
			$\scM\times\Delta^q$ of \cref{def:simplicial_Diff} and $\Phi^*\psi\coloneqq\psi\circ(\Phi,\sfid)$
			for the pullback of $\psi$ along it, i.e.~$(\Phi^*\psi)(x,u)=\psi(\Phi(x,u),u)$, it reads as
			\begin{subequations}\label{eq:Aut_product}
				\begin{equation}
					(\Phi_1,\psi_1)(\Phi_2,\psi_2)\ =\ \big(\Phi_1\circ(\Phi_2,\sfid),(\Phi_2^*\psi_1)\,\psi_2\big)\,,
				\end{equation}
				i.e.
				\begin{equation}
					\psi_{12}(x,u)\ =\ \psi_1\big(\Phi_2(x,u),u\big)\,\psi_2(x,u)~.
				\end{equation}
			\end{subequations}
			Note that, in accordance with our right-to-left composition convention and
			$\tilde\Phi(x,g,u)=(\Phi(x,u),\psi(x,u)g)$, the diffeomorphism of the second factor acts
			on the map of the first; associativity follows from $(\Phi_1\circ\Phi_2)^*=\Phi_2^*\circ\Phi_1^*$.
			The simplicial structure is given by
			\begin{equation}\label{eq:Aut_qfaces}
				\begin{aligned}
					(\sff^\Delta_i(\Phi,\psi))(x,u)\ &=\ (\Phi,\psi)(x,\phi_iu)~,
					\\
					(\sfd^\Delta_i(\Phi,\psi))(x,u)\ &=\ (\Phi,\psi)(x,\delta_iu)~.
				\end{aligned}
			\end{equation}
		\end{proposition}
		\begin{remark}\label{rem:At_TCP}
			Alternatively, exactly as in the ordinary case, one can read off the formulas of \cref{prop:Mayeq} (modulo conventions) directly from the following description of the Atiyah groupoid of a twisted Cartesian product $\scP(\tau)$. The degree-wise morphisms are triples $(x,g,y)$ with $x,y\in\scM_p$ and $g\in\scG_p$, with target $x$ and source $y$, and the composition of morphisms is given by the group multiplication. The degeneracies are the componentwise ones for all $i$. The faces are the componentwise ones for $i>0$ and $\sff_0(x,g,y)=(\sff_0x,\tau(x)^{-1}(\sff_0g)\tau(y),\sff_0y)$.
		\end{remark}

		\begin{remark}
			Similarly to the ordinary case, cf.~\cref{rem:pullbackiso}, consider the twisted Cartesian product over $\scM\times\Delta^q$ with the twisting function $\tau(x,u)\coloneqq\tau(x)$ independent of $u\in\Delta^q$. Then, cf.~\cref{def:equivtw}, \eqref{eq:Psi} states that $\psi$ is an equivalence between this twisting function and its pullback $(x,u)\mapsto\tau(\Phi(x,u))$ along $\Phi$.
		\end{remark}

		\paragraph{Infinitesimal automorphisms.}
		Infinitesimally, $\Phi=\sfid-X+\cdots$ and $\psi=\unit+A+\cdots$, and \cref{prop:Mayeq} yields the following simplicial generalisation of~\eqref{eq:bis1}.

		\begin{proposition}\label{prop:inMayeq}
			An element of $(\uline{\fraut}_{\scP(\tau)})_q$ is a pair $(X,A)$ consisting of a vector field $X$ on $\scM$ parametrised by $u\in\Delta^q$, cf.~\cref{def:diff_simplicial}, and a smooth map $A$ on $\scM\times\Delta^q$ with $A(x,u)\in\frg_p$ for $(x,u)\in\scM_p\times\Delta^q_p$, where $\frg_p$ is the Lie algebra of $\scG_p$, such that for all $i$,
			\begin{subequations}
				\begin{align}
					T\sff_i\big(X(x,u)\big)\ &=\ X(\sff_ix,\sff_iu)~,\label{eq:face_X}
					\\
					T\sfd_i\big(X(x,u)\big)\ &=\ X(\sfd_ix,\sfd_iu)~,\label{eq:deg_X}
				\end{align}
			\end{subequations}
			and such that
			\begin{subequations}
				\begin{align}
					A(\sff_0x,\sff_0u)\ &=\ \tau(x)^{-1}\big(\sff_0A(x,u)\big)\tau(x)+\tau(x)^{-1}X(\tau)(x,u)~,\label{eq:zero_face_A}
					\\
					\sff_iA(x,u)\ &=\ A(\sff_ix,\sff_iu)
					\efor
					i\ >\ 0~,\label{eq:nonzero_face_A}
					\\
					\sfd_iA(x,u)\ &=\ A(\sfd_ix,\sfd_iu)
					\efor
					i\ \geq\ 0~.\label{eq:deg_A}
				\end{align}
			\end{subequations}
			The Lie algebra structure comes from the degree-wise (in $p$) semidirect product of simplicial Lie algebras $\uline{\frdiff}(\scM)\ltimes\uline{\sfMaps}(\scM,\frg)$, and the simplicial structure in the direction of $q$ is given by
			\begin{equation}
				(\sff^\Delta_i(X,A))(x,u)\ =\ (X,A)(x,\phi_iu)
				\eand
				(\sfd^\Delta_i(X,A))(x,u)\ =\ (X,A)(x,\delta_iu)~.
			\end{equation}
		\end{proposition}

		As in \cref{ex:bistriv}, $(X,A)$ corresponds to the $\scG_p$-invariant vector fields $(x,g)\mapsto(X(x,u),-A(x,u)g)$ on $\scP(\tau)_p$, and~\eqref{eq:zero_face_A} is their compatibility with~\eqref{eq:zero_face_TwCar}. In particular, the projection $(X,A)\mapsto X$ is the second map in~\eqref{eq:biseqsim}, and its kernel $\uline{\frgauge}_{\scP(\tau)}$ consists of the pairs $(0,A)$. By~\eqref{eq:deg_A}, $A$ is determined by its values on the non-degenerate simplicial simplices of $\scM\times\Delta^q$, which are subject to~\eqref{eq:zero_face_A} and~\eqref{eq:nonzero_face_A}, and this is how we parametrise infinitesimal automorphisms in \cref{sec:ordinary_again,sec:2-bund,sec:3-bund}.

		\paragraph{Higher-order points.}
		Let $R_k$ be as in~\eqref{eq:Weil_algebras}, and denote by $\frm_k\coloneqq(\varepsilon_1,\ldots,\varepsilon_k)$ its maximal ideal. An \uline{$R_k$-point} of $(\uline{\sfAut}_{\scP(\tau)})_q$ is a pair $(\Phi,\psi)$ as in \cref{prop:Mayeq}, where now $\Phi$ is a collection of automorphisms $\Phi^*_u$ of the $R_k$-algebras $\scC^\infty(\scM_p)\otimes R_k$ for $u\in\Delta^q_p$, congruent to the identity modulo $\frm_k$ and satisfying~\eqref{eq:R1_simplicial}, and $\psi$ is a smooth map with values $\psi(x,u)\in\scG_p(R_k)$ congruent to $\unit$ modulo $\frm_k$. Here, $\scG_p(R_k)$ is the Weil bundle of $\scG_p$, cf.~\cite{KolarMichorSlovak:1993baa}, and, in \cref{prop:Mayeq}, the expressions $\tau(\Phi(x,u))$ and $\psi_1\circ(\Phi_2,\sfid)$ are read as $\Phi^*\tau$ and $\Phi_2^*\psi_1$, with $\Phi^*$ acting on the matrix entries; over $\CechN{U}$, such $\Phi$ act on the functions on each $U_{a_0\cdots a_p}$ separately and involve no relabelling of patches. These $R_k$-points form a group under~\eqref{eq:Aut_product}, where $(\Phi_1\circ\Phi_2)^*=\Phi_2^*\Phi_1^*$, with face and degeneracy maps in the direction of $q$ given by~\eqref{eq:Aut_qfaces}. For $a=(X,A)$ as in \cref{prop:inMayeq} and $\emptyset\neq I\subseteq\{1,\ldots,k\}$, we put $\varepsilon_I\coloneqq\prod_{i\in I}\varepsilon_i$ and
		\begin{equation}
			\unit+\varepsilon_Ia\ \coloneqq\ \big(\sfid-\varepsilon_IX,\unit+\varepsilon_IA\big)\,,
		\end{equation}
		where $\sfid-\varepsilon_IX$ denotes the automorphism $f\mapsto f-\varepsilon_IX(f)$. Similarly, for an $R_k$-point $h=(\Phi,\psi)$, we put $h+\varepsilon_{\{1,\ldots,k\}}a\coloneqq(\Phi^*-\varepsilon_{\{1,\ldots,k\}}X,\psi+\varepsilon_{\{1,\ldots,k\}}A)$.

		\begin{lemma}\label{lem:Rk_points}
			Let $\scP(\tau)$ be a twisted Cartesian product over $\CechN{U}$, let $a,a_1,a_2$ be pairs $(X,A)$ as in \cref{prop:inMayeq} at level $q$, but not necessarily satisfying its conditions, and write $\varepsilon\coloneqq\varepsilon_{\{1,\ldots,k\}}$.
			\begin{enumerate}
				\item\label{lem:Rk_points:i} For every $\emptyset\neq I\subseteq\{1,\ldots,k\}$, $\unit+\varepsilon_Ia$ is an $R_k$-point of $(\uline{\sfAut}_{\scP(\tau)})_q$ if and only if $a\in(\uline{\fraut}_{\scP(\tau)})_q$. Every $R_k$-point congruent to the unit modulo $\varepsilon$ is of the form $\unit+\varepsilon a$, and 
				\begin{equation}
					\sff^\Delta_i(\unit+\varepsilon a)\ =\ \unit+\varepsilon\sff^\Delta_ia
					\eand
					\sfd^\Delta_i(\unit+\varepsilon a)\ =\ \unit+\varepsilon\sfd^\Delta_ia~.
				\end{equation}
				\item\label{lem:Rk_points:ii} For $a\in(\uline{\fraut}_{\scP(\tau)})_q$ and every $R_k$-point $h$ of $(\uline{\sfAut}_{\scP(\tau)})_q$, we have
				\begin{equation}
					(\unit+\varepsilon a)\,h\ =\ h\,(\unit+\varepsilon a)\ =\ h+\varepsilon a~.
				\end{equation}
				\item\label{lem:Rk_points:iii} For $k=2$ and $a_1,a_2\in(\uline{\fraut}_{\scP(\tau)})_q$, we have $(\unit+\varepsilon_1a_1)^{-1}=\unit-\varepsilon_1a_1$ and
				\begin{equation}\label{eq:commutator_R2}
					(\unit+\varepsilon_1a_1)(\unit+\varepsilon_2a_2)(\unit+\varepsilon_1a_1)^{-1}(\unit+\varepsilon_2a_2)^{-1}\ =\ \unit+\varepsilon_1\varepsilon_2[a_1,a_2]~,
				\end{equation}
				with the Lie bracket $[a_1,a_2]=([X_1,X_2],[A_1,A_2]+X_1(A_2)-X_2(A_1))$ of \cref{prop:inMayeq}.
			\end{enumerate}
		\end{lemma}

		\begin{proof}
			For \labelcref{lem:Rk_points:i}, since $\varepsilon_I^2=0$, all conditions of \cref{prop:Mayeq} for $(\sfid-\varepsilon_IX,\unit+\varepsilon_IA)$ are affine in $\varepsilon_I$, and their $\varepsilon_I$-coefficients are precisely the linearisations leading to \cref{prop:inMayeq}. For instance, \eqref{eq:zero_facePsi} reads as $\tau-\varepsilon_IX(\tau)=(\unit+\varepsilon_I\sff_0A)\,\tau\,(\unit-\varepsilon_IA(\sff_0x,\sff_0u))$, whose $\varepsilon_I$-coefficient is~\eqref{eq:zero_face_A}. Since $\varepsilon\frm_k=0$, an $R_k$-point congruent to the unit modulo $\varepsilon$ is of the form $(\sfid-\varepsilon X,\unit+\varepsilon A)$ for some $(X,A)$, and the face and degeneracy maps in the direction of $q$ act on $u$ only.

			For \labelcref{lem:Rk_points:ii}, let $h=(\Phi,\psi)$ and $e\coloneqq\unit+\varepsilon a$. Since $\psi$ and $\Phi^*$ are congruent to $\unit$ and $\sfid$ modulo $\frm_k$, respectively, and $\varepsilon\frm_k=0$, we have $\Phi^*(\unit+\varepsilon A)=\unit+\varepsilon A$ and $(\sfid-\varepsilon X)^*\psi=\psi-\varepsilon X(\psi)=\psi$. Hence, by~\eqref{eq:Aut_product},
			\begin{equation}
				\begin{aligned}
					e\,h\ &=\ \big(\Phi^*\circ(\sfid-\varepsilon X),(\unit+\varepsilon A)\psi\big)\ =\ \big(\Phi^*-\varepsilon X,\psi+\varepsilon A\big)\,,
					\\
					h\,e\ &=\ \big((\sfid-\varepsilon X)\circ\Phi^*,\psi(\unit+\varepsilon A)\big)\ =\ \big(\Phi^*-\varepsilon X,\psi+\varepsilon A\big)\,,
				\end{aligned}
			\end{equation}
			where we have used $\varepsilon X(\Phi^*f)=\varepsilon X(f)$.

			For \labelcref{lem:Rk_points:iii}, write $g_i\coloneqq\unit+\varepsilon_ia_i$ with $a_i=(X_i,A_i)$. By~\eqref{eq:Aut_product}, the second component of $g_1g_2$ is $(\sfid-\varepsilon_2X_2)^*(\unit+\varepsilon_1A_1)\cdot(\unit+\varepsilon_2A_2)$, and its first component is $(\sfid-\varepsilon_2X_2)\circ(\sfid-\varepsilon_1X_1)$, acting on functions. Hence
			\begin{equation}
				\begin{aligned}
					g_1g_2\ &=\ \big(\sfid-\varepsilon_1X_1-\varepsilon_2X_2+\varepsilon_1\varepsilon_2X_2X_1,\,\unit+\varepsilon_1A_1+\varepsilon_2A_2+\varepsilon_1\varepsilon_2(A_1A_2-X_2(A_1))\big)\,,
					\\
					g_2g_1\ &=\ \big(\sfid-\varepsilon_1X_1-\varepsilon_2X_2+\varepsilon_1\varepsilon_2X_1X_2,\,\unit+\varepsilon_1A_1+\varepsilon_2A_2+\varepsilon_1\varepsilon_2(A_2A_1-X_1(A_2))\big)\,.
				\end{aligned}
			\end{equation}
			The difference of the second components is $\varepsilon_1\varepsilon_2([A_1,A_2]+X_1(A_2)-X_2(A_1))$, and that of the first components is $\varepsilon_1\varepsilon_2(X_2X_1-X_1X_2)=-\varepsilon_1\varepsilon_2[X_1,X_2]$. Thus, $g_1g_2=g_2g_1+\varepsilon_1\varepsilon_2[a_1,a_2]$, which, by \labelcref{lem:Rk_points:ii} for $k=2$, equals $(\unit+\varepsilon_1\varepsilon_2[a_1,a_2])\,g_2g_1$. Since $(g_2g_1)^{-1}=g_1^{-1}g_2^{-1}$, \eqref{eq:commutator_R2} follows. The same computation with $a_2=-a_1$ and $\varepsilon_2=\varepsilon_1$, i.e.~with all terms of order $\varepsilon_1^2$ dropped, shows $g_1(\unit-\varepsilon_1a_1)=\unit$.
		\end{proof}

		\subsection{Atiyah sequence for twisted Cartesian products}\label{ssec:lifting}

		We now show that, for twisted Cartesian products over \v Cech nerves, the sequence~\eqref{eq:biseqsim} is short exact, so that the higher Atiyah sequence~\eqref{eq:bisecdgQ} is defined, cf.~\cref{def:highAtQ}. As noted in \cref{ssec:higher_Atiyah}, surjectivity of the projection is the non-trivial part: every vector field on the base has to be lifted to an infinitesimal automorphism, and the lift has to be compatible with the full simplicial structure, i.e.~in all simplicial degrees simultaneously. This is the simplicial analogue of the surjectivity of $\fraut_P\rightarrow\Gamma(TM)$ for an ordinary principal bundle, and, as in that case, a $\scC^\infty(M)$-linear lift is the same as a higher connection with vanishing higher components, cf.~\cref{prop:existence} below. We proceed in three steps. Firstly, over a \v Cech nerve, the simplicial Lie algebra of vector fields on the base is the constant one, $\Gamma(TM)$, cf.~\cref{prop:diff_Cech}. Secondly, over each patch $U_c$, a twisted Cartesian product is equivalent to the trivial one, cf.~\cref{lem:local_triv}, and so vector fields can be lifted locally, as for a product bundle. Thirdly, since the conditions characterising infinitesimal automorphisms are affine and pointwise in $x\in M$, these local lifts can be glued with a partition of unity, cf.~\cref{thm:lifting}.

		Throughout, we work over the \v Cech nerve $\CechN{U}$ of an open cover $U$ of the base manifold $M$, cf.~\cref{sec:twCart}. For a simplicial $p$-simplex $y=(x,a_0,\ldots,a_p)$ of $\CechN{U}$ with $x\in U_c$, we write $(c,y)\coloneqq(x,c,a_0,\ldots,a_p)\in \CechN{U}_{p+1}$, and we denote by $\CechN{U}|_{U_c}\subseteq \CechN{U}$ the simplicial submanifold of simplicial simplices $y$ with $x\in U_c$.

		\begin{lemma}\label{lem:local_triv}
			Let $\tau$ be a twisting function on $\CechN{U}$, and let $c$ be an index of the cover. The smooth maps $\psi_c:\CechN{U}_p|_{U_c}\rightarrow\scG_p$, $\psi_c(y)\coloneqq\tau(c,y)$, satisfy
			\begin{equation}\label{eq:local_triv}
				\begin{gathered}
					\tau(y)\ =\ \big(\sff_0\psi_c(y)\big)^{-1}\psi_c(\sff_0y)~,~~~
					\sff_i\psi_c(y)\ =\ \psi_c(\sff_iy)
					\efor
					i\ >\ 0~,
					\\
					\sfd_i\psi_c(y)\ =\ \psi_c(\sfd_iy)
					\efor
					i\ \geq\ 0~.
				\end{gathered}
			\end{equation}
			That is, $\psi_c^{-1}$ is an equivalence, in the sense of \cref{def:equivtw}, between the trivial twisting function and the restriction of $\tau$ to $\CechN{U}|_{U_c}$.
		\end{lemma}

		\begin{proof}
			Since $\sff_0(c,y)=y$, $\sff_{i+1}(c,y)=(c,\sff_iy)$, and $\sfd_{i+1}(c,y)=(c,\sfd_iy)$, the relations~\eqref{eq:local_triv} are~\eqref{eq:tauzero}, \eqref{eq:taunonzero}, and~\eqref{eq:stau}, respectively, evaluated at $(c,y)$.
		\end{proof}

		For an ordinary principal bundle, cf.~\cref{sec:ordinary_again}, $\psi_c(x,a)=g_{ca}(x)$, and \cref{lem:local_triv} is the familiar trivialisation of $P|_{U_c}$. \Cref{lem:local_triv} is used in the construction of lifts of vector fields in \cref{thm:lifting}, in the local computation of \cref{lem:local_gauge}, and for the smooth parametrisations of the Moore complexes of automorphism groups in \cref{lem:Moore_fillers}.

		\begin{theorem}\label{thm:lifting}
			Let $\scP(\tau)$ be a twisted Cartesian product over $\CechN{U}$, and let $(\rho_c)$ be a smooth partition of unity subordinate to the cover. For every vector field $X$ on $M$ and every $q$, the pair $(X,A)$, with $X$ regarded as independent of $u$ and
			\begin{equation}\label{eq:lift}
				A(y,u)\ \coloneqq\ \sum_c\rho_c(x)\,\psi_c(y)^{-1}X(\psi_c)(y)
			\end{equation}
			for all $y=(x,a_0,\ldots,a_p)\in \CechN{U}_p$ and $u\in\Delta^q_p$, where $g^{-1}X(g)$ denotes the \uline{left logarithmic derivative} of a map $g$ into $\scG_p$ along $X$, acting on the point $x$ of $y$, and where the $c$-th summand is extended by zero outside $U_c$, is an element of $(\uline{\fraut}_{\scP(\tau)})_q$. The map $X\mapsto(X,A)$ is $\scC^\infty(M)$-linear and compatible with the simplicial structure in the direction of $q$. Consequently, the sequence~\eqref{eq:biseqsim} is short exact, and so is the higher Atiyah sequence~\eqref{eq:bisecdgQ}.
		\end{theorem}

		\begin{proof}
			Each summand of~\eqref{eq:lift} is smooth, since the support of $\rho_c$ is a closed subset of $M$ contained in $U_c$, and the sum is locally finite. The vector field $X$, being independent of $u$ and of the labels, satisfies~\eqref{eq:face_X} and~\eqref{eq:deg_X}. Put $A_c\coloneqq\psi_c^{-1}X(\psi_c)$ on $\CechN{U}|_{U_c}$. By \cref{lem:local_triv}, $\tau(y)=P^{-1}Q$ with $P\coloneqq\sff_0\psi_c(y)$ and $Q\coloneqq\psi_c(\sff_0y)$, and since $X$ commutes with $\sff_0$, we have $\sff_0A_c(y)=P^{-1}X(P)$ and $A_c(\sff_0y)=Q^{-1}X(Q)$. A direct computation gives
			\begin{equation}
				\begin{aligned}
					\tau(y)^{-1}\big(\sff_0A_c(y)\big)\tau(y)+\tau(y)^{-1}X(\tau)(y)\ &=\ Q^{-1}\big(X(P)P^{-1}+PX(P^{-1})\big)Q+Q^{-1}X(Q)
					\\
					&=\ A_c(\sff_0y)~.
				\end{aligned}
			\end{equation} Hence, $A_c$ satisfies~\eqref{eq:zero_face_A} on $\CechN{U}|_{U_c}$, and it satisfies~\eqref{eq:nonzero_face_A} and~\eqref{eq:deg_A} because $\psi_c$ commutes with the corresponding face and degeneracy maps. Condition~\eqref{eq:zero_face_A} is affine in $A$, with inhomogeneous term $\tau^{-1}X(\tau)$, and the other conditions are linear. Since the functions $\rho_c$ depend only on the point $x$, which is preserved by all face and degeneracy maps, and since $\sum_c\rho_c=1$, the convex combination~\eqref{eq:lift} satisfies all conditions of \cref{prop:inMayeq}. The remaining statements are evident: $(X,A)$ is independent of $u$ and hence compatible with $\sff^\Delta_i$ and $\sfd^\Delta_i$, the kernel of the projection is $\uline{\frgauge}_{\scP(\tau)}$ by definition, and exactness is preserved by the Moore complex functor, as explained in \cref{ssec:higher_Atiyah}.
		\end{proof}

		The Moore complexes of the automorphism groups of twisted Cartesian products over $\CechN{U}$ have the following general description, which we use in \cref{prop:finite_Aut,prop:finite_Aut3}.
		\begin{lemma}\label{lem:Moore_fillers}
			Let $\scG$ be a simplicial Lie group with $\sfM_k\scG$ trivial for $k\geq n$, and let $\scP$ be a twisted Cartesian product with structure group $\scG$ over $\CechN{U}$. Let $q\geq1$. Then the elements $(\Phi,\psi)$ of $\sfM_q\uline{\sfAut}_\scP$ have $\Phi=\sfid$, and, for each $x\in M$, their values on the simplicial simplices of $\CechN{U}|_x\times\Delta^q$ are parametrised freely by the fillers of the horns of dimensions $k<n$ in a decomposition of the inclusion $\CechN{U}|_x\times\Lambda^q_q\hookrightarrow\CechN{U}|_x\times\Delta^q$ into horn fillings, with values in the subgroups $K_{k,j}\coloneqq\bigcap_{i\neq j}\ker\sff_i$ of $\scG_k$, each of which is diffeomorphic to $\sfM_k\scG$. All other values are uniquely determined and depend smoothly on $x$ and on the parameters. Here, $\CechN{U}|_x$ is the nerve of the codiscrete groupoid on the set of indices $a$ with $x\in U_a$, and $\Lambda^q_q\coloneqq\bigcup_{i=0}^{q-1}\phi_i(\Delta^{q-1})$ is the horn missing the last face. All horns in this decomposition have dimension at least~$q$; in particular, $\sfM_q\uline{\sfAut}_\scP$ is trivial for $q\geq n$.
		\end{lemma}

		\begin{proof}
			Since $\uline{\sfDiff}(\CechN{U})$ is constant, cf.~\cref{prop:Diff_Cech}, its Moore complex is concentrated in degree~$0$, and so $\Phi=\sfid$. All conditions are pointwise in $x\in M$, so we may fix $x$ and restrict to $\CechN{U}|_x$. Since $\CechN{U}|_x$ is contractible, the restriction of $\tau$ to $\CechN{U}|_x$ is equivalent to the trivial twisting function, i.e.~$\tau(y)=\sff_0\psi_0(y)\psi_0(\sff_0y)^{-1}$ for some $\psi_0$ as in \cref{def:equivtw}. Conjugation by $\psi_0$ identifies $\uline{\sfAut}_\scP$ with the automorphisms of the trivial twisted Cartesian product, compatibly with the simplicial structure in the direction of $q$, and it relates the respective parameters by invertible maps.

			For $\tau=\unit$, the conditions~\eqref{eq:facesPhi}--\eqref{eq:degPsi} with $\Phi=\sfid$ state that $\psi:\CechN{U}|_x\times\Delta^q\rightarrow\scG$ is a simplicial map, and $\sfM_q\uline{\sfAut}_\scP$ consists of those simplicial maps that are trivial on $\CechN{U}|_x\times\Lambda^q_q$. The inclusion $\CechN{U}|_x\times\Lambda^q_q\hookrightarrow \CechN{U}|_x\times\Delta^q$ is anodyne, cf.~\cite{Goerss:1999aa}: by the standard decomposition of prisms, $\CechN{U}|_x\times\Delta^q$ is obtained from $\CechN{U}|_x\times\Lambda^q_q$ by successively filling horns, one for each pair consisting of a non-degenerate simplex of $\CechN{U}|_x\times\Delta^q$ not contained in $\CechN{U}|_x\times\Lambda^q_q$ and its free face; such simplices project onto $\Delta^q$ or onto its last face, and since the free face of the larger member of each pair is again not contained in $\CechN{U}|_x\times\Lambda^q_q$, the larger member, i.e.~the filled horn, has dimension at least~$q$.

			Extending a simplicial map into the Kan complex $\scG$ over a horn $\Lambda^k_j\subseteq\Delta^k$ amounts to the choice of a filler, and the fillers form a torsor over the closed subgroup $K_{k,j}\coloneqq\bigcap_{i\neq j}\ker\sff_i$ of $\scG_k$. For $0\leq j<k$, the map $g\mapsto g^{-1}\sfd_j(\sff_jg)$ is a diffeomorphism $K_{k,j}\rightarrow K_{k,j+1}$, with inverse $m\mapsto\sfd_j(\sff_{j+1}m)m^{-1}$, as follows from the simplicial identities; it is not a group homomorphism in general. Hence, every $K_{k,j}$ is diffeomorphic to $K_{k,k}=\sfM_k\scG$, and for $k\geq n$, the filler is unique.

			The parameters depend smoothly on $x$, and so do all other values: on $U_c$, we may take $\psi_0\coloneqq\psi_c^{-1}$ of \cref{lem:local_triv}, which is smooth in $x$; fillers of horns of dimension $k\geq n$ are given by group-theoretic expressions in the faces, such as~\eqref{eq:filler}, and fillers of horns of dimension $k<n$ are products of the parameter with a canonical filler given by a group-theoretic expression in the faces.
		\end{proof}

		\section{Invariance of the higher Atiyah sequence}\label{sec:invariance}

		So far, we have worked with a fixed presentation of a higher principal bundle as a twisted Cartesian product, consisting of an open cover $U=\coprod_aU_a\rightarrow M$, a simplicial Lie group $\scG$, and a twisting function $\tau$ on $\CechN{U}$. In this section, we show that the higher Atiyah sequence~\eqref{eq:bisecdgQ} and its cohomology are independent of these choices up to quasi-isomorphism. In \cref{ssec:functoriality}, we construct the morphisms of higher Atiyah sequences induced by refinements of the cover, by changes of the structure group, and by isomorphisms of twisted Cartesian products. In \cref{ssec:localisation}, we show that whether such a morphism is a quasi-isomorphism can be decided locally on $M$, and we carry out the local computation. In \cref{ssec:invariance}, we combine both to prove the invariance and to compute the cohomology of the higher Atiyah sequence.

		In this section, covers need not be good or non-redundant, since auxiliary covers such as common refinements and the restricted covers of \cref{ssec:localisation} are, in general, neither. This is harmless: goodness is only needed for the existence of pseudo-sections, cf.~\cref{prop:pseudo_section}, and non-redundancy only for the finite diffeomorphisms of \cref{prop:Diff_Cech}, and neither enters here. Throughout, $\frg$ denotes the simplicial Lie algebra of $\scG$, i.e.~$\frg_p$ is the Lie algebra of $\scG_p$, with Moore complex $\sfM\frg$, where $\sfM_j\frg$ sits in degree~$-j$, cf.~\cref{ssec:MooreDK}.

		\subsection{Functoriality}\label{ssec:functoriality}

		All morphisms considered here cover the identity of $M$. Morphisms of principal bundles covering non-trivial maps of the base do not induce maps between the Lie algebras of sections, since vector fields neither push forward nor pull back in general, and so they are not treated here.

		\paragraph{Maps of covers.}
		Let $V=\coprod_{a'}V_{a'}\rightarrow M$ be a second open cover of $M$. A \uline{refinement map} is a map $\lambda$ from the index set of $V$ to that of $U$ such that $V_{a'}\subseteq U_{\lambda(a')}$ for all $a'$. It induces the smooth simplicial map
		\begin{equation}\label{eq:refinement_map}
			\begin{aligned}
				f_\lambda\,:\,\CechN{V}\ &\rightarrow\ \CechN{U}~,
				\\
				(x,a'_0,\ldots,a'_p)\ &\mapsto\ \big(x,\lambda(a'_0),\ldots,\lambda(a'_p)\big)\,,
			\end{aligned}
		\end{equation}
		which leaves the point $x$ unchanged. Since $f_\lambda$ is simplicial, $f_\lambda^*\tau\coloneqq\tau\circ f_\lambda$ is a twisting function, and we call $f_\lambda^*\scP\coloneqq\scP(\tau\circ f_\lambda)$ the \uline{pullback} of $\scP=\scP(\tau)$ along $\lambda$. Any two open covers $U$ and $V$ have the common refinement $U\times_MV=\coprod_{a,a'}(U_a\cap V_{a'})$, with refinement maps to $U$ and $V$ given by the two projections of the index set.

		\begin{lemma}\label{lem:pullback}
			Let $\lambda$ be a refinement map. The assignment $(X,A)\mapsto f_\lambda^*(X,A)\coloneqq(X,A\circ(f_\lambda\times\sfid_{\Delta^q}))$ defines a morphism of short exact sequences of simplicial Lie algebras from~\eqref{eq:biseqsim} for $\scP$ to~\eqref{eq:biseqsim} for $f_\lambda^*\scP$, which is $\scC^\infty(M)$-linear and the identity on $\uline{\frdiff}(\CechN{U})=\Gamma(TM)=\uline{\frdiff}(\CechN{V})$, cf.~\cref{prop:diff_Cech}. Consequently, $f_\lambda^*$ is a morphism of higher Atiyah sequences.
		\end{lemma}

		\begin{proof}
			Since $f_\lambda$ is simplicial and leaves $x$ unchanged, $f_\lambda$ commutes with all face and degeneracy maps, and $X(\tau\circ f_\lambda)=X(\tau)\circ f_\lambda$. Hence, evaluating the conditions~\eqref{eq:zero_face_A}--\eqref{eq:deg_A} for $(X,A)$ and $\tau$ at $(f_\lambda(y),u)$ yields the same conditions for $f_\lambda^*(X,A)$ and $\tau\circ f_\lambda$ at $(y,u)$, and~\eqref{eq:face_X} and~\eqref{eq:deg_X} hold since $X$ is independent of $u$ and of the labels, cf.~\cref{prop:diff_Cech}. The Lie bracket of \cref{prop:inMayeq} is pointwise in $(y,u)$, up to the action of vector fields on the point $x$, and is therefore preserved; so are the face and degeneracy maps in the direction of $q$, which act on $u$ only. The map is clearly $\scC^\infty(M)$-linear, it maps $\uline{\frgauge}_\scP$ to $\uline{\frgauge}_{f_\lambda^*\scP}$, and it is the identity on vector fields. The last statement follows by applying the Moore complex functor.
		\end{proof}

		\paragraph{Change of structure group.}
		Let $\varphi:\scG\rightarrow\scG'$ be a morphism of simplicial Lie groups, and denote its derivative, a morphism of simplicial Lie algebras, by $\varphi_*:\frg\rightarrow\frg'$. Then $\varphi\circ\tau$ is a twisting function, and we write $\varphi_*\scP\coloneqq\scP(\varphi\circ\tau)$. We call $\varphi$ a \uline{strict infinitesimal weak equivalence} if $\varphi_*:\sfM\frg\rightarrow \sfM\frg'$ is a quasi-isomorphism. For instance, a morphism of crossed modules of Lie groups is a strict infinitesimal weak equivalence if it induces isomorphisms on the kernels and on the cokernels of the infinitesimal maps $\sft$. The condition is infinitesimal: e.g.~$(\IZ\rightarrow*)\rightarrow(*\rightarrow*)$ is a strict infinitesimal weak equivalence, although it does not induce an isomorphism on $\pi_1$. This suffices for our purposes, since the higher Atiyah sequence is an infinitesimal object.

		\begin{lemma}\label{lem:pushforward}
			The assignment $(X,A)\mapsto\varphi_*(X,A)\coloneqq(X,\varphi_*\circ A)$ defines a $\scC^\infty(M)$-linear morphism of short exact sequences of simplicial Lie algebras from~\eqref{eq:biseqsim} for $\scP$ to~\eqref{eq:biseqsim} for $\varphi_*\scP$, which is the identity on $\Gamma(TM)$. Consequently, it induces a morphism of higher Atiyah sequences.
		\end{lemma}

		\begin{proof}
			Since $\varphi$ is a morphism of simplicial Lie groups, $\varphi_*$ commutes with face and degeneracy maps and satisfies $\varphi_*(g^{-1}Yg)=\varphi(g)^{-1}\varphi_*(Y)\varphi(g)$ and $\varphi_*(g^{-1}X(g))=\varphi(g)^{-1}X(\varphi(g))$. Applying $\varphi_*$ to~\eqref{eq:zero_face_A}--\eqref{eq:deg_A} therefore yields these conditions for $\varphi_*\circ A$ and $\varphi\circ\tau$. The remaining statements follow as in the proof of \cref{lem:pullback}.
		\end{proof}

		\paragraph{Isomorphisms.}
		Let $\psi$ be an equivalence between twisting functions $\tau$ and $\tau'$ in the sense of \cref{def:equivtw}, so that $(x,g)\mapsto(x,\psi(x)g)$ is an isomorphism $\scP(\tau)\rightarrow\scP(\tau')$ over the identity of the base.

		\begin{lemma}\label{lem:iso_aut}
			The assignment
			\begin{equation}\label{eq:iso_aut}
				(X,A)\ \mapsto\ \big(X,\psi A\psi^{-1}-X(\psi)\psi^{-1}\big)\,,
			\end{equation}
			where $\psi$ is regarded as independent of $u$, defines a $\scC^\infty(M)$-linear isomorphism of short exact sequences of simplicial Lie algebras from~\eqref{eq:biseqsim} for $\scP(\tau)$ to~\eqref{eq:biseqsim} for $\scP(\tau')$, which is the identity on $\Gamma(TM)$. On $\uline{\frgauge}_{\scP(\tau)}$, it is given by $A\mapsto\psi A\psi^{-1}$.
		\end{lemma}

		\begin{proof}
			The map~\eqref{eq:iso_aut} is the push-forward of vector fields along the isomorphism $\scP(\tau)\rightarrow\scP(\tau')$, which is $\scG$-equivariant, simplicial, and covers the identity of the base; hence, it preserves the Lie brackets and all conditions defining~\eqref{eq:biseqsim}. Explicitly, with $P\coloneqq\sff_0\psi(y)$ and $Q\coloneqq\psi(\sff_0y)$, so that $\tau'(y)=P\tau(y)Q^{-1}$, a direct computation using~\eqref{eq:zero_face_A} for $(X,A)$ shows
			\begin{equation}
				\tau'(y)^{-1}\big(\sff_0A'(y,u)\big)\tau'(y)+\tau'(y)^{-1}X(\tau')(y)\ =\ QA(\sff_0y,\sff_0u)Q^{-1}-X(Q)Q^{-1}\ =\ A'(\sff_0y,\sff_0u)
			\end{equation}
			for $A'\coloneqq\psi A\psi^{-1}-X(\psi)\psi^{-1}$, and~\eqref{eq:nonzero_face_A} and~\eqref{eq:deg_A} for $A'$ follow from those for $A$ and the compatibility of $\psi$ with $\sff_i$ for $i>0$ and with $\sfd_i$. The inverse is given by the same formula with $\psi$ replaced by $\psi^{-1}$.
		\end{proof}
		For $\tau'=\tau$, the map $\psi$ is a gauge transformation, i.e.~an element of $\sfGauge_{\scP(\tau)}$, and~\eqref{eq:iso_aut} is its action $\psi_*$ on~\eqref{eq:biseqsim} described in \cref{ssec:higher_Atiyah}; in particular, this action is $\scC^\infty(M)$-linear.

		\subsection{Localisation and the local computation}\label{ssec:localisation}

		Whether a morphism of hypercrossed complexes or of differential graded Lie algebras is a quasi-isomorphism only depends on the underlying morphism of complexes. The Dold--Kan and the Quillen forms of the higher Atiyah sequence have the same underlying complexes, namely the Moore complexes $\sfM\uline{\frgauge}_\scP$, $\sfM\uline{\fraut}_\scP$, and $\sfM\uline{\frdiff}(\CechN{U})$ of the underlying simplicial vector spaces, with differential $(-1)^q\sff_q$ on $\sfM_q$ in the Quillen form and $\sff_q$ in the Dold--Kan form, which are isomorphic via multiplication by $(-1)^{q(q+1)/2}$ in degree~$-q$, cf.~\cref{ssec:MooreDK}, and the morphisms of \cref{ssec:functoriality}, being induced by morphisms of simplicial Lie algebras, induce the same morphisms of these complexes in both cases. In this and the following subsection, we therefore work with the Moore complexes and only return to the algebraic structures at the end.

		The morphisms of \cref{ssec:functoriality} are $\scC^\infty(M)$-linear, and their restrictions to gauge algebras act pointwise on $M$. Hence, whether they are quasi-isomorphisms can be checked on small open subsets of $M$, on which the computation reduces to that for the cover consisting of a single open set.

		\paragraph{Restriction and extension by zero.}
		For an open subset $O\subseteq M$, we write $U|_O\coloneqq\coprod_a(U_a\cap O)\rightarrow O$ for the restricted cover, $\scP|_O$ for the twisted Cartesian product over $\CechN{U|_O}$ with the restriction of $\tau$, and $\sfM\uline{\frgauge}_\scP(O)\coloneqq\sfM\uline{\frgauge}_{\scP|_O}$. Elements of $(\uline{\frgauge}_\scP)_q$ are collections of smooth functions on the manifolds $(U_{a_0\cdots a_p}\cap O)\times\Delta^q_p$ subject to the linear conditions of \cref{prop:inMayeq} with $X=0$, all of which are pointwise in $x\in M$, and the differential of $\sfM\uline{\frgauge}_\scP(O)$ acts on $u$ only. Hence, $O\mapsto\sfM\uline{\frgauge}_\scP(O)$ is a sheaf of complexes of $\scC^\infty(M)$-modules with $\scC^\infty(M)$-linear differential; in particular, we have restriction maps $w\mapsto w|_{O'}$ for $O'\subseteq O$, and for every $\rho\in\scC^\infty(M)$ whose support is contained in $O$, multiplication by $\rho$ followed by extension by zero defines a chain map $e_\rho:\sfM\uline{\frgauge}_\scP(O)\rightarrow\sfM\uline{\frgauge}_\scP(M)=\sfM\uline{\frgauge}_\scP$. The morphisms of \cref{lem:pullback,lem:pushforward,lem:iso_aut} restricted to gauge algebras are also pointwise in $x$, and so they commute with restrictions and with the maps $e_\rho$.

		\begin{lemma}\label{lem:localisation}
			Let $\mu:\sfM\uline{\frgauge}_\scP\rightarrow\sfM\uline{\frgauge}_{\scP'}$ be one of the morphisms of \cref{lem:pullback,lem:pushforward,lem:iso_aut}, restricted to gauge algebras, and let $\{O_i\}$ be an open cover of $M$ such that $\mu(O_i):\sfM\uline{\frgauge}_\scP(O_i)\rightarrow\sfM\uline{\frgauge}_{\scP'}(O_i)$ is a quasi-isomorphism for each $i$. Then $\mu$ is a quasi-isomorphism.
		\end{lemma}

		\begin{proof}
			Let $\sfCone(O)$ be the mapping cone of $\mu(O)$. It inherits restrictions and the maps $e_\rho$, and $\mu(O)$ is a quasi-isomorphism if and only if $\sfCone(O)$ is acyclic. Let $(\rho_i)$ be a partition of unity subordinate to $\{O_i\}$, and let $z\in\sfCone(M)$ be a cocycle. By assumption, $z|_{O_i}=\rmd w_i$ for some $w_i\in\sfCone(O_i)$, where $\rmd$ denotes the differential of the cone. Then $w\coloneqq\sum_ie_{\rho_i}(w_i)$ is a locally finite sum, and, since $e_{\rho_i}$ is a chain map,
			\begin{equation}
				\rmd w\ =\ \sum_ie_{\rho_i}(z|_{O_i})\ =\ \sum_i\rho_iz\ =\ z~.
			\end{equation}
			Hence, $\sfCone(M)$ is acyclic.
		\end{proof}

		\paragraph{Local computation.}
		Let $O\subseteq U_c$ be open, and consider the cover of $O$ consisting of $O$ alone. Its \v Cech nerve $\CechN{O}$ is the constant simplicial manifold $O$, whose simplicial $p$-simplices are $(x,c,\ldots,c)$. Since $O=U_c\cap O$, the map sending the single index to $c$ is a refinement map from this cover to $U|_O$, and we denote the induced simplicial map~\eqref{eq:refinement_map} by $i_c:\CechN{O}\rightarrow \CechN{U|_O}$. Conversely, the map sending all indices to the single one is a refinement map from $U|_O$ to the cover by $O$ alone, and we denote the induced simplicial map by $r$; clearly, $r\circ i_c=\sfid$.

		\begin{lemma}\label{lem:local_gauge}
			Let $O\subseteq U_c$ be open. Then the following hold:
			\begin{enumerate}
				\item\label{lem:local_gauge:i} The twisting function $\tau\circ i_c$ is trivial, and $\sfM\uline{\frgauge}_{i_c^*\scP|_O}=\scC^\infty(O,\sfM\frg)$, with pointwise differential.
				\item\label{lem:local_gauge:ii} The morphism $i_c^*:\sfM\uline{\frgauge}_\scP(O)\rightarrow\scC^\infty(O,\sfM\frg)$ of \cref{lem:pullback} is a quasi-isomorphism. In particular, $H^{-j}(\sfM\uline{\frgauge}_\scP(O))\cong\scC^\infty(O,H^{-j}(\sfM\frg))$.
			\end{enumerate}
		\end{lemma}

		\begin{proof}
			\labelcref{lem:local_gauge:i} Every simplicial $p$-simplex $(x,c,\ldots,c)$ with $p\geq1$ is of the form $\sfd_0(x,c,\ldots,c)$, so that $\tau\circ i_c=\unit$ by~\eqref{eq:szerotau}. For the trivial twisting function and $X=0$, the conditions of \cref{prop:inMayeq} state that $A$ is a smooth simplicial map $\CechN{O}\times\Delta^q\rightarrow\frg$. Since $\CechN{O}$ is the constant simplicial manifold $O$, such maps correspond, by the Yoneda lemma, to smooth maps $O\rightarrow\frg_q$, via $A\mapsto A(-,\Delta_q)$, and this correspondence identifies the face and degeneracy maps in the direction of $q$ with those of $\frg$. Hence, $q\mapsto(\uline{\frgauge}_{i_c^*\scP|_O})_q$ is the simplicial vector space $q\mapsto\scC^\infty(O,\frg_q)$, whose Moore complex is $\scC^\infty(O,\sfM\frg)$.

			\labelcref{lem:local_gauge:ii} We first reduce to the trivial twisting function. By \cref{lem:local_triv}, $\psi\coloneqq\psi_c^{-1}$ is an equivalence between the trivial twisting function and $\tau$ on $\CechN{U|_O}$, and \cref{lem:iso_aut} yields an isomorphism $A\mapsto\psi A\psi^{-1}$ from the gauge algebra of the trivial bundle to $\sfM\uline{\frgauge}_\scP(O)$. Since $\psi_c(i_c(y))=\tau(x,c,c,\ldots,c)=\unit$ by~\eqref{eq:szerotau}, this isomorphism commutes with $i_c^*$. It therefore suffices to prove the claim for the trivial twisting function, for which $(\uline{\frgauge}_\scP(O))_q$ consists of the smooth simplicial maps $A:\CechN{U|_O}\times\Delta^q\rightarrow\frg$.

			For the trivial twisting function, $r^*$ is also defined, and $i_c^*\circ r^*=(r\circ i_c)^*=\sfid$. Moreover, $i_c\circ r$ is simplicially homotopic to the identity: the smooth simplicial map
			\begin{equation}
				\begin{aligned}
					H\,:\,\CechN{U|_O}\times\Delta^1\ &\rightarrow\ \CechN{U|_O}~,
					\\
					\big((x,a_0,\ldots,a_p),(v_0,\ldots,v_p)\big)\ &\mapsto\ (x,b_0,\ldots,b_p)
				\end{aligned}
			\end{equation}
			with $b_i\coloneqq a_i$ for $v_i=0$ and $b_i\coloneqq c$ for $v_i=1$, which is well defined since $x\in O\subseteq U_c$, restricts to the identity at the vertex $0$ of $\Delta^1$ and to $i_c\circ r$ at the vertex $1$. For $A$ a simplicial $q$-simplex of the gauge algebra and $v\in\Delta^1_q$, regarded as a simplicial map $\Delta^q\rightarrow\Delta^1$, put
			\begin{equation}
				h(A,v)(y,u)\ \coloneqq\ A\big(H(y,v(u)),u\big)~.
			\end{equation}
			Then $h$ is a simplicial homotopy, linear in $A$, between the identity and $r^*\circ i_c^*$ on the simplicial vector space $q\mapsto(\uline{\frgauge}_\scP(O))_q$. A simplicial homotopy between morphisms of simplicial vector spaces induces a chain homotopy between the induced morphisms of Moore complexes, cf.~\cite{May:book:1967,Goerss:1999aa}. Hence, $i_c^*$ is a homotopy equivalence with homotopy inverse $r^*$. The last statement follows from~\labelcref{lem:local_gauge:i}, since $\scC^\infty(O,-)$ commutes with taking cohomology of complexes of finite-dimensional vector spaces.
		\end{proof}

		The proof shows that the higher-form data on overlaps are, up to homotopy, determined by the data on a single patch; this is the infinitesimal counterpart of the fact that a principal bundle over $O\subseteq U_c$ is trivial.

		\subsection{Invariance and cohomology}\label{ssec:invariance}

		Combining the functoriality of \cref{ssec:functoriality} with the localisation of \cref{ssec:localisation}, we can now show that the higher Atiyah sequence is independent of the presentation, up to quasi-isomorphism, and compute its cohomology.

		\begin{theorem}\label{thm:invariance}
			Let $\scP=\scP(\tau)$ be a twisted Cartesian product over $\CechN{U}$ with structure group $\scG$. Then the following hold:
			\begin{enumerate}
				\item\label{thm:invariance:i} For every refinement map $\lambda$, the morphism $f_\lambda^*$ of \cref{lem:pullback} from the higher Atiyah sequence of $\scP$ to that of $f_\lambda^*\scP$ is a quasi-isomorphism of short exact sequences of hypercrossed complexes of Lie algebras and of differential graded Lie algebras, i.e.~it is a quasi-isomorphism on each term of both the Dold--Kan and the Quillen form.
				\item\label{thm:invariance:ii} For every strict infinitesimal weak equivalence $\varphi:\scG\rightarrow\scG'$, the morphism $\varphi_*$ of \cref{lem:pushforward} from the higher Atiyah sequence of $\scP$ to that of $\varphi_*\scP$ is a quasi-isomorphism of short exact sequences of hypercrossed complexes of Lie algebras and of differential graded Lie algebras.
			\end{enumerate}

			Consequently, if two presentations are related by a finite sequence of refinements, strict infinitesimal weak equivalences, and isomorphisms over the identity, cf.~\cref{lem:iso_aut}, then their higher Atiyah sequences are related by a zigzag of quasi-isomorphisms. In particular, if $\scP$ over $U$ and $\scP'$ over $V$ have isomorphic pullbacks to $U\times_MV$, then their higher Atiyah sequences are quasi-isomorphic.
		\end{theorem}

		\begin{proof}
			As explained at the beginning of \cref{ssec:localisation}, it suffices to prove the statements for the underlying Moore complexes. In both cases, the morphism is the identity on $\Gamma(TM)$, and both sequences are short exact by \cref{thm:lifting}. By the five lemma, applied to the long exact cohomology sequences, it suffices to show that the restriction to the gauge algebras is a quasi-isomorphism. For~\labelcref{thm:invariance:i}, let $O\coloneqq V_{a'}$ and $c\coloneqq\lambda(a')$, so that $O\subseteq U_c$. Denote by $i_{a'}$ and $i_c$ the maps of \cref{lem:local_gauge} for the covers $V|_O$ and $U|_O$, respectively. Then $f_\lambda\circ i_{a'}=i_c$, and so $i_{a'}^*\circ f_\lambda^*(O)=i_c^*$. Since $i_{a'}^*$ and $i_c^*$ are quasi-isomorphisms by \cref{lem:local_gauge}, so is $f_\lambda^*(O)$, and \cref{lem:localisation}, applied to the cover $\{V_{a'}\}$, shows that $f_\lambda^*$ is a quasi-isomorphism. For~\labelcref{thm:invariance:ii}, let $O\coloneqq U_c$. The morphism $\varphi_*$ commutes with $i_c^*$, and on $\scC^\infty(O,\sfM\frg)$, it is given by $\scC^\infty(O,\varphi_*)$, which is a quasi-isomorphism since $\varphi_*:\sfM\frg\rightarrow \sfM\frg'$ is. Hence, $\varphi_*(O)$ is a quasi-isomorphism by \cref{lem:local_gauge}, and \cref{lem:localisation}, applied to the cover $U$, concludes the proof. The final statements follow from~\labelcref{thm:invariance:i}, \labelcref{thm:invariance:ii}, and \cref{lem:iso_aut}.
		\end{proof}

		\paragraph{Cohomology of the higher Atiyah sequence.}
		The local computation also determines the cohomology of the higher Atiyah sequence. For $O\subseteq U_c$, \cref{lem:local_gauge} provides isomorphisms $\theta_c:H^{-j}(\sfM\uline{\frgauge}_\scP(O))\rightarrow\scC^\infty(O,H^{-j}(\sfM\frg))$, induced by $i_c^*$, which are natural with respect to restrictions. For $O\subseteq U_{cc'}$, the composition $\theta_c\circ\theta_{c'}^{-1}$ is a $\scC^\infty(O)$-linear automorphism of $\scC^\infty(O,H^{-j}(\sfM\frg))$ that is natural in $O$, and so it is given by multiplication with a smooth map $g^{(j)}_{cc'}:U_{cc'}\rightarrow\sfGL(H^{-j}(\sfM\frg))$. These maps satisfy the cocycle condition $g^{(j)}_{cc'}g^{(j)}_{c'c''}=g^{(j)}_{cc''}$ on $U_{cc'c''}$, since $(\theta_c\circ\theta_{c'}^{-1})\circ(\theta_{c'}\circ\theta_{c''}^{-1})=\theta_c\circ\theta_{c''}^{-1}$, and hence define a smooth vector bundle $E_j\rightarrow M$ with typical fibre $H^{-j}(\sfM\frg)$.

		\begin{theorem}\label{thm:Atiyah_cohomology}
			The cohomology of the higher Atiyah sequence of $\scP$ is as follows: $H^{-j}(\sfM\uline{\frgauge}_\scP)\cong\Gamma(M,E_j)$ for all $j\geq0$; $H^{-j}(\sfM\uline{\fraut}_\scP)\cong H^{-j}(\sfM\uline{\frgauge}_\scP)$ for $j\geq1$; and there is a short exact sequence of Lie algebras
			\begin{equation}\label{eq:Atiyah_H0}
				0\ \longrightarrow\ \Gamma(M,E_0)\ \longrightarrow\ H^0(\sfM\uline{\fraut}_\scP)\ \longrightarrow\ \Gamma(TM)\ \longrightarrow\ 0~.
			\end{equation}
			These identifications are compatible with the quasi-isomorphisms of \cref{thm:invariance}, and they hold for both the Dold--Kan and the Quillen form of the higher Atiyah sequence; in particular, the Lie algebra structure on $H^0(\sfM\uline{\fraut}_\scP)$ is the same for both forms, since in degree~$0$ both brackets are induced by the Lie bracket of $\fraut_\scP$.
		\end{theorem}

		\begin{proof}
			Let $(\rho_c)$ be a partition of unity subordinate to $U$. We show that $[z]\mapsto(\theta_c[z|_{U_c}])_c$ is an isomorphism from $H^{-j}(\sfM\uline{\frgauge}_\scP)$ to $\Gamma(M,E_j)$; by construction, its image consists of sections of $E_j$. If $\theta_c[z|_{U_c}]=0$ for all $c$, then $z|_{U_c}=\rmd w_c$, and $z=\rmd\sum_ce_{\rho_c}(w_c)$, as in the proof of \cref{lem:localisation}. Conversely, given a section $(s_c)_c$ of $E_j$, choose cocycles $z_c\in\sfM\uline{\frgauge}_\scP(U_c)$ with $\theta_c[z_c]=s_c$. On $U_{cc'}$, $\theta_{c'}[z_c]=g^{(j)}_{c'c}s_c=s_{c'}=\theta_{c'}[z_{c'}]$, and so $z_c-z_{c'}=\rmd w_{cc'}$ on $U_{cc'}$. The cocycle $z\coloneqq\sum_ce_{\rho_c}(z_c)$ satisfies $z|_{U_{c'}}-z_{c'}=\sum_c\rho_c(z_c-z_{c'})=\rmd\sum_c\rho_cw_{cc'}$ on $U_{c'}$, where $\rho_cw_{cc'}$ is extended by zero from $U_{cc'}$ to $U_{c'}$, which is possible since the support of $\rho_c$ is closed in $M$ and contained in $U_c$. Hence, $\theta_{c'}[z|_{U_{c'}}]=s_{c'}$ for all $c'$. The remaining statements follow from the long exact cohomology sequence of the higher Atiyah sequence, since $\Gamma(TM)$ is concentrated in degree~$0$ and $\sfM\uline{\fraut}_\scP$ is concentrated in non-positive degrees, so that $H^0(\sfM\uline{\fraut}_\scP)\rightarrow\Gamma(TM)$ is surjective by \cref{thm:lifting}. Compatibility with \cref{thm:invariance} follows from the proof of the latter.
		\end{proof}

		For an ordinary principal bundle, $\sfM\frg=\frg$ is concentrated in degree~$0$, $E_0$ is the adjoint bundle, and~\eqref{eq:Atiyah_H0} is the sequence~\eqref{eq:biseq} of sections of the Atiyah algebroid sequence. The cases of principal $2$- and $3$-bundles are discussed in \cref{ssec:2-aut,ssec:3-aut}.

		\paragraph{Scope of the invariance result.}
		The analogues of \cref{thm:invariance} for the simplicial automorphism groups $\uline{\sfAut}_\scP$ are false in our strict setting, for two reasons. Firstly, a diffeomorphism of $M$ that permutes the patches of $U$, cf.~\cref{def:Diff_U}, need not permute those of a refinement of $U$, so that there is no map from $\uline{\sfDiff}(\CechN{U})$ to the corresponding group for the refinement. Secondly, once covers that are not good are admitted, the group of components of the gauge group depends on the cover: for the trivial principal $2$-bundle with structure crossed module $(\sfU(1)\rightarrow*)$, \cref{prop:finite_Aut} below shows that $\pi_0$ of the gauge group is the group of $\sfU(1)$-valued \v Cech $1$-cocycles on $U$ modulo coboundaries, i.e.~the group of isomorphism classes of line bundles trivialisable over $U$, which is $H^2(M,\IZ)$ for every good cover, but trivial for the cover consisting of $M$ alone. Neither issue is visible infinitesimally: vector fields on $M$ are compatible with every cover, cf.~\cref{prop:diff_Cech}, and, as shown above, the cohomology of the gauge algebra is computed by fine sheaves, which have no higher cohomology.

		We also note that \cref{thm:invariance} covers refinements of the cover and strict infinitesimal weak equivalences of the structure group, but not general Morita equivalences of higher Lie groups, such as those given by butterflies between crossed modules~\cite{Aldrovandi:0808.3627}, which are not represented by strict morphisms of simplicial Lie groups; at the level of the higher Atiyah sequence, these would require $L_\infty$-quasi-isomorphisms rather than strict ones.

		\section{Higher connections}\label{sec:higher_connections}

		We now define higher connections on simplicial principal bundles as splittings of the higher Atiyah sequence~\eqref{eq:bisecdgQ}, together with their curvatures and gauge transformations. Throughout, the simplicial base manifold is the nerve $\CechN{U}$ of the \v Cech groupoid of a cover $U=\coprod_aU_a\rightarrow M$ and $\scP=\scP(\tau)$ is a twisted Cartesian product over $\CechN{U}$ for which the higher Atiyah sequence is short exact by \cref{thm:lifting}.

		\subsection{Definition, existence, and curvature}\label{ssec:higher_connections}

		\paragraph{Abstract definition.}
		The abstract definition of higher connections on $\scP$ is the evident generalisation of~\cref{def:principal_connection} to the simplicial algebraic setting. Since the higher Atiyah sequence is a sequence of differential graded Lie algebras rather than of vector bundles, we only require the splitting to be a weak morphism of graded $\scC^\infty(M)$-modules, i.e.~a collection of multilinear maps without compatibility conditions, cf.~below.
		\begin{definition}\label{def:connection_abstract}
			A \uline{higher connection} on $\scP$ is a splitting of the Quillen form~\eqref{eq:bisecdgQ} of the higher Atiyah sequence by a weak morphism of graded $\scC^\infty(M)$-modules. It is \uline{flat} if the splitting is a weak morphism of differential graded Lie algebras, i.e.~a morphism of $L_\infty$-algebras.
		\end{definition}

		\paragraph{Concrete definition.}
		A weak morphism of graded $\scC^\infty(M)$-modules is a morphism of $L_\infty$-algebras with all products trivial, i.e.~a collection of $\scC^\infty(M)$-multilinear graded antisymmetric maps $\sfs_k$ of degree~$1-k$, without further conditions. Since $\uline{\frdiff}^{\sfQ}(\CechN{U})=\Gamma(TM)$ by \cref{prop:diff_Cech}, \cref{def:connection_abstract} therefore reads as follows.
		\begin{definition}\label{def:higher_connection}
			Explicitly, a higher connection on $\scP$ is a collection of $\scC^\infty(M)$-multilinear antisymmetric maps
			\begin{equation}
				\sfs_k\,:\,\Gamma(TM)^{\times k}\ \rightarrow\ \uline{\fraut}^{\sfQ}_\scP
			\end{equation}
			of degree~$1-k$ for $k\geq1$ such that $\sfp\circ\sfs_1=\sfid$ and $\sfp\circ\sfs_k=0$ for $k\geq2$, with $\sfp$ the projection in~\eqref{eq:bisecdgQ}.
		\end{definition}
		The failure of flatness is measured by the curvature defined below.

		The map $\sfs_k$ describes a $k$-form with values in the degree~$1-k$ part of $\uline{\fraut}^{\sfQ}_\scP$, i.e.~in infinitesimal $(k-1)$-fold homotopies between automorphisms, cf.~\cref{rem:why_inthom}; these are the \uline{higher-form gauge potentials}. For ordinary principal bundles, only $\sfs_1$ is non-trivial, cf.~\cref{sec:ordinary_again}, and for principal $2$- and $3$-bundles, $\sfs_2$ and $\sfs_3$ contain the $2$- and $3$-form potentials, cf.~\cref{ssec:connection,ssec:3-connection}. We shall see in \cref{sec:2-bund,sec:3-bund} that higher connections form, in general, a larger class than differential refinements of higher principal bundles in the usual sense: only the $1$-form components receive a gluing constraint. This is remedied by the geometrically distinguished subclass of filled connections, introduced in \cref{ssec:bigons}, which, for principal $2$-bundles, are precisely those filling all infinitesimal bigons.

		\begin{remark}\label{rem:def_connection}
			Two features of \cref{def:higher_connection} deserve comment. Firstly, the $\sfs_k$ are maps of graded vector spaces between the underlying Moore complexes, not simplicial maps, and, apart from $\sfp\circ\sfs_1=\sfid$ and $\sfp\circ\sfs_k=0$ for $k\geq2$, no compatibility with the differentials or brackets is required; such compatibility is precisely flatness. In fact, a simplicial map from the constant simplicial Lie algebra $\uline{\frdiff}(\CechN{U})=\Gamma(TM)$ to $\uline{\fraut}_\scP$ is determined by its component in level~$0$, its values in higher levels being degenerate, and so it would only capture $\sfs_1$, but none of the higher-form potentials; this is why we use the Quillen form of the higher Atiyah sequence. Secondly, in contrast to linear splittings, a splitting of~\eqref{eq:bisecdgQ} by an $L_\infty$-retraction of the first arrow is not equivalent to an $L_\infty$-section of $\sfp$; we therefore always work with sections of $\sfp$.
		\end{remark}

		\paragraph{Existence.}
		Existence of higher connections follows from the lifting of \cref{thm:lifting}.
		\begin{proposition}\label{prop:existence}
			Every twisted Cartesian product over $\CechN{U}$ can be endowed with a higher connection.
		\end{proposition}
		\begin{proof}
			By \cref{thm:lifting}, $\sfs_1(X)\coloneqq(X,A)$ at $q=0$, with $A$ as in~\eqref{eq:lift}, and $\sfs_k\coloneqq0$ for $k\geq2$, define one. For an ordinary principal bundle, this is the familiar construction $\bmA_a=\sum_c\rho_c\,g_{ca}^{-1}\rmd g_{ca}$ of a connection from a partition of unity.
		\end{proof}

		\paragraph{Curvature.}
		As in \cref{sec:ordinary}, we define the curvature as the failure of $(\sfs_k)$ to form an $L_\infty$-morphism. Since $\Gamma(TM)$ is concentrated in degree~$0$ and has vanishing differential, the general formula for this failure for multilinear maps between differential graded Lie algebras, cf.~e.g.~\cite{Jurco:2018sby}, simplifies as follows.
		\begin{definition}\label{def:curvature}
			The \uline{curvature} of a higher connection $(\sfs_k)$ consists of the maps $\caK_k$ of degree~$2-k$ for $k\geq2$ given by
			\begin{equation}\label{eq:curvatureKi}
				\begin{aligned}
					&\caK_k(X_1,\ldots,X_k)\ =\ \mu_1\big(\sfs_k(X_1,\ldots,X_k)\big)
					\\
					&\hspace{1cm}+\tfrac{1}{2}\sum_{j=1}^{k-1}\sum_{\sigma\in\overline{\sfSh}(j;k)}\sfsgn(\sigma)\,(-1)^{j(k-j)+j}\Big[\sfs_{j}\big(X_{\sigma(1)},\ldots,X_{\sigma(j)}\big),\sfs_{k-j}\big(X_{\sigma(j+1)},\ldots,X_{\sigma(k)}\big)\Big]
					\\
					&\hspace{1cm}-\sum_{1\leq m<n\leq k}(-1)^{k+m+n+1}\,\sfs_{k-1}\big([X_m,X_n],X_1,\ldots,\widehat{X_m},\ldots,\widehat{X_n},\ldots,X_k\big)
				\end{aligned}
			\end{equation}
			for $X_1,\ldots,X_k\in\Gamma(TM)$, where a hat indicates that the corresponding argument is omitted. Here, $\mu_1$ denotes the differential of $\uline{\fraut}^{\sfQ}_\scP$, the brackets in the second and third lines are those of $\uline{\fraut}^{\sfQ}_\scP$ and of $\Gamma(TM)$, respectively, $\overline{\sfSh}(j;k)$ is the set of $(j;k)$-unshuffles, i.e.~of permutations $\sigma$ of $\{1,\ldots,k\}$ with $\sigma(1)<\cdots<\sigma(j)$ and $\sigma(j+1)<\cdots<\sigma(k)$, and $\sfsgn(\sigma)$ is the sign of $\sigma$.
		\end{definition}
		\noindent The component $\caK_1=\mu_1\circ\sfs_1$ is omitted, since it vanishes for degree reasons: $\uline{\fraut}^{\sfQ}_\scP$ has no elements of degree~$1$.

		Conceptually, $(\sfs_k)_{k\geq1}$ is an element of degree~$1$ of the \uline{convolution differential graded Lie algebra} $\frC\coloneqq\sfConv_+(\uline{\frdiff}^{\sfQ}(\CechN{U}),\uline{\fraut}^{\sfQ}_\scP)$ of graded antisymmetric multilinear maps of arity $k\geq0$ from $\uline{\frdiff}^{\sfQ}(\CechN{U})$ to $\uline{\fraut}^{\sfQ}_\scP$~\cite{Loday:2012aa,Berglund:2011vz,Robert-Nicoud:1712.00794}, cf.~\eqref{eq:Conv_plus} and \cref{ssec:convolution} for details and further references; its component of arity~$0$ vanishes, again since $\uline{\fraut}^{\sfQ}_\scP$ has no elements of degree~$1$. The differential $\sfd_\rmconv$ of $\frC$, cf.~\eqref{eq:convolution}, involves both the differential $\mu_1$ of $\uline{\fraut}^{\sfQ}_\scP$ and the Lie bracket of the source, i.e.~the bracket of vector fields, and the bracket $[-,-]$ of $\frC$ involves that of $\uline{\fraut}^{\sfQ}_\scP$. The element $\sfs\coloneqq(\sfs_k)_{k\geq1}$ is a Maurer--Cartan element if and only if the higher connection is flat, and its Maurer--Cartan defect is the curvature,
		\begin{equation}\label{eq:curvature_conv}
			\caK\ =\ (\caK_k)_{k\geq2}\ =\ \sfd_\rmconv\sfs+\tfrac12[\sfs,\sfs]~,
		\end{equation}
		cf.~\eqref{eq:MC_curvature}.

		Let us show that the maps $\caK_k$ are indeed differential forms, as expected.
		\begin{theorem}\label{thm:curvature_local_tensorial}
			The maps $\caK_k$ are $\scC^\infty(M)$-multilinear and antisymmetric, and they take values in $\ker\sfp=\uline{\frgauge}^{\sfQ}_\scP$.
		\end{theorem}
		\begin{proof}
			The $\scC^\infty(M)$-multilinearity of the $\caK_k$ follows from that of the $\sfs_k$ and the Leibniz rules $[\sfs_1(X),fv]=f[\sfs_1(X),v]+X(f)v$ and $[X,fY]=f[X,Y]+X(f)Y$, together with the $\scC^\infty(M)$-bilinearity of the bracket on the negative-degree part and the $\scC^\infty(M)$-linearity of $\mu_1$: the terms involving derivatives of $f$ cancel pairwise in~\eqref{eq:curvatureKi}, exactly as for the Chevalley--Eilenberg differential. Since $\sfp$ is a morphism of differential graded Lie algebras, with $\sfp\circ\sfs_1=\sfid$ and $\sfp\circ\sfs_k=0$ for $k\geq2$, we have $\sfp(\caK_2(X_1,X_2))=[X_1,X_2]-[X_1,X_2]=0$, and $\sfp(\caK_k)=0$ for $k\geq3$. 
		\end{proof}

		\paragraph{Connection form.}
		For explicit computations, it is convenient to separate the vector field component of $\sfs$. By \cref{prop:inMayeq}, the elements of $\uline{\fraut}_\scP$, and hence of $\uline{\fraut}^{\sfQ}_\scP$, are pairs $(X,A)$ of a vector field $X$ and the collection $A$ of values at the simplicial simplices of $\CechN{U}\times\Delta^q$. The degree-wise bracket of $\uline{\fraut}_\scP$ is $[(X,A),(X',A')]=([X,X'],[A,A']+X(A')-X'(A))$, where $[A,A']$ is the pointwise bracket, and it induces the shuffle bracket of $\uline{\fraut}^{\sfQ}_\scP$, cf.~\cref{ssec:MooreDK}. We write
		\begin{equation}\label{eq:connection_form}
			\sfs\ =\ \sfh+\caA
			\ewith
			\sfh(X)\ \coloneqq\ (X,0)~,
		\end{equation}
		where $\sfh$ is regarded as a map into the simplicial Lie algebra of all pairs $(X,A)$ of a vector field $X\in\Gamma(TM)$ and an arbitrary collection $A$ of values, with this bracket and with faces and degeneracies in the direction of $q$ acting on $u$, which contains $\uline{\fraut}_\scP$ as a simplicial Lie subalgebra; note that $(X,0)$ is, in general, not an element of $\uline{\fraut}^{\sfQ}_\scP$, since~\eqref{eq:zero_face_A} contains the inhomogeneous term $X(\tau)$. We call $\caA=(\caA_k)_{k\geq1}$, with $\sfs_1(X)=(X,\caA_1(X))$ and $\caA_k=\sfs_k$ for $k\geq2$, the \uline{connection form}. Like the curvature $\caK$ and the gauge parameters introduced below, $\caA$ has no vector field components.

		\paragraph{Sign conventions.}
		We regard collections of $\scC^\infty(M)$-multilinear maps without vector field components, such as $\caA$, $\caK$, and the (higher) gauge parameters below, as differential forms of total degree, i.e.~we identify them with the sum of the corresponding differential forms, where $\alpha\otimes v$, with $\alpha$ an $r$-form and $v$ a collection of values of degree~$|v|$ that is constant in $x\in M$, corresponds to the map
		\begin{equation}\label{eq:map_form}
			(X_1,\ldots,X_r)\ \mapsto\ (-1)^{r|v|}\alpha(X_1,\ldots,X_r)\,v~,
		\end{equation}
		and has total degree $r+|v|$. On forms, the de Rham differential, the differential $\mu_1$, and the bracket of $\uline{\fraut}^{\sfQ}_\scP$ then act by
		\begin{equation}\label{eq:form_signs}
			\rmd(\alpha\otimes v)\ =\ \rmd\alpha\otimes v~,~~~
			\mu_1(\alpha\otimes v)\ =\ (-1)^r\alpha\otimes\mu_1(v)~,~~~
			[\alpha\otimes v,\beta\otimes w]\ =\ (-1)^{|v|s}\alpha\wedge\beta\otimes[v,w]
		\end{equation}
		for an $r$-form $\alpha$ and an $s$-form $\beta$. The resulting signs for the objects used in this paper are listed in \cref{tab:signs}. These are the only signs arising from the identification of multilinear maps with forms; those arising from the coordinates on the Moore complexes are listed in \cref{tab:coordinates}. The signs within the convolution algebra itself, i.e.~the identification of multilinear maps with maps on the symmetric coalgebra, are fixed in \cref{ssec:convolution}.

		\begin{table}[ht]
			\centering
			\footnotesize
			\renewcommand{\arraystretch}{1.15}
			\begin{tabular}{|l|c|c|c|c|}
				\hline
				object & form degree & value degree & total degree & sign $(-1)^{r|v|}$
				\\
				\hline
				connection form $\caA_k$ & $r=k$ & $|v|=1-k$ & $1$ & $+1$
				\\
				curvature $\caK_k$ & $r=k$ & $|v|=2-k$ & $2$ & $(-1)^k$
				\\
				gauge parameter $\caX_k$ & $r=k$ & $|v|=-k$ & $0$ & $(-1)^k$
				\\
				higher gauge parameter $\caY_j$ of order~$k$ & $r=j$ & $|v|=-k-j$ & $-k$ & $(-1)^{j(k+1)}$
				\\
				\hline
			\end{tabular}
			\caption{Signs of the identification~\eqref{eq:map_form} of $\scC^\infty(M)$-multilinear maps with differential forms. In addition, $\mu_1$ acquires the sign $(-1)^r$ on $r$-forms, cf.~\eqref{eq:form_signs}.}\label{tab:signs}
		\end{table}

		In terms of the connection form, the curvature is computed as follows.
		\begin{theorem}\label{thm:curvature_local}
			The curvature of a higher connection with connection form~$\caA$ is given by
			\begin{equation}\label{eq:curvature_local}
				\caK\ =\ \rmd\caA+\mu_1(\caA)+\tfrac12[\caA,\caA]~,
			\end{equation}
			where $\rmd$ is the de Rham differential, and $\rmd$, $\mu_1$, and the bracket act on forms as in~\eqref{eq:form_signs}.
			Here, $\mu_1$ is the differential of $\uline{\fraut}^{\sfQ}_\scP$ as in \cref{def:curvature}, which acts only on the values, and $[v,w]$ is the bracket of $\uline{\fraut}^{\sfQ}_\scP$ on the values, i.e.~the shuffle bracket of \cref{ssec:MooreDK}, which is $\scC^\infty(M)$-bilinear on elements without vector field component.
		\end{theorem}

		\begin{proof}
			Consider the decomposition~\eqref{eq:connection_form}. The map $\sfh$ is flat, $\sfd_\rmconv\sfh+\tfrac12[\sfh,\sfh]=0$, since $\mu_1(X,0)=0$ and $[\sfh(X),\sfh(Y)]=\sfh([X,Y])$. Moreover, on the values, $\sfd_\rmconv+[\sfh,-]=\rmd+\mu_1$: the terms $X_m(\caA(\ldots))$ arise from $[\sfh,\caA]$, the terms $\caA([X_m,X_n],\ldots)$ from $\sfd_\rmconv$, and they combine into $\rmd\caA$ by Cartan's formula. Hence, by~\eqref{eq:curvature_conv},
			\begin{equation}
				\caK\ =\ \sfd_\rmconv\sfs+\tfrac12[\sfs,\sfs]\ =\ \big(\sfd_\rmconv+[\sfh,-]\big)\caA+\tfrac12[\caA,\caA]\ =\ \rmd\caA+\mu_1(\caA)+\tfrac12[\caA,\caA]~,
			\end{equation}
			with the signs of~\eqref{eq:form_signs}.
		\end{proof}

		By \cref{thm:curvature_local}, all curvature components can be computed from the values of $\caA$ at the simplicial simplices of $\CechN{U}\times\Delta^q$ using only the exterior derivative, $\mu_1$, and the (shuffle) brackets of the Lie algebras of the $\scG_p$, the latter two pointwise in $x\in M$. Coordinates on $\uline{\fraut}_\scP$ that are linear in the values, such as the forms $\bmA_a$, $\bmLambda_{ab}$, and $\bmB_a$ of \cref{sec:2-bund}, then directly give the corresponding curvature components; coordinates that also depend on $X$, such as $\bmXi_{abc}$ in \cref{sec:3-bund}, are obtained more indirectly; see there. Explicit examples of the $\caK_k$ for principal $2$- and $3$-bundles are found in~\eqref{eq:curvatures_def} and~\eqref{eq:curvature_components3}, respectively.

		\paragraph{Functoriality of higher connections.}
		Since the morphisms of \cref{lem:pullback,lem:pushforward,lem:iso_aut} are $\scC^\infty(M)$-linear morphisms of hypercrossed complexes of Lie algebras, and hence of the underlying differential graded Lie algebras, that are compatible with the projections $\sfp$ and are the identity on $\Gamma(TM)$, they map higher connections $(\sfs_k)$ to higher connections, by composition, and the curvature of the image is the image of the curvature, cf.~\cref{def:curvature}. Note, however, that not every higher connection on $f_\lambda^*\scP$ is of this form: the invariance statements of \cref{thm:invariance} concern the higher Atiyah sequence, not the spaces of higher connections. The appropriate statement for the latter concerns their moduli, i.e.~higher connections modulo gauge transformations, and requires the notion of homotopy between $\scC^\infty(M)$-multilinear sections, which we do not discuss here.

		\subsection{Gauge and higher gauge transformations}\label{ssec:gauge_general}

		Recall from \cref{def:simplicial_Aut} that $\uline{\sfGauge}_\scP$ is the simplicial subgroup of $\uline{\sfAut}_\scP$ consisting of the automorphisms that cover the identity of the base, i.e.~with $\Phi=\sfid$, cf.~also~\eqref{eq:Biseqsim}, and that $\sfGauge_\scP\coloneqq(\uline{\sfGauge}_\scP)_0$ is the group of gauge transformations of $\scP$. For a twisted Cartesian product, a simplicial $q$-simplex of $\uline{\sfGauge}_\scP$ is, by \cref{prop:Mayeq} with $\Phi=\sfid$, a smooth map $\psi:\CechN{U}\times\Delta^q\rightarrow\scG$ subject to the conditions given there, and the linearisation of $\uline{\sfGauge}_\scP$ is the simplicial Lie algebra $\uline{\frgauge}_\scP$ of~\eqref{eq:biseqsim}, cf.~\cref{prop:inMayeq} with $X=0$; its part $\frgauge_\scP=(\uline{\frgauge}_\scP)_0$ is, formally, the Lie algebra of $\sfGauge_\scP$, cf.~\cref{ssec:higher_Atiyah}.

		Gauge transformations of a higher connection are generated by the elements of $\sfGauge_\scP$, and higher gauge transformations are generated by the higher simplices of $\uline{\sfGauge}_\scP$, i.e.~by homotopies between gauge transformations, cf.~\cref{rem:why_inthom}. Higher gauge transformations of order $k+1$ act on those of order $k$, and those of order~$1$ act on gauge transformations. In both cases, we first define the finite transformations, then linearise them, and finally extend the resulting infinitesimal transformations to parameters of positive arity, which arise naturally from the perspective of the convolution algebra $\frC$. We do not consider transformations covering non-trivial diffeomorphisms of $M$.

		\paragraph{Finite gauge transformations.}
		By \cref{ssec:higher_Atiyah}, a gauge transformation $g\in\sfGauge_\scP$ acts on the higher Atiyah sequence by automorphisms that are the identity on $\Gamma(TM)$, and, by \cref{lem:iso_aut}, these are $\scC^\infty(M)$-linear. We write $g^*\coloneqq(g^{-1})_*$ for the induced automorphism of $\uline{\fraut}^{\sfQ}_\scP$.

		\begin{definition}\label{def:finite_gauge}
			Let $\sfs$ be a higher connection on $\scP$. The \uline{(finite) gauge transformation} of $\sfs$ by $g\in\sfGauge_\scP$ is the collection of maps $g^*\sfs\coloneqq(g^*\circ\sfs_k)_{k\geq1}$.
		\end{definition}

		Finite gauge transformations have the expected properties.
		\begin{proposition}\label{prop:finite_gauge}
			Let $\sfs$ be a higher connection on $\scP$ with curvature $\caK$, and let $g\in\sfGauge_\scP$.
			\begin{enumerate}
				\item\label{prop:finite_gauge:i} The gauge transform $g^*\sfs$ is a higher connection, and its curvature is $g^*\circ\caK$.
				\item\label{prop:finite_gauge:ii} For the $R_1$-point $g=\unit+\varepsilon\alpha$ with $\alpha\in\frgauge_\scP$, cf.~\cref{lem:Rk_points}, we have $g^*\sfs=\sfs+\varepsilon[\sfs,\alpha]$, where the bracket is that of the convolution algebra $\frC$, i.e.~$[\sfs,\alpha]_k=[\sfs_k,\alpha]$.
			\end{enumerate}
		\end{proposition}

		\begin{proof}
			\labelcref{prop:finite_gauge:i} Since $g^*$ is a $\scC^\infty(M)$-linear automorphism of differential graded Lie algebras with $\sfp\circ g^*=\sfp$, the maps $g^*\circ\sfs_k$ satisfy the conditions of \cref{def:higher_connection}, and, since~\eqref{eq:curvatureKi} only involves the differential and the bracket of $\uline{\fraut}^{\sfQ}_\scP$ and the bracket of vector fields, the curvature of $g^*\sfs$ is $g^*\circ\caK$.

			\labelcref{prop:finite_gauge:ii} By \cref{lem:Rk_points}~\labelcref{lem:Rk_points:iii}, $(\unit+\varepsilon\alpha)^{-1}=\unit-\varepsilon\alpha$ acts on each level $q$ by $a\mapsto a+\varepsilon[a,\sfd^\Delta\alpha]$, where $\sfd^\Delta\alpha$ denotes the totally degenerate image of $\alpha$ in level $q$. On the Moore complex, this is $y\mapsto y+\varepsilon[y,\alpha]$ with the shuffle bracket of \cref{ssec:MooreDK}, since for $\alpha$ of degree~$0$ the shuffle bracket reduces to a single term.
		\end{proof}

		\paragraph{Infinitesimal gauge transformations.}
		Recall from \cref{ssec:higher_connections} that a higher connection is an element $\sfs$ of degree~$1$ of the convolution differential graded Lie algebra $(\frC,\sfd_\rmconv,[-,-])$, whose Maurer--Cartan defect is the curvature~\eqref{eq:curvature_conv}. The infinitesimal gauge and higher gauge transformations are parametrised by the following subspace of $\frC$.
		\begin{definition}\label{def:frG}
			For $k\leq0$, let $\frG_k$ be the space of elements of $\frC$ of degree~$k$ with $\scC^\infty(M)$-multilinear components taking values in $\uline{\frgauge}^{\sfQ}_\scP$, i.e.~of collections $(\caY_j)_{j\geq0}$ of $\scC^\infty(M)$-multilinear antisymmetric maps $\caY_j:\Gamma(TM)^{\times j}\rightarrow\uline{\frgauge}^{\sfQ}_\scP$ of degree~$k-j$, and put $\frG\coloneqq\bigoplus_{k\leq0}\frG_k$.
		\end{definition}
		Since $\uline{\frgauge}^{\sfQ}_\scP=\ker\sfp$ is a differential graded ideal with vanishing anchor, the bracket of $\frC$ restricts to $\frG$, which is therefore a graded Lie algebra.

		By \cref{prop:finite_gauge}~\labelcref{prop:finite_gauge:ii}, the linearised finite gauge transformations are of the form $\delta\sfs=[\sfs,\caX_0]$ with $\caX_0\in\frgauge_\scP$, i.e.~with $\caX_0$ an element of $\frG_0$ of arity~$0$. This is the part of arity~$0$ of the natural gauge action $\delta_\caX\sfs=\sfd_\rmconv\caX+[\sfs,\caX]$ of elements $\caX$ of degree~$0$ of a differential graded Lie algebra on its elements of degree~$1$, since $\sfd_\rmconv\caX_0=0$ for degree reasons. This action maps Maurer--Cartan elements to Maurer--Cartan elements and acts covariantly on the Maurer--Cartan defect, cf.~\cref{thm:gauge_general} below, and we take it, with arbitrary parameters in $\frG_0$, as our definition.

		\begin{definition}\label{def:gauge}
			A \uline{gauge parameter} is an element $\caX=(\caX_k)_{k\geq0}$ of $\frG_0$. The \uline{infinitesimal gauge transformation} of a higher connection $\sfs$ with parameter $\caX$ is
			\begin{equation}\label{eq:gauge_general}
				\delta_\caX\sfs\ \coloneqq\ \nabla^\sfs\caX
				\ewith
				\nabla^\sfs\ \coloneqq\ \sfd_\rmconv+[\sfs,-]~.
			\end{equation}
		\end{definition}

		\noindent
		Here, $\caX_0$ is an infinitesimal vertical automorphism, and $\caX_k$ for $k\geq1$ is a $k$-form with values in infinitesimal $k$-fold homotopies between automorphisms. The components of positive arity, such as the $1$-form gauge parameters of principal $2$-bundles, cf.~\cref{ssec:gauge2}, are not linearisations of automorphisms of $\scP$; instead, they correspond to infinitesimal homotopies of $\sfs$ as a weak morphism. Indeed, for a flat higher connection, \eqref{eq:gauge_general} is the infinitesimal gauge action on Maurer--Cartan elements of the convolution algebra, i.e.~an infinitesimal homotopy of $L_\infty$-morphisms~\cite{Dolgushev:2014xxa,Robert-Nicoud:1712.00794}, restricted to homotopies that are vertical and $\scC^\infty(M)$-multilinear. The differential $\sfd_\rmconv$ in~\eqref{eq:gauge_general} contains the differential $\mu_1$ of $\uline{\fraut}^{\sfQ}_\scP$ and the terms involving the bracket of vector fields; together with the vector field component of $\sfs_1$ in $[\sfs,\caX]$, the latter combine into the de Rham differential of the gauge parameter, cf.~\cref{thm:gauge_general}~\labelcref{thm:gauge_general:iv} below. For an ordinary principal bundle, $\caX=\caX_0$ is a section of the adjoint bundle, and~\eqref{eq:gauge_general} reduces to the familiar gauge transformation of the connection $1$-forms, cf.~\cref{sec:ordinary_again}.

		Since $\sfd_\rmconv$ is a derivation of the bracket of $\frC$, the Jacobi identity implies
		\begin{subequations}
			\begin{equation}\label{eq:nabla_squared}
				\nabla^\sfs\nabla^\sfs\ =\ [\caK,-]~,
			\end{equation}
			where $\caK$ is the curvature~\eqref{eq:curvature_conv} of $\sfs$. Moreover, the curvature satisfies the \uline{Bianchi identity}, cf.~\eqref{eq:Bianchi_convolution},
			\begin{equation}\label{eq:Bianchi_general}
				\nabla^\sfs\caK\ =\ \sfd_\rmconv\caK+[\sfs,\caK]\ =\ 0~.
			\end{equation}
		\end{subequations}

		Infinitesimal gauge transformations have the following properties.
		\begin{theorem}\label{thm:gauge_general}
			Let $\sfs$ be a higher connection with curvature $\caK$, and let $\caX$, $\caX'$ be gauge parameters.
			\begin{enumerate}
				\item\label{thm:gauge_general:i} The components of the variation $\delta_\caX\sfs$ are $\scC^\infty(M)$-multilinear with values in $\uline{\frgauge}^{\sfQ}_\scP$. Hence, $\sfs+t\,\delta_\caX\sfs$ is a higher connection for all $t\in\IR$.
				\item\label{thm:gauge_general:ii} The curvature transforms covariantly: $\delta_\caX\caK=[\caK,\caX]$.
				\item\label{thm:gauge_general:iii} The gauge transformations close for every higher connection, flat or not: $[\caX,\caX']$ is a gauge parameter, and $[\delta_\caX,\delta_{\caX'}]\sfs=\delta_{[\caX,\caX']}\sfs$.
				\item\label{thm:gauge_general:iv} In terms of differential forms, cf.~\cref{tab:signs}, the connection form transforms as
				\begin{equation}\label{eq:gauge_local}
					\delta_\caX\caA\ =\ \rmd\caX+\mu_1(\caX)+[\caA,\caX]~.
				\end{equation}
			\end{enumerate}
		\end{theorem}

		\begin{proof}
			For \labelcref{thm:gauge_general:i}, we note that, as explained in \cref{ssec:convolution}, $\nabla^\sfs$ preserves the $\scC^\infty(M)$-multilinear maps with values in $\uline{\frgauge}^{\sfQ}_\scP$: the derivatives of coefficient functions produced by the anchor of $\sfs_1$ cancel against those produced by the codifferential, as in the proof of \cref{thm:curvature_local_tensorial}. Here, we also use that $\caX_0$ has vanishing anchor, so that $[\sfs_k,\caX_0]$ is $\scC^\infty(M)$-multilinear, and that $\uline{\frgauge}^{\sfQ}_\scP=\ker\sfp$ is a differential graded ideal. Since $\sfp\circ\delta_\caX\sfs=0$, adding $t\,\delta_\caX\sfs$ preserves $\sfp\circ\sfs_1=\sfid$ and $\sfp\circ\sfs_k=0$ for $k\geq2$.

			For \labelcref{thm:gauge_general:ii}, $\delta_\caX\caK=\sfd_\rmconv\delta_\caX\sfs+[\sfs,\delta_\caX\sfs]=\nabla^\sfs\nabla^\sfs\caX=[\caK,\caX]$ by~\eqref{eq:nabla_squared}.

			For \labelcref{thm:gauge_general:iii}, $[\caX,\caX']$ is $\scC^\infty(M)$-multilinear, since $\caX_0$ and $\caX'_0$ have vanishing anchors, and takes values in $\uline{\frgauge}^{\sfQ}_\scP$. Moreover, $[\delta_\caX,\delta_{\caX'}]\sfs=[\nabla^\sfs\caX,\caX']-[\nabla^\sfs\caX',\caX]=\sfd_\rmconv[\caX,\caX']+[\sfs,[\caX,\caX']]$ by the Leibniz rule and the Jacobi identity.

			Finally, for \labelcref{thm:gauge_general:iv}, consider the decomposition~\eqref{eq:connection_form}. Since $\delta_\caX\sfh=0$ and $\sfd_\rmconv+[\sfh,-]=\rmd+\mu_1$ on the values, we have $\delta_\caX\caA=\delta_\caX\sfs=\sfd_\rmconv\caX+[\sfh,\caX]+[\caA,\caX]=\rmd\caX+\mu_1(\caX)+[\caA,\caX]$; here, $\caX_0$ has no vector field component, so that no part of $\caX$ has to be split off. For instance, $[\sfs_1(X),\caX_0]$ contributes $X(\caX_0)+[\caA_1(X),\caX_0]$.
		\end{proof}

		Part~\labelcref{thm:gauge_general:ii} shows that the curvature, and hence flatness, is gauge covariant, and part~\labelcref{thm:gauge_general:iii} that the gauge parameters form a Lie algebra acting on the space of higher connections. Part~\labelcref{thm:gauge_general:iv} gives the local form of the gauge transformations, which we use in all explicit computations below. In \cref{ssec:gauge2,ssec:gauge3}, we spell out~\eqref{eq:gauge_general} and the higher gauge transformations for principal $2$- and $3$-bundles and show that the overlap components of the curvature are not gauge artefacts.

		We call a smooth family $\sfs(t)$ of higher connections a \uline{gauge orbit} if $\dder{t}\sfs(t)=\delta_{\caX(t)}\sfs(t)$ for a smooth family of gauge parameters $\caX(t)$.

		The gauge transformations are reducible, and this reducibility is controlled by the higher gauge transformations, to which we turn now.

		\paragraph{Finite higher gauge transformations.}
		The higher simplices of $\uline{\sfGauge}_\scP$ encode homotopies between gauge transformations, homotopies between such homotopies, and so on, cf.~\cref{rem:why_inthom}. In terms of the Moore complex of \cref{ssec:MooreDK}, an element $h\in\sfM_k\uline{\sfGauge}_\scP$ with $k\geq1$ is a $k$-simplex all of whose faces are trivial except possibly the last one,
		\begin{equation}
			\partial h\ \coloneqq\ \sff^\Delta_kh\ \in\ \sfM_{k-1}\uline{\sfGauge}_\scP~,
		\end{equation}
		where $\partial$ is the differential of the Moore complex. That is, $h$ is a $k$-fold homotopy from $\partial h$ to the identity. Since $\partial$ is a differential, we have $\partial\partial h=\unit$, and $\partial(\sfM_k\uline{\sfGauge}_\scP)$ is a normal subgroup of $\sfM_{k-1}\uline{\sfGauge}_\scP$. Recall that $\sfM_0\uline{\sfGauge}_\scP=\sfGauge_\scP$ consists of the gauge transformations.

		\begin{definition}\label{def:finite_higher_gauge}
			A \uline{finite higher gauge transformation of order~$k\geq1$} is an element $h\in\sfM_k\uline{\sfGauge}_\scP$; the finite gauge transformations of \cref{def:finite_gauge} are the finite higher gauge transformations of order~$0$. A finite higher gauge transformation $h$ of order $k+1$ acts on the finite (higher) gauge transformations $h'$ of order $k$ by
			\begin{equation}\label{eq:finite_higher_gauge}
				h'\ \mapsto\ (\partial h)\,h'~.
			\end{equation}
		\end{definition}

		To see that this is the appropriate action, note that the $(k+1)$-simplex $h\,\sfd^\Delta_kh'$ has faces $\sff^\Delta_k(h\,\sfd^\Delta_kh')=h'$ and $\sff^\Delta_{k+1}(h\,\sfd^\Delta_kh')=(\partial h)\,h'$, whilst all its other faces are trivial; hence, it is a $(k+1)$-fold homotopy between $h'$ and $(\partial h)\,h'$. For $k=0$, a homotopy $h\in\sfM_1\uline{\sfGauge}_\scP$ maps a gauge transformation $g$ to $(\partial h)\,g$, and the corresponding gauge transforms of a higher connection $\sfs$ are related by
		\begin{equation}\label{eq:gauge_for_gauge_finite}
			\big((\partial h)\,g\big)^*\sfs\ =\ g^*\big((\partial h)^*\sfs\big)~.
		\end{equation}
		For $k\geq1$, the action~\eqref{eq:finite_higher_gauge} leaves the image under $\partial$ invariant, $\partial((\partial h)\,h')=\partial h'$, since $\partial\partial h=\unit$. That is, a finite higher gauge transformation of order $k+1$ does not change the action of the finite higher gauge transformation of order $k$ it acts on, and the finite higher gauge transformations are globular.

		The action of $\uline{\sfGauge}_\scP$ on the higher Atiyah sequence, cf.~\cref{ssec:higher_Atiyah}, translates finite (higher) gauge transformations into maps on $\uline{\fraut}^{\sfQ}_\scP$. For $h\in\sfM_k\uline{\sfGauge}_\scP$ with $k\geq0$, let $h^*\coloneqq(h^{-1})_*$ be its action on $(\uline{\fraut}_\scP)_k$, and, for $v\in\fraut_\scP$, let $\sfd^\Delta v$ be the totally degenerate image of $v$ in $(\uline{\fraut}_\scP)_k$. We put
		\begin{equation}\label{eq:eta_h}
			\Pi_h(v)\ \coloneqq\ h^*(\sfd^\Delta v)-\sfd^\Delta v~.
		\end{equation}
		For $k=0$, this is $\Pi_g=g^*-\sfid$, so that $g^*\sfs_1=\sfs_1+\Pi_g\circ\sfs_1$.

		\begin{proposition}\label{prop:finite_higher_gauge}
			Let $h\in\sfM_k\uline{\sfGauge}_\scP$ be a finite higher gauge transformation of order $k\geq1$.
			\begin{enumerate}
				\item\label{prop:finite_higher_gauge:i} The map $\Pi_h$ is a $\scC^\infty(M)$-linear map from $\fraut_\scP$ to $(\uline{\frgauge}^{\sfQ}_\scP)_{-k}=\sfM_k\uline{\frgauge}_\scP$ with
				\begin{equation}\label{eq:mu_eta}
					\mu_1\circ\Pi_h\ =\ (-1)^k\Pi_{\partial h}
				\end{equation}
				on elements of degree~$0$.
				\item\label{prop:finite_higher_gauge:ii} Under the action~\eqref{eq:finite_higher_gauge} of $h$ on a finite (higher) gauge transformation $h'$ of order $k-1$, we have
				\begin{equation}\label{eq:eta_shift}
					\Pi_{(\partial h)h'}\ =\ \Pi_{h'}+(-1)^k\,h'^*\circ\mu_1\circ\Pi_h~.
				\end{equation}
				\item\label{prop:finite_higher_gauge:iii} For $h=\unit+\varepsilon\beta$ with $\beta\in(\uline{\frgauge}^{\sfQ}_\scP)_{-k}$, we have $\partial h=\unit+(-1)^k\varepsilon\mu_1(\beta)$ and $\Pi_h(v)=\varepsilon[v,\beta]$ with the shuffle bracket of \cref{ssec:MooreDK}. In particular, $\Pi_h\circ\sfs_1=\varepsilon[\sfs_1,\beta]$, and $(-1)^k[\sfs_1,\beta]$ is the component of arity~$1$ of $\nabla^\sfs\beta$, cf.~\cref{def:gauge}, so that $\nabla^\sfs\beta$ is $(-1)^k$ times the linearisation of $(\partial h,\Pi_h\circ\sfs_1)$ in its components of arity~$0$ and~$1$.
			\end{enumerate}
		\end{proposition}

		\begin{proof}
			\labelcref{prop:finite_higher_gauge:i} For $i<k$, we have $\sff^\Delta_ih=\unit$ and $\sff^\Delta_i\sfd^\Delta v=\sfd^\Delta v$, so that $\sff^\Delta_i\Pi_h(v)=0$ by the compatibility of the action with the face maps, cf.~\cref{ssec:higher_Atiyah}. Since $h^*$ is the identity on $\uline{\frdiff}(\CechN{U})$, $\Pi_h(v)$ lies in $\uline{\frgauge}_\scP$, and since $h$ covers the identity on $M$, $h^*$ and hence $\Pi_h$ are $\scC^\infty(M)$-linear. Thus, $\Pi_h$ takes values in $\sfM_k\uline{\frgauge}_\scP$. Moreover, $\sff^\Delta_k\Pi_h(v)=(\partial h)^*(\sfd^\Delta v)-\sfd^\Delta v=\Pi_{\partial h}(v)$, where now $\sfd^\Delta v$ denotes the totally degenerate image of $v$ in level $k-1$, and~\eqref{eq:mu_eta} follows, since the differential on $\sfM_k\uline{\fraut}_\scP$ is $(-1)^k\sff^\Delta_k$, cf.~\cref{ssec:MooreDK}. For $k=1$, $\Pi_{\partial h}=(\partial h)^*-\sfid$.

			\labelcref{prop:finite_higher_gauge:ii} Since $((\partial h)h')^*=h'^*(\partial h)^*$, we have $\Pi_{(\partial h)h'}(v)=h'^*\big(\Pi_{\partial h}(v)+\sfd^\Delta v\big)-\sfd^\Delta v=h'^*(\Pi_{\partial h}(v))+\Pi_{h'}(v)$, and the claim follows from~\eqref{eq:mu_eta}.

			\labelcref{prop:finite_higher_gauge:iii} By \cref{lem:Rk_points}~\labelcref{lem:Rk_points:i}, $\partial h=\unit+\varepsilon\sff^\Delta_k\beta$, and $\sff^\Delta_k\beta=(-1)^k\mu_1(\beta)$. As in the proof of \cref{prop:finite_gauge}~\labelcref{prop:finite_gauge:ii}, $(\unit+\varepsilon\beta)^{-1}=\unit-\varepsilon\beta$ acts by $a\mapsto a+\varepsilon[a,\beta]$ on level $k$, so that $\Pi_h(v)=\varepsilon[\sfd^\Delta v,\beta]$, which is the shuffle bracket $\varepsilon[v,\beta]$, since for $v$ of degree~$0$ the latter reduces to a single term. Finally, since $\sfd_\rmconv\beta=\mu_1(\beta)$ has arity~$0$, the component of arity~$1$ of $\nabla^\sfs\beta$ is $[\sfs,\beta]_1=(-1)^k[\sfs_1,\beta]$, where the sign is the Koszul sign of moving $\beta$, of degree~$-k$, past one argument.
		\end{proof}

        Part~\labelcref{prop:finite_higher_gauge:i} shows that, on elements of degree~$0$, $\Pi_h$ is a homotopy between $\Pi_{\partial h}$ and zero. In particular, for $k=1$, we have $\mu_1\circ\Pi_h=\sfid-(\partial h)^*$ on $\fraut_\scP$, and $(\partial h)^*\sfs_1=\sfs_1-\mu_1\circ\Pi_h\circ\sfs_1$ for every higher connection $\sfs$. Hence, the gauge transformations of the form $\partial h$ need not act trivially on higher connections; by~\eqref{eq:gauge_for_gauge_finite}, the gauge transforms of $\sfs$ by $g$ and by $(\partial h)\,g$ have components of arity~$1$ that differ by the $\mu_1$-exact term $g^*\circ\mu_1\circ\Pi_h\circ\sfs_1$, which vanishes, e.g., if $\partial h=\unit$. Part~\labelcref{prop:finite_higher_gauge:ii} shows that, at all orders, the action~\eqref{eq:finite_higher_gauge} shifts the maps $\Pi_{h'}$ by the image of $\mu_1$, up to the action of $h'$. If the Moore complex of $\uline{\sfGauge}_\scP$ has length~$n-1$, then there are no finite higher gauge transformations of order $k\geq n$; e.g.~for principal $2$-bundles, there are only finite higher gauge transformations of order~$1$, cf.~\cref{prop:finite_Aut}.

		\paragraph{Infinitesimal higher gauge transformations.}
		By \cref{lem:Rk_points}~\labelcref{lem:Rk_points:ii} and \cref{prop:finite_higher_gauge}~\labelcref{prop:finite_higher_gauge:iii}, the linearisation of the action~\eqref{eq:finite_higher_gauge} of $h=\unit+\varepsilon\beta$ of order $k+1$ on $h'=\unit+\varepsilon\beta'$ of order $k$ is
		\begin{equation}
			(\partial h)\,h'\ =\ \unit+\varepsilon\big(\beta'+(-1)^{k+1}\mu_1(\beta)\big)~.
		\end{equation}
		This is the shift $\beta'\mapsto\beta'+\mu_1(\caZ_0)$ with $\caZ_0\coloneqq(-1)^{k+1}\beta$, where the sign is that of the differential of the Moore complex. Since $\mu_1(\caZ_0)$ is the component of arity~$0$ of $\nabla^\sfs\caZ_0$, cf.~the proof of \cref{prop:finite_higher_gauge}~\labelcref{prop:finite_higher_gauge:iii}, the infinitesimal higher gauge transformations are given by elements of $\frG$ of negative degree acting via $\nabla^\sfs$. As for gauge parameters, we also allow for components of positive arity, such as the $1$-form higher gauge parameters of principal $3$-bundles, cf.~\cref{ssec:gauge3}; these are not linearisations of finite higher gauge transformations.
		\begin{definition}\label{def:higher_gauge}
			A \uline{higher gauge parameter of order~$k\geq1$} is an element $\caY=(\caY_j)_{j\geq0}$ of $\frG_{-k}$; the gauge parameters of \cref{def:gauge} are the higher gauge parameters of order~$0$. Given a higher connection $\sfs$, the \uline{higher gauge transformation} with parameter $\caZ\in\frG_{-k-1}$ is the shift
			\begin{equation}\label{eq:higher_gauge}
				\caY\ \mapsto\ \caY+\delta_\caZ\caY\ \coloneqq\ \caY+\nabla^\sfs\caZ
			\end{equation}
			of the (higher) gauge parameters $\caY\in\frG_{-k}$ of order~$k\geq0$.
		\end{definition}
		\noindent By the above, the components of arity~$0$ of higher gauge parameters of order~$k$ are, up to the sign $(-1)^k$, the linearisations of the finite higher gauge transformations of order~$k$, and the components of arity~$0$ of~\eqref{eq:higher_gauge} linearise~\eqref{eq:finite_higher_gauge}. If $\uline{\frgauge}^{\sfQ}_\scP$ is concentrated in degrees $-n+1,\ldots,0$, then a higher gauge parameter of order $k$ has non-trivial components only in arities $j\leq n-1-k$; in particular, all higher gauge parameters of order $k\geq n$ vanish. For principal $2$-bundles, there are thus only higher gauge parameters of order~$1$ and arity~$0$, cf.~\cref{ssec:gauge2}, and for principal $3$-bundles, there are higher gauge parameters of order~$1$ and arities~$0$ and~$1$, and of order~$2$ and arity~$0$, cf.~\cref{ssec:gauge3}.

		\begin{remark}\label{rem:frG}
			The differential $\sfd_\rmconv$ of $\frC$ does not preserve $\scC^\infty(M)$-multilinearity and hence does not restrict to $\frG$; only the combination $\nabla^\sfs$ does, cf.~the proof of \cref{thm:gauge_general}~\labelcref{thm:gauge_general:i}. It maps $\frG_k$ to $\frG_{k+1}$ for $k<0$ and $\frG_0$ to variations of higher connections, and, by~\eqref{eq:nabla_squared}, it is a differential if $\sfs$ is flat; more precisely, it is a differential if and only if $[\caK,-]$ vanishes on~$\frG$.
		\end{remark}

		In contrast to the finite higher gauge transformations, the infinitesimal higher gauge transformations introduced above are not `globular', i.e.~(higher) gauge parameters related by a higher gauge transformation can act differently, by terms proportional to the curvature; in particular, they are globular for flat higher connections.
		\begin{theorem}\label{thm:higher_gauge_gluing}
			Let $\sfs$ be a higher connection with curvature $\caK$, and let $\caY\in\frG_{-k}$ and $\caZ\in\frG_{-k-1}$ be (higher) gauge parameters of order $k\geq 0$ and $k+1$, respectively. The (higher) gauge transformations by $\caY$ and $\caY+\delta_\caZ\caY$ differ by a term proportional to the curvature,
			\begin{equation}\label{eq:higher_reducibility}
				\nabla^\sfs(\caY+\nabla^\sfs\caZ)\ =\ \nabla^\sfs\caY+[\caK,\caZ]~,
			\end{equation}
			where, for $k=0$, $\nabla^\sfs\caY=\delta_\caY\sfs$ is the gauge transformation of $\sfs$. In particular, for a higher gauge parameter $\caY$ of order~$1$, the \uline{gauge-for-gauge parameter} $\caX_\caY\coloneqq\nabla^\sfs\caY$ acts by $\delta_{\caX_\caY}\sfs=[\caK,\caY]$, i.e.~trivially up to terms proportional to the curvature.
		\end{theorem}
		\begin{proof}
			This follows from~\eqref{eq:nabla_squared}.
		\end{proof}
		This does not contradict the globularity of the finite higher gauge transformations: the latter follows from $\partial\partial h=\unit$ alone and does not involve the connection, whereas the infinitesimal (higher) gauge parameters act through $\nabla^\sfs$, whose square is the curvature by~\eqref{eq:nabla_squared}. On components of arity~$0$, which are the linearisations of finite higher gauge transformations, $\nabla^\sfs$ reduces to $\mu_1$, which squares to zero. Explicitly, since $\caK$ only has components of arity $i\geq2$, cf.~\cref{def:curvature}, so does the defect $[\caK,\caZ]$. For $k\geq1$, the components of arity~$0$ of both sides of~\eqref{eq:higher_reducibility} therefore agree, in accordance with the globularity $\partial((\partial h)\,h')=\partial h'$ at the finite level, and the failure of globularity resides entirely in components of arity $j\geq2$, which have no finite counterpart. For $k=0$, the gauge-for-gauge parameter $\caX_\caY$ consists of the linearisation $\mu_1(\caY_0)$ of $\partial h$ together with components of positive arity; the latter compensate the $\mu_1$-exact change of $\sfs_1$ found after \cref{prop:finite_higher_gauge}, so that $\delta_{\caX_\caY}\sfs$ has vanishing component of arity~$1$.

		We discuss two ways of dealing with this failure of globularity: restricting to filled connections, cf.~\cref{ssec:bigons}, and prescribing the overlap curvature by an adjustment in the sense of~\cite{Saemann:2017zpd,Saemann:2019dsl}, cf.~\cref{ssec:adjusted}, which, however, requires a modification of the gauge transformations not captured by \cref{def:gauge}, cf.~\eqref{eq:adjusted_gauge_B}.

		\subsection{Filled connections}\label{ssec:bigons}

		By \cref{def:higher_connection}, only the component $\sfs_1$ of a higher connection is constrained beyond $\scC^\infty(M)$-multilinearity, and all relations of an $L_\infty$-morphism are relegated to the curvature. In the description of $2$-connections via parallel transport, some of these relations are part of the definition: $2$-functoriality of the local parallel transport along bigons, i.e.~along surfaces between paths with common endpoints, enforces fake flatness, and naturality of the transition data along bigons enforces the gluing relation of the $2$-form potentials, cf.~\cite{Baez:0511710,Schreiber:2008aa}. We now show that the same relations arise in our framework once we differentiate automorphisms to second order: the component $\sfs_2$ of a higher connection is then a choice of infinitesimal bigons of automorphisms, and requiring these bigons to be actual fillers singles out a natural subclass of higher connections; for this, we use the $R_k$-points of \cref{lem:Rk_points}.

		\paragraph{Infinitesimal bigons.}
		Let $\sfs$ be a higher connection and $X_1,X_2\in\Gamma(TM)$. By \cref{lem:Rk_points}~\labelcref{lem:Rk_points:i}, $g_i\coloneqq\unit+\varepsilon_i\sfs_1(X_i)$ are $R_2$-points of $(\uline{\sfAut}_\scP)_0$, lifting the first-order flows $\sfid-\varepsilon_iX_i$ of the vector fields $X_i$. By \cref{lem:Rk_points}~\labelcref{lem:Rk_points:iii}, their commutator and the lift of the commutator of the vector fields are
		\begin{equation}\label{eq:bigon_ends}
			\begin{aligned}
				c_\sfs(X_1,X_2)\ &\coloneqq\ g_1g_2g_1^{-1}g_2^{-1}\ =\ \unit+\varepsilon_1\varepsilon_2\big[\sfs_1(X_1),\sfs_1(X_2)\big]\,,
				\\
				\gamma_\sfs(X_1,X_2)\ &\coloneqq\ \unit+\varepsilon_1\varepsilon_2\,\sfs_1([X_1,X_2])~.
			\end{aligned}
		\end{equation}
		Since $\sfp$ is a morphism of Lie algebras and $\sfp\circ\sfs_1=\sfid$, both cover the same $R_2$-point $\sfid-\varepsilon_1\varepsilon_2[X_1,X_2]$ of the diffeomorphisms of $M$; they are two lifts to automorphisms of $\scP$ of the infinitesimal square spanned by $X_1$ and $X_2$. Here, the infinitesimal square consists of the flows along $\pm X_1$ and $\pm X_2$; on $M$, it closes only up to the flow of $[X_1,X_2]$, and $c_\sfs$ lifts the four sides, whereas $\gamma_\sfs$ lifts the gap directly. For an ordinary principal bundle, $c_\sfs$ and $\gamma_\sfs$ agree if and only if the connection is flat, and their difference is the curvature. For a higher principal bundle, two automorphisms covering the same diffeomorphism need only be homotopic, and simplicial $1$-simplices of $\uline{\sfAut}_\scP$ are precisely homotopies between automorphisms, cf.~\cref{rem:why_inthom}. The natural requirement is therefore a homotopy between $c_\sfs$ and $\gamma_\sfs$, cf.~\cref{fig:bigon}.

		\begin{figure}[ht]
			\centering
			\begin{tikzpicture}[
				lab/.style={font=\small},
				small/.style={font=\footnotesize}
			]
				\begin{scope}
					\coordinate (x0) at (0,0);
					\coordinate (x1) at (2.2,0);
					\coordinate (x2) at (2.2,2.2);
					\coordinate (x3) at (0.6,2.2);
					\coordinate (x4) at (0.6,0.75);
					\draw[->,thick] (x0) -- node[lab,below] {$X_1$} (x1);
					\draw[->,thick] (x1) -- node[lab,right] {$X_2$} (x2);
					\draw[->,thick] (x2) -- node[lab,above] {$-X_1$} (x3);
					\draw[->,thick] (x3) -- node[lab,left] {$-X_2$} (x4);
					\draw[->,dashed] (x0) -- node[small,left=4pt,pos=0.6] {$\varepsilon_1\varepsilon_2[X_1,X_2]$} (x4);
					\fill (x4) circle (1.2pt);
					\fill (x0) circle (1.2pt);
					\node[small,anchor=north] at (1.1,-0.55) {(a) infinitesimal square on $M$};
				\end{scope}
				\begin{scope}[xshift=6.2cm,yshift=0.2cm]
					\coordinate (e) at (0,0.9);
					\coordinate (f) at (5,0.9);
					\fill (e) circle (1.2pt) node[left] {$\unit$};
					\fill (f) circle (1.2pt);
					\draw[->,thick] (e) to[out=60,in=120] node[pos=0.5,above,lab] {$c_\sfs(X_1,X_2)$} (f);
					\draw[->,thick] (e) to[out=-30,in=-150] node[pos=0.5,below,lab] {$\gamma_\sfs(X_1,X_2)$} (f);
					\draw[-implies,double equal sign distance,shorten >=4pt,shorten <=4pt] (2.5,1.95) -- node[right,lab] {$\beta_{\sfs_2(X_1,X_2)}$} (2.5,0.35);
					\node[small,anchor=north] at (2.5,-0.75) {(b) candidate bigon in $\uline{\sfAut}_\scP$};
				\end{scope}
			\end{tikzpicture}
			\caption{Infinitesimal bigons. (a) The infinitesimal square spanned by $X_1$ and $X_2$ on $M$ closes only up to the flow of $\varepsilon_1\varepsilon_2[X_1,X_2]$. (b) The lift $c_\sfs(X_1,X_2)=g_1g_2g_1^{-1}g_2^{-1}$ of the four sides and the lift $\gamma_\sfs(X_1,X_2)$ of the gap are automorphisms of $\scP$ covering the same diffeomorphism of $M$. The component $\sfs_2$ of a higher connection provides a candidate homotopy $\beta_{\sfs_2(X_1,X_2)}$ between them, i.e.~an $R_2$-point of $(\uline{\sfAut}_\scP)_1$, and this candidate is an infinitesimal bigon if and only if $\caK_2(X_1,X_2)=0$, cf.~\cref{prop:bigon_K2}.}\label{fig:bigon}
		\end{figure}
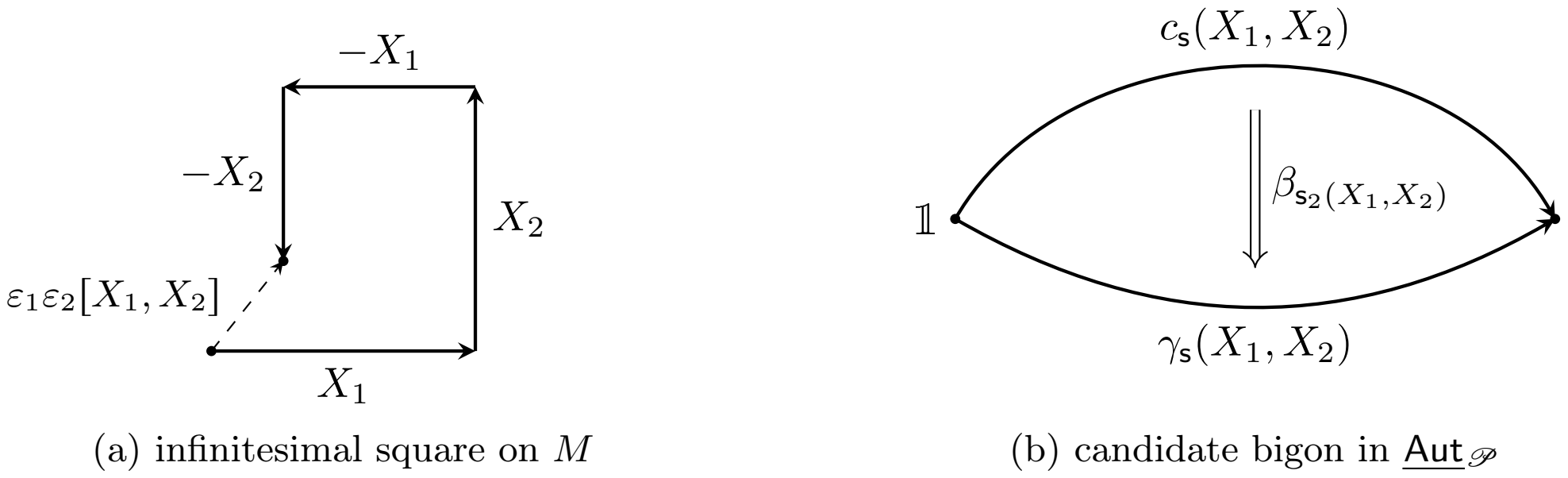

		\begin{definition}\label{def:bigon}
			Let $\sfs$ be a higher connection and $X_1,X_2\in\Gamma(TM)$. An \uline{infinitesimal bigon} of $\sfs$ over $(X_1,X_2)$ is an $R_2$-point $\beta$ of $(\uline{\sfAut}_\scP)_1$ that is congruent to the unit modulo $\varepsilon_1\varepsilon_2$ and satisfies
			\begin{equation}
				\sff^\Delta_1\beta\ =\ c_\sfs(X_1,X_2)
				\eand
				\sff^\Delta_0\beta\ =\ \gamma_\sfs(X_1,X_2)~,
			\end{equation}
			i.e.~$\beta$ is a homotopy between $c_\sfs(X_1,X_2)$ at the vertex $0$ of $\Delta^1$ and $\gamma_\sfs(X_1,X_2)$ at the vertex $1$.
		\end{definition}

		Since $c_\sfs$ and $\gamma_\sfs$ cover the same diffeomorphism and $\uline{\sfDiff}(\CechN{U})$ is constant in the direction of $q$, an infinitesimal bigon covers a fixed diffeomorphism, independent of $u$: it is a $2$-cell in the higher group of symmetries of $\scP$ between two $1$-cells with common boundary, whence the name.

		\begin{proposition}\label{prop:bigon_K2}
			Let $\sfs$ be a higher connection and $X_1,X_2\in\Gamma(TM)$.
			\begin{enumerate}
				\item\label{prop:bigon_K2:i} The assignment
				\begin{equation}\label{eq:bigon_from_y}
					y\ \mapsto\ \beta_y\ \coloneqq\ \unit+\varepsilon_1\varepsilon_2\big(y+\sfd^\Delta_0\sfs_1([X_1,X_2])\big)
				\end{equation}
				is a bijection from the set of elements $y\in(\uline{\fraut}^{\sfQ}_\scP)_{-1}=\sfM_1\uline{\fraut}_\scP$ with
				\begin{equation}
					\mu_1(y)\ =\ \sfs_1([X_1,X_2])-\big[\sfs_1(X_1),\sfs_1(X_2)\big]
				\end{equation}
				to the set of infinitesimal bigons of $\sfs$ over $(X_1,X_2)$.
				\item\label{prop:bigon_K2:ii} In particular, $\beta_{\sfs_2(X_1,X_2)}$ is an infinitesimal bigon of $\sfs$ over $(X_1,X_2)$ if and only if $\caK_2(X_1,X_2)=0$.
			\end{enumerate}
		\end{proposition}

		\begin{proof}
			By \cref{lem:Rk_points}~\labelcref{lem:Rk_points:i} for $k=2$ and $I=\{1,2\}$, the $R_2$-points of $(\uline{\sfAut}_\scP)_1$ that are congruent to the unit modulo $\varepsilon_1\varepsilon_2$ are precisely the elements $\unit+\varepsilon_1\varepsilon_2b$ with $b\in(\uline{\fraut}_\scP)_1$, and the face maps act on $b$, i.e.~$\sff^\Delta_i(\unit+\varepsilon_1\varepsilon_2b)=\unit+\varepsilon_1\varepsilon_2\sff^\Delta_ib$. Hence, $\beta=\unit+\varepsilon_1\varepsilon_2b$ is an infinitesimal bigon if and only if
			\begin{equation}
				\sff^\Delta_0b\ =\ \sfs_1([X_1,X_2])
				\eand
				\sff^\Delta_1b\ =\ \big[\sfs_1(X_1),\sfs_1(X_2)\big]\,.
			\end{equation}
			Put $y\coloneqq b-\sfd^\Delta_0\sfs_1([X_1,X_2])$. Since $\sff^\Delta_0\sfd^\Delta_0=\sff^\Delta_1\sfd^\Delta_0=\sfid$, the first condition is equivalent to $y\in\ker\sff^\Delta_0=\sfM_1\uline{\fraut}_\scP$, and the second one then becomes $\sff^\Delta_1y=[\sfs_1(X_1),\sfs_1(X_2)]-\sfs_1([X_1,X_2])$. Since the differential of $\uline{\fraut}^{\sfQ}_\scP$ is $(-1)^q\sff^\Delta_q$, cf.~\cref{ssec:MooreDK}, we have $\mu_1(y)=-\sff^\Delta_1y$, and~\labelcref{prop:bigon_K2:i} follows. Part~\labelcref{prop:bigon_K2:ii} follows from~\labelcref{prop:bigon_K2:i} and $\caK_2(X_1,X_2)=[\sfs_1(X_1),\sfs_1(X_2)]-\sfs_1([X_1,X_2])+\mu_1(\sfs_2(X_1,X_2))$, cf.~\eqref{eq:curvatureKi}.
		\end{proof}

		Thus, the component $\sfs_2$ of a higher connection can be read as a choice of candidate bigons $\beta_{\sfs_2(X_1,X_2)}$, whose normalised part $\sfs_2(X_1,X_2)$ is $\scC^\infty(M)$-bilinear and antisymmetric, and $\caK_2$ measures the failure of these candidates to have the boundary~\eqref{eq:bigon_ends}: by the proof of \cref{prop:bigon_K2}, $\sff^\Delta_0\beta_{\sfs_2(X_1,X_2)}=\gamma_\sfs(X_1,X_2)$ always holds, and
		\begin{equation}\label{eq:bigon_failure}
			c_\sfs(X_1,X_2)\ =\ \big(\unit+\varepsilon_1\varepsilon_2\,\caK_2(X_1,X_2)\big)\,\sff^\Delta_1\beta_{\sfs_2(X_1,X_2)}~.
		\end{equation}
		If $\caK_2=0$, the lifted square $c_\sfs$ therefore need not be equal to the lift $\gamma_\sfs$ of the gap, but it is connected to it by the specified homotopy $\beta_{\sfs_2(X_1,X_2)}$; the two agree on the nose only if, in addition, $\mu_1(\sfs_2)=0$. For an ordinary principal bundle, there are no non-trivial homotopies, so that $\sfs_2=0$, nothing can be filled, and $\caK_2$ is the usual curvature.

		\paragraph{Infinitesimal \texorpdfstring{$3$}{3}-cells.}
		Bigons are the first instance of a general pattern; to expose it, we briefly sketch the next step, infinitesimal $3$-cells and the corresponding $R_3$-points, which is not needed in the following. For $1\leq i<j\leq3$, the candidate bigons $\beta_{ij}\coloneqq\beta_{\sfs_2(X_i,X_j)}$ are $R_3$-points via the parameters $\varepsilon_i\varepsilon_j$, and so are the candidate bigons over $([X_i,X_j],X_k)$, with $\varepsilon_i\varepsilon_j$ in place of the first parameter. By \cref{lem:Rk_points}~\labelcref{lem:Rk_points:ii} and~\labelcref{lem:Rk_points:iii}, conjugating $\beta_{ij}$ by $\unit+\varepsilon_k\sfs_1(X_k)$ adds $\varepsilon_1\varepsilon_2\varepsilon_3[\sfd^\Delta\sfs_1(X_k),b_{ij}]$, where $\beta_{ij}=\unit+\varepsilon_i\varepsilon_jb_{ij}$ and $\sfd^\Delta\sfs_1(X_k)$ is the degenerate image of $\sfs_1(X_k)$ in level~$1$. Following the Hall--Witt identity,\footnote{i.e.~the group-theoretic counterpart of the Jacobi identity:
		\begin{equation}
			\Ad_{g_2}([[g_2^{-1},g_1], g_3])\,\Ad_{g_3}([[g_3^{-1},g_2], g_1])\,\Ad_{g_1}([[g_1^{-1},g_3], g_2])\ =\ \unit
		\end{equation}
		with $[g_1,g_2]\coloneqq g_1g_2g_1^{-1}g_2^{-1}$ the group commutator and $\Ad_{g_1}(g_2)\coloneqq g_1g_2g_1^{-1}$.
		} one expects these candidate bigons, once the lower filling conditions hold, to assemble into a closed chain of homotopies whose $\varepsilon_1\varepsilon_2\varepsilon_3$-coefficient is the cyclic sum in $\caK_3$, and the normalised $\varepsilon_1\varepsilon_2\varepsilon_3$-coefficient of a simplicial $2$-simplex of $\uline{\sfAut}_\scP$ filling this chain plays the role of $\sfs_3$.

		\paragraph{Filled connections.}
        Let $\scP$ be a principal $n$-bundle, i.e.~a twisted Cartesian product with structure group a simplicial Lie group whose Moore complex has length~$n-1$, so that $\uline{\fraut}^{\sfQ}_\scP$ is concentrated in degrees $1-n,\ldots,0$, as for $n=1,2,3$, cf.~\cref{sec:ordinary_again,sec:2-bund,sec:3-bund}. The integer $n$ is part of the data. The curvature component $\caK_k$ contains $\sfs_k$ only through the term $\mu_1\circ\sfs_k$, cf.~\eqref{eq:curvatureKi}, and so $\caK_k=0$ is an equation of the form $\mu_1\circ\sfs_k=-R_k(\sfs_1,\ldots,\sfs_{k-1})$. For $k=2$, this is the condition for $\sfs_2$ to fill infinitesimal bigons, cf.~\cref{prop:bigon_K2}; for $k\geq3$, we read it, following the sketch above, as the analogous condition for $\sfs_k$ to fill an infinitesimal $k$-cell. For $k\leq n$, there is room for such a filler in $\uline{\fraut}^{\sfQ}_\scP$, whereas for $k=n+1$, there is none, since $\uline{\fraut}^{\sfQ}_\scP$ vanishes in degree~$-n$. This suggests the following definition.

		\begin{definition}\label{def:filled}
			In this situation, a higher connection $\sfs$ on $\scP$ is \uline{filled} if
			\begin{equation}
				\caK_k\ =\ 0
				\efor
				2\ \leq\ k\ \leq\ n~.
			\end{equation}
		\end{definition}

		For principal $2$-bundles, i.e.~$n=2$, \cref{prop:bigon_K2} shows that a higher connection is filled if and only if all its candidate bigons are infinitesimal bigons. In general, the only curvature component of a filled connection is $\caK_{n+1}$, which is the obstruction to filling infinitesimal $(n+1)$-cells; the components $\caK_k$ with $k>n+1$ vanish for degree reasons, since they take values in degree $2-k<1-n$. Note that filled connections need not be flat. Concretely, for principal $2$-bundles, the filled connections are precisely those with $\caK_2=0$, i.e.~with vanishing fake curvature and vanishing overlap component of the $2$-form curvature, cf.~\cref{thm:filled2}, and for principal $3$-bundles, they are described in \cref{thm:filled3}.

		\begin{theorem}\label{thm:filled}
		    Let $\scP$ be a principal $n$-bundle with $n\geq2$, and let $\sfs$ be a filled connection on $\scP$ with curvature $\caK$.
			\begin{enumerate}
				\item\label{thm:filled:i} For every gauge parameter $\caX$, we have $\delta_\caX\caK_k=0$ for $2\leq k\leq n$. In particular, filled connections remain filled along gauge orbits.
				\item\label{thm:filled:ii} For every higher gauge parameter $\caY$ of order~$1$, the gauge-for-gauge parameter $\caX_\caY$ of \cref{thm:higher_gauge_gluing} acts trivially, $\delta_{\caX_\caY}\sfs=0$, without any further condition, i.e.~for arbitrary $\caK_{n+1}$.
				\item\label{thm:filled:iii} $\mu_1(\caK_{n+1})=0$. Consequently, $\caK_{n+1}$ takes values in $H^{1-n}(\uline{\frgauge}^{\sfQ}_\scP)$, and the Bianchi identity reads as $\nabla^\sfs\caK_{n+1}=0$.
				\item\label{thm:filled:iv} Under gauge transformations, $\delta_\caX\caK_{n+1}=[\caK_{n+1},\caX_0]$, and this depends on $\caX_0$ only through its class in $H^0(\uline{\frgauge}^{\sfQ}_\scP)$.
			\end{enumerate}
		\end{theorem}

		\begin{proof}
			All statements follow from the arity decomposition of the identities of \cref{thm:gauge_general} and of the Bianchi identity~\eqref{eq:Bianchi_general}. Recall that the component of arity $k$ of $\caK$ has degree~$2-k$, that the components of $\sfs$ have arity at least $1$, and that those of $\caK$ have arity at least $2$.

			For \labelcref{thm:filled:i}, the component of arity $k$ of $\delta_\caX\caK=[\caK,\caX]$ is $\sum_{l+j=k}[\caK_l,\caX_j]$ with $l\leq k$, which vanishes for $k\leq n$. Moreover, $\delta_\caX(\caK_2,\ldots,\caK_n)$ is linear in $(\caK_2,\ldots,\caK_n)$ and contains no derivatives of these, so that, along a gauge orbit, cf.~\cref{ssec:gauge_general}, their values at each point solve a linear ordinary differential equation and hence vanish either for all $t$ or for none.

			For \labelcref{thm:filled:ii}, $\delta_{\caX_\caY}\sfs=[\caK,\caY]$ has components $\sum_{l+j=k}[\caK_l,\caY_j]$ of arity $k$ and degree~$1-k$. For $k\leq n$, all terms contain some $\caK_l$ with $l\leq n$ and vanish; for $k>n$, the degree~$1-k<1-n$ is outside the range of $\uline{\frgauge}^{\sfQ}_\scP$.

			For \labelcref{thm:filled:iii}, we use $\sfd_\rmconv\caK=\mu_1\circ\caK-\caK\circ D$, cf.~\eqref{eq:convolution}, where $D$ is the codifferential~\eqref{eq:CE_codifferential} of $\sfCE^\rmco(\Gamma(TM))$, which encodes the Lie bracket of vector fields, and where we have used that $\caK$ has degree~$2$. The component of arity $n+1$ of~\eqref{eq:Bianchi_general} is
			\begin{equation}
				\mu_1(\caK_{n+1})-(\caK\circ D)_{n+1}+[\sfs,\caK]_{n+1}\ =\ 0~.
			\end{equation}
			Here, $(\caK\circ D)_{n+1}$ involves only $\caK_n$, since $D$ lowers the arity by one, and $[\sfs,\caK]_{n+1}=\sum_{j\geq1}[\sfs_j,\caK_{n+1-j}]$ involves only $\caK_k$ with $k\leq n$. Hence $\mu_1(\caK_{n+1})=0$. By \cref{thm:curvature_local_tensorial}, $\caK_{n+1}$ is $\scC^\infty(M)$-multilinear with values in the lowest degree~$1-n$ of $\uline{\frgauge}^{\sfQ}_\scP$, where cocycles and cohomology classes coincide, since $\uline{\frgauge}^{\sfQ}_\scP$ vanishes in degree~$-n$. Finally, since $\caK=\caK_{n+1}$ for a filled connection, the Bianchi identity~\eqref{eq:Bianchi_general} reads $\nabla^\sfs\caK_{n+1}=0$.

			For \labelcref{thm:filled:iv}, the component of arity $n+1$ of $[\caK,\caX]$ is $[\caK_{n+1},\caX_0]+\sum_{j\geq1}[\caK_{n+1-j},\caX_j]=[\caK_{n+1},\caX_0]$. If $\caX_0=\mu_1(y)$ with $y\in(\uline{\frgauge}^{\sfQ}_\scP)_{-1}$, then $[\caK_{n+1},\mu_1(y)]=\pm\mu_1([\caK_{n+1},y])$ by \labelcref{thm:filled:iii}, and $[\caK_{n+1},y]$ has degree~$-n$ and vanishes.
		\end{proof}

		\subsection{Ordinary principal bundles revisited}\label{sec:ordinary_again}

		As a first check, and as a template for \cref{sec:2-bund,sec:3-bund}, we apply the above to ordinary principal bundles and recover the local description of \cref{ssec:local_ordinary}.

		\paragraph{Setting.}
		Let $\sfG$ be a Lie group, and consider a twisted Cartesian product over $\CechN{U}$ with the constant simplicial Lie group $\scG$, $\scG_p\coloneqq\sfG$, all of whose faces and degeneracies are identities. Its Moore complex is concentrated in degree~$0$, $\sfM_0\scG=\sfG$, and its classifying space is the nerve $\overline{\sfW}\scG=N(\sfB\sfG)$ of the delooping $\sfB\sfG=(\sfG\multirightarrow{2}*)$, cf.~\cref{ex:BG}, which is $2$-coskeletal, cf.~\cref{ssec:simplicial_basics}. Since twisting functions $\tau:\CechN{U}\rightarrow\scG$ are the same as simplicial maps $g:\CechN{U}\rightarrow\overline{\sfW}\scG$, cf.~\eqref{eq:tau_to_g}, we are precisely in the setting of~\cite{Jurco:2016qwv}, where a principal $\sfG$-bundle subordinate to the cover is defined as a simplicial map $g:\CechN{U}\rightarrow N(\sfB\sfG)$; in particular, the cocycle conditions and coboundary relations below agree with those of~\cite{Jurco:2016qwv}.

		\paragraph{Twisting functions and transition functions.}
		By the $2$-coskeletality of $\overline{\sfW}\scG=N(\sfB\sfG)$, a twisting function is uniquely determined by its values on simplicial $1$- and $2$-simplices, and by~\eqref{eq:taunonzero}, the latter are determined by the former. We put $g_{ab}(x)\coloneqq\tau(x,a,b)$ for $x\in U_{ab}$. Since all faces of $\scG$ are identities, the condition~\eqref{eq:tauzero} can be written with the first $\sff_0$ replaced by $\sff_1$, i.e.~$\sff_1\tau(y)\tau(\sff_0y)=\tau(\sff_1y)$ for simplicial $2$-simplices $y$, and using $\sff_1\tau(y)=\tau(\sff_2y)$ from~\eqref{eq:taunonzero}, we obtain $\tau(\sff_2y)\tau(\sff_0y)=\tau(\sff_1y)$. For $y=(x,a,b,c)$ with $x\in U_{abc}$, we have $\sff_0y=(x,b,c)$, $\sff_1y=(x,a,c)$, and $\sff_2y=(x,a,b)$, and hence the twisting function yields transition functions,
		\begin{equation}
			g_{ab}g_{bc}\ =\ g_{ac}~,
		\end{equation}
		with $g_{aa}=\unit$ by~\eqref{eq:szerotau}. Conversely, every such cocycle defines a twisting function by $\tau(x,a_0,\ldots,a_p)\coloneqq g_{a_0a_1}(x)$, as required by~\eqref{eq:taunonzero}; then~\eqref{eq:stau} holds trivially, and~\eqref{eq:tauzero} and~\eqref{eq:szerotau} reduce to the cocycle condition and $g_{aa}=\unit$. Hence, a principal $\sfG$-bundle over $M$, given in terms of its local description, can be presented as a twisted Cartesian product over $\CechN{U}$ with constant structure group.

		\paragraph{Automorphisms.}
		Since all faces and degeneracies of $\scG$ are identities, the conditions~\eqref{eq:Psi}, together with $\tau(\sfd_0y)=\unit$, imply that $\psi(y,u)$ is independent of $u\in\Delta^q$; hence, $\uline{\sfAut}_\scP$ is a constant simplicial group, and it suffices to consider $q=0$. In the language of \cref{rem:why_inthom}, an ordinary principal bundle admits no non-trivial homotopies between automorphisms; consequently, $\uline{\fraut}^{\sfQ}_\scP$ is concentrated in degree~$0$, and no higher-form potentials arise. Let $y=(x,a,b)$ with $x\in U_{ab}$, and consider~\eqref{eq:zero_facePsi} for $u=\sfd_0\Delta_0$. As above, $\sff_0\psi(y,\sfd_0\Delta_0)=\sff_1\psi(y,\sfd_0\Delta_0)=\psi(\sff_1y,\Delta_0)$, and so
		\begin{equation}
			\tau(\Phi(y,\sfd_0\Delta_0))\ =\ \psi(\sff_1y,\Delta_0)\,\tau(y)\,\psi(\sff_0y,\Delta_0)^{-1}~.
		\end{equation}
		With $g_a(x)\coloneqq\psi((x,a),\Delta_0)$ and $\tau(\Phi(y,\sfd_0\Delta_0))=g_{\Phi(a)\Phi(b)}(\Phi(x))$, this becomes
		\begin{equation}
			g_a(x)\,g_{ab}(x)\ =\ g_{\Phi(a)\Phi(b)}(\Phi(x))\,g_b(x)~,
		\end{equation}
		which is~\eqref{eq:Bis1}; for $\Phi=\sfid$, it is the \v Cech coboundary relation, cf.~\cite{Jurco:2016qwv}.

		\paragraph{Connections and curvature.}
		The above paragraphs show that our simplicial description of an ordinary principal bundle reproduces the usual local description of the bundle and of its automorphism group. Correspondingly, since $\uline{\fraut}^{\sfQ}_\scP$ is concentrated in degree~$0$, a higher connection consists of $\sfs_1$ alone, $\sfs_1(X)=(X,\caA_1(X))$, and its connection form $\caA=\caA_1$ is given by the values $\bmA_a(X)$ at the vertices $(x,a)$. By~\eqref{eq:zero_face_A} at the edges $(x,a,b)$, together with $\sff_0=\sff_1$ on $\scG$, the $\bmA_a$ satisfy~\eqref{eq:gaugeA}, and by \cref{thm:curvature_local}, with $\mu_1=0$ and $\sfs_2=0$, the curvature is $\caK=\caK_2$ with components $\bmF_a=\rmd\bmA_a+\tfrac12[\bmA_a,\bmA_a]$, glued by~\eqref{eq:F_gluing1}; flatness is~\eqref{eq:MC1}. Since $\uline{\frgauge}^{\sfQ}_\scP$ is concentrated in degree~$0$, the gauge parameters of \cref{def:gauge} are sections $\caX=\alpha$ of the adjoint bundle, acting by $\delta\bmA_a=\rmd\alpha_a+[\bmA_a,\alpha_a]$ by \cref{thm:gauge_general}~\labelcref{thm:gauge_general:iv}, which is the linearisation of $\bmA_a\mapsto g_a^{-1}\bmA_ag_a+g_a^{-1}\rmd g_a$, cf.~\eqref{eq:gaugeA}, at $g_a=\unit+\alpha_a$, and there are no higher gauge transformations. The principal $2$- and $3$-bundles of \cref{sec:2-bund,sec:3-bund} are the first cases in which the dependence on $u\in\Delta^q$, and hence the higher-form potentials and the higher gauge parameters, becomes non-trivial.

		\section{Connections on principal \texorpdfstring{$2$}{2}-bundles}\label{sec:2-bund}

		In this section, we evaluate the general constructions of \cref{sec:higher_connections} for principal $2$-bundles. We recover the non-Abelian \v Cech cocycles and coboundaries, compute the automorphisms and the higher Atiyah sequence, and derive the local form of higher connections, their curvatures, and their gauge transformations, which leads to the relations between the classes of higher connections summarised in \cref{fig:classes}.

		Let $(\sfH\xrightarrow{~\sft~}\sfD,\acton)$ be a crossed module of Lie groups, $\scG$ the corresponding simplicial Lie group, cf.~\cref{ex:cm}, with face and degeneracy maps~\eqref{eq:faces_G}, and $\scP$ a twisted Cartesian product with structure group $\scG$ over $\CechN{U}$. Since $\overline{\sfW}\scG$ is $3$-coskeletal, cf.~\cref{ssec:simplicial_basics}, the twisting function is uniquely determined by its components up to $p=3$. Here and in \cref{sec:3-bund}, we follow the conventions of~\cite{Saemann:2013pca} for crossed modules and $2$-crossed modules and for their non-Abelian \v Cech cocycles and coboundaries, and we omit routine verifications in simplicial calculus. The local data of this section and of \cref{sec:3-bund} are listed in \cref{tab:overview}, together with the equations in which they are defined or in which their gluing or transformation is given.

		\subsection{Principal \texorpdfstring{$2$}{2}-bundles}

		We first identify twisted Cartesian products with structure group $\scG$ with principal $2$-bundles.
		\begin{proposition}\label{prop:2-bundle}
			Twisting functions $\tau$ on $\CechN{U}$ with values in $\scG$ are in bijection with normalised non-Abelian \v Cech $2$-cocycles $(d_{ab},h_{abc})$ satisfying~\eqref{eq:cocycle_d} and~\eqref{eq:cocycle_h}, and hence twisted Cartesian products $\scP(\tau)$ describe principal $2$-bundles over $M$ subordinate to $U$. Equivalences of twisting functions correspond to the \v Cech $1$-coboundaries $(g_a,h_{ab})$ of~\eqref{eq:coboundary_2}, i.e.~to bundle $1$-isomorphisms, and homotopies between equivalences correspond to the \v Cech $2$-coboundaries $(h_a)$ of~\eqref{eq:coboundary_2_higher}, i.e.~to bundle $2$-isomorphisms, cf.~\cite{Saemann:2013pca}.
		\end{proposition}
		We prove this in the remainder of this subsection.

		\paragraph{Non-Abelian \v Cech cocycles.}
		We denote by $\tau_{a_0\cdots a_p}:U_{a_0\cdots a_p}\rightarrow\scG_{p-1}$ the components of the twisting function $\tau$. These are depicted in \cref{fig:cocycle}. We adopt the notation $\tau_{ab}\eqqcolon d_{ab}\in\sfD$ on double overlaps. On triple overlaps, the $\sff_1$ condition~\eqref{eq:taunonzero} implies that the $(\scG_1=\sfH\rtimes\sfD)$-valued component of the twisting function is of the form $\tau_{abc}(x)=(h_{abc}(x),d_{ab}(x))$, where $d_{ab}$ is understood to be restricted to $U_{abc}$. The $\sff_0$ condition~\eqref{eq:tauzero} on triple overlaps then gives
		\begin{subequations}
			\begin{equation}\label{eq:cocycle_d}
				\sft(h_{abc})d_{ab}d_{bc}\ =\ d_{ac}~.
			\end{equation}
			On quadruple overlaps, the $\sff_2$ and $\sff_1$ conditions imply that
			\begin{equation}
				\tau_{abcd}(x)\ =\ \big(h_{abd}(x)h_{abc}(x)^{-1},h_{abc}(x),d_{ab}(x)\big)\,;
			\end{equation}
			again, omitting indices means restricting. Finally, the $\sff_0$ condition on quadruple overlaps,
			\begin{equation}
				\big(h_{abd}h_{abc}^{-1},\sft(h_{abc})d_{ab}\big)(h_{bcd},d_{bc})\ =\ (h_{acd},d_{ac})~,
			\end{equation}
			gives, together with the Peiffer identity,
			\begin{equation}\label{eq:cocycle_h}
				h_{acd}h_{abc}\ =\ h_{abd}(d_{ab}\acton h_{bcd})~.
			\end{equation}
		\end{subequations}
		Here, we also used~\eqref{eq:cocycle_d}. The condition $\tau(\sfd_0x)=\unit$ from~\eqref{eq:szerotau} gives the normalisation $d_{aa}=\unit$ and $h_{aab}=\unit$, and~\eqref{eq:stau} for $i=0$, $\sfd_0\tau(x,a,b)=\tau(x,a,b,b)$, gives $h_{abb}=\unit$. The relations~\eqref{eq:cocycle_d} and~\eqref{eq:cocycle_h} together with this normalisation are precisely the \v Cech cocycle conditions~\cite{Saemann:2013pca} of a principal $2$-bundle with structure $2$-group the crossed module $(\sfH\xrightarrow{~\sft~}\sfD,\acton)$, also known as a \uline{non-Abelian gerbe}, cf.~\cite{Breen:math0106083,Aschieri:2003mw,Aschieri:2004yz}. Equivalently, in terms of the classifying map $g:\CechN{U}\rightarrow\overline{\sfW}\scG$, cf.~\eqref{eq:tau_to_g}, these are the conditions of~\cite{Jurco:2016qwv}.

		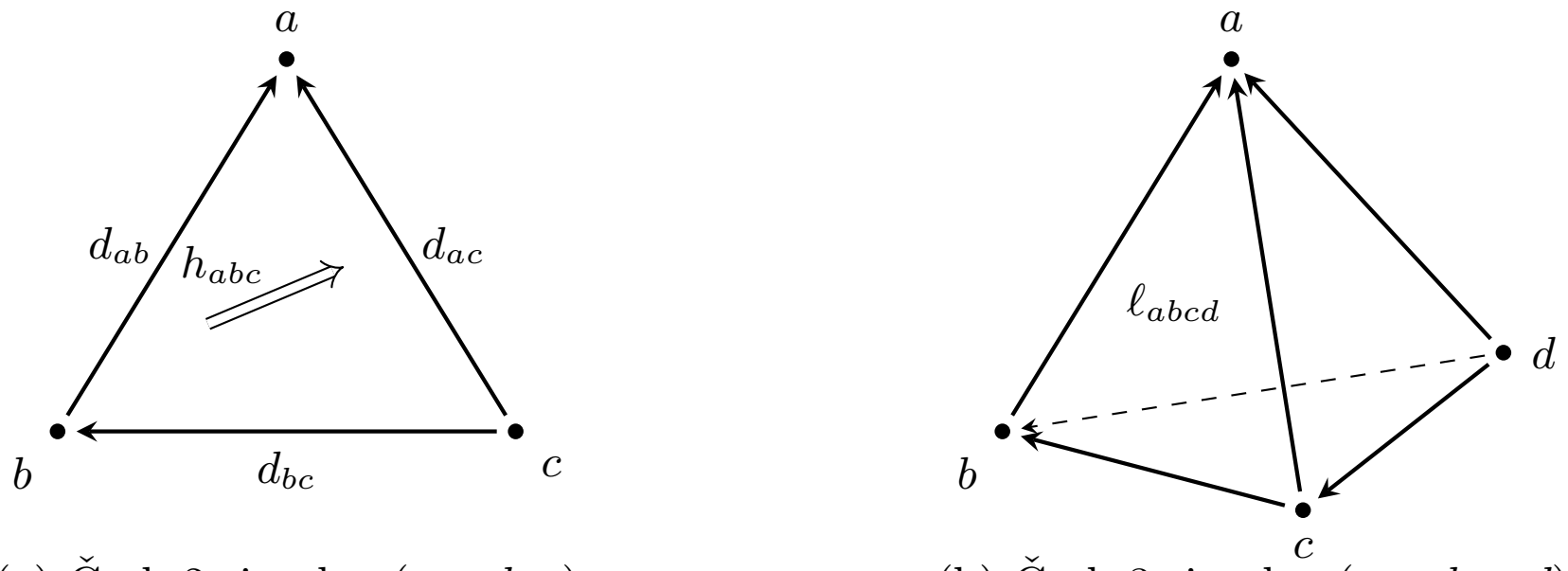
\begin{figure}[ht]
			\centering
			\begin{tikzpicture}[
				v/.style={circle,fill,inner sep=1.1pt},
				lab/.style={font=\footnotesize}
			]
				\begin{scope}
					\node[v,label={[lab]above:$a$}] (a) at (1.6,2.6) {};
					\node[v,label={[lab]below left:$b$}] (b) at (0,0) {};
					\node[v,label={[lab]below right:$c$}] (c) at (3.2,0) {};
					\draw[->,thick,shorten >=2pt,shorten <=2pt] (b) -- node[lab,left] {$d_{ab}$} (a);
					\draw[->,thick,shorten >=2pt,shorten <=2pt] (c) -- node[lab,below] {$d_{bc}$} (b);
					\draw[->,thick,shorten >=2pt,shorten <=2pt] (c) -- node[lab,right] {$d_{ac}$} (a);
					\draw[-implies,double equal sign distance] (1.05,0.75) -- node[lab,above left=-2pt] {$h_{abc}$} (2.0,1.15);
					\node[lab,anchor=north] at (1.6,-0.75) {(a) \v Cech $2$-simplex $(x,a,b,c)$};
				\end{scope}
				\begin{scope}[xshift=6.6cm]
					\node[v,label={[lab]above:$a$}] (a) at (1.6,2.6) {};
					\node[v,label={[lab]below left:$b$}] (b) at (0,0) {};
					\node[v,label={[lab]below:$c$}] (c) at (2.1,-0.55) {};
					\node[v,label={[lab]right:$d$}] (d) at (3.5,0.55) {};
					\draw[->,thick,shorten >=2pt,shorten <=2pt] (b) -- (a);
					\draw[->,thick,shorten >=2pt,shorten <=2pt] (c) -- (b);
					\draw[->,thick,shorten >=2pt,shorten <=2pt] (c) -- (a);
					\draw[->,thick,shorten >=2pt,shorten <=2pt] (d) -- (a);
					\draw[->,thick,shorten >=2pt,shorten <=2pt] (d) -- (c);
					\draw[->,dashed,shorten >=2pt,shorten <=2pt] (d) -- (b);
					\node[lab] at (1.2,0.9) {$\ell_{abcd}$};
					\node[lab,anchor=north] at (1.75,-0.75) {(b) \v Cech $3$-simplex $(x,a,b,c,d)$};
				\end{scope}
			\end{tikzpicture}
			\caption{Components of the twisting function on simplicial simplices of $\CechN{U}$, where an edge $(x,a,b)$ is drawn as an arrow from $b$ to $a$. (a) The component $d_{ab}$ sits on edges, and the component $h_{abc}$ of $\tau_{abc}=(h_{abc},d_{ab})$ is a $2$-cell relating the composite $d_{ab}d_{bc}$ and $d_{ac}$, i.e.~$\sft(h_{abc})d_{ab}d_{bc}=d_{ac}$, cf.~\eqref{eq:cocycle_d}. (b) On a $3$-simplex, the four $2$-cells $h_{abc}$, $h_{abd}$, $h_{acd}$, and $h_{bcd}$ on the faces compose consistently for a principal $2$-bundle, cf.~\eqref{eq:cocycle_h}; for a principal $3$-bundle, they are related by the $3$-cell $\ell_{abcd}$, cf.~\eqref{eq:cocycle3_h}, which is in turn subject to~\eqref{eq:cocycle3_l} on $4$-simplices.}\label{fig:cocycle}
		\end{figure}

		\paragraph{Equivalences.}
		Let $\tau$ and $\tilde\tau$ be equivalent twisting functions, cf.~\cref{def:equivtw}, with \v Cech cocycles $(d_{ab},h_{abc})$ and $(\tilde d_{ab},\tilde h_{abc})$, respectively. As for the twisting function, the conditions $\sff_i\psi(x)=\psi(\sff_ix)$ for $i>0$ in \cref{def:equivtw} imply that the map $\psi$ is determined by its values $\psi(x,a)\eqqcolon g_a(x)$ and $\psi(x,a,b)\eqqcolon(h_{ab}(x)^{-1},g_a(x))$, and the condition $\tau(x)=\sff_0\psi(x)\tilde\tau(x)\psi(\sff_0x)^{-1}$ on simplicial $1$- and $2$-simplices becomes
		\begin{equation}\label{eq:coboundary_2}
			g_a\tilde d_{ab}\ =\ \sft(h_{ab})d_{ab}g_b
			\eand
			h_{ac}h_{abc}\ =\ (g_a\acton\tilde h_{abc})h_{ab}(d_{ab}\acton h_{bc})~,
		\end{equation}
		which are the $1$-coboundary relations~\cite{Saemann:2013pca}.

		\paragraph{Homotopies between equivalences.}
		To obtain higher coboundary relations, we consider homotopies between equivalences. Let $\psi$ and $\hat\psi$ be two equivalences between $\tau$ and $\tilde\tau$ with data $(g_a,h_{ab})$ and $(\hat g_a,\hat h_{ab})$, respectively. A simplicial homotopy between the corresponding isomorphisms $\scP(\tilde\tau)\rightarrow\scP(\tau)$ that is $\scG$-equivariant and covers the identity on $\scM$ is a map $\scP(\tilde\tau)\times\Delta^1\rightarrow\scP(\tau)$ covering the projection $\scM\times\Delta^1\rightarrow\scM$. Since $\scP(\tilde\tau)\times\Delta^1$ is the twisted Cartesian product over $\scM\times\Delta^1$ for the pullback of $\tilde\tau$ along this projection, such a homotopy is the same as an equivalence, in the sense of \cref{def:equivtw}, between the pullbacks of $\tau$ and $\tilde\tau$ to $\scM\times\Delta^1$ that restricts to $\psi$ and $\hat\psi$ over the two vertices of $\Delta^1$.

		Explicitly, writing the simplicial $p$-simplices of $\Delta^1$ as monotone strings $\sigma=0\cdots01\cdots1$ of length $p+1$, we have maps $\Psi:\scM_p\times\Delta^1_p\rightarrow\scG_p$ such that
		\begin{equation}\label{eq:homotopy_equiv}
			\begin{gathered}
				\tau(x)\ =\ \sff_0\Psi(x;\sigma)\,\tilde\tau(x)\,\Psi(\sff_0x;\sff_0\sigma)^{-1}~,
				\\
				\sff_i\Psi(x;\sigma)\ =\ \Psi(\sff_ix;\sff_i\sigma)
				\efor
				i\ >\ 0~,~~~
				\sfd_i\Psi(x;\sigma)\ =\ \Psi(\sfd_ix;\sfd_i\sigma)
				\efor
				i\ \geq\ 0~,
				\\
				\Psi(x;0\cdots0)\ =\ \psi(x)~,~~~
				\Psi(x;1\cdots1)\ =\ \hat\psi(x)~.
			\end{gathered}
		\end{equation}
		Over $\CechN{U}$, the components of $\Psi$ are determined by those over the non-degenerate simplicial $1$-simplex $01$ of $\Delta^1$. The $\sff_1$ condition implies $\Psi(x,a,b;01)=(k_{ab}(x),g_a(x))$ for some $k_{ab}:U_{ab}\rightarrow\sfH$, and we set $h_a\coloneqq k_{aa}$. The components on simplicial $2$-simplices are then fixed by the $\sff_2$ and $\sff_1$ conditions,
		\begin{equation}
			\Psi(x,a,b,c;001)\ =\ \big(k_{ac}h_{ab},h_{ab}^{-1},g_a\big)
			\eand
			\Psi(x,a,b,c;011)\ =\ \big(k_{ac}k_{ab}^{-1},k_{ab},g_a\big)\,,
		\end{equation}
		and the $\sff_0$ condition evaluated on $(x,a,a;01)$, $(x,a,b,b;001)$, and $(x,a,a,b;011)$ yields $k_{ab}=(d_{ab}\acton h_b)h_{ab}^{-1}$ together with
		\begin{equation}\label{eq:coboundary_2_higher}
			\hat g_a\ =\ \sft(h_a)g_a
			\eand
			\hat h_{ab}\ =\ h_ah_{ab}(d_{ab}\acton h_b^{-1})~.
		\end{equation}
		All remaining conditions in~\eqref{eq:homotopy_equiv} follow from~\eqref{eq:cocycle_d}, \eqref{eq:coboundary_2}, and the normalisations. Homotopies between equivalences are thus parametrised by maps $h_a:U_a\rightarrow\sfH$, and~\eqref{eq:coboundary_2_higher} are the $2$-coboundary relations between the $1$-coboundaries $(g_a,h_{ab})$ and $(\hat g_a,\hat h_{ab})$, cf.~\cite{Saemann:2013pca}.

		\subsection{Automorphisms of a principal \texorpdfstring{$2$}{2}-bundle}\label{ssec:2-aut}

		We now describe the automorphism group $\uline{\sfAut}_\scP$ of a principal $2$-bundle explicitly; for the gauge $2$-group of a principal $2$-bundle, cf.~also~\cite{Wockel:2008aa}. By \cref{prop:Mayeq}, a simplicial $q$-simplex of $\uline{\sfAut}_\scP$ is a pair $(\Phi,\psi)$ subject to the conditions~\eqref{eq:facesPhi}--\eqref{eq:degPsi}, and since $\uline{\sfDiff}(\CechN{U})$ is constant with $\uline{\sfDiff}(\CechN{U})_q\cong\sfDiff_U(M)$, cf.~\cref{prop:Diff_Cech}, $\Phi(x,u)=\Phi(x)$ is independent of $u$, with $\Phi\in\sfDiff_U(M)$, cf.~\cref{def:Diff_U}.

		\paragraph{Automorphisms.}
		We denote vertices of $\Delta^q$ by $k,l,m\in\{0,\ldots,q\}$ and edges and triangles by $(k,l)$ and $(k,l,m)$ with $k\leq l\leq m$. We first solve the conditions~\eqref{eq:nonzero_facePsi} and~\eqref{eq:degPsi}.

		\begin{lemma}\label{lem:psi_values}
			For each $q$, the solutions of~\eqref{eq:nonzero_facePsi} and~\eqref{eq:degPsi} are in bijection with collections of smooth maps $d_a(-,k):U_a\rightarrow\sfD$ and $h_{ab}(-,(k,l)):U_{ab}\rightarrow\sfH$, for all vertices $k$ and edges $(k,l)$ of $\Delta^q$, with $h_{aa}(x,(k,k))=\unit$. Explicitly,
			\begin{equation}\label{eq:psi_values}
				\begin{aligned}
					\psi((x,a),k)\ &=\ d_a(x,k)~,
					\\
					\psi((x,a,b),(k,l))\ &=\ \big(h_{ab}(x,(k,l))^{-1},d_a(x,k)\big)\,,
					\\
					\psi((x,a,b,c),(k,l,m))\ &=\ \big(h_{ac}(x,(k,m))^{-1}h_{ab}(x,(k,l)),h_{ab}(x,(k,l))^{-1},d_a(x,k)\big)\,,
				\end{aligned}
			\end{equation}
			and, generally, the $j$-th $\sfH$-component\footnote{counted from the right} of $\psi((x,a_0,\ldots,a_p),(u_0,\ldots,u_p))$ is $h_{a_0a_j}(x,(u_0,u_j))^{-1}h_{a_0a_{j-1}}(x,(u_0,u_{j-1}))$, where $h_{a_0a_0}(x,(u_0,u_0))=\unit$.
		\end{lemma}

		\begin{proof}
			The conditions~\eqref{eq:nonzero_facePsi} for $i=p$ and $i=1$ determine the components of $\psi$ on simplicial $p$-simplices from those on simplicial $(p-1)$-simplices, cf.~the face maps~\eqref{eq:faces_G}, and lead to~\eqref{eq:psi_values}. The remaining conditions with $i>0$ then hold identically. The degeneracy conditions~\eqref{eq:degPsi} are equivalent to $h_{aa}(x,(k,k))=\unit$; e.g.~$\psi(\sfd_0(x,a),\sfd_0k)=\sfd_0\psi((x,a),k)=(\unit,d_a(x,k))$.
		\end{proof}

		\begin{remark}\label{rem:coskeletal_At}
			By the explicit description of the Atiyah groupoid $\sfAt_\scP$ of a twisted Cartesian product in \cref{rem:At_TCP}, the $1$-coskeletality of $\CechN{U}$, and the $2$-coskeletality of the simplicial group of a crossed module, the Atiyah groupoid $\sfAt_\scP$ of a principal $2$-bundle over $\CechN{U}$ is $2$-coskeletal. Hence, a bisection of $\sfAt_\scP$ (an internal automorphism of $\scP$), which, for each $q$, is in particular a simplicial map $\CechN{U}\times\Delta^q\rightarrow\sfAt_\scP$, is determined by its values on $(x,u)$ up to simplicial degree~$p=2$; this is also seen explicitly in~\eqref{eq:psi_values}.
		\end{remark}

		The inverses in~\eqref{eq:psi_values} are chosen such that the conditions below take the form of the coboundary relations~\eqref{eq:coboundary_2} and such that the multiplication of the Moore complex in degree~$1$ becomes pointwise, cf.~\cref{prop:crossed_moduleAut}.

		\begin{proposition}\label{prop:psi_zero_face}
			The remaining condition~\eqref{eq:zero_facePsi} is equivalent to
			\begin{subequations}
				\begin{equation}\label{eq:C1}
					d_a(x,k)\,d_{ab}(x)\ =\ \sft\big(h_{ab}(x,(k,l))\big)\,d_{\Phi(a)\Phi(b)}(\Phi(x))\,d_b(x,l)
				\end{equation}
				for all edges $(k,l)$ and $x\in U_{ab}$ and
				\begin{equation}\label{eq:C2}
					\begin{aligned}
						&h_{ac}(x,(k,m))\,h_{\Phi(a)\Phi(b)\Phi(c)}(\Phi(x))
						\\
						&\kern1cm=\ \big(d_a(x,k)\acton h_{abc}(x)\big)\,h_{ab}(x,(k,l))\,\big(d_{\Phi(a)\Phi(b)}(\Phi(x))\acton h_{bc}(x,(l,m))\big)
					\end{aligned}
				\end{equation}
			\end{subequations}
			for all triangles $(k,l,m)$ and $x\in U_{abc}$. That is, for each vertex $k$ of $\Delta^q$, the data $d_a(-,k)$ and $h_{ab}(-,(k,k))$ form a \v Cech coboundary~\eqref{eq:coboundary_2} between the pullback $\Phi^*(d,h)$ of the cocycle and the cocycle $(d,h)$ itself, and the data on the non-degenerate edges $(k,l)$ encode homotopies between these coboundaries.
		\end{proposition}

		\begin{proof}
			Condition~\eqref{eq:zero_facePsi} on simplicial $1$-simplices $((x,a,b),(k,l))$ reads as
			\begin{equation}
				d_{\Phi(a)\Phi(b)}(\Phi(x))\ =\ \sff_0\big(h_{ab}(x,(k,l))^{-1},d_a(x,k)\big)\,d_{ab}(x)\,d_b(x,l)^{-1}~,
			\end{equation}
			which is~\eqref{eq:C1} by~\eqref{eq:faces_G}. On simplicial $2$-simplices $((x,a,b,c),(k,l,m))$, the $\sfD$-component of~\eqref{eq:zero_facePsi} is again~\eqref{eq:C1}, and the $\sfH$-component is
			\begin{equation}
				h_{\Phi(a)\Phi(b)\Phi(c)}(\Phi(x))\ =\ h_{ac}^{-1}h_{ab}\big((\sft(h_{ab})^{-1}d_a)\acton h_{abc}\big)\big(d_{\Phi(a)\Phi(b)}(\Phi(x))\acton h_{bc}\big)\,,
			\end{equation}
			with the arguments as in~\eqref{eq:C2}; by the Peiffer identity, this is~\eqref{eq:C2}. A direct computation using the simplicial identities shows that the conditions on simplicial $p$-simplices with $p\geq3$ follow from these.
		\end{proof}

		\paragraph{Moore complex.}
		We now determine the Moore complex of $\uline{\sfAut}_\scP$, cf.~\cref{fig:prism}. Recall from \cref{ssec:MooreDK} that $\sfM_q\uline{\sfAut}_\scP=\bigcap_{i=0}^{q-1}\ker\sff^\Delta_i$ with the differential induced by $\sff^\Delta_q$. By~\eqref{eq:Aut_qfaces}, we have $(\sff^\Delta_i\psi)(x,u)=\psi(x,\phi_iu)$; in particular, $\sff^\Delta_0$ and $\sff^\Delta_1$ on $(\uline{\sfAut}_\scP)_1$ evaluate at the vertices $1$ and $0$ of $\Delta^1$, respectively.

		\begin{figure}[ht]
			\centering
			\begin{tikzpicture}[
				v/.style={circle,fill,inner sep=1.1pt},
				lab/.style={font=\footnotesize},
				small/.style={font=\scriptsize}
			]
				\begin{scope}
					\node[v,label={[lab]below left:$d_a(x,0)$}] (a0) at (0,0) {};
					\node[v,label={[lab]below right:$d_b(x,0)$}] (b0) at (4.3,0) {};
					\node[v,label={[lab]above left:$d_a(x,1)$}] (a1) at (0,3.2) {};
					\node[v,label={[lab]above right:$d_b(x,1)$}] (b1) at (4.3,3.2) {};
					\draw[thick] (a0) -- node[lab,below] {$h_{ab}(x,(0,0))$} (b0);
					\draw[thick] (a1) -- node[lab,above] {$h_{ab}(x,(1,1))$} (b1);
					\draw[thick] (a0) -- node[lab,left] {$h_{aa}(x,(0,1))$} (a1);
					\draw[thick] (b0) -- node[lab,right] {$h_{bb}(x,(0,1))$} (b1);
					\draw[thick] (a0) -- node[lab,pos=0.55,below right=-1pt] {$h_{ab}(x,(0,1))$} (b1);
					\node[small] at (1.45,2.6) {$((x,a,a,b),(0,1,1))$};
					\node[small] at (2.85,0.5) {$((x,a,b,b),(0,0,1))$};
					\node[lab,anchor=north] at (2.3,-0.9) {(a) values on $(x,a,b)\times\Delta^1$};
				\end{scope}
				\begin{scope}[xshift=7.5cm]
					\node[v,label={[lab]below left:$\sft(h^1_a)$}] (a0) at (0,0) {};
					\node[v,label={[lab]below right:$\sft(h^1_b)$}] (b0) at (4.3,0) {};
					\node[v,label={[lab]above left:$\unit$}] (a1) at (0,3.2) {};
					\node[v,label={[lab]above right:$\unit$}] (b1) at (4.3,3.2) {};
					\draw[thick] (a0) -- node[lab,below] {$h^1_{ab}$} (b0);
					\draw[thick] (a1) -- node[lab,above] {$\unit$} (b1);
					\draw[ultra thick] (a0) -- node[lab,left] {$h^1_a$} (a1);
					\draw[ultra thick] (b0) -- node[lab,right] {$h^1_b$} (b1);
					\draw[thick] (a0) -- node[lab,pos=0.55,below right=-1pt] {$h^1_a$} (b1);
					\node[lab,anchor=north] at (2.3,-0.9) {(b) an element of $\sfM_1\uline{\sfAut}_\scP$};
				\end{scope}
			\end{tikzpicture}
			\caption{Simplicial $1$-simplices of $\uline{\sfAut}_\scP$ for a principal $2$-bundle over a \v Cech edge, with the \v Cech direction drawn horizontally and the direction of $q$ vertically. (a) By \cref{lem:psi_values}, $\psi$ is determined by its values $d_a(x,k)$ at the vertices and $h_{ab}(x,(k,l))$ at the edges of $(x,a,b)\times\Delta^1$; its values on the two triangles are then fixed by~\eqref{eq:psi_values}. (b) For an element of $\sfM_1\uline{\sfAut}_\scP$, the values at the vertex $1$ of $\Delta^1$ are trivial, and all values are determined by the free parameters $h^1_a$ on the vertical edges, drawn thick, cf.~\eqref{eq:def_h1}, in accordance with \cref{lem:Moore_fillers}; here, $h^1_{ab}=h^1_a(d_{ab}\acton h^1_b)^{-1}$.}\label{fig:prism}
		\end{figure}

		\begin{proposition}\label{prop:finite_Aut}
			For a principal $2$-bundle, the Moore complex of $\uline{\sfAut}_\scP$ has the following form.
			\begin{enumerate}
				\item\label{prop:finite_Aut:i} $\sfM_0\uline{\sfAut}_\scP$ consists of triples $(\Phi,d^0_a,h^0_{ab})$ with $d^0_a(x)\coloneqq d_a(x,0)$ and $h^0_{ab}(x)\coloneqq h_{ab}(x,(0,0))$, satisfying
				\begin{subequations}\label{eq:finite_dh}
					\begin{align}
						d^0_a(x)\,d_{ab}(x)\ &=\ \sft(h^0_{ab}(x))\,d_{\Phi(a)\Phi(b)}(\Phi(x))\,d^0_b(x)~,\label{eq:finite_d}
						\\
						h^0_{ac}(x)\,h_{\Phi(a)\Phi(b)\Phi(c)}(\Phi(x))\ &=\ \big(d^0_a(x)\acton h_{abc}(x)\big)\,h^0_{ab}(x)\,\big(d_{\Phi(a)\Phi(b)}(\Phi(x))\acton h^0_{bc}(x)\big)\,.\label{eq:finite_h}
					\end{align}
				\end{subequations}
				\item\label{prop:finite_Aut:ii} $\sfM_1\uline{\sfAut}_\scP$ is parametrised by arbitrary smooth maps $h^1_a:U_a\rightarrow\sfH$, defined by $h^1_a(x)\coloneqq h_{aa}(x,(0,1))$. For these elements, $\Phi=\sfid$, and all other values are determined by $h^1_a$:
				\begin{equation}\label{eq:def_h1}
					\begin{gathered}
						d_a(x,1)\ =\ \unit~,~~~
						h_{ab}(x,(1,1))\ =\ \unit~,~~~
						d_a(x,0)\ =\ \sft(h^1_a(x))~,
						\\
						h_{ab}(x,(0,1))\ =\ h^1_a(x)~,~~~
						h_{ab}(x,(0,0))\ =\ h^1_{ab}(x)\ \coloneqq\ h^1_a(x)\big(d_{ab}(x)\acton h^1_b(x)\big)^{-1}~.
					\end{gathered}
				\end{equation}
				\item\label{prop:finite_Aut:iii} $\sfM_q\uline{\sfAut}_\scP$ is trivial for $q\geq2$.
				\item\label{prop:finite_Aut:iv} The differential $\sff^\Delta_1:\sfM_1\uline{\sfAut}_\scP\rightarrow \sfM_0\uline{\sfAut}_\scP$ is
				\begin{equation}\label{eq:chain_map}
					\{h^1_a\}\ \mapsto\ \big(\sfid,\sft(h^1_a),h^1_{ab}\big)\,.
				\end{equation}
			\end{enumerate}
		\end{proposition}

		\begin{proof}
			Part \labelcref{prop:finite_Aut:i} is \cref{prop:psi_zero_face} at $q=0$. For \labelcref{prop:finite_Aut:ii}, elements of $\ker\sff^\Delta_0$ satisfy $d_a(x,1)=\unit$ and $h_{ab}(x,(1,1))=\unit$, and since $\uline{\sfDiff}(\CechN{U})$ is constant, its Moore complex is concentrated in degree~$0$, so that $\Phi=\sfid$. Condition~\eqref{eq:C1} for the edge $(0,1)$ gives $d_a(x,0)=\sft(h_{ab}(x,(0,1)))$, and for $a=b$ this is $d_a(x,0)=\sft(h^1_a)$. Condition~\eqref{eq:C2} for $(0,1,1)$ and $a=b$ gives $h_{ac}(x,(0,1))=h_{aa}(x,(0,1))=h^1_a(x)$, and condition~\eqref{eq:C2} for $(0,0,1)$ and $c=b$ then yields the last relation in~\eqref{eq:def_h1}. All remaining instances of~\eqref{eq:C1} and~\eqref{eq:C2} hold identically by~\eqref{eq:cocycle_d}, \eqref{eq:cocycle_h}, and the Peiffer identity; e.g.~\eqref{eq:C2} for $(0,1,1)$ reduces to $h^1_ah_{abc}=(\sft(h^1_a)\acton h_{abc})h^1_a$.

			For \labelcref{prop:finite_Aut:iii}, let $q\geq2$ and $\psi\in \sfM_q\uline{\sfAut}_\scP$. Since $\sff^\Delta_i\psi=\unit$ for $i\leq q-1$, the values of $\psi$ on all vertices and edges of $\Delta^q$ contained in a face $\phi_i(\Delta^{q-1})$ with $i\leq q-1$ are trivial. This leaves only the edge $(0,1)$ for $q=2$, and~\eqref{eq:C2} for $(0,1,2)$ then gives $h_{ab}(x,(0,1))=\unit$. Alternatively, \labelcref{prop:finite_Aut:iii} follows from \cref{lem:Moore_fillers} with $n=2$. Finally, \labelcref{prop:finite_Aut:iv} follows from $(\sff^\Delta_1\psi)(x,u)=\psi(x,\phi_1u)$, which evaluates $\psi$ at the vertex $0$ and at the edge $(0,0)$.
		\end{proof}

		\Cref{prop:finite_Aut} illustrates \cref{rem:why_inthom} explicitly. The datum $h^1_a$ parametrising $\sfM_1\uline{\sfAut}_\scP$ is the value of $\psi$ on the simplicial simplex $((x,a,a),(0,1))$, which is degenerate in the direction of $p$ but non-degenerate in the direction of $q$; it would not be visible without the dependence on $u$. The corresponding element of $\sfM_1\uline{\sfAut}_\scP$ is a homotopy from the automorphism $(\sfid,\sft(h^1_a),h^1_{ab})$ at the vertex~$0$ to the identity at the vertex~$1$, and~\eqref{eq:chain_map} records its source. This is the familiar $2$-morphism between automorphisms of principal $2$-bundles, i.e.~the $2$-coboundary relation~\eqref{eq:coboundary_2_higher}, with $h_a=(h^1_a)^{-1}$; the inverse arises since, in contrast to $\psi$, cf.~\eqref{eq:psi_values}, the $\sfH$-component $k_{ab}$ of the homotopy $\Psi$ in~\eqref{eq:homotopy_equiv} is not inverted.

		\paragraph{Crossed module structure.}
		We now turn to the crossed module structure of $\uline{\sfAut}_\scP$. Define the groups $\sfD^0\coloneqq\sfMaps(\coprod_aU_a,\sfD)$, $\sfH^0\coloneqq\sfMaps(\coprod_{a,b}U_{ab},\sfH)$, and $\sfH^1\coloneqq\sfMaps(\coprod_aU_a,\sfH)$ with pointwise multiplication, so that $\{d^0_a\}\in\sfD^0$, $\{h^0_{ab}\}\in\sfH^0$, and $\{h^1_a\}\in\sfH^1$. By~\eqref{eq:Aut_product} and~\eqref{eq:psi_values}, the multiplication of $\sfM_0\uline{\sfAut}_\scP$ is, for $\Phi=\Phi'=\sfid$,
		\begin{equation}
			(d^0,h^0)(d'^0,h'^0)\ =\ \big(d^0_ad'^0_a,(d^0_a\acton h'^0_{ab})h^0_{ab}\big)\,,
		\end{equation}
		where $d^0_a$ is restricted to the double overlaps, and the diffeomorphisms in $\sfDiff_U(M)$ act by pullback, with the relabelling of indices described in \cref{def:Diff_U}. We set
		\begin{equation}
		    \ID\ \coloneqq\ \sfM_0\uline{\sfAut}_\scP\ =\ \sfAut_\scP\ \subseteq\ \big((\sfH^0)^{\rm op}\rtimes\sfD^0\big)\rtimes\sfDiff_U(M)~,
		\end{equation}
		i.e.~$\ID$ is the subset of elements satisfying~\eqref{eq:finite_dh}, which is a subgroup; the factors $\sfH^0$, $\sfD^0$, and $\sfDiff_U(M)$ themselves are not contained in $\ID$ in general. Moreover,
		\begin{equation}
			\IH\ \coloneqq\ \sfM_1\uline{\sfAut}_\scP\ \cong\ \sfH^1~,
		\end{equation}
		where the isomorphism is that of \cref{prop:finite_Aut}~\labelcref{prop:finite_Aut:ii}; by~\eqref{eq:psi_values}, \eqref{eq:def_h1}, and the Peiffer identity, the multiplication in $\IH$ is pointwise, $(h^1h'^1)_a=h^1_a h'^1_a$. Recall from \cref{ssec:MooreDK} that the action of $\sfM_0\uline{\sfAut}_\scP$ on $\sfM_1\uline{\sfAut}_\scP$ in the Moore complex is conjugation by $\sfd^\Delta_0(\sfM_0\uline{\sfAut}_\scP)$, and that $\sfd^\Delta_0g$ for $g\in\sfM_0\uline{\sfAut}_\scP$ is constant in $u$.

		\begin{proposition}\label{prop:crossed_moduleAut}
			The Moore complex of $\uline{\sfAut}_\scP$ carries the structure of a crossed module of Lie groups $(\IH\xrightarrow{~\sff^\Delta_1~}\ID,\acton)$ with $\sff^\Delta_1$ given by~\eqref{eq:chain_map} and with the action of $g=(\Phi,d^0,h^0)\in\ID$ on $h^1\in\IH$ given by
			\begin{equation}\label{eq:action_D_on_H}
				(g\acton h^1)_{\Phi(a)}(\Phi(x))\ =\ d^0_a(x)\acton h^1_a(x)~.
			\end{equation}
			In particular, the action of $(\Phi,d^0,h^0)$ depends only on $(\Phi,d^0)$: the component $d^0$ acts pointwise via the action $\acton$ of the crossed module $(\sfH\xrightarrow{~\sft~}\sfD,\acton)$, and $\Phi$ acts by pullbacks.
		\end{proposition}

		\begin{proof}
			This is a special case of~\cite{Conduche:1984:155}, see also~\cite{Carrasco:1991:195-235}. Formula~\eqref{eq:action_D_on_H} follows by evaluating the conjugate $(\sfd^\Delta_0g)\psi(\sfd^\Delta_0g)^{-1}$, computed using~\eqref{eq:Aut_product}, at the simplex $((x,a,a),(0,1))$, using
			\begin{equation}
				(\sfd^\Delta_0g)\big((x,a,a),(0,1)\big)\ =\ (\unit,d^0_a(x))
				\eand
				\psi\big((x,a,a),(0,1)\big)\ =\ \big(h^1_a(x)^{-1},\sft(h^1_a(x))\big)\,.
			\end{equation}
		\end{proof}

		\paragraph{Linearisation.}
		We denote the formal Lie algebras of $\ID=\sfAut_\scP$ and $\IH$, cf.~\cref{ssec:simplicial_Diff}, by $\frD=\fraut_\scP$ and $\frH$, respectively, and the Lie algebras of $\sfD$ and $\sfH$ by $\frd$ and $\frh$. The crossed module of Lie algebras $(\frH\rightarrow\frD,\acton)$ is the infinitesimal version of \cref{prop:crossed_moduleAut}. We expand
		\begin{equation}\label{eq:expansion}
			\begin{gathered}
				\Phi(x)\ =\ \sfid-X+\cdots~,~~~
				d^0_a(x)\ =\ \unit+A_a(x)+\cdots~,
				\\
				h^0_{ab}(x)\ =\ \unit+d_{ab}(x)\acton\Lambda_{ab}(x)+\cdots~,~~~
				h^1_a(x)\ =\ \unit+B_a(x)+\cdots~,
			\end{gathered}
		\end{equation}
		where $X$ is a vector field on $M$, $A_a$ is $\frd$-valued, and $\Lambda_{ab}$ and $B_a$ are $\frh$-valued. For maps $h$ into $\sfH$, we write $\nabla^X_ah\coloneqq X(h)+\left.\dder{t}\right|_{t=0}\exp(tA_a)\acton h$, so that $h\nabla^X_ah^{-1}$ and $h^{-1}\nabla^X_ah$ take values in $\frh$. Linearising~\eqref{eq:finite_dh}, cf.~the discussion of the ordinary case after~\eqref{eq:bis1}, we obtain the following.

		\begin{proposition}\label{prop:aut}
			The Lie algebra $\frD$ consists of triples $(X,A_a,\Lambda_{ab})$ satisfying
			\begin{subequations}
				\begin{equation}\label{eq:A}
					A_b\ =\ d_{ab}^{-1}A_ad_{ab}+d_{ab}^{-1}X(d_{ab})-\sft(\Lambda_{ab})
				\end{equation}
				on $U_{ab}$ and
				\begin{equation}\label{eq:a}
					\Lambda_{ac}\ =\ \Lambda_{bc}+d_{bc}^{-1}\acton\Lambda_{ab}-d_{ac}^{-1}\acton\big(h_{abc}\nabla^X_ah_{abc}^{-1}\big)
				\end{equation}
			\end{subequations}
			on $U_{abc}$. The Lie algebra $\frH$ consists of arbitrary smooth maps $B_a:U_a\rightarrow\frh$.
		\end{proposition}

		\begin{proof}
			Linearising~\eqref{eq:finite_d} gives~\eqref{eq:A} directly. Linearising~\eqref{eq:finite_h} gives
			\begin{equation}
				h_{abc}^{-1}(d_{ac}\acton\Lambda_{ac})h_{abc}-h_{abc}^{-1}\nabla^X_ah_{abc}\ =\ d_{ab}\acton\Lambda_{ab}+(d_{ab}d_{bc})\acton\Lambda_{bc}~.
			\end{equation}
			Using the Peiffer identity and~\eqref{eq:cocycle_d}, we have $h_{abc}^{-1}(d_{ac}\acton\Lambda_{ac})h_{abc}=(d_{ab}d_{bc})\acton\Lambda_{ac}$ and $(d_{ab}d_{bc})^{-1}\acton(h_{abc}^{-1}\nabla^X_ah_{abc})=-d_{ac}^{-1}\acton(h_{abc}\nabla^X_ah_{abc}^{-1})$, and~\eqref{eq:a} follows.
		\end{proof}

		\begin{proposition}\label{prop:dgLie}
			For a principal $2$-bundle, the hypercrossed complex $\uline{\fraut}^{\sfDK}_\scP$ is concentrated in degrees $-1$ and $0$, with $(\uline{\fraut}^{\sfDK}_\scP)_0=\frD$ and $(\uline{\fraut}^{\sfDK}_\scP)_{-1}=\frH$, i.e.~it is the crossed module of Lie algebras $(\frH\rightarrow\frD,\acton)$, which is the same as a differential graded Lie algebra concentrated in degrees $-1$ and $0$, cf.~\cref{ssec:MooreDK}. The differential is minus the linearisation of~\eqref{eq:chain_map},
			\begin{subequations}
				\begin{equation}\label{eq:differential_B}
					\mu_1(B)\ =\ \big(0,-\sft(B_a),B_b-d_{ab}^{-1}\acton B_a\big)\,,
				\end{equation}
				and the Lie brackets are given by the following semidirect-product-type formulas, together with the action of $\frD$ on $\frH$:
				\begin{equation}\label{eq:aut_brackets}
					\begin{aligned}
						\big[(X,A,\Lambda),(X',A',\Lambda')\big]\ &=\ \big([X,X'],X(A')-X'(A)+[A,A'],
						\\
						&\kern2cm X(\Lambda')-X'(\Lambda)+[\Lambda,\Lambda']+A_b\acton\Lambda'_{ab}-A'_b\acton\Lambda_{ab}\big)\,,
						\\
						\big[(X,A,\Lambda),B\big]\ &=\ X(B_a)+A_a\acton B_a~,
						\\
						[B,B']\ &=\ 0~,
					\end{aligned}
				\end{equation}
			\end{subequations}
			where vector fields act on maps by differentiation and all other brackets are pointwise. The last bracket vanishes for degree reasons.
		\end{proposition}

		\begin{proof}
			By~\eqref{eq:psi_values}, the group law of \cref{prop:crossed_moduleAut} linearises to the bracket $X(\hat\Lambda')-X'(\hat\Lambda)-[\hat\Lambda,\hat\Lambda']+A_a\acton\hat\Lambda'-A'_a\acton\hat\Lambda$ for $\hat\Lambda_{ab}\coloneqq d_{ab}\acton\Lambda_{ab}$. Rewriting this in terms of $\Lambda_{ab}$ using~\eqref{eq:A} and the Peiffer identity $\sft(\Lambda)\acton\Lambda'=[\Lambda,\Lambda']$ yields~\eqref{eq:aut_brackets}.

			Finally, $\mu_1(B)$ indeed lies in $\frD$, i.e.~it satisfies~\eqref{eq:A} and~\eqref{eq:a} with $X=0$: for~\eqref{eq:A}, this is $\sft(d_{ab}^{-1}\acton B_a)=d_{ab}^{-1}\sft(B_a)d_{ab}$, and for~\eqref{eq:a}, using $h_{abc}(\sft(B_a)\acton h_{abc}^{-1})=h_{abc}B_ah_{abc}^{-1}-B_a$, the relation reduces to
			\begin{equation}\label{eq:delta}
			d_{ac}^{-1}\acton(h_{abc}B_ah_{abc}^{-1})\ =\ (d_{ab}d_{bc})^{-1}\acton B_a~,
			\end{equation}
			which follows from~\eqref{eq:cocycle_d} and the Peiffer identity.
		\end{proof}

		\paragraph{Cohomology.}
		We now make \cref{thm:Atiyah_cohomology} explicit. For a principal $2$-bundle with structure crossed module $(\sfH\xrightarrow{~\sft~}\sfD,\acton)$, we have $H^0(\sfM\frg)=\frc\coloneqq\frd/\sft(\frh)$ and $H^{-1}(\sfM\frg)=\frk\coloneqq\ker(\sft:\frh\rightarrow\frd)$. Here, $\sft(\frh)$ is an ideal of $\frd$ that is invariant under $\sfD$, and $\frk$ is central in $\frh$ and invariant under $\sfD$; moreover, $\Ad_{\sft(h)}$ acts trivially on $\frc$, and $\sft(h)\acton Y=hYh^{-1}=Y$ for $Y\in\frk$, by the Peiffer identity. Hence, by~\eqref{eq:cocycle_d}, the maps $d_{ab}$ induce cocycles on $\frc$ and $\frk$. Since $i_c^*$ evaluates at the vertex $(x,c)$, \cref{prop:dgLie} and~\eqref{eq:A} show that $E_1$ is the vector bundle with fibre $\frk$ whose sections are collections $B_a:U_a\rightarrow\frk$ with $B_b=d_{ab}^{-1}\acton B_a$, and that $E_0$ is the vector bundle with fibre $\frc$ whose sections are collections $[A_a]:U_a\rightarrow\frc$ with $[A_b]=d_{ab}^{-1}[A_a]d_{ab}$. If $\sft(\sfH)$, which is always normal, is a closed subgroup of $\sfD$ with Lie algebra $\sft(\frh)$, the images of $d_{ab}$ in $\sfD/\sft(\sfH)$ form a \v Cech cocycle by~\eqref{eq:cocycle_d}, and~\eqref{eq:Atiyah_H0} is the sequence of sections of the Atiyah algebroid sequence of the corresponding principal $\sfD/\sft(\sfH)$-bundle: the map $(X,A_a,\Lambda_{ab})\mapsto(X,[A_a])$ is well defined on $H^0(\sfM\uline{\fraut}_\scP)$, since $\mu_1(B)$ has $\frd$-component $-\sft(B_a)$, and it is an isomorphism by the five lemma. Thus, the cohomology of the higher Atiyah sequence of a principal $2$-bundle consists of the Atiyah algebra of its truncation to an ordinary principal bundle in degree~$0$ and of the sections of the bundle of Abelian Lie algebras $E_1$ with fibre $\frk$ in degree~$-1$.

		\subsection{Connection and curvature}\label{ssec:connection}

		We determine the connection forms and the curvature of a higher connection on a principal $2$-bundle, and introduce the terminology for the various classes of higher connections, cf.~\cref{def:terminology2}.

		\paragraph{Connection forms.}
		We now make \cref{def:higher_connection} explicit for a principal $2$-bundle. Since $\uline{\frdiff}^{\sfQ}(\CechN{U})=\Gamma(TM)$ is concentrated in degree~$0$, cf.~\cref{prop:diff_Cech}, and $\uline{\fraut}^{\sfQ}_\scP$ is concentrated in degrees $-1$ and $0$, a higher connection consists of $\sfs_1$ and $\sfs_2$ only. By $\scC^\infty(M)$-multilinearity, they are of the form
		\begin{equation}
			\sfs_1(X)\ =\ \big(X,\bmA_a(X),\bmLambda_{ab}(X)\big)
			\eand
			\sfs_2(X,Y)\ =\ \bmB_a(X,Y)
		\end{equation}
		with local differential forms $\bmA_a\in\Omega^1(U_a,\frd)$, $\bmLambda_{ab}\in\Omega^1(U_{ab},\frh)$, and $\bmB_a\in\Omega^2(U_a,\frh)$. In accordance with the convention of \cref{ssec:local_ordinary}, $\bmA_a(X)=A_a$ and $\bmLambda_{ab}(X)=\Lambda_{ab}$ are the components of the element $\sfs_1(X)=(X,A_a,\Lambda_{ab})$ of $\frD$ in the notation of \cref{prop:aut}, and $\bmB_a(X,Y)=B_a$ is the element $\sfs_2(X,Y)$ of $\frH$. In the notation of~\eqref{eq:connection_form}, the connection form is thus $\caA=(\caA_1,\caA_2)$ with $\caA_1=(\bmA_a,\bmLambda_{ab})$ and $\caA_2=\bmB_a$, which we also write as $\caA=(\bmA,\bmLambda)+\bmB$. Since $\sfs_1(X)\in\frD$ for all $X$, \cref{prop:aut} yields the gluing conditions for $\bmA$ and $\bmLambda$, with $X(d_{ab})=(\rmd d_{ab})(X)$.

		\begin{proposition}\label{prop:gauge_tr}
			The local forms of a higher connection on a principal $2$-bundle satisfy
			\begin{subequations}\label{eq:gauge_tr}
				\begin{align}
					\bmA_b\ &=\ d_{ab}^{-1}\bmA_ad_{ab}+d_{ab}^{-1}\rmd d_{ab}-\sft(\bmLambda_{ab})
					\eon
					U_{ab}~,\label{eq:gauge_tr_A}
					\\
					\bmLambda_{ac}\ &=\ \bmLambda_{bc}+d_{bc}^{-1}\acton\bmLambda_{ab}-d_{ac}^{-1}\acton\big(h_{abc}\nabla_ah_{abc}^{-1}\big)
					\eon
					U_{abc}~,\label{eq:gauge_tr_a}
				\end{align}
			\end{subequations}
			where $\nabla_a\coloneqq\rmd+\bmA_a\acton$, whilst no gluing condition is imposed on $\bmB_a$ by the splitting itself. These are the gluing relations of~\cite{Saemann:2013pca}.
		\end{proposition}
		\noindent In the following, we use
		\begin{equation}\label{eq:nabla_prime}
			\bmA'_b\ \coloneqq\ \bmA_b+\sft(\bmLambda_{ab})\ =\ d_{ab}^{-1}\bmA_ad_{ab}+d_{ab}^{-1}\rmd d_{ab}
			\eand
			\nabla'_b\ \coloneqq\ \rmd+\bmA'_b\acton\ =\ \nabla_b+\sft(\bmLambda_{ab})\acton~,
		\end{equation}
		so that $d_{ab}^{-1}\acton(\nabla_a\bmY)=\nabla'_b(d_{ab}^{-1}\acton\bmY)$ for all differential forms $\bmY$ on $U_{ab}$ with values in a representation of $\sfD$.

		\paragraph{Curvatures.}
		By \cref{def:curvature}, cf.~\eqref{eq:curvatureKi}, the curvature of $\sfs=(\sfs_1,\sfs_2)$ consists of $\caK_2$ and $\caK_3$, given by
		\begin{equation}\label{eq:curvatures_def}
			\begin{aligned}
				\caK_2(X,Y)\ &\coloneqq\ [\sfs_1(X),\sfs_1(Y)]+\mu_1(\sfs_2(X,Y))-\sfs_1([X,Y])~,
				\\
				\caK_3(X,Y,Z)\ &\coloneqq\ -\sum_{\text{cycl}}\big([\sfs_1(X),\sfs_2(Y,Z)]-\sfs_2([X,Y],Z)\big)\,.
			\end{aligned}
		\end{equation}
		Using~\eqref{eq:differential_B} and~\eqref{eq:aut_brackets}, and identifying multilinear maps with forms as in~\eqref{eq:map_form}, which absorbs the minus sign in $\caK_3$, cf.~\cref{tab:signs}, a short computation gives $\caK_2=(0,\bmF_a,\bmK_{ab})$ and $\caK_3=\bmH_a$, where
		\begin{subequations}\label{eq:curvatures}
			\begin{align}
				\bmF_a\ &\coloneqq\ \rmd\bmA_a+\tfrac12[\bmA_a,\bmA_a]-\sft(\bmB_a)~,\label{eq:F}
				\\
				\bmK_{ab}\ &\coloneqq\ \nabla_b\bmLambda_{ab}+\tfrac12[\bmLambda_{ab},\bmLambda_{ab}]+\bmB_b-d_{ab}^{-1}\acton\bmB_a~,\label{eq:kappa}
				\\
				\bmH_a\ &\coloneqq\ \rmd\bmB_a+\bmA_a\acton\bmB_a~.\label{eq:H}
			\end{align}
		\end{subequations}
		Here, $\bmF$ is the $\frd$-valued $2$-form curvature, usually called the \uline{fake curvature}, and $\bmH$ is the $\frh$-valued \uline{$3$-form curvature}, cf.~\cite{Saemann:2013pca}. Note that $\bmLambda$ does not enter $\bmH$, since $\sfH^0$ acts trivially on $\IH$, cf.~\cref{prop:crossed_moduleAut}. We use the following terminology throughout.

		\begin{definition}\label{def:terminology2}
			Let $\sfs$ be a higher connection on a principal $2$-bundle with curvature components $\bmF_a$, $\bmK_{ab}$, and $\bmH_a$ as in~\eqref{eq:curvatures}.
			\begin{enumerate}
				\item\label{def:terminology2:i} The \uline{patch curvatures} of $\sfs$ are the fake curvature $\bmF_a$ and the $3$-form curvature $\bmH_a$, and its \uline{overlap curvature} is $\bmK_{ab}$.
				\item\label{def:terminology2:ii} The higher connection $\sfs$ is \uline{fake-flat} if $\bmF_a=0$, and \uline{flat} if $\bmF_a=0$, $\bmK_{ab}=0$, and $\bmH_a=0$, i.e.~if $\caK=0$.
				\item\label{def:terminology2:iii} The higher connection $\sfs$ is \uline{unadjusted} if its overlap curvature vanishes, $\bmK_{ab}=0$.
				\item\label{def:terminology2:iv} Given an adjustment $\kappa$, cf.~\cref{def:adjustment} below, the higher connection $\sfs$ is \uline{adjusted} if $\bmK_{ab}=\kappa(d_{ab}^{-1},\bmF_a)$, cf.~\cref{thm:adjusted}.
			\end{enumerate}
		\end{definition}

		\noindent Formally, unadjusted connections are the case $\kappa=0$ of adjusted ones; however, $\kappa=0$ satisfies the first relation in~\eqref{eq:adjustment} only if $h(V\acton h^{-1})=0$ for all $h\in\sfH$ and $V\in\frd$, which is reflected in the consistency condition~\eqref{eq:Rist_consistency}.

		\begin{remark}\label{rem:ACJ-delta}
			The $\bmLambda_{ab}$-dependent part $\nabla_b\bmLambda_{ab}+\tfrac12[\bmLambda_{ab},\bmLambda_{ab}]$ of $\bmK_{ab}$ has a geometric meaning in the bundle gerbe description of~\cite{Aschieri:2003mw}: there, the local transition data on double overlaps are bibundles, the $\bmLambda_{ab}$ correspond to the local $1$-forms of $2$-connections on these bibundles, and this expression corresponds to the local form of their $2$-curvature. Moreover, $\bmK_{ab}$ itself corresponds to the $2$-form $\delta_{\alpha\beta}$ of~\cite{Aschieri:2003mw}, which measures the failure of the curvature of the bibundle connections to be given by the difference of the curvings and which is subject to a relation on triple overlaps analogous to~\eqref{eq:curvature_gluing}, cf.~also~\cite{Breen:math0106083}. As observed in~\cite{Aschieri:2003mw}, $\delta_{\alpha\beta}$ cannot, in general, be set to zero in the non-Abelian case.
		\end{remark}

		\paragraph{Bianchi identities.}
		With $\nabla_a$ as in \cref{prop:gauge_tr}, where $\bmA_a$ acts on $\frd$-valued forms by the adjoint action, the curvatures~\eqref{eq:curvatures} satisfy
		\begin{equation}\label{eq:Bianchi2}
			\nabla_a\bmF_a\ =\ -\sft(\bmH_a)
			\eand
			\nabla_a\bmH_a\ =\ \bmF_a\acton\bmB_a~.
		\end{equation}
		The first identity follows from the Bianchi identity of $\rmd\bmA_a+\tfrac12[\bmA_a,\bmA_a]$ and the equivariance of $\sft$, the second from $\nabla_a\nabla_a=(\rmd\bmA_a+\tfrac12[\bmA_a,\bmA_a])\acton$ and the Peiffer identity $\sft(\bmB_a)\acton\bmB_a=[\bmB_a,\bmB_a]$, which vanishes since $\bmB_a$ has even form degree. Conceptually, \eqref{eq:Bianchi2} consists of the patch components of the Bianchi identity~\eqref{eq:Bianchi_general}.

		\paragraph{Gluing of curvatures.}
		Since $\caK_2(X,Y)$ is an element of $\frD$ with vanishing vector field component, $(\bmF,\bmK)$ satisfies~\eqref{eq:A} and~\eqref{eq:a} with $X=0$, $A_a$ replaced by $\bmF_a$, and $\Lambda_{ab}$ replaced by $\bmK_{ab}$,
		\begin{equation}\label{eq:curvature_gluing}
			\begin{aligned}
				\bmF_b\ &=\ d_{ab}^{-1}\bmF_ad_{ab}-\sft(\bmK_{ab})~,
				\\
				\bmK_{ac}\ &=\ \bmK_{bc}+d_{bc}^{-1}\acton\bmK_{ab}-d_{ac}^{-1}\acton\big(h_{abc}(\bmF_a\acton h_{abc}^{-1})\big)\,,
			\end{aligned}
		\end{equation}
		where $h(\bmF_a\acton h^{-1})$ denotes the infinitesimal action as in~\eqref{eq:a}. Moreover, on double overlaps, \eqref{eq:gauge_tr_A}, \eqref{eq:kappa}, and the Peiffer identity imply
		\begin{equation}\label{eq:H_gluing}
			\bmH_b\ =\ d_{ab}^{-1}\acton\bmH_a-\bmF_b\acton\bmLambda_{ab}+\nabla_b\bmK_{ab}+[\bmLambda_{ab},\bmK_{ab}]~,
		\end{equation}
		where all wedge products are taken in the order written. To derive~\eqref{eq:H_gluing}, we first note that $d_{ab}^{-1}\acton\bmH_a=\nabla'_b(d_{ab}^{-1}\acton\bmB_a)$ by~\eqref{eq:nabla_prime}. We then insert $d_{ab}^{-1}\acton\bmB_a=\bmB_b+\nabla_b\bmLambda_{ab}+\tfrac12[\bmLambda_{ab},\bmLambda_{ab}]-\bmK_{ab}$, and use $\sft(\bmLambda_{ab})\acton(-)=[\bmLambda_{ab},-]$, the Jacobi identity, and $\sft(\bmB_b)\acton\bmLambda_{ab}=-[\bmLambda_{ab},\bmB_b]$.

		\paragraph{Unadjusted and filled connections.}
		For a general higher connection, the $2$-form $\bmK_{ab}$ is an additional datum, subject to~\eqref{eq:curvature_gluing}, cf.~\cref{rem:ACJ-delta}. In order to obtain concrete gluing relations for $\bmB_a$, we can choose to fix this datum. One interesting choice will be the adjusted connections of~\cite{Saemann:2017zpd,Saemann:2019dsl,Kim:2019owc,Rist:2022hci} discussed below in \cref{ssec:adjusted}. A simpler one is to set $\bmK_{ab}=0$.
		This choice gives the unadjusted connections of \cref{def:terminology2}~\labelcref{def:terminology2:iii}, for which we obtain the following gluing conditions of $\bmB_a$ and $\bmH_a$,
		\begin{equation}\label{eq:unadjusted_trafos}
			\begin{aligned}
				\bmB_b\ &=\ d_{ab}^{-1}\acton\bmB_a-\nabla_b\bmLambda_{ab}-\tfrac12[\bmLambda_{ab},\bmLambda_{ab}]~,
				\\
				\bmH_b\ &=\ d_{ab}^{-1}\acton\bmH_a-\bmF_b\acton\bmLambda_{ab}~.
			\end{aligned}
		\end{equation}
		These are the usual gluing conditions as found, e.g., in~\cite{Saemann:2012uq,Saemann:2013pca}.

		\begin{theorem}\label{thm:filled2}
			A higher connection on a principal $2$-bundle is filled in the sense of \cref{def:filled} if and only if it is unadjusted and fake-flat, i.e.~$\bmK_{ab}=0$ and $\bmF_a=0$.
		\end{theorem}

		\begin{proof}
			Here, $n=2$, and so a higher connection is filled if and only if $\caK_2=(0,\bmF_a,\bmK_{ab})$ vanishes.
		\end{proof}

		By \cref{thm:filled}~\labelcref{thm:filled:iii} with $n=2$, the $3$-form curvature of a filled connection satisfies
		\begin{equation}
			\sft(\bmH_a)\ =\ 0~,~~~
			\bmH_b\ =\ d_{ab}^{-1}\acton\bmH_a~,
			\eand
			\nabla_a\bmH_a\ =\ 0~,
		\end{equation}
		i.e.~it takes values in $\ker(\sft:\frh\rightarrow\frd)$, glues covariantly, and is covariantly closed with respect to the fake-flat connection given on the patches by $\rmd+\bmA_a\acton$; these relations also follow directly from~\eqref{eq:Bianchi2}, \eqref{eq:unadjusted_trafos}, and $\bmF_a=0$.

		In terms of the infinitesimal bigons of \cref{ssec:bigons}, cf.~\cref{prop:bigon_K2} and~\eqref{eq:bigon_failure}, $\bmF_a=0$ means that $\rmd\bmA_a+\tfrac12[\bmA_a,\bmA_a]=\sft(\bmB_a)$, cf.~\eqref{eq:F}: the curvature of $\bmA_a$ need not vanish, but it is absorbed by the homotopy $\bmB_a$. The condition $\bmK_{ab}=0$ means that these homotopies agree on overlaps, and what remains is the $3$-form curvature $\bmH_a$, which measures whether the bigons fit together around infinitesimal cubes, cf.~\cref{ssec:bigons}. Thus, filled connections reproduce the familiar picture of non-Abelian $2$-connections~\cite{Baez:0511710,Schreiber:2008aa}, in which fake flatness is required for the consistency of parallel transport and the $2$-form potentials glue as in~\eqref{eq:unadjusted_trafos}. Here, both conditions arise from the single requirement of filling infinitesimal bigons, cf.~\cref{def:filled}: fake flatness is its component on the \uline{patch diagonal}, i.e.~at the simplicial simplices $((x,a,\ldots,a),u)$, and the gluing relation of the $2$-form potentials is its component in the \v Cech direction.

		\paragraph{Filling only in the \v Cech direction.}
		For a principal $2$-bundle, the two components of $\caK_2=(0,\bmF_a,\bmK_{ab})$ live on different simplicial simplices: $\bmF_a$ is the value at the vertices $(x,a)$, and $\bmK_{ab}$ is the non-degenerate part of the value at the edges $(x,a,b)$. One may therefore require the candidate bigons of \cref{ssec:bigons} to be filled only in the \v Cech direction, i.e.~require $c_\sfs$ and $\sff^\Delta_1\beta_{\sfs_2}$ to agree only up to an $R_2$-point whose values on all simplicial simplices of positive \v Cech degree are degenerate, i.e.~lie in the images of the degeneracy maps of $\scG$. By~\eqref{eq:bigon_failure} and~\eqref{eq:psi_values}, this is equivalent to
		\begin{equation}
			\caK_2\ \in\ I_0\ \coloneqq\ \big\{(0,\alpha_a,0)\big\}\ \subseteq\ \frgauge_\scP~,
		\end{equation}
		i.e.~to $\bmK_{ab}=0$, and so the higher connections whose bigons are filled in the \v Cech direction are precisely the unadjusted connections. In contrast to the definition of general filled connections, this is not a natural condition, and fake flatness reappears as an obstruction in two ways:
		\begin{enumerate}
			\item By~\eqref{eq:a} with $X=0$ and $\Lambda=0$, an element $(0,\alpha_a,0)$ lies in $\frD$ only if $d_{ac}^{-1}\acton(h_{abc}(\alpha_a\acton h_{abc}^{-1}))=0$. Hence, bigons can be filled in the \v Cech direction only if the fake curvature satisfies
				\begin{equation}\label{eq:Rist_consistency}
					d_{ac}^{-1}\acton\big(h_{abc}(\bmF_a\acton h_{abc}^{-1})\big)\ =\ 0~,
				\end{equation}
				which is the second relation in~\eqref{eq:curvature_gluing} for $\bmK=0$ and the consistency condition of~\cite{Rist:2022hci}.
			\item $I_0$ is not stable under the bracket with $\frgauge_\scP$: by~\eqref{eq:aut_brackets},
			\begin{equation}
				\big[(0,\alpha',0),(0,\alpha,\lambda)\big]\ =\ \big(0,[\alpha',\alpha],\alpha'_b\acton\lambda_{ab}\big)\,,
			\end{equation}
			and for $\alpha'=\bmF$, this is the term $\bmF_b\acton\lambda_{ab}$ in the variation~\eqref{eq:gauge2_curvatures} of $\bmK_{ab}$, which is responsible for \cref{thm:kappa_gauge}~\labelcref{thm:kappa_gauge:ii}.
		\end{enumerate}
		Both obstructions disappear if $\bmF$ acts trivially on $\frh$, in particular if $\bmF=0$, i.e.~if the bigons are filled also on the patch diagonal, returning us essentially to the case of filled connections.

		\subsection{Gauge and higher gauge transformations}\label{ssec:gauge2}

		We make the gauge and higher gauge transformations explicit, cf.~\cref{prop:gauge2,prop:higher_gauge2}, and show that the overlap curvature is not an artefact of the gauge freedom and that unadjusted connections are closed under gauge transformations only if the fake curvature acts trivially on $\frh$ on overlaps, cf.~\cref{thm:kappa_gauge}.

		\paragraph{Gauge parameters.}
		Since $\uline{\frgauge}^{\sfQ}_\scP$ is concentrated in degrees $-1$ and $0$, a gauge parameter, cf.~\cref{def:gauge}, consists of $\caX_0=(0,\alpha_a,\lambda_{ab})\in\frD$ and $\caX_1(X)=-\bmtheta_a(X)\in\frH$, with the sign of~\eqref{eq:map_form}, cf.~\cref{tab:signs}. By \cref{prop:aut} with $X=0$, the $\frd$-valued functions $\alpha_a$ and the $\frh$-valued functions $\lambda_{ab}$ are subject to
		\begin{equation}\label{eq:gauge_parameters}
			\alpha_b\ =\ d_{ab}^{-1}\alpha_ad_{ab}-\sft(\lambda_{ab})
			\eand
			\lambda_{ac}\ =\ \lambda_{bc}+d_{bc}^{-1}\acton\lambda_{ab}-d_{ac}^{-1}\acton\big(h_{abc}(\alpha_a\acton h_{abc}^{-1})\big)
		\end{equation}
		on $U_{ab}$ and $U_{abc}$, respectively, whilst the $\bmtheta_a\in\Omega^1(U_a,\frh)$ are arbitrary. The parameters $\alpha_a$ and $\lambda_{ab}$ are the infinitesimal versions of the $0$-form gauge parameters of~\cite{Breen:math0106083,Aschieri:2003mw,Saemann:2013pca}, and $\bmtheta_a$ is the $1$-form gauge parameter.

		\begin{proposition}\label{prop:gauge2}
			\begin{enumerate}
				\item\label{prop:gauge2:i} The infinitesimal gauge transformation~\eqref{eq:gauge_general} of a higher connection $(\bmA_a,\bmLambda_{ab},\bmB_a)$ on a principal $2$-bundle with parameter $(\alpha_a,\lambda_{ab},\bmtheta_a)$ is
				\begin{subequations}\label{eq:gauge2}
					\begin{align}
						\delta\bmA_a\ &=\ \nabla_a\alpha_a+\sft(\bmtheta_a)~,\label{eq:gauge2_A}
						\\
						\delta\bmLambda_{ab}\ &=\ \nabla_b\lambda_{ab}+[\bmLambda_{ab},\lambda_{ab}]-\alpha_b\acton\bmLambda_{ab}+d_{ab}^{-1}\acton\bmtheta_a-\bmtheta_b~,\label{eq:gauge2_Lambda}
						\\
						\delta\bmB_a\ &=\ \nabla_a\bmtheta_a-\alpha_a\acton\bmB_a~,\label{eq:gauge2_B}
					\end{align}
				\end{subequations}
				with $\nabla_a$ as in \cref{prop:gauge_tr}, acting by the adjoint action on $\frd$-valued forms.
				\item\label{prop:gauge2:ii} The curvatures~\eqref{eq:curvatures} transform as
				\begin{equation}\label{eq:gauge2_curvatures}
					\begin{gathered}
						\delta\bmF_a\ =\ [\bmF_a,\alpha_a]~,~~~
						\delta\bmH_a\ =\ \bmF_a\acton\bmtheta_a-\alpha_a\acton\bmH_a~,
						\\
						\delta\bmK_{ab}\ =\ [\bmK_{ab},\lambda_{ab}]+\bmF_b\acton\lambda_{ab}-\alpha_b\acton\bmK_{ab}~.
					\end{gathered}
				\end{equation}
				\item\label{prop:gauge2:iii} The commutator of two gauge parameters is
				\begin{equation}
					\begin{aligned}
						\big[(\alpha,\lambda,\bmtheta),(\alpha',\lambda',\bmtheta')\big]\ =\ \big(&[\alpha_a,\alpha'_a],[\lambda_{ab},\lambda'_{ab}]+\alpha_b\acton\lambda'_{ab}-\alpha'_b\acton\lambda_{ab},
						\\
						&\alpha_a\acton\bmtheta'_a-\alpha'_a\acton\bmtheta_a\big)\,.
					\end{aligned}
				\end{equation}
			\end{enumerate}
		\end{proposition}

		\begin{proof}
			By \cref{thm:gauge_general}~\labelcref{thm:gauge_general:iv}, with $\caA=(\bmA,\bmLambda)+\bmB$ and $\caX=(\alpha,\lambda)+\bmtheta$, we have $\delta\caA=\rmd\caX+\mu_1(\caX)+[\caA,\caX]$. By~\eqref{eq:differential_B} and the sign for $1$-forms in~\eqref{eq:form_signs}, $\mu_1(\bmtheta)=(0,\sft(\bmtheta_a),d_{ab}^{-1}\acton\bmtheta_a-\bmtheta_b)$, and by~\eqref{eq:aut_brackets}, $[(\bmA,\bmLambda),(\alpha,\lambda)]=([\bmA_a,\alpha_a],[\bmLambda_{ab},\lambda_{ab}]+\bmA_b\acton\lambda_{ab}-\alpha_b\acton\bmLambda_{ab})$, $[(\bmA,\bmLambda),\bmtheta]=\bmA_a\acton\bmtheta_a$, and $[\bmB,\alpha]=-\alpha_a\acton\bmB_a$; the bracket $[\bmB,\bmtheta]$ has degree~$-2$ and vanishes. This gives~\labelcref{prop:gauge2:i}. Part~\labelcref{prop:gauge2:ii} follows in the same way from \cref{thm:gauge_general}~\labelcref{thm:gauge_general:ii} with $\caK=(\bmF,\bmK)+\bmH$; alternatively, it can be verified directly from~\eqref{eq:curvatures} and~\eqref{eq:gauge2} using the Peiffer identity in crossed modules of Lie algebras. Part~\labelcref{prop:gauge2:iii} follows from~\eqref{eq:aut_brackets} and the sign rule for brackets in \cref{thm:curvature_local}, which yields the term $-\alpha'_a\acton\bmtheta_a$.
		\end{proof}

		The transformations~\eqref{eq:gauge2_A} and~\eqref{eq:gauge2_B} of $\bmA_a$ and $\bmB_a$ are the infinitesimal versions of the familiar gauge transformations of $2$-connections, cf.~\cite{Schreiber:2008aa,Saemann:2013pca}. Note that, by~\eqref{eq:gauge2_curvatures}, the $3$-form curvature is gauge covariant only up to the term $\bmF_a\acton\bmtheta_a$, and by \cref{prop:higher_gauge2}~\labelcref{prop:higher_gauge2:i} below, the gauge-for-gauge transformations act by the fake curvature. Both are well-known features of non-Abelian higher gauge theory that are usually removed by imposing fake flatness, $\bmF_a=0$, cf.~\cite{Baez:0511710,Baez:2010ya,Saemann:2017zpd}.

		\paragraph{Higher gauge transformations.}
		Correspondingly, the higher gauge parameters of \cref{def:higher_gauge} are of order~$1$ only: an element $\caY\in\frG_{-1}$ consists of its component of arity~$0$, i.e.~of arbitrary smooth maps $\beta_a:U_a\rightarrow\frh$, since a component of arity~$j\geq1$ would have degree~$-1-j$. The following proposition collects the resulting formulas.

		\begin{proposition}\label{prop:higher_gauge2}
			\begin{enumerate}
				\item\label{prop:higher_gauge2:i} The higher gauge transformation~\eqref{eq:higher_gauge} with parameter $\beta=(\beta_a)$ acts on gauge parameters by
				\begin{equation}\label{eq:higher_gauge2}
					\alpha_a\ \mapsto\ \alpha_a-\sft(\beta_a)~,~~~
					\lambda_{ab}\ \mapsto\ \lambda_{ab}+\beta_b-d_{ab}^{-1}\acton\beta_a~,~~~
					\bmtheta_a\ \mapsto\ \bmtheta_a+\nabla_a\beta_a~,
				\end{equation}
				and the shifted parameters again satisfy~\eqref{eq:gauge_parameters}. In particular, the gauge-for-gauge parameter $\caX_\beta=\nabla^\sfs\beta$ of \cref{thm:higher_gauge_gluing} is the shift of $\caX=0$,
					\begin{equation}\label{eq:gauge_for_gauge}
						(\alpha_a,\lambda_{ab},\bmtheta_a)\ =\ \big({-\sft(\beta_a)},\beta_b-d_{ab}^{-1}\acton\beta_a,\nabla_a\beta_a\big)\,.
					\end{equation}
					The corresponding change of the gauge transformation of the higher connection is $\delta\bmA_a=0$, $\delta\bmLambda_{ab}=0$, and $\delta\bmB_a=\bmF_a\acton\beta_a$; in particular, it vanishes if and only if $\bmF_a\acton\beta_a=0$, e.g.~for fake-flat higher connections.
				\item\label{prop:higher_gauge2:ii} Gauge transformations act on higher gauge parameters by $\delta\beta_a=-\alpha_a\acton\beta_a$, and the shift~\eqref{eq:higher_gauge2} is gauge covariant: under a gauge transformation with parameter $(\alpha,\lambda,\bmtheta)$, the triple $(-\sft(\beta_a),\beta_b-d_{ab}^{-1}\acton\beta_a,\nabla_a\beta_a)$ transforms by the commutator of \cref{prop:gauge2}~\labelcref{prop:gauge2:iii} with $(\alpha,\lambda,\bmtheta)$.
				\item\label{prop:higher_gauge2:iii} The arity-$0$ part $(-\sft(\beta_a),\beta_b-d_{ab}^{-1}\acton\beta_a)=\mu_1(\beta)$ of~\eqref{eq:higher_gauge2} is the linearisation of~\eqref{eq:chain_map} at $\Phi=\sfid$: an element $h^1_a$ of $\sfM_1\uline{\sfGauge}_\scP$ is a simplicial homotopy between the gauge transformation $(\sft(h^1_a),h^1_a(d_{ab}\acton h^1_b)^{-1})$ and the identity, and $\beta_a$ is its linearisation, $h^1_a=\unit+\beta_a+\cdots$, up to the sign of the Moore differential. Hence, the higher gauge parameters $\beta_a$ are the infinitesimal versions of the $2$-morphisms between \v Cech coboundaries of principal $2$-bundles~\cite{Breen:math0106083,Saemann:2013pca}.
			\end{enumerate}
		\end{proposition}

		\begin{proof}
			By \cref{thm:gauge_general}~\labelcref{thm:gauge_general:iv}, $\nabla^\sfs\beta$ is described by $\rmd\beta+\mu_1(\beta)+[\caA,\beta]$ with $\caA=(\bmA,\bmLambda)+\bmB$. By~\eqref{eq:differential_B}, $\mu_1(\beta)=(0,-\sft(\beta_a),\beta_b-d_{ab}^{-1}\acton\beta_a)$, by~\eqref{eq:aut_brackets}, $[(\bmA,\bmLambda),\beta]=\bmA_a\acton\beta_a$, and $[\bmB,\beta]$ vanishes for degree reasons. This gives~\eqref{eq:higher_gauge2} and~\eqref{eq:gauge_for_gauge}; the shifted parameters satisfy~\eqref{eq:gauge_parameters}, since $\nabla^\sfs\beta\in\frG_0$, cf.~also the proof of \cref{prop:dgLie}. The change of the gauge transformation is $[\caK,\beta]=\bmF_a\acton\beta_a$ by~\eqref{eq:higher_reducibility}. Alternatively, inserting~\eqref{eq:gauge_for_gauge} into~\eqref{eq:gauge2}, the variation of $\bmA_a$ vanishes by the equivariance of $\sft$, that of $\bmLambda_{ab}$ vanishes by~\eqref{eq:gauge_tr_A} and the Peiffer identity, and $\delta\bmB_a=\nabla_a\nabla_a\beta_a+\sft(\beta_a)\acton\bmB_a=\bmF_a\acton\beta_a$. For~\labelcref{prop:higher_gauge2:ii}, $[\caY,\caX]$ with $\caY=\beta$ and $\caX=(\alpha,\lambda)+\bmtheta$ gives $[\beta,(\alpha,\lambda)]=-\alpha_a\acton\beta_a$ by~\eqref{eq:aut_brackets}, whilst $[\beta,\bmtheta]$ has degree~$-2$ and vanishes. Part~\labelcref{prop:higher_gauge2:iii} follows from~\eqref{eq:chain_map} and \cref{prop:dgLie}.
		\end{proof}

		\paragraph{Overlap curvature is not a gauge artefact.}
		A natural question is whether the larger class of higher connections is an artefact of the gauge freedom, i.e.~whether every higher connection is gauge equivalent to an unadjusted one. The following theorem shows that this is not the case. Note that, for $\bmF=0$, the first relation in~\eqref{eq:curvature_gluing} implies $\sft(\bmK_{ab})=0$. Conversely, shifting $\bmB_a$ by $\ker\sft$-valued $2$-forms $\bmY_a$ leaves $\bmF_a$ unchanged and changes $\bmK_{ab}$ by $\bmY_b-d_{ab}^{-1}\acton\bmY_a$, cf.~\eqref{eq:kappa}, so that higher connections with $\bmF=0$ and $\bmK_{ab}\neq0$ exist provided that (i)~$\ker\sft\neq0$, (ii)~there is a higher connection with $\bmF=0$ at all, and (iii)~there are $a\neq b$ with $U_{ab}\neq\emptyset$ and $\dim M\geq2$: one chooses $\bmY_b$ supported in $U_b$ with $\bmY_b(x)\neq0$ at some $x\in U_{ab}$, and $\bmY_c=0$ for $c\neq b$.

		\begin{theorem}\label{thm:kappa_gauge}
			\begin{enumerate}
				\item\label{thm:kappa_gauge:i} The condition $\bmF_a=0$ is gauge invariant, and for fake-flat higher connections, $\delta\bmK_{ab}(x)$ is linear in $\bmK_{ab}(x)$ for each $x\in U_{ab}$. Hence, if $\bmK_{ab}(x)=0$ at some point of a gauge orbit of a fake-flat higher connection, then $\bmK_{ab}(x)=0$ on the entire gauge orbit. In particular, fake-flat higher connections with $\bmK_{ab}\neq0$ are not gauge equivalent to unadjusted connections.
				\item\label{thm:kappa_gauge:ii} Let $\bmK_{ab}=0$, and suppose that $\bmF_b(x)\acton Y\neq0$ for some $x\in U_{ab}$ with $a\neq b$ and some $Y\in\frh$. Then there is a gauge parameter $\caX$ of the form~\eqref{eq:gauge_for_gauge} with $\delta\bmK_{ab}(x)=\bmF_b(x)\acton Y$. Hence, the unadjusted connections are not closed under gauge transformations unless $\bmF_b(x)\acton Y=0$ for all $x\in U_{ab}$ with $a\neq b$ and all $Y\in\frh$.
			\end{enumerate}
		\end{theorem}

		\begin{proof}
			Part~\labelcref{thm:kappa_gauge:i} follows from~\eqref{eq:gauge2_curvatures}: for $\bmF_a=0$, $\bmK_{ab}$ transforms homogeneously, $\delta\bmK_{ab}=[\bmK_{ab},\lambda_{ab}]-\alpha_b\acton\bmK_{ab}$. That is, the variation of $\bmK_{ab}$ at $x$ depends linearly on $\bmK_{ab}(x)$, since $\alpha_b$ and $\lambda_{ab}$ are functions. Along a one-parameter family of gauge transformations, $\bmK_{ab}(t)(x)$ therefore solves a linear ordinary differential equation in the finite-dimensional vector space $\wedge^2T^*_xM\otimes\frh$, and so $\bmK_{ab}(t)(x)=T(t)\bmK_{ab}(0)(x)$ for an invertible linear map $T(t)$. For~\labelcref{thm:kappa_gauge:ii}, choose a smooth function $f$ with compact support on $U_b$ and $f=1$ near $x$, and put $\beta_b\coloneqq fY$ and $\beta_c\coloneqq0$ for $c\neq b$. Then $\lambda_{ab}=\beta_b$ near $x$, and~\eqref{eq:gauge2_curvatures} with $\bmK_{ab}=0$ gives $\delta\bmK_{ab}(x)=\bmF_b(x)\acton Y$. Equivalently, by \cref{prop:higher_gauge2}~\labelcref{prop:higher_gauge2:i}, $\delta\bmB_b=\bmF_b\acton\beta_b$ and $\delta\bmB_a=0$ near $x$.
		\end{proof}

		Thus, gauge transformations that are trivial up to curvature generate non-vanishing $\bmK_{ab}$ from $\bmK_{ab}=0$. This is the gauge-theoretic counterpart of the consistency condition~\eqref{eq:Rist_consistency} of~\cite{Rist:2022hci}. The class of all higher connections, by contrast, is closed under gauge transformations by \cref{thm:gauge_general}~\labelcref{thm:gauge_general:i}.

		\subsection{Adjusted connections}\label{ssec:adjusted}

		We show that adjusted connections are precisely the adjusted differential cocycles of~\cite{Rist:2022hci}, cf.~\cref{thm:adjusted}, and discuss their gauge transformations.

		\paragraph{Adjustments of crossed modules.}
		Special cases of adjustments were introduced in the form of Chern--Simons terms in~\cite{Sati:2008eg}, and the general notion is due to~\cite{Saemann:2017zpd,Saemann:2019dsl}, see also the review of related concepts in~\cite{Kim:2022opr}. Adjustments were then developed further, including the corresponding parallel transport, in~\cite{Kim:2019owc,Fischer:2024vak,Gagliardo:2025oio}, and studied from the perspective of bundle gerbes and classified for central crossed modules in~\cite{Waldorf:2604.24513,Ludewig:2510.19607}. We use the definition in the form of~\cite{Rist:2022hci}.
		\begin{definition}\label{def:adjustment}
			An \uline{adjustment} of the crossed module $(\sfH\xrightarrow{~\sft~}\sfD,\acton)$ is a smooth map $\kappa:\sfD\times\frd\rightarrow\frh$, linear in the second argument, such that
			\begin{equation}\label{eq:adjustment}
				\begin{aligned}
					\kappa(\sft(h),V)\ &=\ h(V\acton h^{-1})~,
					\\
					\kappa(d_2d_1,V)\ &=\ d_2\acton\kappa(d_1,V)+\kappa\big(d_2,d_1Vd_1^{-1}-\sft(\kappa(d_1,V))\big)
				\end{aligned}
			\end{equation}
			for all $h\in\sfH$, $d_{1,2}\in\sfD$, and $V\in\frd$. We denote its linearisation in the first argument by the same symbol; for forms, $\kappa(\bmA_a,\bmF_a)$ includes the wedge product.
		\end{definition}

		\paragraph{Adjusted differential cocycles.}
		The conventions of~\cite{Rist:2022hci}, indicated by a superscript RSW, are related to ours as in \cref{tab:conventions}. Then we have the following.
		\begin{theorem}\label{thm:adjusted}
			Let $\kappa$ be an adjustment of $(\sfH\xrightarrow{~\sft~}\sfD,\acton)$.
			\begin{enumerate}
				\item\label{thm:adjusted:i} A higher connection $(\bmA_a,\bmLambda_{ab},\bmB_a)$ on a principal $2$-bundle defines, together with the cocycle $(d_{ab},h_{abc})$, an \uline{adjusted differential cocycle} in the sense of~\cite{Rist:2022hci} if and only if
				\begin{subequations}
					\begin{equation}\label{eq:kappa_adjusted}
						\bmK_{ab}\ =\ \kappa(d_{ab}^{-1},\bmF_a)~.
					\end{equation}
					In this case, the \uline{adjusted $3$-form curvature}
					\begin{equation}\label{eq:H_adjusted}
						\bmH^{\rm adj}_a\ \coloneqq\ \bmH_a+\kappa(\bmA_a,\bmF_a)\ =\ \rmd\bmB_a+\bmA_a\acton\bmB_a+\kappa(\bmA_a,\bmF_a)
					\end{equation}
					glues as
					\begin{equation}\label{eq:H_adjusted_gluing}
						\bmH^{\rm adj}_b\ =\ d_{ab}^{-1}\acton\bmH^{\rm adj}_a-\kappa\big(d_{ab}^{-1},\sft(\bmH^{\rm adj}_a)\big)\,,
					\end{equation}
				\end{subequations}
				i.e.~the terms $-\bmF_b\acton\bmLambda_{ab}+\nabla_b\bmK_{ab}+[\bmLambda_{ab},\bmK_{ab}]$ in~\eqref{eq:H_gluing} are absorbed, and $\bmLambda_{ab}$ no longer appears.
				\item\label{thm:adjusted:ii} The prescription~\eqref{eq:kappa_adjusted} is consistent with~\eqref{eq:curvature_gluing}: for the cocycle $(d_{ab},h_{abc})$ and $\frd$-valued $2$-forms $\bmF_a$ on $U_a$, put
				\begin{equation}\label{eq:adj_consistency}
					\begin{aligned}
						\bmF_b'\ &\coloneqq\ d_{ab}^{-1}\bmF_ad_{ab}-\sft\big(\kappa(d_{ab}^{-1},\bmF_a)\big)\,;
						\\
						\text{then}~~~\kappa(d_{ac}^{-1},\bmF_a)\ &=\ \kappa(d_{bc}^{-1},\bmF'_b)+d_{bc}^{-1}\acton\kappa(d_{ab}^{-1},\bmF_a)-d_{ac}^{-1}\acton\big(h_{abc}(\bmF_a\acton h_{abc}^{-1})\big)\,.
					\end{aligned}
				\end{equation}
				Thus, for $\bmK_{ab}=\kappa(d_{ab}^{-1},\bmF_a)$, the first relation in~\eqref{eq:curvature_gluing} states $\bmF_b=\bmF'_b$, and the second one becomes~\eqref{eq:adj_consistency}.
			\end{enumerate}
		\end{theorem}

		\begin{proof}
			For \labelcref{thm:adjusted:i}, the cocycle conditions on $(d_{ab},h_{abc})$ and the gluing relations~\eqref{eq:gauge_tr} for $\bmA$ and $\bmLambda$ are those of~\cite{Rist:2022hci}, and the remaining relation there, $B^{\rm RSW}_b=d_{ab}^{-1}\acton B^{\rm RSW}_a+\nabla_b\bmLambda_{ab}+\tfrac12[\bmLambda_{ab},\bmLambda_{ab}]-\kappa(d_{ab}^{-1},\bmF_a)$, is~\eqref{eq:kappa_adjusted} by~\eqref{eq:kappa}. Our gluing relation~\eqref{eq:H_gluing} becomes, upon inserting~\eqref{eq:kappa_adjusted} and $\bmF_b=d_{ab}^{-1}\bmF_ad_{ab}-\sft(\bmK_{ab})$,
			\begin{equation}
				\bmH_b\ =\ d_{ab}^{-1}\acton\bmH_a-(d_{ab}^{-1}\bmF_ad_{ab})\acton\bmLambda_{ab}+\nabla_b\kappa(d_{ab}^{-1},\bmF_a)~,
			\end{equation}
			which is precisely the corresponding relation of~\cite{Rist:2022hci} in our conventions. There, it is shown, using further identities and the Bianchi identity~\eqref{eq:Bianchi2}, that this is equivalent to the gluing relation of the adjusted $3$-form curvature, which in our conventions is~\eqref{eq:H_adjusted_gluing}; alternatively, the latter follows as in the proof of \cref{thm:adjusted3}~\labelcref{thm:adjusted3:i} with $\kappa^{\rm adj}_2=\kappa^{\rm adj}_3=0$.

			For \labelcref{thm:adjusted:ii}, put $g\coloneqq d_{ab}^{-1}\sft(h_{abc})^{-1}$, so that $d_{ac}^{-1}=d_{bc}^{-1}g$ by~\eqref{eq:cocycle_d}. By the second relation in~\eqref{eq:adjustment}, $\kappa(d_{ac}^{-1},\bmF_a)=d_{bc}^{-1}\acton\kappa(g,\bmF_a)+\kappa(d_{bc}^{-1},g\bmF_ag^{-1}-\sft(\kappa(g,\bmF_a)))$. Applying the second relation once more, and then the first one, we find $\kappa(g,\bmF_a)=d_{ab}^{-1}\acton\big(h_{abc}^{-1}(\bmF_a\acton h_{abc})\big)+\kappa(d_{ab}^{-1},\bmF_a)$, where we have used that $\sft(h^{-1}(V\acton h))=\sft(h)^{-1}V\sft(h)-V$. The same identity yields $g\bmF_ag^{-1}-\sft(\kappa(g,\bmF_a))=\bmF'_b$, and~\eqref{eq:adj_consistency} follows using $d_{ac}^{-1}\acton(h(V\acton h^{-1}))=-(d_{ab}d_{bc})^{-1}\acton(h^{-1}(V\acton h))$, which is a consequence of~\eqref{eq:cocycle_d} and the Peiffer identity.
		\end{proof}

		\paragraph{Interpretation.}
		By~\eqref{eq:kappa}, prescribing $\bmK_{ab}$ is the same as prescribing the gluing law of the $2$-form potential $\bmB_a$. Unadjusted connections, $\bmK_{ab}=0$, and adjusted ones, $\bmK_{ab}=\kappa(d_{ab}^{-1},\bmF_a)$, are two such prescriptions. The latter is consistent with~\eqref{eq:curvature_gluing} for arbitrary $\bmF_a$ by \cref{thm:adjusted}~\labelcref{thm:adjusted:ii}, whereas the former imposes the consistency condition~\eqref{eq:Rist_consistency} of~\cite{Rist:2022hci}. Since $\kappa$ is linear in its second argument, filled connections, i.e.~fake-flat unadjusted ones, are adjusted for every adjustment.

		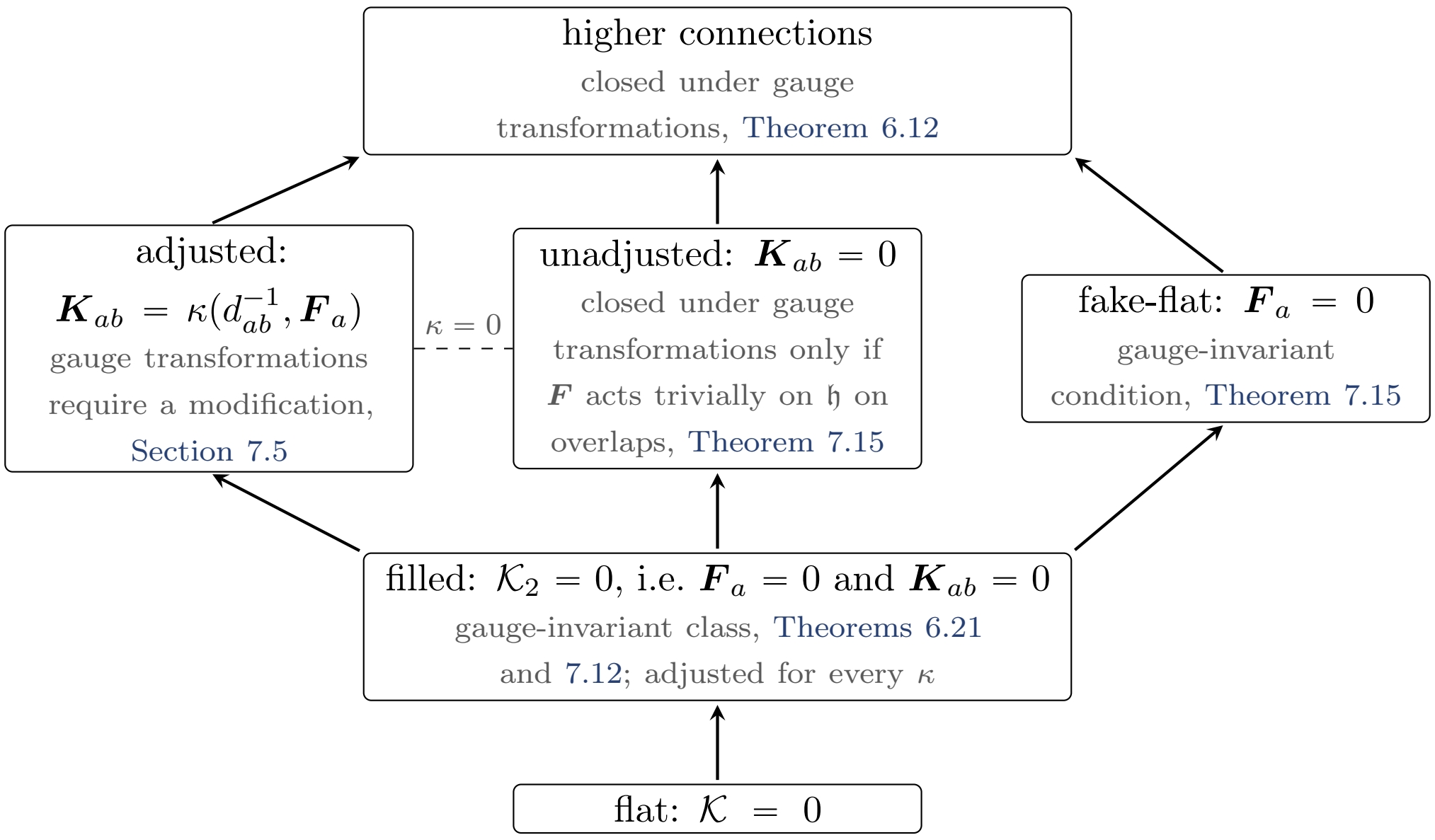
\begin{figure}[!htb]
			\centering
			\begin{tikzpicture}[
				box/.style={draw,rounded corners=2pt,align=center,inner sep=3pt,font=\small,execute at begin node={\hyphenpenalty=10000}},
				note/.style={font=\scriptsize,color=black!65},
				inc/.style={->,thick,shorten >=1pt,shorten <=1pt}
			]
				\newcommand{\gauge}[1]{\par{\scriptsize\color{black!65}#1\par}}
				\node[box,text width=6.4cm] (gen) at (0,4.7) {higher connections\gauge{closed under gauge transformations, \cref{thm:gauge_general}}};
				\node[box,text width=3.6cm] (adj) at (-4.75,2.2) {adjusted: $\bmK_{ab}=\kappa(d_{ab}^{-1},\bmF_a)$\gauge{gauge transformations require a modification, \cref{ssec:adjusted}}};
				\node[box,text width=3.6cm] (unadj) at (0,2.2) {unadjusted: $\bmK_{ab}=0$\gauge{closed under gauge transformations only if $\bmF$ acts trivially on $\frh$ on overlaps, \cref{thm:kappa_gauge}}};
				\node[box,text width=3.6cm] (ff) at (4.75,2.2) {fake-flat: $\bmF_a=0$\gauge{gauge-invariant condition, \cref{thm:kappa_gauge}}};
				\node[box,text width=6.4cm] (fill) at (0,-0.4) {filled: $\caK_2=0$, i.e.~$\bmF_a=0$ and $\bmK_{ab}=0$\gauge{gauge-invariant class, \cref{thm:filled,thm:filled2}; adjusted for every $\kappa$}};
				\node[box,text width=3.6cm] (flat) at (0,-2.1) {flat: $\caK=0$};
				\draw[inc] (adj.north) -- (gen.south west);
				\draw[inc] (unadj.north) -- (gen.south);
				\draw[inc] (ff.north) -- (gen.south east);
				\draw[inc] (fill.north west) -- (adj.south);
				\draw[inc] (fill.north) -- (unadj.south);
				\draw[inc] (fill.north east) -- (ff.south);
				\draw[inc] (flat.north) -- (fill.south);
				\draw[dashed] (adj.east) -- node[note,above] {$\kappa=0$} (unadj.west);
			\end{tikzpicture}
			\caption{Classes of higher connections on a principal $2$-bundle, cf.~\cref{def:terminology2}, where arrows denote inclusions, together with their behaviour under the gauge transformations of \cref{ssec:gauge2}. The adjusted connections depend on the choice of an adjustment $\kappa$, and the unadjusted ones are formally the case $\kappa=0$, which is, in general, not an adjustment. For principal $3$-bundles, the analogous classes are defined in \cref{def:terminology3}, where fake flatness includes $\bmH_a=0$ and filled connections additionally satisfy $\hat{\bmomega}_{ab}=0$, cf.~\cref{thm:filled3}; their behaviour under gauge transformations is described in \cref{thm:kappa_gauge3} and \cref{ssec:adjusted3}.}\label{fig:classes}
		\end{figure}

		\paragraph{Gauge transformations.}
		The gauge transformations of \cref{def:gauge} are determined by the differential graded Lie algebra $\uline{\fraut}^{\sfQ}_\scP$, which is built from the crossed module and the cocycle alone; they therefore cannot involve $\kappa$. Consequently, like unadjusted connections, cf.~\cref{thm:kappa_gauge}, adjusted connections are, in general, not preserved by them. Explicitly, let $(\bmA_a,\bmLambda_{ab},\bmB_a)$ be adjusted, and let $(\alpha_a,\lambda_{ab},\bmtheta_a)$ be a gauge parameter. Linearising the second relation in~\eqref{eq:adjustment} for the two factorisations of $d_{ab}^{-1}(\unit+\varepsilon\alpha_a)=(\unit+\varepsilon(\alpha_b+\sft(\lambda_{ab})))d_{ab}^{-1}$ with $\varepsilon^2=0$, cf.~\eqref{eq:gauge_parameters}, and using the linearisation $\kappa(\sft(Y),V)=-V\acton Y$ of the first relation, $\bmF_b=\bmF'_b$, and~\eqref{eq:gauge2_curvatures}, one finds
		\begin{subequations}
			\begin{equation}\label{eq:adjusted_discrepancy}
				\delta\kappa(d_{ab}^{-1},\bmF_a)-\delta\bmK_{ab}\ =\ -\kappa(\alpha_b,\bmF_b)+d_{ab}^{-1}\acton\kappa(\alpha_a,\bmF_a)-\kappa\big(d_{ab}^{-1},\sft(\kappa(\alpha_a,\bmF_a))\big)\,,
			\end{equation}
			which does not vanish in general; note that $\lambda_{ab}$ and $\bmtheta_a$ do not contribute. This discrepancy is compensated precisely by modifying the gauge transformation~\eqref{eq:gauge2_B} of the $2$-form potential to
			\begin{equation}\label{eq:adjusted_gauge_B}
				\delta^\kappa\bmB_a\ \coloneqq\ \nabla_a\bmtheta_a-\alpha_a\acton\bmB_a-\kappa(\alpha_a,\bmF_a)~,
			\end{equation}
		\end{subequations}
		leaving $\delta\bmA_a$ and $\delta\bmLambda_{ab}$ unchanged: the additional term changes $\delta\bmK_{ab}$ by $-\kappa(\alpha_b,\bmF_b)+d_{ab}^{-1}\acton\kappa(\alpha_a,\bmF_a)$ and $\delta\bmF_a$ by $\sft(\kappa(\alpha_a,\bmF_a))$, and hence $\delta\kappa(d_{ab}^{-1},\bmF_a)$ by $\kappa(d_{ab}^{-1},\sft(\kappa(\alpha_a,\bmF_a)))$. In our conventions, \eqref{eq:adjusted_gauge_B} is the linearisation of the adjusted gauge transformations of~\cite{Rist:2022hci}, cf.~also~\cite{Saemann:2019dsl,Kim:2019owc}. The additional term only changes $\bmB_a$, on which the splitting imposes no gluing condition, cf.~\cref{prop:gauge_tr}, and so the modified variation still yields higher connections; it is, however, not of the form~\eqref{eq:gauge_general}, since it depends on $\kappa$. On the image of $\sft$, the modification is not new: if $\alpha_a=\sft(Y_a)$ for $\frh$-valued functions $Y_a$, then $-\kappa(\alpha_a,\bmF_a)=\bmF_a\acton Y_a$, and so, by \cref{prop:higher_gauge2}~\labelcref{prop:higher_gauge2:i}, the modified transformation with parameter $\caX$ is the gauge transformation~\eqref{eq:gauge_general} with parameter $\caX+\nabla^\sfs Y$. Thus, the adjustment contains genuinely new information only on $\frd/\sft(\frh)$. An intrinsic origin of the adjusted gauge transformations is an open problem, cf.~the open questions in \cref{sec:intro}. For principal $3$-bundles, adjusted connections are discussed in \cref{ssec:adjusted3}.

		The relations between the classes of higher connections established in \cref{ssec:connection,ssec:gauge2,ssec:adjusted} are summarised in \cref{fig:classes}.

		\section{Connections on principal \texorpdfstring{$3$}{3}-bundles}\label{sec:3-bund}

		In this section, we repeat the analysis of \cref{sec:2-bund} for principal $3$-bundles. The results are parallel to those for principal $2$-bundles, one categorical level higher, cf.~\cref{def:terminology3,thm:filled3,thm:kappa_gauge3,thm:adjusted3}.

		Let $(\sfL\xrightarrow{~\sft~}\sfH\xrightarrow{~\sft~}\sfD,\acton,\{-,-\})$ be a $2$-crossed module of Lie groups, $\scG$ the corresponding simplicial Lie group, cf.~\cref{ex:2cm}, with face and degeneracy maps in low degrees~\eqref{eq:faces_G2}, and $\scP$ a twisted Cartesian product with structure group $\scG$ over $\CechN{U}$. Since $\overline{\sfW}\scG$ is $4$-coskeletal, cf.~\cref{ssec:simplicial_basics}, the twisting function is uniquely determined by its components up to $p=4$. We proceed as in \cref{sec:2-bund}; the new features are the data on quadruple overlaps, the Peiffer lifting, which enters most formulas, and a contractible part of the differential graded Lie algebra underlying the higher Atiyah sequence, which can be split off, cf.~\cref{prop:contraction}.

		\subsection{Principal \texorpdfstring{$3$}{3}-bundles}

		As for principal $2$-bundles, we first identify twisted Cartesian products with structure group $\scG$ with principal $3$-bundles.
		\begin{proposition}\label{prop:3-bundle}
			Twisting functions $\tau$ on $\CechN{U}$ with values in $\scG$ are in bijection with normalised non-Abelian \v Cech $3$-cocycles $(d_{ab},h_{abc},\ell_{abcd})$ satisfying~\eqref{eq:cocycle3_d}, \eqref{eq:cocycle3_h}, and~\eqref{eq:cocycle3_l}, and hence twisted Cartesian products $\scP(\tau)$ describe principal $3$-bundles over $M$ subordinate to $U$. Equivalences of twisting functions correspond to the \v Cech $1$-coboundaries $(g_a,h_{ab},\ell_{abc})$ of~\eqref{eq:coboundary_3} and~\eqref{eq:coboundary_3_ell}, i.e.~to bundle $1$-isomorphisms, cf.~\cite{Saemann:2013pca}.
		\end{proposition}
		We prove this in the remainder of this subsection. Homotopies between equivalences and higher homotopies can similarly be identified with the \v Cech $2$- and $3$-coboundaries of~\cite{Saemann:2013pca,Gagliardo:2025oio}, respectively; the computation is as in \cref{sec:2-bund}, but lengthy, and we omit it.

		\paragraph{Non-Abelian \v Cech cocycles.}
		As in \cref{sec:2-bund}, cf.~\eqref{eq:cocycle_d} and \cref{fig:cocycle}, we write $\tau_{ab}=d_{ab}\in\sfD$ and $\tau_{abc}=(h_{abc},d_{ab})\in\scG_1$, and the $\sff_0$ condition on triple overlaps gives
		\begin{subequations}
			\begin{equation}\label{eq:cocycle3_d}
				\sft(h_{abc})d_{ab}d_{bc}\ =\ d_{ac}~.
			\end{equation}
			On quadruple overlaps, the $\sff_2$ and $\sff_1$ conditions imply that, in the coordinates~\eqref{eq:G2_coordinates} on $\scG_2$,
			\begin{equation}
				\tau_{abcd}\ =\ \big(\varsigma_{abcd},h_{abd}h_{abc}^{-1},h_{abc},d_{ab}\big)
			\end{equation}
			for some $\varsigma_{abcd}:U_{abcd}\rightarrow\sfL$. Rather than $\varsigma_{abcd}$, we use the $\sfL$-valued functions $\ell_{abcd}$ defined by the following relation, which is chosen such that the cocycle conditions take the form of~\cite{Saemann:2013pca}:
			\begin{equation}\label{eq:lambda_ell}
				\varsigma_{abcd}\ =\ \big((h_{acd}h_{abc})\acton\ell_{abcd}\big)^{-1}\Big((h_{abd}h_{abc}^{-1})\acton\big\{h_{abc},d_{ab}\acton h_{bcd}\big\}\Big)\,.
			\end{equation}
			With this parametrisation, the $\sfH$-component of the $\sff_0$ condition on quadruple overlaps,
			\begin{equation}
				\big(\sft(\varsigma_{abcd})h_{abd}h_{abc}^{-1},\sft(h_{abc})d_{ab}\big)(h_{bcd},d_{bc})\ =\ (h_{acd},d_{ac})~,
			\end{equation}
			becomes
			\begin{equation}\label{eq:cocycle3_h}
				h_{acd}h_{abc}\sft(\ell_{abcd})\ =\ h_{abd}(d_{ab}\acton h_{bcd})~,
			\end{equation}
			where we have used axiom~\labelcref{ax:2cm:ii} of \cref{ex:2cm}. On quintuple overlaps, the $\sff_1$, $\sff_2$, and $\sff_3$ conditions determine $\tau_{abcde}\in\scG_3$ as the unique filler of the corresponding horn, and its $\sff_0$-face is given by~\eqref{eq:filler}. A lengthy computation then shows that the $\sff_0$ condition on quintuple overlaps amounts to
			\begin{equation}\label{eq:cocycle3_l}
				\begin{aligned}
					&\ell_{abcd}\big((d_{ab}\acton h_{bcd}^{-1})\acton\ell_{abde}\big)(d_{ab}\acton\ell_{bcde})
					\\
					&\kern1cm=\ (h_{abc}^{-1}\acton\ell_{acde})\big\{h_{abc}^{-1},d_{ac}\acton h_{cde}^{-1}\big\}\big((d_{ab}d_{bc}\acton h_{cde}^{-1})\acton\ell_{abce}\big)\,.
				\end{aligned}
			\end{equation}
		\end{subequations}
		The degeneracy conditions yield the normalisation $d_{aa}=\unit$, $h_{aab}=h_{abb}=\unit$, and $\ell_{aabc}=\ell_{abbc}=\ell_{abcc}=\unit$. Equations~\eqref{eq:cocycle3_d}, \eqref{eq:cocycle3_h}, and~\eqref{eq:cocycle3_l} together with this normalisation are precisely the \v Cech $3$-cocycle conditions~\cite{Saemann:2013pca} of a principal $3$-bundle with structure $3$-group the $2$-crossed module $(\sfL\rightarrow\sfH\rightarrow\sfD)$, derived in~\cite{Jurco:2009px}. Equivalently, in terms of the classifying map $g:\CechN{U}\rightarrow\overline{\sfW}\scG$, cf.~\eqref{eq:tau_to_g}, this is the description of~\cite{Jurco:2016qwv} for the Lie $3$-quasi-group $\overline{\sfW}\scG$.

		\paragraph{Equivalences.}
		Let $\tau$ and $\tilde \tau$ be equivalent twisting functions with cocycles $(d_{ab},h_{abc},\ell_{abcd})$ and $(\tilde d_{ab},\tilde h_{abc},\tilde\ell_{abcd})$, respectively, let $\psi$ be an equivalence between them, cf.~\cref{def:equivtw}, and parametrise $\psi$ by its values $g_a$, $h_{ab}$, and $\varsigma_{abc}$ on simplicial $0$-, $1$-, and $2$-simplices, which, as for the twisting function, determine $\psi$ by the conditions $\sff_i\psi(x)=\psi(\sff_ix)$ for $i>0$, cf.~also \cref{lem:psi_values3} with $q=0$. We define $\ell_{abc}:U_{abc}\rightarrow\sfL$ by
		\begin{subequations}
			\begin{equation}\label{eq:lambda_ell_3}
				\begin{gathered}
					\varsigma_{abc}\ =\ h_{ac}^{-1}\acton\Big(\big(w_{abc}\acton\ell_{abc}\big)\big(h_{ab}\acton\big\{h_{ab}^{-1},g_a\acton\tilde h_{abc}\big\}\big)\Big)\,,
					\\
					w_{abc}\ \coloneqq\ (g_a\acton\tilde h_{abc})h_{ab}(d_{ab}\acton h_{bc})~.
				\end{gathered}
			\end{equation}
			The conditions on simplicial $1$- and $2$-simplices become
			\begin{equation}\label{eq:coboundary_3}
				g_a\tilde d_{ab}\ =\ \sft(h_{ab})d_{ab}g_b
				\eand
				h_{ac}h_{abc}\ =\ (g_a\acton\tilde h_{abc})h_{ab}(d_{ab}\acton h_{bc})\sft(\ell_{abc})~,
			\end{equation}
		\end{subequations}
		which are the $1$-coboundary relations~\cite{Saemann:2013pca}. The $\sfL$-component of the condition on simplicial $3$-simplices yields a relation between $\ell_{abcd}$, $\tilde\ell_{abcd}$, and the components $(g_a,h_{ab},\ell_{abc})$ of the $1$-coboundary. We derive it in \cref{sec:coboundary3}, working with the $\sfL$-components $\varsigma_{abcd}$, $\tilde\varsigma_{abcd}$, and $\varsigma_{abc}$ of $\tau$, $\tilde\tau$, and $\psi$; solved for $\tilde\ell_{abcd}$, it reads
		\begin{equation}\label{eq:coboundary_3_ell}
			\begin{aligned}
				\tilde\ell_{abcd}\ &=\ g_a^{-1}\acton\bigg(\big(h_{ab}(d_{ab}\acton h_{bc})\big)\acton\bigg(\ell_{abc}\,\Big(h_{abc}^{-1}\acton\big\{h_{abc},(d_{ab}d_{bc})\acton h_{cd}\big\}^{-1}\Big)
				\\
				&\kern1cm\times\big((d_{ab}d_{bc})\acton h_{cd}\big)\acton\Big(\big(h_{abc}^{-1}\acton\ell_{acd}\big)\ell_{abcd}
				\\
				&\kern2cm\times\big(d_{ab}\acton h_{bcd}^{-1}\big)\acton\Big(\ell_{abd}^{-1}\,\Big(\big((d_{ab}\acton h_{bd}^{-1})h_{ab}^{-1}\big)\acton\big\{h_{ab},d_{ab}\acton h_{bd}\big\}^{-1}\Big)
				\\
				&\kern4cm\times\Big(h_{ab}^{-1}\acton\big\{h_{ab},d_{ab}\acton h_{bcd}\big\}^{-1}\Big)\Big)
				\\
				&\kern2cm\times\Big(h_{ab}^{-1}\acton\big\{h_{ab},\sft(d_{ab}\acton\ell_{bcd}^{-1})\big\}^{-1}\Big)\big(d_{ab}\acton\ell_{bcd}^{-1}\big)
				\\
				&\kern4cm\times\Big(h_{ab}^{-1}\acton\big\{h_{ab},(d_{ab}d_{bc})\acton h_{cd}^{-1}\big\}^{-1}\Big)\Big)
				\\
				&\kern1cm\times\Big(h_{ab}^{-1}\acton\big\{h_{ab},d_{ab}\acton h_{bc}^{-1}\big\}^{-1}\Big)\bigg)\bigg)\,.
			\end{aligned}
		\end{equation}
		This is the $1$-coboundary relation of~\cite{Gagliardo:2025oio}, where it is stated as known from the literature, cf.~\cite{Saemann:2013pca}, with the $1$-coboundary component $\ell_{abc}$ there corresponding to $\ell_{abc}^{-1}$ here, as follows from comparing the coboundary relations for $h_{abc}$ there and~\eqref{eq:coboundary_3}. For $\sfL$ trivial, \eqref{eq:coboundary_3} reduces to~\eqref{eq:coboundary_2}, and~\eqref{eq:coboundary_3_ell} is void.

		\subsection{Automorphisms of a principal \texorpdfstring{$3$}{3}-bundle}\label{ssec:3-aut}

		We now describe the automorphism group $\uline{\sfAut}_\scP$ of a principal $3$-bundle explicitly, using the notation of \cref{ssec:2-aut}; in particular, $\Phi(x,u)=\Phi(x)$ with $\Phi\in\sfDiff_U(M)$.

		\paragraph{Automorphisms.}
		As in \cref{ssec:2-aut}, we first solve the conditions~\eqref{eq:nonzero_facePsi} and~\eqref{eq:degPsi}, with vertices, edges, and triangles of $\Delta^q$ denoted as there. The new feature is that $\psi$ now also has $\sfL$-valued components on simplicial $2$-simplices.

		\begin{lemma}\label{lem:psi_values3}
			For each $q$, the solutions of~\eqref{eq:nonzero_facePsi} and~\eqref{eq:degPsi} are in bijection with collections of smooth maps $d_a(-,k):U_a\rightarrow\sfD$, $h_{ab}(-,(k,l)):U_{ab}\rightarrow\sfH$, and $\varsigma_{abc}(-,(k,l,m)):U_{abc}\rightarrow\sfL$, for all vertices, edges, and triangles of $\Delta^q$, with
			\begin{subequations}
				\begin{equation}\label{eq:psi_norm3}
					h_{aa}(x,(k,k))\ =\ \unit~,~~~\varsigma_{aab}(x,(k,k,l))\ =\ \unit~,~~~\varsigma_{abb}(x,(k,l,l))\ =\ \unit~.
				\end{equation}
				Explicitly, $\psi$ is given on simplicial $0$- and $1$-simplices by~\eqref{eq:psi_values}, on simplicial $2$-simplices by
				\begin{equation}\label{eq:psi_values3}
					\begin{aligned}
						&\psi((x,a,b,c),(k,l,m))
						\\ 
						&\kern1cm=\ \big(\varsigma_{abc}(x,(k,l,m)),h_{ac}(x,(k,m))^{-1}h_{ab}(x,(k,l)),h_{ab}(x,(k,l))^{-1},d_a(x,k)\big)
					\end{aligned}
				\end{equation}
			\end{subequations}
			in the coordinates~\eqref{eq:G2_coordinates}, and on simplicial $p$-simplices with $p\geq3$ as the unique filler of the horn formed by its faces $\sff_1,\ldots,\sff_p$, i.e.~by~\eqref{eq:nonzero_facePsi}.
		\end{lemma}

		\begin{proof}
			The conditions~\eqref{eq:nonzero_facePsi} for $i=1,2$ on simplicial $2$-simplices fix all but the $\sfL$-component of $\psi$, cf.~\eqref{eq:faces_G2}, and for $p\geq3$ they fix $\psi$ completely, since $\sfM_p\scG$ is trivial for $p\geq3$. The degeneracy conditions are equivalent to~\eqref{eq:psi_norm3}, by~\eqref{eq:faces_G2}.
		\end{proof}

		As in~\eqref{eq:lambda_ell_3}, we trade $\varsigma_{abc}(x,(k,l,m))$ for $\ell_{abc}(x,(k,l,m))$, with $(g_a,h_{ab},h_{bc},h_{ac})$ in~\eqref{eq:lambda_ell_3} replaced by $(d_a(x,k),h_{ab}(x,(k,l)),h_{bc}(x,(l,m)),h_{ac}(x,(k,m)))$, $\tilde h_{abc}$ by $h_{abc}(x)$, and $d_{ab}$ by $d_{\Phi(a)\Phi(b)}(\Phi(x))$. Note that~\eqref{eq:psi_norm3} is equivalent to $\ell_{aab}(x,(k,k,l))=\ell_{abb}(x,(k,l,l))=\unit$.

		\begin{proposition}\label{prop:psi_zero_face3}
			The remaining condition~\eqref{eq:zero_facePsi} is equivalent to~\eqref{eq:C1} for all edges, to
			\begin{subequations}
				\begin{equation}\label{eq:C2_3}
					\begin{aligned}
						&h_{ac}(x,(k,m))\,h_{\Phi(a)\Phi(b)\Phi(c)}(\Phi(x))
						\\
						&\kern1cm=\ \big(d_a(x,k)\acton h_{abc}(x)\big)\,h_{ab}(x,(k,l))
						\\
						&\kern2cm\times\big(d_{\Phi(a)\Phi(b)}(\Phi(x))\acton h_{bc}(x,(l,m))\big)\,\sft\big(\ell_{abc}(x,(k,l,m))\big)
					\end{aligned}
				\end{equation}
				for all triangles, and to the $\sfL$-component of
				\begin{equation}\label{eq:C3}
					\begin{aligned}
						\tau(\Phi(y))\ &=\ \psi(\sff_1y,\sff_1u)\,\sfd_1(\sff_1\psi_{(3)})^{-1}\,\psi_{(3)}\,\psi_{(2)}^{-1}\,\sfd_0\big(\sff_0\psi_{(2)}\,(\sff_0\psi_{(3)})^{-1}\big)
						\\
						&\kern1cm\times\sfd_1(\sff_0\psi_{(3)})\,\tau(y)\,\psi(\sff_0y,\sff_0u)^{-1}
					\end{aligned}
				\end{equation}
				with
				\begin{equation}
					\psi_{(2)}\ \coloneqq\ \psi(\sff_2y,\sff_2u)
					\eand
					\psi_{(3)}\ \coloneqq\ \psi(\sff_3y,\sff_3u)
				\end{equation}
			\end{subequations}
			for all simplicial $3$-simplices $(y,u)=((x,a,b,c,d),(k,l,m,n))$. The conditions on simplicial $p$-simplices with $p\geq4$ follow from these by a direct computation using the simplicial identities, since $\scG$ is $3$-coskeletal. That is, for each vertex $k$ of $\Delta^q$, the data $d_a(-,k)$, $h_{ab}(-,(k,k))$, and $\ell_{abc}(-,(k,k,k))$ form a \v Cech $1$-coboundary~\eqref{eq:coboundary_3} and~\eqref{eq:coboundary_3_ell} between the pullback $\Phi^*(d,h,\ell)$ of the cocycle and the cocycle $(d,h,\ell)$ itself, and the data on the non-degenerate edges and triangles of $\Delta^q$ encode homotopies between these coboundaries and the compatibilities between these homotopies.
		\end{proposition}

		\begin{proof}
			On simplicial $1$-simplices, the computation is as in \cref{prop:psi_zero_face}. On simplicial $2$-simplices, the $\sfH$-component of~\eqref{eq:zero_facePsi} reads as
			\begin{equation}
				h_{\Phi(a)\Phi(b)\Phi(c)}(\Phi(x))\ =\ \sft(\varsigma_{abc})h_{ac}^{-1}h_{ab}\big((\sft(h_{ab})^{-1}d_a)\acton h_{abc}\big)\big(d_{\Phi(a)\Phi(b)}(\Phi(x))\acton h_{bc}\big)\,,
			\end{equation}
			and using axiom~\labelcref{ax:2cm:ii} of \cref{ex:2cm} and~\eqref{eq:lambda_ell_3}, this becomes~\eqref{eq:C2_3}. On simplicial $3$-simplices, \eqref{eq:C3} is~\eqref{eq:zero_facePsi} with $\sff_0\psi(y,u)$ computed using~\eqref{eq:filler}; its $\sfD$- and $\sfH$-components reproduce~\eqref{eq:C1} and~\eqref{eq:C2_3}.
		\end{proof}

		\paragraph{Moore complex.}
		Unlike the case of principal $2$-bundles, the components of the Moore complex of $\uline{\sfAut}_\scP$ in degrees~$1$ and~$2$ contain data on double overlaps; this is due to non-degenerate simplicial simplices of $\CechN{U}\times\Delta^q$ such as $((x,a,a,b),(0,1,1))$ and $((x,a,b,b),(0,0,1))$, on which $\psi$ takes values in $\scG_2$. As for principal $2$-bundles, these components are homotopies between automorphisms, now including homotopies between homotopies in degree~$2$, cf.~\cref{rem:why_inthom}. After linearisation, $(h^1_a,\ell^1_{ab},\hat\ell^1_{ab})$ in degree~$1$ and $(\ell^2_a,\ell^2_{ab})$ in degree~$2$ yield the values $(B_a,\Sigma_{ab},\hat\Sigma_{ab})$ and $(C_a,\Theta_{ab})$ of the $2$-form and $3$-form potentials, see~\eqref{eq:expansion3} below and \cref{ssec:3-connection}.

		\begin{proposition}\label{prop:finite_Aut3}
			For a principal $3$-bundle, the Moore complex of $\uline{\sfAut}_\scP$ has length~$2$:
			\begin{enumerate}
				\item\label{prop:finite_Aut3:i} $\sfM_0\uline{\sfAut}_\scP$ consists of quadruples $(\Phi,d^0_a,h^0_{ab},\ell^0_{abc})$, where
				\begin{equation}
					d^0_a(x)\ \coloneqq\ d_a(x,0)~,~~~h^0_{ab}(x)\ \coloneqq\ h_{ab}(x,(0,0))~,~~~\ell^0_{abc}(x)\ \coloneqq\ \ell_{abc}(x,(0,0,0))~,
				\end{equation}
				satisfying~\eqref{eq:finite_d}, \eqref{eq:C2_3}, and~\eqref{eq:C3} at $k=l=m=n=0$, as well as the normalisations $h^0_{aa}=\unit$ and $\ell^0_{aab}=\ell^0_{abb}=\unit$ inherited from~\eqref{eq:psi_norm3}.
				\item\label{prop:finite_Aut3:ii} $\sfM_1\uline{\sfAut}_\scP$ is parametrised by arbitrary smooth maps $h^1_a:U_a\rightarrow\sfH$ and $\ell^1_{ab},\hat\ell^1_{ab}:U_{ab}\rightarrow\sfL$ with $\ell^1_{aa}=\hat\ell^1_{aa}=\unit$, defined by
				\begin{equation}
					h^1_a(x)\ \coloneqq\ h_{aa}(x,(0,1))~,~~~
					\ell^1_{ab}(x)\ \coloneqq\ \ell_{aab}(x,(0,1,1))~,~~~
					\hat\ell^1_{ab}(x)\ \coloneqq\ \ell_{abb}(x,(0,0,1))~.
				\end{equation}
				For these elements, $\Phi=\sfid$, all values at simplicial simplices of $\CechN{U}\times\{1\}$ are trivial, and
				\begin{equation}\label{eq:def_h1_3}
					\begin{gathered}
						d_a(x,0)\ =\ \sft(h^1_a)~,~~~
						h_{ab}(x,(0,1))\ =\ h^1_a\sft(\ell^1_{ab})~,
						\\
						h_{ab}(x,(0,0))\ =\ h^1_a\sft\big(\ell^1_{ab}(\hat\ell^1_{ab})^{-1}\big)(d_{ab}\acton h^1_b)^{-1}~;
					\end{gathered}
				\end{equation}
				the remaining values of $\ell_{abc}(x,(k,l,m))$ are determined by~\eqref{eq:C2_3} and~\eqref{eq:C3}.
				\item\label{prop:finite_Aut3:iii} $\sfM_2\uline{\sfAut}_\scP$ is parametrised by arbitrary smooth maps $\ell^2_a:U_a\rightarrow\sfL$ and $\ell^2_{ab}:U_{ab}\rightarrow\sfL$ with $\ell^2_{aa}=\ell^2_a$, defined by
				\begin{equation}
					\ell^2_a(x)\ \coloneqq\ \ell_{aaa}(x,(0,1,2))
					\eand
					\ell^2_{ab}(x)\ \coloneqq\ \ell_{abb}(x,(0,1,2))~.
				\end{equation}
				For these elements, $d_a(x,k)=\unit$, $h_{ab}(x,(k,l))=\unit$ unless $(k,l)=(0,1)$, and
				\begin{equation}\label{eq:def_l2}
					\begin{gathered}
						h_{ab}(x,(0,1))\ =\ \sft(\ell^2_{ab})^{-1}~,~~~
						\ell_{abc}(x,(0,1,2))\ =\ \ell^2_{ab}~,
						\\
						\ell_{aab}(x,(0,1,1))\ =\ \ell^2_a(\ell^2_{ab})^{-1}~,~~~
						\ell_{abb}(x,(0,0,1))\ =\ (d_{ab}\acton\ell^2_b)(\ell^2_{ab})^{-1}~.
					\end{gathered}
				\end{equation}
				\item\label{prop:finite_Aut3:iv} The differentials are
				\begin{equation}\label{eq:chain_map3}
					\begin{aligned}
						\sff^\Delta_1\,:\,(h^1_a,\ell^1_{ab},\hat\ell^1_{ab})\ &\mapsto\ \Big(\sfid,\sft(h^1_a),h^1_a\sft\big(\ell^1_{ab}(\hat\ell^1_{ab})^{-1}\big)(d_{ab}\acton h^1_b)^{-1},\ell_{abc}(-,(0,0,0))\Big)\,,
						\\
						\sff^\Delta_2\,:\,(\ell^2_a,\ell^2_{ab})\ &\mapsto\ \Big(\sft(\ell^2_a)^{-1},\ell^2_a(\ell^2_{ab})^{-1},(d_{ab}\acton\ell^2_b)(\ell^2_{ab})^{-1}\Big)\,.
					\end{aligned}
				\end{equation}
			\end{enumerate}
		\end{proposition}

		\begin{proof}
			Parts \labelcref{prop:finite_Aut3:i}--\labelcref{prop:finite_Aut3:iii} follow from \cref{prop:psi_zero_face3} as in the proof of \cref{prop:finite_Aut}. For instance, in \labelcref{prop:finite_Aut3:ii}, \eqref{eq:C1} for the edge $(0,1)$ and $a=b$ gives $d_a(x,0)=\sft(h^1_a)$, \eqref{eq:C2_3} for $(0,1,1)$ and $a=b$ gives $h_{ab}(x,(0,1))=h^1_a\sft(\ell^1_{ab})$, and~\eqref{eq:C2_3} for $(0,0,1)$ and $c=b$ gives $h_{ab}(x,(0,1))=h_{ab}(x,(0,0))(d_{ab}\acton h^1_b)\sft(\hat\ell^1_{ab})$. In \labelcref{prop:finite_Aut3:iii}, \eqref{eq:C2_3} for $(0,1,2)$ gives $h_{ab}(x,(0,1))=\sft(\ell_{abc}(x,(0,1,2)))^{-1}$ for all $c$.

			It remains to show that there are no further constraints, i.e.~that $h^1_a$, $\ell^1_{ab}$, $\hat\ell^1_{ab}$, $\ell^2_a$, and $\ell^2_{ab}$ are indeed free and determine all other values. This follows from \cref{lem:Moore_fillers} with $n=3$: for $q=1$, the horns of dimensions~$1$ and~$2$ are filled by the edges $((x,a,a),(0,1))$ and by the triangles $((x,a,a,b),(0,1,1))$ and $((x,a,b,b),(0,0,1))$, respectively, which yields the parameters $h^1_a$, $\ell^1_{ab}$, and $\hat\ell^1_{ab}$; for $q=2$, those of dimension~$2$ are filled by the triangles $((x,a,a,a),(0,1,2))$ and $((x,a,b,b),(0,1,2))$, which yields $\ell^2_a$ and $\ell^2_{ab}$; and $\sfM_q\uline{\sfAut}_\scP$ is trivial for $q\geq3$. Here, the $\sfL$-valued fillers $\varsigma_{abc}$ and the parameters $\ell_{abc}$ are related by the invertible maps~\eqref{eq:lambda_ell_3}. Part \labelcref{prop:finite_Aut3:iv} follows by evaluating at the last face.
		\end{proof}

		Note that the map $\ell^2_{ab}\mapsto(\ell^1_{ab},\hat\ell^1_{ab})$ in~\eqref{eq:chain_map3} is injective, and only the combination $\ell^1_{ab}(\hat\ell^1_{ab})^{-1}$, which is invariant under $\ell^2_{ab}$, enters $\sff^\Delta_1$. Hence, the data on double overlaps in degrees~$1$ and~$2$ contain a contractible part, which does not contribute to the homotopy groups, cf.~\cref{ssec:MooreDK}; after linearisation, we split it off explicitly in \cref{prop:contraction}.

		\paragraph{$2$-crossed module structure.}
		Since a Moore complex of length~$2$ is a $2$-crossed module~\cite{Conduche:1984:155}, $\sfM\uline{\sfAut}_\scP$ is a $2$-crossed module of (infinite-dimensional) groups. Restricted to the patch diagonal, i.e.~to the values at the simplicial simplices $((x,a,\ldots,a),u)$, cf.~\cref{ssec:connection}, the conditions of \cref{prop:psi_zero_face3} reduce to the condition that $\psi$ restricts to a simplicial map $\Delta^q\rightarrow\scG$, i.e.~to an element of $\scG_q$, at each point $x\in U_a$. Hence, the components $(d^0_a,h^1_a,\ell^2_a)$ of the Moore complex of $\uline{\sfAut}_\scP$ are, pointwise, those of the Moore complex of $\scG$.

		\paragraph{Linearisation.}
		Linearising \cref{prop:finite_Aut3} gives the hypercrossed complex $\uline{\fraut}^{\sfDK}_\scP$, which is now a $2$-crossed module of Lie algebras, cf.~\cref{ssec:MooreDK}. We expand as in~\eqref{eq:expansion} and, in addition,
		\begin{equation}\label{eq:expansion3}
			\begin{gathered}
				\ell^0_{abc}\ =\ \unit+\zeta_{abc}+\cdots~,~~~
				\ell^1_{ab}\ =\ \unit+\Sigma_{ab}+\cdots~,~~~
				\hat\ell^1_{ab}\ =\ \unit+\hat\Sigma_{ab}+\cdots~,
				\\
				\ell^2_a\ =\ \unit-C_a+\cdots~,~~~
				\ell^2_{ab}\ =\ \unit-\Theta_{ab}+\cdots
			\end{gathered}
		\end{equation}
		with $\frl$-valued $\zeta_{abc}$, $\Sigma_{ab}$, $\hat\Sigma_{ab}$, $C_a$, and $\Theta_{ab}$, where $\frl$ is the Lie algebra of $\sfL$. For $h\in\sfH$ and $Y\in\frh$, we write $\{h,Y\}\coloneqq\left.\tfrac{\rmd}{\rmd s}\right|_{s=0}\{h,\exp(sY)\}\in\frl$ and $\{Y,h\}\coloneqq\left.\tfrac{\rmd}{\rmd s}\right|_{s=0}\{\exp(sY),h\}\in\frl$ for the linearisations of the Peiffer lifting in its second and first argument, respectively; by axiom~\labelcref{ax:2cm:ii} of \cref{ex:2cm}, $hYh^{-1}=\sft(h)\acton Y+\sft(\{h,Y\})$. We denote the bilinear linearisation of the Peiffer lifting by the same symbol, $\{Y,Y'\}\in\frl$ for $Y,Y'\in\frh$, cf.~\cref{sec:coboundary3}.

		\begin{proposition}\label{prop:aut3}
			The Lie algebra $\frD=\fraut_\scP$ of $\sfM_0\uline{\sfAut}_\scP=\sfAut_\scP$ consists of quadruples $(X,A_a,\Lambda_{ab},\Xi_{abc})$, where $(X,A_a,\Lambda_{ab})$ satisfy~\eqref{eq:A} on $U_{ab}$ and
			\begin{subequations}
				\begin{equation}\label{eq:a3}
					\Lambda_{ac}\ =\ \Lambda_{bc}+d_{bc}^{-1}\acton\Lambda_{ab}-d_{ac}^{-1}\acton\big(h_{abc}\nabla^X_ah_{abc}^{-1}\big)-\sft(\Xi_{abc})
				\end{equation}
				on $U_{abc}$, with
				\begin{equation}\label{eq:Xi}
					\Xi_{abc}\ \coloneqq\ d_{ac}^{-1}\acton\big\{h_{abc},h_{abc}^{-1}\nabla^X_ah_{abc}\big\}+(d_{ab}d_{bc})^{-1}\acton\Big(\big\{h_{abc}^{-1},d_{ac}\acton\Lambda_{ac}\big\}-\zeta_{abc}\Big)\,,
				\end{equation}
				and $\Xi_{abc}$ is subject to the linear condition
				\begin{equation}\label{eq:Xi_quad}
					z_{acd}-z_{abd}+z_{abc}\ =\ \pi_\frl\Big(\Ad_{\tau_{abcd}}\big(z_{bcd},\eta_{bc}-\eta_{bd},-\eta_{bc},A_b\big)\Big)-\pi_\frl\big(X(\tau_{abcd})\tau_{abcd}^{-1}\big)
				\end{equation}
				on $U_{abcd}$ and to the normalisations $\Xi_{aab}=\Xi_{abb}=0$, which follow from~\eqref{eq:psi_norm3} via $\zeta_{aab}=\zeta_{abb}=0$ and imply $\Lambda_{aa}=0$ by~\eqref{eq:a3}. Here, $\eta_{ab}\coloneqq d_{ab}\acton\Lambda_{ab}$, the $\frl$-valued functions $z_{abc}$ are the linear expressions
				\begin{equation}\label{eq:z_Xi}
					\begin{gathered}
						z_{abc}\ \coloneqq\ h_{abc}\acton\zeta_{abc}-\{\eta_{ab},h_{abc}\}~,
						\\
						\zeta_{abc}\ =\ \big\{h_{abc}^{-1},d_{ac}\acton\Lambda_{ac}\big\}+(d_{ab}d_{bc})\acton\Big(d_{ac}^{-1}\acton\big\{h_{abc},h_{abc}^{-1}\nabla^X_ah_{abc}\big\}-\Xi_{abc}\Big)\,,
					\end{gathered}
				\end{equation}
			\end{subequations}
			where the second relation is~\eqref{eq:Xi} solved for $\zeta_{abc}$, the element $\tau_{abcd}\in\scG_2$ is written in the coordinates~\eqref{eq:G2_coordinates}, and $\pi_\frl$ denotes the $\frl$-component of an element of the Lie algebra of $\scG_2$, given explicitly in~\eqref{eq:piAd} and~\eqref{eq:pilog}. The Lie algebra of $\sfM_1\uline{\sfAut}_\scP$ consists of arbitrary triples $(B_a,\Sigma_{ab},\hat\Sigma_{ab})$ with $\Sigma_{aa}=\hat\Sigma_{aa}=0$, and that of $\sfM_2\uline{\sfAut}_\scP$ of arbitrary pairs $(C_a,\Theta_{ab})$ with $\Theta_{aa}=C_a$.
		\end{proposition}

		\begin{proof}
			The linearisation of~\eqref{eq:C2_3} at $q=0$ differs from that of~\eqref{eq:finite_h} by the term $h_{abc}\sft(\zeta_{abc})$, and the Peiffer identity used in the proof of \cref{prop:aut} is now replaced by $hYh^{-1}=\sft(h)\acton Y+\sft(\{h,Y\})$. Collecting the resulting $\sft(\frl)$-valued terms yields~\eqref{eq:a3} with~\eqref{eq:Xi}. For the condition on quadruple overlaps, we linearise $\psi=\unit+\sfa+\cdots$ and $\Phi=\sfid-X+\cdots$. Condition~\eqref{eq:zero_facePsi} then becomes~\eqref{eq:zero_face_A}, which we solve for $\sff_0\sfa(y)$, i.e.~$\sff_0\sfa(y)=\Ad_{\tau(y)}\sfa(\sff_0y)-X(\tau)\tau^{-1}(y)$, since it is the $\frl$-component of $\sff_0\sfa(y)$ that is accessible via~\eqref{eq:filler}. On a $3$-simplex $y=(x,a,b,c,d)$, the linearisation of~\eqref{eq:filler} gives $\sff_0\sfa(y)=\sfa(\sff_1y)-\sfa(\sff_2y)+\sfa(\sff_3y)$ up to terms in the images of $\sfd_0$ and $\sfd_1$, which have vanishing $\frl$-component. By~\eqref{eq:psi_values3}, the $\frl$-component of $\sfa(x,a,b,c)$ is the linearisation $z_{abc}$ of $\varsigma_{abc}$, which is related to $\zeta_{abc}$ by linearising~\eqref{eq:lambda_ell_3}, and~\eqref{eq:Xi_quad} follows.
		\end{proof}

		Thus, \eqref{eq:a3} is the obvious categorification of~\eqref{eq:a}, cf.~\cite{Saemann:2013pca}; note that~\eqref{eq:Xi} is merely a convenient choice of coordinate on $\frD$. The condition~\eqref{eq:Xi_quad} is the infinitesimal version of~\eqref{eq:C3}; its $\Xi$-independent terms describe the infinitesimal action of $(X,A,\Lambda)$ on the cocycle component $\tau_{abcd}$, i.e.~on $\ell_{abcd}$. In terms of the coordinates $\Xi_{abc}$, \eqref{eq:Xi_quad} is equivalent to the explicit relation
		\begin{equation}\label{eq:Xi_quad_explicit}
			\begin{aligned}
				\Xi_{abd}\ &=\ d_{cd}^{-1}\acton\Xi_{abc}+\Xi_{acd}-\Xi_{bcd}+d_{bd}^{-1}\acton\big(\{h_{bcd},\Lambda_{ab}\}+\{\Lambda_{ab},h_{bcd}\}\big)
				\\
				&\kern1cm-(d_{ab}d_{bd})^{-1}\acton\big(\hat h_{abcd}\acton(\ell_{abcd}\nabla^X_a\ell_{abcd}^{-1})\big)
				\\
				&\kern1cm+d_{ad}^{-1}\acton\big(\{h_{abd},\hat h_{abcd}\nabla^X_a\hat h_{abcd}^{-1}\}-\{h_{acd},h_{abc}\nabla^X_ah_{abc}^{-1}\}\big)
			\end{aligned}
		\end{equation}
		on $U_{abcd}$, where $\hat h_{abcd}\coloneqq h_{abd}^{-1}h_{acd}h_{abc}$. Here, $f\nabla^X_af^{-1}\coloneqq fX(f^{-1})+\left.\dder{t}\right|_{t=0}f\,(\exp(tA_a)\acton f^{-1})$ for $\sfH$- and $\sfL$-valued $f$, as for $h\nabla^X_ah^{-1}$ above, and $\hat h_{abcd}$ acts on $\frl$ by the linearisation of the induced action~\eqref{eq:H_on_L}. 

		\paragraph{Underlying differential graded Lie algebra.}
		Contrary to the case of crossed modules of Lie algebras, $2$-crossed modules of Lie algebras are not (1-)categorically equivalent to differential graded Lie algebras~\cite{Kim:2019owc}. For principal $3$-bundles, the Dold--Kan form of the higher Atiyah sequence therefore differs from the Quillen form. Both have the same underlying graded vector space, their differentials agree up to a sign, and the brackets of the Quillen form are those of the differential graded Lie algebra underlying a $2$-crossed module of Lie algebras, cf.~\cref{ssec:MooreDK}.

		\begin{proposition}\label{prop:dgLie3}
			For a principal $3$-bundle, the differential graded Lie algebra $\uline{\fraut}^{\sfQ}_\scP$ is concentrated in degrees $-2$, $-1$, and $0$, with $(\uline{\fraut}^{\sfQ}_\scP)_0=\frD$, and with $(\uline{\fraut}^{\sfQ}_\scP)_{-1}$ and $(\uline{\fraut}^{\sfQ}_\scP)_{-2}$ the Lie algebras of $\sfM_1\uline{\sfAut}_\scP$ and $\sfM_2\uline{\sfAut}_\scP$, respectively, as in \cref{prop:aut3}. Its differential is
			\begin{equation}\label{eq:differential3}
				\begin{aligned}
					\mu_1(B,\Sigma,\hat\Sigma)\ &=\ \Big(0,-\sft(B_a),B_b-d_{ab}^{-1}\acton B_a-\sft(\tilde\sigma_{ab}),
					\\
					&\kern1cm\tilde\sigma_{ac}-\tilde\sigma_{bc}-d_{bc}^{-1}\acton\tilde\sigma_{ab}+d_{ac}^{-1}\acton\big(\{h_{abc},B_a\}+\{B_a,h_{abc}\}\big)\Big)\,,
					\\
					\mu_1(C,\Theta)\ &=\ \big(\sft(C_a),\Theta_{ab}-C_a,\Theta_{ab}-d_{ab}\acton C_b\big)\,,
				\end{aligned}
			\end{equation}
			with $\sigma_{ab}\coloneqq\Sigma_{ab}-\hat\Sigma_{ab}$ and $\tilde\sigma_{ab}\coloneqq d_{ab}^{-1}\acton\sigma_{ab}$. Its brackets are as follows:
			\begin{enumerate}
				\item The $(X,A,\Lambda)$-components of the bracket of $\frD$ are as in~\eqref{eq:aut_brackets}, except that the $\Lambda$-component of $[(X,A,\Lambda,\Xi),(X',A',\Lambda',\Xi')]$ acquires the additional term $-\sft(\{\Lambda_{ab},\Lambda'_{ab}\}-\{\Lambda'_{ab},\Lambda_{ab}\})$.
				\item For $\sfa=(X,A,\Lambda,\Xi)\in\frD$, let
				\begin{equation}\label{eq:value_abc}
					\hat{\sfa}_{abc}\ \coloneqq\ \big(z_{abc},\eta_{ab}-\eta_{ac},-\eta_{ab},A_a\big)
				\end{equation}
				be its value at the simplex $((x,a,b,c),(0,0,0))$ in the coordinates of the Lie algebra of $\scG_2$ introduced in \cref{sec:coboundary3}, cf.~\eqref{eq:psi_values3}, with $\eta_{ab}=d_{ab}\acton\Lambda_{ab}$ and $z_{abc}$ as in~\eqref{eq:z_Xi}. Then the $z$-component of the bracket of $\sfa$ and $\sfa'=(X',A',\Lambda',\Xi')$ is
				\begin{equation}\label{eq:z_bracket}
					z([\sfa,\sfa'])_{abc}\ =\ X(z'_{abc})-X'(z_{abc})+\pi_\frl[\hat{\sfa}_{abc},\hat{\sfa}'_{abc}]~,
				\end{equation}
				with the $\frl$-component of the Lie bracket of the Lie algebra of $\scG_2$ given explicitly in~\eqref{eq:pil_bracket}, and the $\Xi$-component of $[\sfa,\sfa']$ follows from~\eqref{eq:z_bracket}, the $\frd$- and $\Lambda$-components of $[\sfa,\sfa']$, and the vector field $[X,X']$ by solving~\eqref{eq:z_Xi} for $\Xi$.
				\item On the patch diagonal, the brackets are, pointwise, those of the differential graded Lie algebra underlying the $2$-crossed module of Lie algebras $(\frl\rightarrow\frh\rightarrow\frd)$, up to the identification $B_a=-W$ and $C_a=-Z$ of \cref{tab:coordinates}: the $U_a$-components of the brackets are
				\begin{equation}\label{eq:aut3_local_brackets}
					\begin{gathered}
						[(X,A,\ldots),B]_a\ =\ X(B_a)+A_a\acton B_a~,~~~
						[(X,A,\ldots),C]_a\ =\ X(C_a)+A_a\acton C_a~,
						\\
						[B,B']_a\ =\ \{B_a,B'_a\}+\{B'_a,B_a\}~.
					\end{gathered}
				\end{equation}
			\end{enumerate}
		\end{proposition}

		\begin{proof}
			By \cref{ssec:MooreDK} and~\eqref{eq:chain_map3}, the differential is induced by $(-1)^q\sff^\Delta_q$, which gives the $\frd$- and $\Lambda$-components of~\eqref{eq:differential3} and $\mu_1(C,\Theta)$. The $\Xi$-component follows from linearising $\ell_{abc}(-,(0,0,0))$ in~\eqref{eq:chain_map3}: solving~\eqref{eq:C3} successively on the three simplicial $3$-simplices $((x,a,a,b,c),(0,1,1,1))$, $((x,a,b,b,c),(0,0,1,1))$, and $((x,a,b,c,c),(0,0,0,1))$ of the prism over $(x,a,b,c)$, one finds that the $\frl$-component of $\psi((x,a,b,c),(0,0,0))$ for an element of $\sfM_1\uline{\sfAut}_\scP$ linearises to
			\begin{equation}
				\begin{gathered}
					\sigma_{ac}-\sigma_{ab}-h_{abc}\acton(d_{ab}\acton\sigma_{bc})+\big\{h_{abc},(d_{ab}d_{bc})\acton B_c\big\}-h_{abc}\acton\big\{d_{ab}\acton B_b,h_{abc}^{-1}\big\}~,
				\end{gathered}
			\end{equation}
			and inserting this, together with the $\frd$- and $\Lambda$-components, into~\eqref{eq:z_Xi} and~\eqref{eq:Xi} yields the $\Xi$-component in~\eqref{eq:differential3}. The additional term in the $\Lambda$-component of the bracket arises since the Peiffer identity $\sft(\Lambda)\acton\Lambda'=[\Lambda,\Lambda']$ used in the proof of \cref{prop:dgLie} now holds only up to $\sft(\{\Lambda,\Lambda'\})$. Formula~\eqref{eq:z_bracket} follows from \cref{prop:inMayeq}, since $z_{abc}$ is linear in the values of the automorphism, and the brackets on the patch diagonal follow from the corresponding statement for the Moore complex of $\uline{\sfAut}_\scP$.
		\end{proof}

		The axioms of a differential graded Lie algebra hold by the general construction of \cref{ssec:MooreDK}, since $\uline{\fraut}_\scP$ is a simplicial Lie algebra. As a check of the coordinate expressions, $\mu_1(B,\Sigma,\hat\Sigma)$ satisfies~\eqref{eq:A} and~\eqref{eq:a3} with $X=0$, and $\mu_1\circ\mu_1=0$ on $(C,\Theta)$: $\mu_1(C,\Theta)$ has $\tilde\sigma_{ab}=C_b-d_{ab}^{-1}\acton C_a$, so that $\Theta_{ab}$ drops out, and the only non-obvious component, the $\Xi$-component,
		\begin{equation}
			(d_{ab}d_{bc})^{-1}\acton C_a-d_{ac}^{-1}\acton C_a+d_{ac}^{-1}\acton\big(\{h_{abc},\sft(C_a)\}+\{\sft(C_a),h_{abc}\}\big)\,,
		\end{equation}
		vanishes by the linearisation $\{h,\sft(Z)\}+\{\sft(Z),h\}=Z-\sft(h)\acton Z$ of axiom~\labelcref{ax:2cm:vi} of \cref{ex:2cm} and by~\eqref{eq:cocycle3_d}.

		\paragraph{Cohomology.}
		For a principal $3$-bundle, the fibres of the vector bundles $E_0$, $E_1$, and $E_2$ of \cref{thm:Atiyah_cohomology} are, by \cref{ssec:MooreDK}, $\frd/\sft(\frh)$, $\ker(\sft:\frh\rightarrow\frd)/\sft(\frl)$, and $\ker(\sft:\frl\rightarrow\frh)$, respectively. As in \cref{ssec:2-aut}, if $\sft(\sfH)$ is a closed subgroup of $\sfD$ with Lie algebra $\sft(\frh)$, the images of $d_{ab}$ in $\sfD/\sft(\sfH)$ form a \v Cech cocycle by~\eqref{eq:cocycle3_d}, and~\eqref{eq:Atiyah_H0} is the sequence of sections of the Atiyah algebroid sequence of the corresponding principal $\sfD/\sft(\sfH)$-bundle.

		\subsection{Connection and curvature}\label{ssec:3-connection}

		We determine the connection forms and the curvature of a higher connection on a principal $3$-bundle, split off the contractible part of the higher Atiyah sequence, cf.~\cref{prop:contraction}, and characterise the filled connections, cf.~\cref{thm:filled3}.

		\paragraph{Connection forms.}
		Let us now make \cref{def:higher_connection} explicit for a principal $3$-bundle. Since $\uline{\frdiff}^{\sfQ}(\CechN{U})=\Gamma(TM)$ is concentrated in degree~$0$, cf.~\cref{prop:diff_Cech}, and $\uline{\fraut}^{\sfQ}_\scP$ is now concentrated in degrees $-2$, $-1$, and $0$, a higher connection consists of $\sfs_1$, $\sfs_2$, and $\sfs_3$. By $\scC^\infty(M)$-multilinearity, these maps are of the form
		\begin{equation}
			\begin{gathered}
				\sfs_1(X)\ =\ \big(X,\bmA_a(X),\bmLambda_{ab}(X),\bmXi_{abc}(X)\big)\,,~~~
				\sfs_2(X,Y)\ =\ \big(\bmB_a,\bmSigma_{ab},\hat{\bmSigma}_{ab}\big)(X,Y)~,
				\\
				\sfs_3(X,Y,Z)\ =\ \big(\bmC_a,\bmTheta_{ab}\big)(X,Y,Z)
			\end{gathered}
		\end{equation}
		with local differential forms $\bmA_a\in\Omega^1(U_a,\frd)$, $\bmLambda_{ab}\in\Omega^1(U_{ab},\frh)$, $\bmXi_{abc}\in\Omega^1(U_{abc},\frl)$, $\bmB_a\in\Omega^2(U_a,\frh)$, $\bmSigma_{ab},\hat{\bmSigma}_{ab}\in\Omega^2(U_{ab},\frl)$ with $\bmSigma_{aa}=\hat{\bmSigma}_{aa}=0$, $\bmC_a\in\Omega^3(U_a,\frl)$, and $\bmTheta_{ab}\in\Omega^3(U_{ab},\frl)$ with $\bmTheta_{aa}=\bmC_a$, $\bmLambda_{aa}=0$, and $\bmXi_{aab}=\bmXi_{abb}=0$. As before, the values of these forms on vector fields are the components of \cref{prop:aut3}, e.g.~$\bmXi_{abc}(X)=\Xi_{abc}$ for $\sfs_1(X)=(X,A_a,\Lambda_{ab},\Xi_{abc})$, $\bmSigma_{ab}(X,Y)=\Sigma_{ab}$, and $\bmC_a(X,Y,Z)=C_a$. Since $\sfs_1(X)\in\frD$ for all $X$, \cref{prop:aut3} yields the gluing conditions for $\bmA_a$, $\bmLambda_{ab}$, and $\bmXi_{abc}$.

		\begin{proposition}\label{prop:gauge_tr3}
			The local forms of a higher connection on a principal $3$-bundle satisfy
			\begin{equation}\label{eq:gauge_tr3}
				\begin{aligned}
					\bmA_b\ &=\ d_{ab}^{-1}\bmA_ad_{ab}+d_{ab}^{-1}\rmd d_{ab}-\sft(\bmLambda_{ab})
					\eon
					U_{ab}~,
					\\
					\bmLambda_{ac}\ &=\ \bmLambda_{bc}+d_{bc}^{-1}\acton\bmLambda_{ab}-d_{ac}^{-1}\acton\big(h_{abc}\nabla_ah_{abc}^{-1}\big)-\sft(\bmXi_{abc})
					\eon
					U_{abc}~,
				\end{aligned}
			\end{equation}
			where $\nabla_a\coloneqq\rmd+\bmA_a\acton$, and $\bmXi_{abc}$ is subject to the condition~\eqref{eq:Xi_quad}, or equivalently~\eqref{eq:Xi_quad_explicit}, on $U_{abcd}$, with $X(-)$ replaced by $\rmd$ and $(A_a,\Lambda_{ab},\Xi_{abc})$ by $(\bmA_a,\bmLambda_{ab},\bmXi_{abc})$. No gluing conditions are imposed on $\bmB_a$, $\bmSigma_{ab}$, $\hat{\bmSigma}_{ab}$, $\bmC_a$, and $\bmTheta_{ab}$ by the splitting itself. The first relation in~\eqref{eq:gauge_tr3} is the corresponding gluing relation of~\cite{Saemann:2013pca}.
		\end{proposition}

		\paragraph{Curvatures.}
		By \cref{def:curvature}, the curvature of $\sfs=(\sfs_1,\sfs_2,\sfs_3)$ consists of $\caK_2$, $\caK_3$, and $\caK_4$. By \cref{thm:curvature_local_tensorial}, $\caK_2$ is a $2$-form with values in $\frD$ with vanishing vector field component, $\caK_3$ is a $3$-form with values in the Lie algebra of $\sfM_1\uline{\sfAut}_\scP$, and $\caK_4$ is a $4$-form with values in the Lie algebra of $\sfM_2\uline{\sfAut}_\scP$. In the coordinates of \cref{prop:aut3}, we write
		\begin{equation}\label{eq:curvature_components3}
			\caK_2\ =\ \big(0,\bmF_a,\bmK_{ab},\bmUpsilon_{abc}\big)\,,~~~
			\caK_3\ =\ \big(\bmH_a,\bmomega_{ab},\hat{\bmomega}_{ab}\big)\,,~~~
			\caK_4\ =\ \big(\bmG_a,\bmG^\Theta_{ab}\big)\,,
		\end{equation}
		with $\bmomega_{aa}=\hat{\bmomega}_{aa}=0$ and $\bmG^\Theta_{aa}=\bmG_a$. These components are computed from the values of $\rmd\caA+\mu_1(\caA)+\tfrac12[\caA,\caA]$ at the simplicial simplices of $\CechN{U}\times\Delta^q$, cf.~\eqref{eq:curvature_local}, using the pointwise brackets of the Lie algebras of the $\scG_p$; in particular, $\mu_1$ contributes with the sign $(-1)^r$ on $r$-forms, so that $\bmC_a$ enters $\bmH_a$ with a minus sign, and the half-bracket of $\bmB_a$ with itself contributes $+\{\bmB_a,\bmB_a\}$ to $\bmG_a$. 

		\paragraph{Curvature components on patches.}
		By~\eqref{eq:differential3} and~\eqref{eq:aut3_local_brackets}, the components of the curvatures on the patches $U_a$ are
		\begin{equation}\label{eq:curvatures3}
			\begin{aligned}
				\bmF_a\ &\coloneqq\ \rmd\bmA_a+\tfrac12[\bmA_a,\bmA_a]-\sft(\bmB_a)~,
				\\
				\bmH_a\ &\coloneqq\ \rmd\bmB_a+\bmA_a\acton\bmB_a-\sft(\bmC_a)~,
				\\
				\bmG_a\ &\coloneqq\ \rmd\bmC_a+\bmA_a\acton\bmC_a+\{\bmB_a,\bmB_a\}~,
			\end{aligned}
		\end{equation}
		where the Peiffer lifting of two $\frh$-valued forms includes the wedge product, as in~\cite{Saemann:2013pca}. These are precisely the \uline{$2$-form and $3$-form fake curvatures} and the \uline{$4$-form curvature} of~\cite{Saemann:2013pca}. For $\sfL$ trivial, they reduce to $\bmF_a$ and $\bmH_a$ of~\eqref{eq:curvatures}. 

		\paragraph{Components on double overlaps.}
		The $\Lambda_{ab}$-component of $\caK_2$ is
		\begin{equation}\label{eq:kappa3}
			\begin{aligned}
				\bmK_{ab}\ &\coloneqq\ \nabla_b\bmLambda_{ab}+\tfrac12[\bmLambda_{ab},\bmLambda_{ab}]-\sft(\{\bmLambda_{ab},\bmLambda_{ab}\})
				\\
				&\kern1cm+\bmB_b-d_{ab}^{-1}\acton\bmB_a-\sft(\tilde{\bmsigma}_{ab})\,,
			\end{aligned}
		\end{equation}
		where $\bmsigma_{ab}\coloneqq\bmSigma_{ab}-\hat{\bmSigma}_{ab}$ and $\tilde{\bmsigma}_{ab}\coloneqq d_{ab}^{-1}\acton\bmsigma_{ab}$ are the $2$-form versions of $\sigma_{ab}$ and $\tilde\sigma_{ab}$, cf.~\eqref{eq:differential3} and the proof of \cref{prop:dgLie3}. This reduces to~\eqref{eq:kappa} for $\sfL$ trivial. The $\Sigma_{ab}$- and $\hat\Sigma_{ab}$-components of $\caK_3$ are its values at the simplicial simplices $((x,a,a,b),(0,1,1))$ and~$((x,a,b,b),(0,0,1))$. They involve the brackets of $\frD$ with the Lie algebra of $\sfM_1\uline{\sfAut}_\scP$ at these simplices, which follow from the Lie bracket of the Lie algebra of $\scG_2$, together with~\eqref{eq:differential3}. With $\bmeta_{ab}\coloneqq d_{ab}\acton\bmLambda_{ab}$, they read as
		\begin{equation}\label{eq:omega3}
			\begin{aligned}
				\bmomega_{ab}\ &\coloneqq\ \nabla_a\bmSigma_{ab}-\bmeta_{ab}\acton\bmSigma_{ab}+\{\bmB_a,\bmeta_{ab}\}+\bmC_a-\bmTheta_{ab}~,
				\\
				\hat{\bmomega}_{ab}\ &\coloneqq\ \nabla_a\hat{\bmSigma}_{ab}-\sft(\bmeta_{ab})\acton\hat{\bmSigma}_{ab}-\big\{\bmeta_{ab},\sft(\hat{\bmSigma}_{ab})+d_{ab}\acton\bmB_b\big\}+d_{ab}\acton\bmC_b-\bmTheta_{ab}~,
			\end{aligned}
		\end{equation}
		where $\bmeta_{ab}\acton\bmSigma_{ab}$ denotes the induced action~\eqref{eq:H_on_L}. The $\Theta$-component of $\caK_4$ is computed in \cref{sec:coboundary3} and reads as
		\begin{equation}\label{eq:GTheta}
			\bmG^\Theta_{ab}\ =\ \rmd\bmTheta_{ab}+\big(\bmA_a-\sft(\bmeta_{ab})\big)\acton\bmTheta_{ab}-\big\{\bmeta_{ab},\sft(\bmTheta_{ab})\big\}+\big\{\bmB_a+\sft(\bmSigma_{ab}),\sft(\hat{\bmSigma}_{ab})+d_{ab}\acton\bmB_b\big\}~.
		\end{equation}
		For $a=b$, we have $\bmTheta_{aa}=\bmC_a$, $\bmSigma_{aa}=\hat{\bmSigma}_{aa}=0$, and $\bmeta_{aa}=0$, so that $\bmomega_{aa}=\hat{\bmomega}_{aa}=0$ and~\eqref{eq:GTheta} reduces to $\bmG_a$, as required. The difference of the two components~\eqref{eq:omega3} is independent of $\bmTheta_{ab}$; using the linearisations $Y\acton Z=-\{\sft(Z),Y\}$ of~\eqref{eq:H_on_L} and $\sft(Y)\acton Z=-\{\sft(Z),Y\}-\{Y,\sft(Z)\}$ of axiom~\labelcref{ax:2cm:vi}, we find
		\begin{equation}\label{eq:omega_diff}
			\bmomega_{ab}-\hat{\bmomega}_{ab}\ =\ \nabla_a\bmsigma_{ab}+\{\sft(\bmsigma_{ab}),\bmeta_{ab}\}+\{\bmB_a,\bmeta_{ab}\}+\{\bmeta_{ab},d_{ab}\acton\bmB_b\}+\bmC_a-d_{ab}\acton\bmC_b~.
		\end{equation}

		\paragraph{Component on triple overlaps.}
		The $\Xi_{abc}$-component of $\caK_2$ is computed from the values at the simplicial simplices $((x,a,b,c),(0,0,0))$. Let $\bmz_{abc}$ be the $\frl$-valued $1$-forms obtained from~\eqref{eq:z_Xi} by replacing $(\Lambda_{ab},\Xi_{abc})$ by $(\bmLambda_{ab},\bmXi_{abc})$ and $\nabla^X_a$ by $\nabla_a$. By~\eqref{eq:value_abc}, \eqref{eq:curvature_local}, and~\eqref{eq:pil_bracket}, the $\frl$-component of the value of $\caK_2$ at $((x,a,b,c),(0,0,0))$ is
		\begin{equation}\label{eq:zF}
			\begin{aligned}
				\bmz^{\caK_2}_{abc}\ &=\ \rmd\bmz_{abc}+\big(\bmA_a-\sft(\bmeta_{ab})\big)\acton\bmz_{abc}+(\bmeta_{ab}-\bmeta_{ac})\acton\bmz_{abc}+\tfrac12[\bmz_{abc},\bmz_{abc}]
				\\
				&\kern1cm+\{\bmeta_{ab},\bmeta_{ab}-\bmeta_{ac}\}-\bmsigma_{ac}+\bmsigma_{ab}
				\\
				&\kern1cm+h_{abc}\acton(d_{ab}\acton\bmsigma_{bc})-\big\{h_{abc},(d_{ab}d_{bc})\acton\bmB_c\big\}+h_{abc}\acton\big\{d_{ab}\acton\bmB_b,h_{abc}^{-1}\big\}~,
			\end{aligned}
		\end{equation}
		where the terms involving $\bmsigma$ and $\bmB$ constitute the $\frl$-component of $\mu_1(\sfs_2)$, cf.~the proof of \cref{prop:dgLie3}. The $\Xi$-component $\bmUpsilon_{abc}$ of $\caK_2$ is obtained from $\bmz^{\caK_2}_{abc}$ by solving~\eqref{eq:z_Xi} for $\Xi$, with $X=0$ and with $(A_a,\Lambda_{ab})$ replaced by the components $(\bmF_a,\bmK_{ab})$ of $\caK_2$:
		\begin{equation}\label{eq:Upsilon}
			\begin{aligned}
				\bmUpsilon_{abc}\ &=\ d_{ac}^{-1}\acton\big\{h_{abc},h_{abc}^{-1}(\bmF_a\acton h_{abc})\big\}
				\\
				&\kern1cm+(d_{ab}d_{bc})^{-1}\acton\Big(\big\{h_{abc}^{-1},d_{ac}\acton\bmK_{ac}\big\}-h_{abc}^{-1}\acton\big(\bmz^{\caK_2}_{abc}+\{d_{ab}\acton\bmK_{ab},h_{abc}\}\big)\Big)\,.
			\end{aligned}
		\end{equation}

		\paragraph{Contractible part.}
		We now split off the contractible part of the data on double overlaps, cf.~the discussion following \cref{prop:finite_Aut3}. Let $\frD$ be as in \cref{prop:aut3}, and let $\fra_{\rm red}$ be the graded vector space with $(\fra_{\rm red})_0\coloneqq\frD$, with $(\fra_{\rm red})_{-1}$ consisting of pairs $(B_a,\sigma_{ab})$ of smooth maps $B_a:U_a\rightarrow\frh$ and $\sigma_{ab}:U_{ab}\rightarrow\frl$ with $\sigma_{aa}=0$, and with $(\fra_{\rm red})_{-2}$ consisting of smooth maps $C_a:U_a\rightarrow\frl$.

		\begin{proposition}\label{prop:contraction}
			For a principal $3$-bundle, let $\fra$ be the differential graded Lie algebra $\uline{\fraut}^{\sfQ}_\scP$. The maps
			\begin{equation}
				\begin{gathered}
					\iota\,:\,(B_a,\sigma_{ab})\ \mapsto\ (B_a,0,-\sigma_{ab})~,~~~C_a\ \mapsto\ (C_a,\Theta_{ab}\coloneqq C_a)~,
					\\
					\varpi\,:\,(B_a,\Sigma_{ab},\hat\Sigma_{ab})\ \mapsto\ (B_a,\Sigma_{ab}-\hat\Sigma_{ab})~,~~~(C_a,\Theta_{ab})\ \mapsto\ C_a~,
					\\
					\chi\,:\,(B_a,\Sigma_{ab},\hat\Sigma_{ab})\ \mapsto\ (0,\Theta_{ab}\coloneqq\Sigma_{ab})~,
				\end{gathered}
			\end{equation}
			extended by the identity on $\frD$ for $\iota$ and $\varpi$ and by zero in all other degrees for $\chi$, satisfy $\varpi\circ\iota=\sfid$, $\sfid-\iota\circ\varpi=\mu_1\circ\chi+\chi\circ\mu_1$, $\chi\circ\iota=0$, $\varpi\circ\chi=0$, and $\chi\circ\chi=0$, and $\iota$ and $\varpi$ are chain maps for the differential on $\fra_{\rm red}$ given by
			\begin{equation}\label{eq:differential_red}
				\mu_1^{\rm red}(B,\sigma)\ \coloneqq\ \mu_1(B,0,-\sigma)~,~~~
				\mu_1^{\rm red}(C)\ \coloneqq\ \big(\sft(C_a),d_{ab}\acton C_b-C_a\big)\,.
			\end{equation}
			Moreover, $\ker\varpi=\{(0,\Sigma_{ab},\Sigma_{ab})\}\oplus\{(0,\Theta_{ab})\,|\,\Theta_{aa}=0\}$ is an acyclic differential graded ideal of $\fra$. Hence, $\fra_{\rm red}\cong\fra/\ker\varpi$ is a differential graded Lie algebra with bracket $[x,y]_{\rm red}\coloneqq\varpi[\iota(x),\iota(y)]$, and $\varpi:\fra\rightarrow\fra_{\rm red}$ is a surjective quasi-isomorphism of differential graded Lie algebras that is compatible with the projections onto $\Gamma(TM)$.
		\end{proposition}

		\begin{proof}
			By~\eqref{eq:differential3}, $\mu_1(C,\Theta)=(\sft(C_a),\Theta_{ab}-C_a,\Theta_{ab}-d_{ab}\acton C_b)$, and $\mu_1(B,\Sigma,\hat\Sigma)$ depends on $(\Sigma,\hat\Sigma)$ only through $\Sigma-\hat\Sigma$. The chain map property of $\iota$ and $\varpi$ and the homotopy relations follow directly; e.g.~in degree~$-1$, $(\sfid-\iota\circ\varpi)(B,\Sigma,\hat\Sigma)=(0,\Sigma,\Sigma)=\mu_1(0,\Sigma)=\mu_1(\chi(B,\Sigma,\hat\Sigma))$, and in degree~$-2$, $(\sfid-\iota\circ\varpi)(C,\Theta)=(0,\Theta-C)=\chi(\mu_1(C,\Theta))$. The subspace $\ker\varpi$ is closed under $\mu_1$, and $\mu_1$ maps its degree~$-2$ part isomorphically onto its degree~$-1$ part, so that it is acyclic. It is an ideal: the brackets of $\frD$ with $(0,\Sigma,\Sigma)$ have vanishing $B$-component and, by the $\Sigma$- and $\hat\Sigma$-components of the brackets underlying~\eqref{eq:omega3}, coinciding $\Sigma$- and $\hat\Sigma$-components, since $-\eta\acton\Sigma=\{\sft(\Sigma),\eta\}=-\sft(\eta)\acton\Sigma-\{\eta,\sft(\Sigma)\}$ by the linearisations of~\eqref{eq:H_on_L} and of axiom~\labelcref{ax:2cm:vi}; and all brackets with elements of $\ker\varpi$ of degree~$-2$ or with $(0,\Sigma,\Sigma)$ in degree~$-1$ have vanishing $C$-component, since the $C$-components of the brackets only involve the components $B_a$ and $C_a$, cf.~\eqref{eq:aut3_local_brackets}. Since $\ker\varpi$ is an acyclic ideal and $\varpi$ is a surjective chain map, the remaining statements follow.
		\end{proof}

		Equivalently, $\fra_{\rm red}$ with the bracket $[-,-]_{\rm red}$ is the result of homotopy transfer of the differential graded Lie algebra structure of $\fra$ along the contraction $(\iota,\varpi,\chi)$, cf.~\cite{Loday:2012aa}; all higher transferred brackets vanish: in each tree of the transfer formula, an internal edge carries $\chi$, whose image consists of elements $(0,\Theta)$ of degree~$-2$; since $\fra$ is concentrated in degrees $\geq-2$, such an element can only be bracketed with elements of degree~$0$, which yields again an element of degree~$-2$ with vanishing $C$-component, and this is annihilated both by $\chi$, which vanishes in degree~$-2$, and by $\varpi$. Composing a higher connection with $\varpi$, we obtain an $\fra_{\rm red}$-valued higher connection, the \uline{reduced higher connection}, with local data $(\bmA_a,\bmLambda_{ab},\bmXi_{abc},\bmB_a,\bmsigma_{ab},\bmC_a)$; its curvature is the image of the curvature under $\varpi$, with components $\bmF_a$, $\bmK_{ab}$, $\bmUpsilon_{abc}$, $\bmH_a$, $\bmomega_{ab}-\hat{\bmomega}_{ab}$, and $\bmG_a$. The kernel of $\varpi$ is parametrised by $\bmSigma_{ab}$ and $\bmTheta_{ab}-\bmC_a$, and the corresponding components of the curvature are $\bmomega_{ab}$ and $\bmG^\Theta_{ab}-\bmG_a$; these are the data discarded by passing to the reduced higher connection. Up to the identification $\bmsigma_{ab}=-d_{ab}\acton(\bmSigma^{\rm SW}_{ab}+\{\bmLambda_{ab},\bmLambda_{ab}\})$ of~\eqref{eq:B_gluing3} below, the local data of the reduced higher connection are the field content of a degree-$3$ cochain in the sense of~\cite{Saemann:2013pca}.

		\paragraph{Bianchi identities.}
		With $\nabla_a\coloneqq\rmd+\bmA_a\acton$, the patch curvatures~\eqref{eq:curvatures3} satisfy
		\begin{equation}\label{eq:Bianchi3}
			\begin{gathered}
				\nabla_a\bmF_a\ =\ -\sft(\bmH_a)~,~~~
				\nabla_a\bmH_a\ =\ \bmF_a\acton\bmB_a-\sft(\bmG_a)~,
				\\
				\nabla_a\bmG_a\ =\ \bmF_a\acton\bmC_a+\{\bmH_a,\bmB_a\}+\{\bmB_a,\bmH_a\}~.
			\end{gathered}
		\end{equation}
		These follow from~\eqref{eq:curvatures3}, $\nabla_a\nabla_a=(\rmd\bmA_a+\tfrac12[\bmA_a,\bmA_a])\acton$, and the linearisations
		\begin{equation}
			\sft(Y)\acton Y'\ =\ [Y,Y']-\sft(\{Y,Y'\})
			\eand
			\{\sft(Z),Y\}+\{Y,\sft(Z)\}\ =\ -\sft(Y)\acton Z
		\end{equation}
		of axioms~\labelcref{ax:2cm:ii} and~\labelcref{ax:2cm:vi} of \cref{ex:2cm}, applied to forms with the wedge products taken in the order written; e.g.~$\sft(\bmB_a)\acton\bmB_a=-\sft(\{\bmB_a,\bmB_a\})$, since $[\bmB_a,\bmB_a]=0$ for a $2$-form, and $\sft(\bmB_a)\acton\bmC_a+\{\sft(\bmC_a),\bmB_a\}+\{\bmB_a,\sft(\bmC_a)\}=0$. For $\sfL$ trivial, \eqref{eq:Bianchi3} reduces to~\eqref{eq:Bianchi2}. As in the case of principal $2$-bundles, these are the patch components of the Bianchi identity~\eqref{eq:Bianchi_general}.

		\paragraph{Gluing of curvatures.}
		Since $\caK_2(X,Y)$ is an element of $\frD$ with vanishing vector field component, $(\bmF_a,\bmK_{ab},\bmUpsilon_{abc})$ satisfies~\eqref{eq:A}, \eqref{eq:a3}, and~\eqref{eq:Xi_quad} with $X=0$ and $A_a$ replaced by $\bmF_a$; in particular,
		\begin{equation}\label{eq:curvature_gluing3}
			\begin{aligned}
				\bmF_b\ &=\ d_{ab}^{-1}\bmF_ad_{ab}-\sft(\bmK_{ab})~,
				\\
				\bmK_{ac}\ &=\ \bmK_{bc}+d_{bc}^{-1}\acton\bmK_{ab}-d_{ac}^{-1}\acton\big(h_{abc}(\bmF_a\acton h_{abc}^{-1})\big)-\sft(\bmUpsilon_{abc})~,
			\end{aligned}
		\end{equation}
		as in~\eqref{eq:curvature_gluing}. On quadruple overlaps, the triple overlap component $\bmUpsilon_{abc}$ is most conveniently glued in terms of the $\frl$-valued $2$-forms $\bmz^{\caK_2}_{abc}$ of~\eqref{eq:zF}, which are related to $\bmUpsilon_{abc}$ by~\eqref{eq:Upsilon}. With $\bmeta^{\caK_2}_{ab}\coloneqq d_{ab}\acton\bmK_{ab}$, condition~\eqref{eq:Xi_quad} becomes
		\begin{equation}\label{eq:Upsilon_gluing}
			\bmz^{\caK_2}_{acd}-\bmz^{\caK_2}_{abd}+\bmz^{\caK_2}_{abc}\ =\ \pi_\frl\Big(\Ad_{\tau_{abcd}}\big(\bmz^{\caK_2}_{bcd},\bmeta^{\caK_2}_{bc}-\bmeta^{\caK_2}_{bd},-\bmeta^{\caK_2}_{bc},\bmF_b\big)\Big)
		\end{equation}
		on $U_{abcd}$, where the inhomogeneous term of~\eqref{eq:Xi_quad} is absent since the vector field component of $\caK_2$ vanishes, and $\pi_\frl\circ\Ad$ is given by~\eqref{eq:piAd}.

		The gluing of the $3$-form and $4$-form curvatures follows, as for principal $2$-bundles, by expressing $d_{ab}^{-1}\acton\bmB_a$ and $d_{ab}^{-1}\acton\bmC_a$ in terms of the data on $U_b$. Put
		\begin{equation}\label{eq:nu_sigmatilde}
			\bmnu_{ab}\ \coloneqq\ d_{ab}^{-1}\acton\big(\bmomega_{ab}-\hat{\bmomega}_{ab}\big)\,,
		\end{equation}
		so that $\bmnu_{ab}$ is, up to the action of $d_{ab}^{-1}$, the overlap component in degree~$-1$ of the curvature of the reduced higher connection, cf.~\cref{prop:contraction}, and recall $\nabla'_b$ from~\eqref{eq:nabla_prime}. Then, on $U_{ab}$,
		\begin{subequations}\label{eq:HG_gluing3}
			\begin{align}
				\bmH_b\ &=\ d_{ab}^{-1}\acton\bmH_a-\bmF_b\acton\bmLambda_{ab}+\nabla'_b\bmK_{ab}+\sft\big(\bmnu_{ab}+\{\bmK_{ab},\bmLambda_{ab}\}\big)\,,\label{eq:H_gluing3}
				\\
				\bmG_b\ &=\
				\begin{aligned}[t]
					&d_{ab}^{-1}\acton\bmG_a+\bmF_b\acton\tilde{\bmsigma}_{ab}+\{\bmF_b\acton\bmLambda_{ab},\bmLambda_{ab}\}+\{\bmH_b,\bmLambda_{ab}\}-\{\bmLambda_{ab},\bmH_b\}
					\\
					&-\nabla'_b\big(\bmnu_{ab}+\{\bmK_{ab},\bmLambda_{ab}\}\big)+\{d_{ab}^{-1}\acton\bmB_a,\bmK_{ab}\}+\{\bmK_{ab},d_{ab}^{-1}\acton\bmB_a\}+\{\bmK_{ab},\bmK_{ab}\}~,
				\end{aligned}\label{eq:G_gluing3}
			\end{align}
		\end{subequations}
		where all wedge products are taken in the order written, and $\bmF_b\acton(-)$ denotes the action of the $\frd$-valued form $\bmF_b$ on $\frh$- and $\frl$-valued forms. For $\sfL$ trivial, $\nabla'_b\bmK_{ab}=\nabla_b\bmK_{ab}+[\bmLambda_{ab},\bmK_{ab}]$ by the Peiffer identity, and~\eqref{eq:H_gluing3} reduces to~\eqref{eq:H_gluing}.

		The overlap component $\bmnu_{ab}$, in turn, satisfies a relation on triple overlaps, which is the analogue of the second relation in~\eqref{eq:curvature_gluing3} in degree~$-1$. Let $\hat\caA_{abc}\coloneqq(\bmz_{abc},\bmeta_{ab}-\bmeta_{ac},-\bmeta_{ab},\bmA_a)$ and $\hat\caK_{2,abc}\coloneqq(\bmz^{\caK_2}_{abc},\bmeta^{\caK_2}_{ab}-\bmeta^{\caK_2}_{ac},-\bmeta^{\caK_2}_{ab},\bmF_a)$ be the values of $\sfs_1$ and $\caK_2$ at the simplex $((x,a,b,c),(0,0,0))$ in the coordinates~\eqref{eq:value_abc}. Then, on $U_{abc}$,
		\begin{equation}\label{eq:nu_gluing}
			\begin{aligned}
				d_{ac}\acton\bmnu_{ac}\ &=\ d_{ab}\acton\bmnu_{ab}+h_{abc}\acton\big((d_{ab}d_{bc})\acton\bmnu_{bc}\big)-\big\{h_{abc},(d_{ab}d_{bc})\acton\bmH_c\big\}
				\\
				&\kern1cm+h_{abc}\acton\big\{d_{ab}\acton\bmH_b,h_{abc}^{-1}\big\}-\rmd\bmz^{\caK_2}_{abc}-\pi_\frl\big[\hat\caA_{abc},\hat\caK_{2,abc}\big]\,,
			\end{aligned}
		\end{equation}
		where, by~\eqref{eq:pil_bracket},
		\begin{equation}
			\begin{aligned}
				\rmd\bmz^{\caK_2}_{abc}+\pi_\frl\big[\hat\caA_{abc},\hat\caK_{2,abc}\big]\ &=\ \rmd\bmz^{\caK_2}_{abc}+\big(\bmA_a-\sft(\bmeta_{ab})\big)\acton\bmz^{\caK_2}_{abc}+(\bmeta_{ab}-\bmeta_{ac})\acton\bmz^{\caK_2}_{abc}+[\bmz_{abc},\bmz^{\caK_2}_{abc}]
				\\
				&\kern1cm-\big(\bmF_a-\sft(\bmeta^{\caK_2}_{ab})\big)\acton\bmz_{abc}-(\bmeta^{\caK_2}_{ab}-\bmeta^{\caK_2}_{ac})\acton\bmz_{abc}
				\\
				&\kern1cm+\{\bmeta_{ab},\bmeta^{\caK_2}_{ab}-\bmeta^{\caK_2}_{ac}\}-\{\bmeta^{\caK_2}_{ab},\bmeta_{ab}-\bmeta_{ac}\}~.
			\end{aligned}
		\end{equation}
		The terms on the right-hand side of~\eqref{eq:nu_gluing} that do not involve $\bmz^{\caK_2}_{abc}$, minus $d_{ac}\acton\bmnu_{ac}$, form the $\frl$-component of the value of $\mu_1(\caK_3)$ at $((x,a,b,c),(0,0,0))$, cf.~the proof of \cref{prop:dgLie3}.

		The relations~\eqref{eq:H_gluing3} and~\eqref{eq:nu_gluing} are the $\Lambda$- and the $\frl$-components at $((x,a,b,c),(0,0,0))$, respectively, of the Bianchi identity
		\begin{equation}\label{eq:Bianchi_F_conv}
			\rmd\caK_2+[\hat\caA,\caK_2]\ =\ \mu_1(\caK_3)~,
		\end{equation}
		which is the component in degree~$0$ of $\rmd\caK+\mu_1(\caK)+[\caA,\caK]=0$ for $\caK=\caK_2+\caK_3+\caK_4$, cf.~\eqref{eq:Bianchi_general}. Here, $\hat\caA$ denotes the values of $\sfs_1$, the bracket is that of $\frD$, and $\mu_1$ acts on the values of $\caK_3$ as on elements of the Lie algebra of $\sfM_1\uline{\sfAut}_\scP$, cf.~\eqref{eq:differential3}, i.e.~without the sign $(-1)^r$ of~\eqref{eq:form_signs}, which, for the $3$-form $\caK_3$, has been moved to the right-hand side. For instance, the $\frd$-component of~\eqref{eq:Bianchi_F_conv} is the first relation in~\eqref{eq:Bianchi3}, and its $\Lambda$-component is $\nabla'_b\bmK_{ab}-\bmF_b\acton\bmLambda_{ab}+\sft(\{\bmK_{ab},\bmLambda_{ab}\})=\bmH_b-d_{ab}^{-1}\acton\bmH_a-\sft(\bmnu_{ab})$, which is~\eqref{eq:H_gluing3}. The $\frl$-component of the left-hand side of~\eqref{eq:Bianchi_F_conv} at $((x,a,b,c),(0,0,0))$ is $\rmd\bmz^{\caK_2}_{abc}+\pi_\frl[\hat\caA_{abc},\hat\caK_{2,abc}]$, cf.~\eqref{eq:z_bracket}, and that of the right-hand side consists of these terms, which yields~\eqref{eq:nu_gluing}.

		The relation~\eqref{eq:G_gluing3}, which is not contained in~\eqref{eq:Bianchi_F_conv}, and, alternatively, \eqref{eq:H_gluing3} follow by direct computation. Put $\bmbeta_{ab}\coloneqq d_{ab}^{-1}\acton\bmB_a$ and $\bmgamma_{ab}\coloneqq d_{ab}^{-1}\acton\bmC_a$. By the $\sfD$-equivariance of $\sft$ and of the Peiffer lifting, $d_{ab}^{-1}\acton\bmH_a=\nabla'_b\bmbeta_{ab}-\sft(\bmgamma_{ab})$ and $d_{ab}^{-1}\acton\bmG_a=\nabla'_b\bmgamma_{ab}+\{\bmbeta_{ab},\bmbeta_{ab}\}$. By~\eqref{eq:kappa3} and~\eqref{eq:omega_diff}, acting with $d_{ab}^{-1}$ and using $d_{ab}^{-1}\acton\nabla_a(d_{ab}\acton\tilde{\bmsigma}_{ab})=\nabla_b\tilde{\bmsigma}_{ab}+\sft(\bmLambda_{ab})\acton\tilde{\bmsigma}_{ab}$, which follows from~\eqref{eq:gauge_tr3}, together with the linearisation of axiom~\labelcref{ax:2cm:vi},
		\begin{equation}
			\begin{aligned}
				\bmbeta_{ab}\ &=\ \bmB_b+\nabla_b\bmLambda_{ab}+\tfrac12[\bmLambda_{ab},\bmLambda_{ab}]-\sft(\{\bmLambda_{ab},\bmLambda_{ab}\})-\sft(\tilde{\bmsigma}_{ab})-\bmK_{ab}~,
				\\
				\bmgamma_{ab}\ &=\ \bmC_b+\bmnu_{ab}-\nabla_b\tilde{\bmsigma}_{ab}+\{\bmLambda_{ab},\sft(\tilde{\bmsigma}_{ab})\}-\{\bmbeta_{ab},\bmLambda_{ab}\}-\{\bmLambda_{ab},\bmB_b\}~,
			\end{aligned}
		\end{equation}
		which, for $\bmK_{ab}=\bmnu_{ab}=0$, become the gluing relations~\eqref{eq:B_gluing3} and~\eqref{eq:C_gluing3} below. We insert these expressions and use $\nabla_b\nabla_b=(\bmF_b+\sft(\bmB_b))\acton$, $\nabla_b\bmB_b=\bmH_b+\sft(\bmC_b)$, the graded Leibniz rules for $\nabla_b$ and for $\sft(\bmLambda_{ab})\acton$ acting on brackets and Peiffer liftings, the graded Jacobi identity, and the linearisations
		\begin{equation}
			\begin{gathered}
				\sft(\bmY_1)\acton\bmY_2\ =\ [\bmY_1,\bmY_2]-\sft(\{\bmY_1,\bmY_2\})\,,
				\\
				\sft(\bmY_1)\acton\bmZ_1\ =\ -(-1)^{rs}\{\sft(\bmZ_1),\bmY_1\}-\{\bmY_1,\sft(\bmZ_1)\}~,
				\\
				\{\sft(\bmZ_1),\sft(\bmZ_2)\}\ =\ [\bmZ_1,\bmZ_2]
			\end{gathered}
		\end{equation}
		of axioms~\labelcref{ax:2cm:ii}, \labelcref{ax:2cm:vi}, and~\labelcref{ax:2cm:iii} of \cref{ex:2cm}, for $\frh$-valued forms $\bmY_{1,2}$ and $\frl$-valued forms $\bmZ_{1,2}$, where $r$ and $s$ are the form degrees of $\bmY_1$ and $\bmZ_1$. All terms not involving the curvature components then cancel pairwise.

		\paragraph{Unadjusted and filled connections.}
		As for principal $2$-bundles, the overlap components of the curvature are additional data, subject to~\eqref{eq:curvature_gluing3} and~\eqref{eq:nu_gluing}, and in order to obtain concrete gluing relations for the higher-form potentials, we can choose to fix them. We use the following terminology, which extends \cref{def:terminology2}.

		\begin{definition}\label{def:terminology3}
			Let $\sfs$ be a higher connection on a principal $3$-bundle.
			\begin{enumerate}
				\item\label{def:terminology3:i} The \uline{patch curvatures} of $\sfs$ are the $2$-form and $3$-form fake curvatures $\bmF_a$ and $\bmH_a$ and the $4$-form curvature $\bmG_a$ of~\eqref{eq:curvatures3}, and its \uline{overlap curvature} consists of the overlap components $\bmK_{ab}$, $\bmUpsilon_{abc}$, and $\bmnu_{ab}$ of the curvature of the reduced higher connection, cf.~\eqref{eq:kappa3}, \eqref{eq:Upsilon}, and~\eqref{eq:nu_sigmatilde}.
				\item\label{def:terminology3:ii} The higher connection $\sfs$ is \uline{fake-flat} if $\bmF_a=0$ and $\bmH_a=0$, and \uline{flat} if its curvature vanishes, $\caK=0$, i.e.~if, in addition, $\bmG_a=0$, its overlap curvature vanishes, and $\hat{\bmomega}_{ab}=0$; the remaining component $\bmG^\Theta_{ab}$ of $\caK_4$ then vanishes, since $\bmG^\Theta_{ab}=\bmG_a$ by \cref{thm:filled}~\labelcref{thm:filled:iii}, cf.~the discussion following \cref{thm:filled3}.
				\item\label{def:terminology3:iii} The higher connection $\sfs$ is \uline{unadjusted} if its overlap curvature vanishes, i.e.~if $\bmK_{ab}=0$, $\bmUpsilon_{abc}=0$, and $\bmomega_{ab}=\hat{\bmomega}_{ab}$.
			\end{enumerate}
			Adjusted connections on principal $3$-bundles are defined in \cref{def:adjusted3}.
		\end{definition}

		\noindent Note that fake flatness for principal $3$-bundles includes the vanishing of the $3$-form fake curvature $\bmH_a$, as in~\cite{Saemann:2013pca}; where only $\bmF_a=0$ is required, we say so explicitly.

		For unadjusted connections, we obtain the following gluing conditions for the $2$- and $3$-form potentials and the curvatures. In terms of $\tilde{\bmsigma}_{ab}$, the condition $\bmK_{ab}=0$ is equivalent to
		\begin{equation}\label{eq:B_gluing3}
			\begin{gathered}
				\bmB_b\ =\ d_{ab}^{-1}\acton\bmB_a-\nabla_b\bmLambda_{ab}-\tfrac12[\bmLambda_{ab},\bmLambda_{ab}]-\sft(\bmSigma^{\rm SW}_{ab})~,
				\\
				\bmSigma^{\rm SW}_{ab}\ \coloneqq\ -\{\bmLambda_{ab},\bmLambda_{ab}\}-\tilde{\bmsigma}_{ab}~,
			\end{gathered}
		\end{equation}
		which is the gluing relation of~\cite{Saemann:2013pca} with $\bmSigma_{ab}$ there identified with $\bmSigma^{\rm SW}_{ab}$.

		The condition $\hat{\bmomega}_{ab}=0$ merely determines $\bmTheta_{ab}$, whereas $\bmomega_{ab}-\hat{\bmomega}_{ab}=0$, which is independent of $\bmTheta_{ab}$, is equivalent to a gluing relation for $\bmC$: acting with $d_{ab}^{-1}$ on~\eqref{eq:omega_diff} and using $d_{ab}^{-1}\acton\nabla_a(d_{ab}\acton\tilde{\bmsigma}_{ab})=\nabla_b\tilde{\bmsigma}_{ab}+\sft(\bmLambda_{ab})\acton\tilde{\bmsigma}_{ab}$, which follows from~\eqref{eq:gauge_tr3}, the terms involving $\{\sft(\tilde{\bmsigma}_{ab}),\bmLambda_{ab}\}$ cancel, and $\bmomega_{ab}-\hat{\bmomega}_{ab}=0$ becomes
		\begin{equation}\label{eq:C_gluing3}
			\bmC_b\ =\ d_{ab}^{-1}\acton\bmC_a+\nabla_b\tilde{\bmsigma}_{ab}-\{\bmLambda_{ab},\sft(\tilde{\bmsigma}_{ab})\}+\{d_{ab}^{-1}\acton\bmB_a,\bmLambda_{ab}\}+\{\bmLambda_{ab},\bmB_b\}~,
		\end{equation}
		where we have used~\eqref{eq:gauge_tr3} and the linearisations of axioms~\labelcref{ax:2cm:ii} and~\labelcref{ax:2cm:vi} of \cref{ex:2cm}. If, in addition, $\bmK_{ab}=0$, then inserting $\tilde{\bmsigma}_{ab}=-\bmSigma^{\rm SW}_{ab}-\{\bmLambda_{ab},\bmLambda_{ab}\}$, which is the definition of $\bmSigma^{\rm SW}_{ab}$ in~\eqref{eq:B_gluing3}, and using the gluing relation in~\eqref{eq:B_gluing3} to replace $d_{ab}^{-1}\acton\bmB_a$ turns~\eqref{eq:C_gluing3} into
		\begin{equation}\label{eq:C_gluing3_SW}
			\begin{aligned}
				\bmC_b\ &=\ d_{ab}^{-1}\acton\bmC_a-\nabla'_b\bmSigma^{\rm SW}_{ab}+\{\bmB_b,\bmLambda_{ab}\}+\{\bmLambda_{ab},\bmB_b\}
				\\
				&\kern1cm+\{\bmLambda_{ab},\nabla_b\bmLambda_{ab}\}+\tfrac12\{[\bmLambda_{ab},\bmLambda_{ab}],\bmLambda_{ab}\}+\{\bmLambda_{ab},\sft(\{\bmLambda_{ab},\bmLambda_{ab}\})\}~.
			\end{aligned}
		\end{equation}
		This is the gluing relation of~\cite{Saemann:2013pca}.

		For the curvatures of an unadjusted connection, we have $\bmnu_{ab}=0$, and~\eqref{eq:HG_gluing3} becomes
		\begin{equation}\label{eq:HG_gluing3_unadjusted}
			\begin{aligned}
				\bmH_b\ &=\ d_{ab}^{-1}\acton\bmH_a-\bmF_b\acton\bmLambda_{ab}~,
				\\
				\bmG_b\ &=\ d_{ab}^{-1}\acton\bmG_a+\bmF_b\acton\tilde{\bmsigma}_{ab}+\{\bmF_b\acton\bmLambda_{ab},\bmLambda_{ab}\}+\{\bmH_b,\bmLambda_{ab}\}-\{\bmLambda_{ab},\bmH_b\}~,
			\end{aligned}
		\end{equation}
		with $\tilde{\bmsigma}_{ab}=-\bmSigma^{\rm SW}_{ab}-\{\bmLambda_{ab},\bmLambda_{ab}\}$ by~\eqref{eq:B_gluing3}. Moreover, by the second relation in~\eqref{eq:curvature_gluing3}, $\bmK=0$ alone fixes $\sft(\bmUpsilon_{abc})=-d_{ac}^{-1}\acton(h_{abc}(\bmF_a\acton h_{abc}^{-1}))$, and so unadjusted connections satisfy the consistency condition
		\begin{equation}\label{eq:F_constraint3}
			d_{ac}^{-1}\acton\big(h_{abc}(\bmF_a\acton h_{abc}^{-1})\big)\ =\ 0
		\end{equation}
		of~\cite{Rist:2022hci} on $U_{abc}$, as for principal $2$-bundles, cf.~\eqref{eq:Rist_consistency}. Similarly, \eqref{eq:nu_gluing} with $\bmnu=0$ becomes a constraint on the $3$-form curvature on triple overlaps, in which $\bmz^{\caK_2}_{abc}$ is determined by $\bmF_a$ via~\eqref{eq:z_Xi}, since $\bmK_{ab}=0$ and $\bmUpsilon_{abc}=0$. This is the analogue, one degree lower, of the consistency condition~\eqref{eq:Rist_consistency}. In particular, if, in addition, $\bmF=0$, then $\bmz^{\caK_2}_{abc}=0$, the $3$-form curvature glues covariantly, and~\eqref{eq:nu_gluing} reduces to
		\begin{equation}\label{eq:H_constraint3}
			\big\{h_{abc},(d_{ab}d_{bc})\acton\bmH_c\big\}\ =\ h_{abc}\acton\big\{d_{ab}\acton\bmH_b,h_{abc}^{-1}\big\}\,,
		\end{equation}
		and if $\bmF=0$ and $\bmH=0$, then also $\bmG$ glues covariantly.

		These are the gluing relations of~\cite{Saemann:2013pca} on double overlaps. On triple and quadruple overlaps, \cite{Saemann:2013pca} does not state the corresponding relations explicitly, and our conditions provide them: since $\bmK=0$ fixes $\sft(\bmUpsilon_{abc})$, the condition $\bmUpsilon=0$ is an $\frl$-valued triple-overlap relation for $\bmSigma^{\rm SW}_{ab}$ whose image under $\sft$ is, together with~\eqref{eq:F_constraint3}, the consistency of~\eqref{eq:B_gluing3} on triple overlaps. For $\bmF=0$, in particular in the fake-flat setting of~\cite{Saemann:2013pca}, \eqref{eq:Upsilon} shows that $\bmUpsilon=0$ is equivalent to $\bmz^{\caK_2}=0$, which, with $\bmsigma_{ab}=-d_{ab}\acton(\bmSigma^{\rm SW}_{ab}+\{\bmLambda_{ab},\bmLambda_{ab}\})$ by~\eqref{eq:B_gluing3}, is an explicit relation for $\bmSigma^{\rm SW}$ on triple overlaps, cf.~\eqref{eq:zF}. Likewise, \eqref{eq:Xi_quad} for the connection forms, cf.~\cref{prop:gauge_tr3}, supplies the condition on $\bmXi_{abc}$ on quadruple overlaps.

		\begin{theorem}\label{thm:filled3}
			A higher connection on a principal $3$-bundle is filled in the sense of \cref{def:filled} if and only if it is unadjusted and fake-flat, $\bmF_a=0$ and $\bmH_a=0$, and, in addition, $\hat{\bmomega}_{ab}=0$, which merely fixes $\bmTheta_{ab}$, cf.~\eqref{eq:omega3}. That is,
			\begin{equation}
				\bmF_a\ =\ 0~,~~~
				\bmK_{ab}\ =\ 0~,~~~
				\bmUpsilon_{abc}\ =\ 0~,~~~
				\bmH_a\ =\ 0~,~~~
				\bmomega_{ab}\ =\ 0~,
				\eand
				\hat{\bmomega}_{ab}\ =\ 0~.
			\end{equation}
		\end{theorem}

		\begin{proof}
			Here, $n=3$, and so a higher connection is filled if and only if $\caK_2$ and $\caK_3$ vanish, cf.~\eqref{eq:curvature_components3}.
		\end{proof}

		By \cref{thm:filled}~\labelcref{thm:filled:iii} with $n=3$, $\mu_1(\caK_4)=0$ and $\nabla^\sfs\caK_4=0$, which, by~\eqref{eq:differential3} and~\eqref{eq:Bianchi3}, mean that
		\begin{equation}
			\sft(\bmG_a)\ =\ 0~,~~~
			\bmG_b\ =\ d_{ab}^{-1}\acton\bmG_a~,~~~
			\bmG^\Theta_{ab}\ =\ \bmG_a~,
			\eand
			\nabla_a\bmG_a\ =\ 0~,
		\end{equation}
		i.e.~the $4$-form curvature takes values in $\ker(\sft:\frl\rightarrow\frh)$, glues covariantly, and is covariantly closed with respect to the fake-flat connection given on the patches by $\rmd+\bmA_a\acton$; the last relation is~\eqref{eq:Bianchi3} for $\bmF=\bmH=0$.

		\subsection{Gauge and higher gauge transformations}\label{ssec:gauge3}

		We make the gauge and higher gauge transformations explicit, cf.~\cref{prop:gauge3,prop:higher_gauge3}, and show that the behaviour of the overlap curvature under gauge transformations is as for principal $2$-bundles, with the $3$-form fake curvature $\bmH_a$ playing the role of the fake curvature for the overlap component $\bmomega_{ab}-\hat{\bmomega}_{ab}$ one degree lower, cf.~\cref{thm:kappa_gauge3}.

		\paragraph{Gauge parameters.}
		Since $\uline{\frgauge}^{\sfQ}_\scP$ is concentrated in degrees $-2$, $-1$, and $0$, a gauge parameter, cf.~\cref{def:gauge}, consists of $\caX_0=(0,\alpha_a,\lambda_{ab},\xi_{abc})\in\frD$, i.e.~$(\alpha,\lambda,\xi)$ satisfy~\eqref{eq:A}, \eqref{eq:a3}, and~\eqref{eq:Xi_quad} with $X=0$, of $\caX_1(X)=-(\bmtheta_a,\bmvartheta_{ab},\hat\bmvartheta_{ab})(X)$, with the sign of \cref{tab:signs}, where $\bmtheta_a\in\Omega^1(U_a,\frh)$ and $\bmvartheta_{ab},\hat\bmvartheta_{ab}\in\Omega^1(U_{ab},\frl)$ with $\bmvartheta_{aa}=\hat\bmvartheta_{aa}=0$, and of $\caX_2(X,Y)=(\bmvarphi_a,\bmvarphi^\Theta_{ab})(X,Y)$ with $\bmvarphi_a\in\Omega^2(U_a,\frl)$ and $\bmvarphi^\Theta_{ab}\in\Omega^2(U_{ab},\frl)$ with $\bmvarphi^\Theta_{aa}=\bmvarphi_a$, $\lambda_{aa}=0$, and $\xi_{aab}=\xi_{abb}=0$.

		Since the projection $\varpi$ of \cref{prop:contraction} is a morphism of differential graded Lie algebras compatible with the projections onto $\Gamma(TM)$, it induces a morphism of convolution algebras, which maps $\frG$ to the corresponding algebra for $\fra_{\rm red}$ and commutes with $\nabla^\sfs$ and the brackets. In particular, $\varpi(\delta_\caX\sfs)=\sfd_\rmconv(\varpi\caX)+[\varpi\sfs,\varpi\caX]$: the reduced higher connection transforms under the \uline{reduced gauge parameter} $\varpi\caX=(\alpha_a,\lambda_{ab},\xi_{abc};\bmtheta_a,\bmvartheta_{ab}-\hat\bmvartheta_{ab};\bmvarphi_a)$, whilst the complementary component $\bmvartheta_{ab}$, at fixed $\bmvartheta_{ab}-\hat\bmvartheta_{ab}$, and $\bmvarphi^\Theta_{ab}$ only act on the contractible part, cf.~the homotopy $\chi$ in \cref{prop:contraction}. We therefore restrict to the reduced data, here and for the higher gauge transformations below.

		We write
		\begin{equation}
			\bmeta_{ab}\ =\ d_{ab}\acton\bmLambda_{ab}~,~~~
			\eta^\alpha_{ab}\ \coloneqq\ d_{ab}\acton\lambda_{ab}~,~~~
			\bmsigma_{ab}\ =\ \bmSigma_{ab}-\hat{\bmSigma}_{ab}~,~~~
			\bmsigma^\vartheta_{ab}\ \coloneqq\ \bmvartheta_{ab}-\hat\bmvartheta_{ab}~,
		\end{equation}
		and we let $\hat\caX_{abc}\coloneqq(z^\alpha_{abc},\eta^\alpha_{ab}-\eta^\alpha_{ac},-\eta^\alpha_{ab},\alpha_a)$ be the value of $\caX_0$ at $((x,a,b,c),(0,0,0))$ in the coordinates~\eqref{eq:value_abc}, where $z^\alpha_{abc}$ is obtained from~\eqref{eq:z_Xi} with $X=0$ and $(A,\Lambda,\Xi)$ replaced by $(\alpha,\lambda,\xi)$, and $\hat\caA_{abc}$ is given in~\eqref{eq:nu_gluing}.

		\begin{proposition}\label{prop:gauge3}
			\begin{enumerate}
				\item\label{prop:gauge3:i} Under the infinitesimal gauge transformation~\eqref{eq:gauge_general}, the patch components of a higher connection on a principal $3$-bundle transform as
				\begin{equation}\label{eq:gauge3_patch}
					\begin{aligned}
						\delta\bmA_a\ &=\ \nabla_a\alpha_a+\sft(\bmtheta_a)~,
						\\
						\delta\bmB_a\ &=\ \nabla_a\bmtheta_a-\alpha_a\acton\bmB_a+\sft(\bmvarphi_a)~,
						\\
						\delta\bmC_a\ &=\ \nabla_a\bmvarphi_a-\alpha_a\acton\bmC_a-\{\bmB_a,\bmtheta_a\}-\{\bmtheta_a,\bmB_a\}~,
					\end{aligned}
				\end{equation}
				where all Peiffer liftings of forms include the wedge product in the order written.
				\item\label{prop:gauge3:ii} The components of the reduced higher connection on double overlaps transform as
				\begin{subequations}\label{eq:gauge3_overlap}
					\begin{align}
						\delta\bmLambda_{ab}\ &=\ \nabla_b\lambda_{ab}+[\bmLambda_{ab},\lambda_{ab}]-\sft\big(\{\bmLambda_{ab},\lambda_{ab}\}-\{\lambda_{ab},\bmLambda_{ab}\}\big)-\alpha_b\acton\bmLambda_{ab}
						\notag
						\\
						&\kern1cm+d_{ab}^{-1}\acton\bmtheta_a-\bmtheta_b+\sft\big(d_{ab}^{-1}\acton\bmsigma^\vartheta_{ab}\big)\,,\label{eq:gauge3_Lambda}
						\\
						\delta\bmsigma_{ab}\ &=\ \nabla_a\bmsigma^\vartheta_{ab}-\{\sft(\bmsigma^\vartheta_{ab}),\bmeta_{ab}\}-\{\bmtheta_a,\bmeta_{ab}\}+\{\bmeta_{ab},d_{ab}\acton\bmtheta_b\}
						\notag
						\\
						&\kern1cm-\alpha_a\acton\bmsigma_{ab}-\{\sft(\bmsigma_{ab}),\eta^\alpha_{ab}\}-\{\bmB_a,\eta^\alpha_{ab}\}-\{\eta^\alpha_{ab},d_{ab}\acton\bmB_b\}
						\notag
						\\
						&\kern1cm-\bmvarphi_a+d_{ab}\acton\bmvarphi_b~.\label{eq:gauge3_sigma}
					\end{align}
				\end{subequations}
				\item\label{prop:gauge3:iii} The variation of $\bmXi_{abc}$ is obtained from that of the $\frl$-valued $1$-forms $\bmz_{abc}$ of \cref{ssec:3-connection} by solving~\eqref{eq:z_Xi} for $\Xi_{abc}$ as in~\eqref{eq:Upsilon}, with $(\bmF_a,\bmK_{ab},\bmz^{\caK_2}_{abc})$ replaced by $(\delta\bmA_a,\delta\bmLambda_{ab},\delta\bmz_{abc})$, where
				\begin{equation}\label{eq:gauge3_z}
					\begin{aligned}
						\delta\bmz_{abc}\ &=\ \rmd z^\alpha_{abc}+\pi_\frl[\hat\caA_{abc},\hat\caX_{abc}]+\bmsigma^\vartheta_{ac}-\bmsigma^\vartheta_{ab}-h_{abc}\acton(d_{ab}\acton\bmsigma^\vartheta_{bc})
						\\
						&\kern1cm+\big\{h_{abc},(d_{ab}d_{bc})\acton\bmtheta_c\big\}-h_{abc}\acton\big\{d_{ab}\acton\bmtheta_b,h_{abc}^{-1}\big\}~,
					\end{aligned}
				\end{equation}
				and where $\pi_\frl[\hat\caA_{abc},\hat\caX_{abc}]$ is given by the terms other than $\rmd\bmz^{\caK_2}_{abc}$ in the expression following~\eqref{eq:nu_gluing}, with $(\bmF_a,\bmeta^{\caK_2}_{ab},\bmz^{\caK_2}_{abc})$ replaced by $(\alpha_a,\eta^\alpha_{ab},z^\alpha_{abc})$.
				\item\label{prop:gauge3:iv} The patch curvatures and the overlap curvature $\bmK_{ab}$ transform as
				\begin{subequations}
					\begin{equation}\label{eq:gauge3_curvatures}
						\begin{gathered}
							\delta\bmF_a\ =\ [\bmF_a,\alpha_a]~,~~~
							\delta\bmH_a\ =\ \bmF_a\acton\bmtheta_a-\alpha_a\acton\bmH_a~,
							\\
							\delta\bmG_a\ =\ \bmF_a\acton\bmvarphi_a-\{\bmH_a,\bmtheta_a\}+\{\bmtheta_a,\bmH_a\}-\alpha_a\acton\bmG_a~,
							\\
							\delta\bmK_{ab}\ =\ [\bmK_{ab},\lambda_{ab}]-\sft\big(\{\bmK_{ab},\lambda_{ab}\}-\{\lambda_{ab},\bmK_{ab}\}\big)+\bmF_b\acton\lambda_{ab}-\alpha_b\acton\bmK_{ab}~,
						\end{gathered}
					\end{equation}
					and the remaining overlap components of the curvature of the reduced higher connection transform as
					\begin{equation}\label{eq:gauge3_curvatures_overlap}
						\begin{aligned}
							\delta\bmz^{\caK_2}_{abc}\ &=\ \pi_\frl[\hat\caK_{2,abc},\hat\caX_{abc}]~,
							\\
							\delta(\bmomega_{ab}-\hat{\bmomega}_{ab})\ &=\ \bmF_a\acton\bmsigma^\vartheta_{ab}+\{\sft(\bmsigma^\vartheta_{ab}),\bmeta^{\caK_2}_{ab}\}+\{\bmtheta_a,\bmeta^{\caK_2}_{ab}\}+\{\bmeta^{\caK_2}_{ab},d_{ab}\acton\bmtheta_b\}
							\\
							&\kern1cm-\alpha_a\acton(\bmomega_{ab}-\hat{\bmomega}_{ab})-\{\sft(\bmomega_{ab}-\hat{\bmomega}_{ab}),\eta^\alpha_{ab}\}
							\\
							&\kern1cm-\{\bmH_a,\eta^\alpha_{ab}\}-\{\eta^\alpha_{ab},d_{ab}\acton\bmH_b\}~,
						\end{aligned}
					\end{equation}
				\end{subequations}
				with $\hat\caK_{2,abc}$ and $\bmeta^{\caK_2}_{ab}=d_{ab}\acton\bmK_{ab}$ as in~\eqref{eq:nu_gluing} and~\eqref{eq:Upsilon_gluing}.
			\end{enumerate}
		\end{proposition}

		\begin{proof}
			All statements follow from \cref{thm:gauge_general}, applied to the reduced higher connection, by evaluating~\eqref{eq:gauge_local} and $\delta\caK=[\caK,\caX]$ at the simplicial simplices used in \cref{ssec:3-connection}. Since $\caX$ enters linearly, each formula is obtained from the corresponding curvature component by polarisation: the terms of the curvature linear in $\caA$ yield $\rmd\caX+\mu_1(\caX)$, with the sign $(-1)^r$ of $\mu_1$ on $r$-forms, and the terms bilinear in $\caA$ yield $[\caA,\caX]$, with the signs of \cref{thm:curvature_local} and the graded commutativity of forms taken into account.

			Explicitly, \labelcref{prop:gauge3:i} follows from~\eqref{eq:curvatures3}, \eqref{eq:differential3}, and~\eqref{eq:aut3_local_brackets}, where, for the $2$-form $\bmB_a$ and the $1$-form $\bmtheta_a$, the bracket of elements of degree~$-1$ in~\eqref{eq:aut3_local_brackets} together with the sign rule~\eqref{eq:form_signs} gives $[\bmB_a,\bmtheta_a]=-\{\bmB_a,\bmtheta_a\}-\{\bmtheta_a,\bmB_a\}$. The variation~\eqref{eq:gauge3_Lambda} follows from the $\Lambda$-component of the bracket of $\frD$ described after~\eqref{eq:differential3} and from~\eqref{eq:differential3}, \eqref{eq:gauge3_sigma} from the terms of~\eqref{eq:omega_diff} that are linear and bilinear in the connection forms, and~\eqref{eq:gauge3_z} from~\eqref{eq:zF} and the polarised bracket following~\eqref{eq:nu_gluing}. Part~\labelcref{prop:gauge3:iv} follows in the same way from $\delta\caK=[\caK,\caX]$.

			As a consistency check, the patch formulas~\eqref{eq:gauge3_patch} and~\eqref{eq:gauge3_curvatures} for $\bmF$, $\bmH$, and $\bmG$ can also be verified directly from~\eqref{eq:curvatures3}, using the linearisations of axioms~\labelcref{ax:2cm:ii} and~\labelcref{ax:2cm:vi} of \cref{ex:2cm} as in the derivation of~\eqref{eq:Bianchi3}. Moreover, for $\sfL$ trivial, \cref{prop:gauge3} reduces to \cref{prop:gauge2}.
		\end{proof}

		The transformations~\eqref{eq:gauge3_patch} are the linearisations of the degree-$3$ coboundary relations of~\cite{Saemann:2013pca} at $g_a=\unit+\alpha_a$, with the gauge parameters identified as in \cref{tab:conventions}, and the transformations of the patch curvatures~\eqref{eq:gauge3_curvatures} are those obtained by linearising these coboundary relations. The transformations of the overlap data, which are not stated explicitly in~\cite{Saemann:2013pca}, are given by~\eqref{eq:gauge3_overlap} and~\eqref{eq:gauge3_z}. The commutator of two gauge parameters follows from the brackets of \cref{prop:dgLie3}. As for principal $2$-bundles, the $3$-form fake curvature is gauge covariant only up to the term $\bmF_a\acton\bmtheta_a$, and the $4$-form curvature only up to terms involving $\bmF_a$ and $\bmH_a$; the gauge-for-gauge transformations act by the curvature, cf.~\cref{prop:higher_gauge3}~\labelcref{prop:higher_gauge3:i} below. These features are removed by imposing fake flatness, $\bmF_a=0$ and $\bmH_a=0$, cf.~\cite{Saemann:2013pca}, except for the gauge-for-gauge change of $\bmsigma_{ab}$, which also involves $\bmK_{ab}$ and vanishes if, in addition, $\bmK_{ab}=0$.

		\paragraph{Higher gauge transformations.}
		Correspondingly, there are higher gauge parameters of orders $1$ and $2$, and we again restrict to the reduced data. A reduced higher gauge parameter of order~$1$ consists of its arity-$0$ component $(\beta_a,\upsilon_{ab})\in(\fra_{\rm red})_{-1}$, i.e.~of smooth maps $\beta_a:U_a\rightarrow\frh$ and $\upsilon_{ab}:U_{ab}\rightarrow\frl$ with $\upsilon_{aa}=0$, and of its arity-$1$ component $\bmgamma_a\in\Omega^1(U_a,\frl)$, whilst a reduced higher gauge parameter of order~$2$ consists of its arity-$0$ component, i.e.~of smooth maps $\rho_a:U_a\rightarrow\frl$. The components $\bmgamma_a$ are the $1$-form higher gauge parameters, which have no analogue for principal $2$-bundles.

		\begin{proposition}\label{prop:higher_gauge3}
			\begin{enumerate}
				\item\label{prop:higher_gauge3:i} The higher gauge transformation of order~$1$ with parameter $\caY=(\beta_a,\upsilon_{ab};\bmgamma_a)$ shifts the reduced gauge parameters $(\alpha_a,\lambda_{ab},\xi_{abc};\bmtheta_a,\bmsigma^\vartheta_{ab};\bmvarphi_a)$ by
				\begin{equation}\label{eq:higher_gauge3_1}
					\begin{aligned}
						\delta\alpha_a\ &=\ -\sft(\beta_a)~,~~~
						\delta\lambda_{ab}\ =\ \beta_b-d_{ab}^{-1}\acton\beta_a-\sft\big(d_{ab}^{-1}\acton \upsilon_{ab}\big)\,,
						\\
						\delta\bmtheta_a\ &=\ \nabla_a\beta_a-\sft(\bmgamma_a)~,
						\\
						\delta\bmsigma^\vartheta_{ab}\ &=\ \nabla_a\upsilon_{ab}+\{\sft(\upsilon_{ab}),\bmeta_{ab}\}+\{\beta_a,\bmeta_{ab}\}+\{\bmeta_{ab},d_{ab}\acton\beta_b\}+\bmgamma_a-d_{ab}\acton\bmgamma_b~,
						\\
						\delta\bmvarphi_a\ &=\ \nabla_a\bmgamma_a+\{\bmB_a,\beta_a\}+\{\beta_a,\bmB_a\}~,
					\end{aligned}
				\end{equation}
				and $\delta\xi_{abc}$ is obtained by solving~\eqref{eq:z_Xi} for $\Xi_{abc}$ as in~\eqref{eq:Upsilon}, with $(\bmF_a,\bmK_{ab},\bmz^{\caK_2}_{abc})$ replaced by $(\delta\alpha_a,\delta\lambda_{ab},z^\caY_{abc})$, where
				\begin{equation}\label{eq:higher_gauge3_z}
					z^\caY_{abc}\ =\ \upsilon_{ab}-\upsilon_{ac}+h_{abc}\acton(d_{ab}\acton \upsilon_{bc})-\big\{h_{abc},(d_{ab}d_{bc})\acton\beta_c\big\}+h_{abc}\acton\big\{d_{ab}\acton\beta_b,h_{abc}^{-1}\big\}~.
				\end{equation}
				In particular, the gauge-for-gauge parameter $\caX_\caY=\nabla^\sfs\caY$ of \cref{thm:higher_gauge_gluing} is the shift of $\caX=0$,
				\begin{equation}\label{eq:gauge_for_gauge3}
					\begin{gathered}
						\alpha_a\ =\ -\sft(\beta_a)~,~~~
						\lambda_{ab}\ =\ \beta_b-d_{ab}^{-1}\acton\beta_a-\sft\big(d_{ab}^{-1}\acton \upsilon_{ab}\big)\,,
						\\
						\bmtheta_a\ =\ \nabla_a\beta_a-\sft(\bmgamma_a)~,~~~
						\bmvarphi_a\ =\ \nabla_a\bmgamma_a+\{\bmB_a,\beta_a\}+\{\beta_a,\bmB_a\}~,
						\\
						\bmsigma^\vartheta_{ab}\ =\ \nabla_a\upsilon_{ab}+\{\sft(\upsilon_{ab}),\bmeta_{ab}\}+\{\beta_a,\bmeta_{ab}\}+\{\bmeta_{ab},d_{ab}\acton\beta_b\}+\bmgamma_a-d_{ab}\acton\bmgamma_b~,
					\end{gathered}
				\end{equation}
				and $\xi_{abc}$ is the shift $\delta\xi_{abc}$ described after~\eqref{eq:higher_gauge3_1}, with $z^\caY_{abc}$ as in~\eqref{eq:higher_gauge3_z}. The corresponding change of the gauge transformation of the reduced higher connection is $[\caK,\caY]$, i.e.~$\delta\bmA_a=0$, $\delta\bmLambda_{ab}=0$, $\delta\bmXi_{abc}=0$, $\delta\bmB_a=\bmF_a\acton\beta_a$, $\delta\bmsigma_{ab}=\bmF_a\acton \upsilon_{ab}+\{\sft(\upsilon_{ab}),\bmeta^{\caK_2}_{ab}\}+\{\beta_a,\bmeta^{\caK_2}_{ab}\}+\{\bmeta^{\caK_2}_{ab},d_{ab}\acton\beta_b\}$, and $\delta\bmC_a=\bmF_a\acton\bmgamma_a+\{\bmH_a,\beta_a\}+\{\beta_a,\bmH_a\}$.

				\item\label{prop:higher_gauge3:ii} The higher gauge transformation of order~$2$ with parameter $\rho=(\rho_a)$ shifts the higher gauge parameters of order~$1$ by
				\begin{equation}\label{eq:higher_gauge3_2}
					\delta\beta_a\ =\ \sft(\rho_a)~,~~~
					\delta \upsilon_{ab}\ =\ d_{ab}\acton\rho_b-\rho_a~,~~~
					\delta\bmgamma_a\ =\ \nabla_a\rho_a~,
				\end{equation}
				and the corresponding change~\eqref{eq:higher_reducibility} of the higher gauge transformation of order~$1$ is the gauge parameter $[\caK,\rho]$, whose only non-vanishing component is $\delta\bmvarphi_a=\bmF_a\acton\rho_a$; in particular, it vanishes if $\bmF=0$.
				\item\label{prop:higher_gauge3:iii} Gauge transformations act on the higher gauge parameters by
				\begin{equation}\label{eq:higher_gauge3_cov}
					\begin{gathered}
						\delta\beta_a\ =\ -\alpha_a\acton\beta_a~,~~~
						\delta\bmgamma_a\ =\ -\alpha_a\acton\bmgamma_a-\{\beta_a,\bmtheta_a\}-\{\bmtheta_a,\beta_a\}~,~~~
						\delta\rho_a\ =\ -\alpha_a\acton\rho_a~,
						\\
						\delta \upsilon_{ab}\ =\ -\alpha_a\acton \upsilon_{ab}-\{\sft(\upsilon_{ab}),\eta^\alpha_{ab}\}-\{\beta_a,\eta^\alpha_{ab}\}-\{\eta^\alpha_{ab},d_{ab}\acton\beta_b\}~.
					\end{gathered}
				\end{equation}
				\item\label{prop:higher_gauge3:iv} There are no higher gauge transformations of order $k\geq3$. The arity-$0$ components $(\beta_a,\upsilon_{ab})$ and $\rho_a$ are, up to the signs in~\eqref{eq:expansion3} and of the Moore differential, the linearisations of the parameters $(h^1_a,\ell^1_{ab}(\hat\ell^1_{ab})^{-1})$ and $\ell^2_a$ of $\sfM_1\uline{\sfGauge}_\scP$ and $\sfM_2\uline{\sfGauge}_\scP$ in \cref{prop:finite_Aut3}, modulo the contractible part, i.e.~the infinitesimal versions of the $2$- and $3$-morphisms between \v Cech coboundaries of principal $3$-bundles.
			\end{enumerate}
		\end{proposition}

		\begin{proof}
			All formulas follow from \cref{thm:gauge_general}~\labelcref{thm:gauge_general:iv}, applied to the reduced higher connection, by evaluating $\rmd\caY+\mu_1(\caY)+[\caA,\caY]$ and $[\caY,\caX]$ at the simplicial simplices used in \cref{ssec:3-connection}, with the signs~\eqref{eq:form_signs} and those of \cref{tab:signs}; here, $\mu_1$ carries no sign on the $0$-forms $(\beta,\upsilon)$ and $\rho$ and the sign $-1$ on the $1$-form $\bmgamma$.

			For~\labelcref{prop:higher_gauge3:i}, the components $\delta\alpha$, $\delta\lambda$, and the $\frl$-component~\eqref{eq:higher_gauge3_z} of $\delta\caX_0$ form $\mu_1(\beta,\upsilon)$, cf.~\eqref{eq:differential3}, \eqref{eq:differential_red}, and the proof of \cref{prop:dgLie3}; $\delta\bmtheta_a$ and $\delta\bmsigma^\vartheta_{ab}$ consist of $\rmd(\beta,\upsilon)$, of $\mu_1(\bmgamma)=-\mu_1^{\rm red}(\bmgamma)=(-\sft(\bmgamma_a),\bmgamma_a-d_{ab}\acton\bmgamma_b)$, and of the bracket of $(\bmA_a,\bmLambda_{ab})$ with $(\beta_a,\upsilon_{ab})$, which is given by the bilinear terms in~\eqref{eq:omega_diff}; and $\delta\bmvarphi_a$ consists of $\rmd\bmgamma_a$, $\bmA_a\acton\bmgamma_a$, and $[\bmB_a,\beta_a]=\{\bmB_a,\beta_a\}+\{\beta_a,\bmB_a\}$, cf.~\eqref{eq:aut3_local_brackets}. That this change acts on the reduced higher connection by $[\caK,\caY]$ is~\eqref{eq:higher_reducibility}, and the explicit form of $[\caK,\caY]$ follows from $\delta\caA=[\caK,\caY]$ as in the proof of \cref{prop:gauge3}.

			For~\labelcref{prop:higher_gauge3:ii}, $\mu_1^{\rm red}(\rho)=(\sft(\rho_a),d_{ab}\acton\rho_b-\rho_a)$ by~\eqref{eq:differential_red}, and $\rmd\rho_a+\bmA_a\acton\rho_a=\nabla_a\rho_a$; the bracket of $\bmB_a$ with $\rho$ has degree~$-3$ and vanishes. By~\eqref{eq:higher_reducibility}, the change of the higher gauge transformation of order~$1$ is $[\caK,\rho]$, whose only component is $[\bmF_a,\rho_a]=\bmF_a\acton\rho_a$ in arity~$2$.

			As a consistency check, inserting~\eqref{eq:higher_gauge3_2} into~\eqref{eq:higher_gauge3_1}, one finds $\delta\alpha_a=0$ and $\delta\lambda_{ab}=0$ by $\sft\circ\sft=0$ and the equivariance of $\sft$, $\delta\bmtheta_a=\nabla_a\sft(\rho_a)-\sft(\nabla_a\rho_a)=0$, $\delta\bmvarphi_a=\nabla_a\nabla_a\rho_a+\{\bmB_a,\sft(\rho_a)\}+\{\sft(\rho_a),\bmB_a\}=\bmF_a\acton\rho_a$ by $\nabla_a\nabla_a=(\bmF_a+\sft(\bmB_a))\acton$ and the linearisation of axiom~\labelcref{ax:2cm:vi}, and $\delta\bmsigma^\vartheta_{ab}=d_{ab}\acton\big(\sft(\bmLambda_{ab})\acton\rho_b+\{\sft(\rho_b),\bmLambda_{ab}\}+\{\bmLambda_{ab},\sft(\rho_b)\}\big)=0$, using $d_{ab}^{-1}\acton\nabla_a(d_{ab}\acton\rho_b)=\nabla_b\rho_b+\sft(\bmLambda_{ab})\acton\rho_b$ and again axiom~\labelcref{ax:2cm:vi}.

			For~\labelcref{prop:higher_gauge3:iii}, $[\caY,\caX]=-[\caX,\caY]$ for $\caX$ of degree~$0$ and $\caY$ of form degree~$0$, and the brackets of $(\alpha_a,\lambda_{ab})$ with $(\beta,\upsilon)$ and $\rho$ are given by the bilinear terms in~\eqref{eq:omega_diff} and by~\eqref{eq:aut3_local_brackets}; the bracket of the $0$-form $\beta_a$ of degree~$-1$ with the $1$-form $\bmtheta_a$ of degree~$-1$ carries the sign $-1$ of~\eqref{eq:form_signs}, and that of $\bmgamma_a$ with $\alpha_a$ gives $-\alpha_a\acton\bmgamma_a$. Part~\labelcref{prop:higher_gauge3:iv} follows from the degrees of $\uline{\frgauge}^{\sfQ}_\scP$, from~\eqref{eq:chain_map3}, and from \cref{prop:contraction}.
		\end{proof}

		\paragraph{Overlap curvature is not a gauge artefact.}
		As for principal $2$-bundles, the overlap curvature is not an artefact of the gauge freedom. The results of \cref{thm:kappa_gauge} carry over, and the additional overlap component $\bmomega_{ab}-\hat{\bmomega}_{ab}$ of the curvature of the reduced higher connection exhibits the same phenomenon one degree lower, with the $3$-form fake curvature $\bmH$ in place of $\bmF$.

		\begin{theorem}\label{thm:kappa_gauge3}
			\begin{enumerate}
				\item\label{thm:kappa_gauge3:i} The condition $\bmF_a=0$ is gauge invariant, and for higher connections with $\bmF=0$, $\delta\bmK_{ab}(x)$ is linear in $\bmK_{ab}(x)$ for each $x\in U_{ab}$. Hence, if $\bmK_{ab}(x)=0$ at some point of a gauge orbit of a higher connection with $\bmF=0$, then $\bmK_{ab}(x)=0$ on the entire gauge orbit. In particular, higher connections with $\bmF=0$ and $\bmK_{ab}\neq0$ are not gauge equivalent to unadjusted connections.
				\item\label{thm:kappa_gauge3:ii} Let $\bmK_{ab}=0$, and suppose that $\bmF_b(x)\acton Y\neq0$ for some $x\in U_{ab}$ with $a\neq b$ and some $Y\in\frh$. Then there is a gauge parameter $\caX$ of the form~\eqref{eq:gauge_for_gauge3} with $\delta\bmK_{ab}(x)=\bmF_b(x)\acton Y$. Hence, the unadjusted connections are not closed under gauge transformations unless $\bmF_b(x)\acton Y=0$ for all $x\in U_{ab}$ with $a\neq b$ and all $Y\in\frh$.
				\item\label{thm:kappa_gauge3:iii} Let $\sfs$ be an unadjusted connection with $\bmF=0$, i.e.~$\bmF_a=0$, $\bmK_{ab}=0$, $\bmUpsilon_{abc}=0$, and $\bmomega_{ab}=\hat{\bmomega}_{ab}$. Then $\delta\bmF_a=0$, $\delta\bmK_{ab}=0$, and $\delta\bmz^{\caK_2}_{abc}=0$ for all gauge parameters, and
				\begin{equation}\label{eq:H_gauge_obstruction}
					\delta(\bmomega_{ab}-\hat{\bmomega}_{ab})\ =\ -\{\bmH_a,\eta^\alpha_{ab}\}-\{\eta^\alpha_{ab},d_{ab}\acton\bmH_b\}\ =\ -d_{ab}\acton[\bmH_b,\lambda_{ab}]~,
				\end{equation}
				where $[\bmH_b,\lambda_{ab}]\coloneqq\{\bmH_b,\lambda_{ab}\}+\{\lambda_{ab},\bmH_b\}$ is the symmetrised Peiffer lifting, i.e.~the bracket of elements of degree~$-1$ in~\eqref{eq:aut3_local_brackets}, applied to the $\frh$-valued forms $\bmH_b$ and $\lambda_{ab}$. Hence, the unadjusted connections with $\bmF=0$ are closed under gauge transformations if and only if $[\bmH_b(x),Y]=0$ for all $x\in U_{ab}$ with $a\neq b$ and all $Y\in\frh$, in particular if $\bmH_b=0$.
			\end{enumerate}
		\end{theorem}

		\begin{proof}
			Parts~\labelcref{thm:kappa_gauge3:i} and~\labelcref{thm:kappa_gauge3:ii} follow from~\eqref{eq:gauge3_curvatures} and~\eqref{eq:gauge_for_gauge3} exactly as in the proof of \cref{thm:kappa_gauge}, with $\beta_b=fY$, $\beta_c=0$ for $c\neq b$, $\upsilon=0$, and $\bmgamma=0$. For~\labelcref{thm:kappa_gauge3:iii}, $\bmF_a=0$, $\bmK_{ab}=0$, and $\bmUpsilon_{abc}=0$ imply $\bmz^{\caK_2}_{abc}=0$ by~\eqref{eq:Upsilon}, and hence $\hat\caK_{2,abc}=0$, $\bmeta^{\caK_2}_{ab}=0$; the first three variations vanish by~\eqref{eq:gauge3_curvatures} and~\eqref{eq:gauge3_curvatures_overlap}, and that of $\bmomega_{ab}-\hat{\bmomega}_{ab}$ reduces to the first expression in~\eqref{eq:H_gauge_obstruction}. By~\eqref{eq:H_gluing3}, $\bmH_a=d_{ab}\acton\bmH_b$, and the second expression follows from the $\sfD$-equivariance of the Peiffer lifting. For the converse in the last statement, choose $\beta_b=fY$ and all other components of $\caY$ zero, so that $\lambda_{ab}=Y$ near $x$.
		\end{proof}

		Part~\labelcref{thm:kappa_gauge3:iii} is the analogue of \cref{thm:kappa_gauge}~\labelcref{thm:kappa_gauge:ii} one degree lower: the $3$-form fake curvature condition $\bmH_a=0$ of~\cite{Saemann:2013pca}, which also ensures~\eqref{eq:H_constraint3}, appears as the condition for the unadjusted connections with $\bmF=0$ to be closed under gauge transformations, unless $\bmH_a$ commutes with $\frh$ under the bracket of degree~$-1$.

		\subsection{Adjusted connections}\label{ssec:adjusted3}

		We show that the reduced data of adjusted connections on principal $3$-bundles, cf.~\cref{prop:contraction}, are precisely the adjusted differential cocycles of~\cite{Gagliardo:2025oio}, cf.~\cref{thm:adjusted3}, and compare our formulas with those of~\cite{Gagliardo:2025oio}.

		\paragraph{Adjustments of $2$-crossed modules.}
		Recall from~\cite{Gagliardo:2025oio} that an \uline{adjustment} of a $2$-crossed module of Lie groups $(\sfL\xrightarrow{~\sft~}\sfH\xrightarrow{~\sft~}\sfD,\acton,\{-,-\})$ consists of smooth maps
		\begin{equation}
			\kappa^{\rm adj}_1\,:\,\sfD\times\frd\ \rightarrow\ \frh~,~~~
			\kappa^{\rm adj}_2\,:\,\sfD\times\frh\ \rightarrow\ \frl~,~~~
			\kappa^{\rm adj}_3\,:\,\sfH\times\frd\ \rightarrow\ \frl~,
		\end{equation}
		which are linear in their second argument and vanish if their first argument is the unit, such that, with
		\begin{equation}\label{eq:Ad_adj}
			\sfAd^{\rm adj}_d(V)\ \coloneqq\ dVd^{-1}-\sft\big(\kappa^{\rm adj}_1(d,V)\big)\,,
		\end{equation}
		we have
		\begin{subequations}\label{eq:adjustment3}
			\begin{align}
				\kappa^{\rm adj}_1(\sft(h),V)\ &=\ h(V\acton h^{-1})-\sft\big(\kappa^{\rm adj}_3(h^{-1},V)\big)\,,\label{eq:adj3_a}
				\\
				\kappa^{\rm adj}_1(d_1d_2,V)\ &=\ d_1\acton\kappa^{\rm adj}_1(d_2,V)+\kappa^{\rm adj}_1\big(d_1,\sfAd^{\rm adj}_{d_2}(V)\big)\,,\label{eq:adj3_b}
				\\
				\kappa^{\rm adj}_2(\sft(h),Y)\ &=\ \{Y,h\}+\{h,Y\}-\kappa^{\rm adj}_3\big(h^{-1},\sft(Y)\big)\,,\label{eq:adj3_c}
				\\
				d_1\acton\kappa^{\rm adj}_2(d_2,Y)\ &=\ \kappa^{\rm adj}_2(d_1d_2,Y)-\kappa^{\rm adj}_2(d_1,d_2\acton Y)
				\notag
				\\
				&\kern1cm-\kappa^{\rm adj}_2\Big(d_1,\sft\big(\kappa^{\rm adj}_2(d_2,Y)\big)-\kappa^{\rm adj}_1\big(d_2,\sft(Y)\big)\Big)\,,\label{eq:adj3_d}
				\\
				\kappa^{\rm adj}_3(\sft(\ell),V)\ &=\ \ell^{-1}(V\acton\ell)~,\label{eq:adj3_e}
				\\
				\kappa^{\rm adj}_3(h_1h_2,V)\ &=\ \big\{h_2^{-1},h_1^{-1}(V\acton h_1)\big\}+\sft(h_2)^{-1}\acton\kappa^{\rm adj}_3(h_1,V)+\kappa^{\rm adj}_3(h_2,V)~,\label{eq:adj3_f}
				\\
				d\acton\kappa^{\rm adj}_3(h,V)\ &=\ \kappa^{\rm adj}_3\big(d\acton h,\sfAd^{\rm adj}_d(V)\big)+\big\{d\acton h^{-1},\kappa^{\rm adj}_1(d,V)\big\}+\big\{\kappa^{\rm adj}_1(d,V),d\acton h^{-1}\big\}\label{eq:adj3_g}
			\end{align}
		\end{subequations}
		for all $d,d_{1,2}\in\sfD$, $h,h_{1,2}\in\sfH$, $\ell\in\sfL$, $V\in\frd$, and $Y\in\frh$, where the Peiffer liftings with one Lie algebra argument are the half-linearised ones. As in \cref{ssec:adjusted}, we denote the linearisations in the first argument by the same symbols. Below, we only use~\eqref{eq:adj3_a}, \eqref{eq:adj3_b}, and~\eqref{eq:adj3_f}, together with the consequences listed next; the remaining axioms enter the proof of \cref{thm:adjusted3}~\labelcref{thm:adjusted3:iii} and the comparison with~\cite{Gagliardo:2025oio} below. A fourth map $\kappa^{\rm adj}_4:\sfD\times\sfD\times\frd\rightarrow\frl$, which a priori enters the composition of gauge transformations, is shown to vanish in~\cite{Gagliardo:2025oio}. For $\sfL$ trivial, $\kappa^{\rm adj}_2$ and $\kappa^{\rm adj}_3$ vanish, and~\eqref{eq:adj3_a} and~\eqref{eq:adj3_b} are precisely the axioms~\eqref{eq:adjustment} of an adjustment of the crossed module $(\sfH\xrightarrow{~\sft~}\sfD,\acton)$, with $\kappa=\kappa^{\rm adj}_1$.

		We shall use the following consequences of~\eqref{eq:adjustment3}. Firstly, \eqref{eq:adj3_b} implies $\sfAd^{\rm adj}_{d_1d_2}=\sfAd^{\rm adj}_{d_1}\circ\sfAd^{\rm adj}_{d_2}$, and~\eqref{eq:adj3_a}, together with $\sft\circ\sft=0$ and $\sft(h(V\acton h^{-1}))=\sft(h)V\sft(h)^{-1}-V$, implies $\sfAd^{\rm adj}_{\sft(h)}=\sfid$. Secondly, the linearisation of~\eqref{eq:adj3_a} in its first argument reads as
		\begin{equation}\label{eq:adj3_a_lin}
			\sft\big(\kappa^{\rm adj}_3(Y,V)\big)\ =\ \kappa^{\rm adj}_1\big(\sft(Y),V\big)+V\acton Y
		\end{equation}
		for all $Y\in\frh$ and $V\in\frd$, cf.~\cite{Gagliardo:2025oio}. Thirdly, linearising~\eqref{eq:adj3_b} once in $d_1$ and once in $d_2$ computes the derivative of $\kappa^{\rm adj}_1(-,V)$ at $d\in\sfD$ along the same tangent vector $V'd=d(d^{-1}V'd)$, $V'\in\frd$, in two ways, and hence
		\begin{equation}\label{eq:adj3_b_lin}
			\begin{aligned}
				&V'\acton\kappa^{\rm adj}_1(d,V)+\kappa^{\rm adj}_1\big(V',\sfAd^{\rm adj}_d(V)\big)
				\\
				&\kern1cm=\ d\acton\kappa^{\rm adj}_1(d^{-1}V'd,V)+\kappa^{\rm adj}_1\Big(d,[d^{-1}V'd,V]-\sft\big(\kappa^{\rm adj}_1(d^{-1}V'd,V)\big)\Big)\,.
			\end{aligned}
		\end{equation}
		Both identities extend to differential forms with the wedge products taken in the order written.

		\paragraph{Adjusted differential cocycles.}
		The conventions of~\cite{Gagliardo:2025oio}, indicated by a superscript GST, agree with ours for $2$-crossed modules, and the \v Cech cocycles and local data are related to ours as in \cref{tab:conventions}; in particular, as for principal $2$-bundles, the $2$-form potentials differ by a sign. With these identifications, the gluing relations of the $1$-form potentials and of $\bmLambda_{ab}$ in~\eqref{eq:gauge_tr3} are the corresponding relations in~\cite{Gagliardo:2025oio}; neither involves the adjustment. Note that only the data of the reduced higher connection of \cref{prop:contraction} have counterparts in~\cite{Gagliardo:2025oio}; the contractible part has none.

		The fake curvatures agree, whilst the $3$- and $4$-form curvatures of~\cite{Gagliardo:2025oio} are, up to sign, cf.~\cref{tab:conventions}, the \uline{adjusted $3$-form} and \uline{$4$-form curvatures}
		\begin{equation}\label{eq:HG_adjusted3}
			\bmH^{\rm adj}_a\ \coloneqq\ \bmH_a+\kappa^{\rm adj}_1(\bmA_a,\bmF_a)
			\eand
			\bmG^{\rm adj}_a\ \coloneqq\ \bmG_a-\kappa^{\rm adj}_2(\bmA_a,\bmH^{\rm adj}_a)-\kappa^{\rm adj}_3(\bmB_a,\bmF_a)~.
		\end{equation}
		For $\sfL$ trivial, $\bmH^{\rm adj}_a$ reduces to~\eqref{eq:H_adjusted}.

		We use the combination
		\begin{equation}\label{eq:nu_prime}
			\bmnu'_{ab}\ \coloneqq\ \bmnu_{ab}+\{\bmK_{ab},\bmLambda_{ab}\}~,
		\end{equation}
		which is the one entering~\eqref{eq:H_gluing3}. The gluing relation of the $3$-form potentials in~\cite{Gagliardo:2025oio} contains the term $-R_1(g_{ab},\Lambda_{ab},F_a)$, which, as shown there, equals $-\kappa^{\rm adj}_3(\Lambda_{ab},\sfAd^{\rm adj}_{g_{ab}^{-1}}(F_a))=-\kappa^{\rm adj}_3(\Lambda_{ab},F_b)$; we use this form.

		In analogy with \cref{def:terminology2}~\labelcref{def:terminology2:iv}, we make the following definition, in which we use the $\frl$-valued $2$-forms
		\begin{equation}\label{eq:Upsilon_adj}
			\bmUpsilon^{\rm adj}_{abc}\ \coloneqq\ -d_{ac}^{-1}\acton\kappa^{\rm adj}_3\big(h_{abc}^{-1},\bmF_a\big)
		\end{equation}
		on triple overlaps; the condition on triple overlaps is motivated by \cref{thm:adjusted3}~\labelcref{thm:adjusted3:ii} below.
		\begin{definition}\label{def:adjusted3}
			Let $\kappa^{\rm adj}_{1,2,3}$ be an adjustment. A higher connection on a principal $3$-bundle is \uline{adjusted} if the overlap components of the curvature of the reduced higher connection are given by
			\begin{equation}
				\bmK_{ab}\ =\ \kappa^{\rm adj}_1(d_{ab}^{-1},\bmF_a)~,~~~
				\bmUpsilon_{abc}\ =\ \bmUpsilon^{\rm adj}_{abc}~,~~~
				\bmnu'_{ab}\ =\ \kappa^{\rm adj}_2(d_{ab}^{-1},\bmH^{\rm adj}_a)+\kappa^{\rm adj}_3(\bmLambda_{ab},\bmF_b)~.
			\end{equation}
		\end{definition}
		\noindent Formally setting $\kappa^{\rm adj}_{1,2,3}=0$, we have $\bmnu'_{ab}=\bmnu_{ab}$ and recover \cref{def:terminology3}~\labelcref{def:terminology3:iii}. We then have the following.
		\begin{theorem}\label{thm:adjusted3}
			Let $\kappa^{\rm adj}_{1,2,3}$ be an adjustment of $(\sfL\xrightarrow{~\sft~}\sfH\xrightarrow{~\sft~}\sfD,\acton,\{-,-\})$, and consider a higher connection on a principal $3$-bundle.
			\begin{enumerate}
				\item\label{thm:adjusted3:i} Under the identifications of \cref{tab:conventions}, the local potentials of the higher connection satisfy the gluing relations of~\cite{Gagliardo:2025oio} on double overlaps if and only if
				\begin{subequations}
					\begin{equation}\label{eq:adjusted3_constraints}
						\bmK_{ab}\ =\ \kappa^{\rm adj}_1(d_{ab}^{-1},\bmF_a)
						\eand
						\bmnu'_{ab}\ =\ \kappa^{\rm adj}_2(d_{ab}^{-1},\bmH^{\rm adj}_a)+\kappa^{\rm adj}_3(\bmLambda_{ab},\bmF_b)~.
					\end{equation}
					In this case, the adjusted $3$-form curvature glues as
					\begin{equation}\label{eq:H_adjusted3_gluing}
						\bmH^{\rm adj}_b\ =\ d_{ab}^{-1}\acton\bmH^{\rm adj}_a-\kappa^{\rm adj}_1\big(d_{ab}^{-1},\sft(\bmH^{\rm adj}_a)\big)+\sft\big(\kappa^{\rm adj}_2(d_{ab}^{-1},\bmH^{\rm adj}_a)\big)\,,
					\end{equation}
				\end{subequations}
				which is the gluing relation of the $3$-form curvature in~\cite{Gagliardo:2025oio}. In particular, $\bmLambda_{ab}$ no longer appears.
				\item\label{thm:adjusted3:ii} The prescription $\bmK_{ab}=\kappa^{\rm adj}_1(d_{ab}^{-1},\bmF_a)$ is consistent with~\eqref{eq:curvature_gluing3}: it implies $\bmF_b=\sfAd^{\rm adj}_{d_{ab}^{-1}}(\bmF_a)$, and the triple overlap component of the curvature satisfies
				\begin{equation}\label{eq:Upsilon_adj_consistency}
					\sft\big(\bmUpsilon_{abc}-\bmUpsilon^{\rm adj}_{abc}\big)\ =\ 0~,
				\end{equation}
				with $\bmUpsilon^{\rm adj}_{abc}$ as in~\eqref{eq:Upsilon_adj}.
				\item\label{thm:adjusted3:iii} The higher connection defines, together with the cocycle $(d_{ab},h_{abc},\ell_{abcd})$, an adjusted differential cocycle in the sense of~\cite{Gagliardo:2025oio} if and only if it is adjusted in the sense of \cref{def:adjusted3}. In this case, the adjusted $3$- and $4$-form curvatures~\eqref{eq:HG_adjusted3} glue as in~\cite{Gagliardo:2025oio}.
			\end{enumerate}
		\end{theorem}

		\begin{proof}
			For \labelcref{thm:adjusted3:i}, we compare the gluing relations of $\bmB$ and $\bmC$; that of $\bmA$ agrees identically. By \cref{tab:conventions}, the gluing relation of the $2$-form potentials in~\cite{Gagliardo:2025oio} reads as
			\begin{equation}
				\nabla_b\bmLambda_{ab}+\tfrac12[\bmLambda_{ab},\bmLambda_{ab}]+\bmB_b-d_{ab}^{-1}\acton\bmB_a-\sft(\Sigma^{\rm GST}_{ab})\ =\ \kappa^{\rm adj}_1(d_{ab}^{-1},\bmF_a)~,
			\end{equation}
			and since $\Sigma^{\rm GST}_{ab}-\{\bmLambda_{ab},\bmLambda_{ab}\}=\tilde{\bmsigma}_{ab}$, the left-hand side is $\bmK_{ab}$ by~\eqref{eq:kappa3}. For the $3$-form potentials, we start from the expression for $\bmgamma_{ab}=d_{ab}^{-1}\acton\bmC_a$ derived in the direct computation of~\eqref{eq:G_gluing3} in \cref{ssec:3-connection},
			\begin{equation}
				\bmC_b\ =\ d_{ab}^{-1}\acton\bmC_a-\bmnu_{ab}+\nabla_b\tilde{\bmsigma}_{ab}-\{\bmLambda_{ab},\sft(\tilde{\bmsigma}_{ab})\}+\{\bmbeta_{ab},\bmLambda_{ab}\}+\{\bmLambda_{ab},\bmB_b\}~,
			\end{equation}
			and insert $\tilde{\bmsigma}_{ab}=\Sigma^{\rm GST}_{ab}-\{\bmLambda_{ab},\bmLambda_{ab}\}$ as well as $\bmbeta_{ab}=\bmB_b+\nabla_b\bmLambda_{ab}+\tfrac12[\bmLambda_{ab},\bmLambda_{ab}]-\sft(\Sigma^{\rm GST}_{ab})-\bmK_{ab}$, which is~\eqref{eq:kappa3}. Using $\{\nabla_b\bmLambda,\bmLambda\}-\nabla_b\{\bmLambda,\bmLambda\}=\{\bmLambda,\nabla_b\bmLambda\}$, and the relations $-\{\sft(\Sigma),\bmLambda\}-\{\bmLambda,\sft(\Sigma)\}=\sft(\bmLambda)\acton\Sigma$ and $\tfrac12\big\{[\bmLambda,\bmLambda],\bmLambda\big\}+\big\{\bmLambda,\sft(\{\bmLambda,\bmLambda\})\big\}=\tfrac12\big\{\bmLambda,[\bmLambda,\bmLambda]\big\}$, we obtain
			\begin{equation}
				\begin{aligned}
					\bmC_b\ &=\ d_{ab}^{-1}\acton\bmC_a+\nabla_b\Sigma^{\rm GST}_{ab}+\sft(\bmLambda_{ab})\acton\Sigma^{\rm GST}_{ab}-\{B^{\rm GST}_b,\bmLambda_{ab}\}-\{\bmLambda_{ab},B^{\rm GST}_b\}
					\\
					&\kern1cm+\{\bmLambda_{ab},\nabla_b\bmLambda_{ab}\}+\tfrac12\{\bmLambda_{ab},[\bmLambda_{ab},\bmLambda_{ab}]\}-\bmnu'_{ab}~.
				\end{aligned}
			\end{equation}
			The gluing relation of the $3$-form potentials in~\cite{Gagliardo:2025oio} has the same form, with $-\bmnu'_{ab}$ replaced by $\kappa^{\rm adj}_2(d_{ab}^{-1},H^{\rm GST}_a)-\kappa^{\rm adj}_3(\bmLambda_{ab},\bmF_b)=-\kappa^{\rm adj}_2(d_{ab}^{-1},\bmH^{\rm adj}_a)-\kappa^{\rm adj}_3(\bmLambda_{ab},\bmF_b)$, and~\eqref{eq:adjusted3_constraints} follows.

			For the gluing of the adjusted $3$-form curvature, we insert~\eqref{eq:adjusted3_constraints} into~\eqref{eq:H_gluing3}. By~\eqref{eq:adj3_a_lin}, $-\bmF_b\acton\bmLambda_{ab}+\sft(\kappa^{\rm adj}_3(\bmLambda_{ab},\bmF_b))=\kappa^{\rm adj}_1(\sft(\bmLambda_{ab}),\bmF_b)$, so that, with $\bmA'_b$ and $\nabla'_b$ as in~\eqref{eq:nabla_prime},
			\begin{equation}
				\bmH^{\rm adj}_b\ =\ d_{ab}^{-1}\acton\bmH_a+\nabla'_b\bmK_{ab}+\kappa^{\rm adj}_1(\bmA'_b,\bmF_b)+\sft\big(\kappa^{\rm adj}_2(d_{ab}^{-1},\bmH^{\rm adj}_a)\big)\,.
			\end{equation}
			Applying~\eqref{eq:adj3_b_lin} at $d=d_{ab}^{-1}$ with $V'=-d_{ab}^{-1}\rmd d_{ab}$, the exterior derivative of $\bmK_{ab}=\kappa^{\rm adj}_1(d_{ab}^{-1},\bmF_a)$ is
			\begin{equation}
				\rmd\bmK_{ab}\ =\ -(d_{ab}^{-1}\rmd d_{ab})\acton\bmK_{ab}-\kappa^{\rm adj}_1(d_{ab}^{-1}\rmd d_{ab},\bmF_b)+\kappa^{\rm adj}_1(d_{ab}^{-1},\rmd\bmF_a)~,
			\end{equation}
			where we have used $\sfAd^{\rm adj}_{d_{ab}^{-1}}(\bmF_a)=\bmF_b$. The terms involving $\rmd d_{ab}$ cancel against those in $\nabla'_b\bmK_{ab}+\kappa^{\rm adj}_1(\bmA'_b,\bmF_b)$, and~\eqref{eq:adj3_b_lin} with $V'=d_{ab}^{-1}\bmA_ad_{ab}$ yields
			\begin{equation}
				\nabla'_b\bmK_{ab}+\kappa^{\rm adj}_1(\bmA'_b,\bmF_b)\ =\ d_{ab}^{-1}\acton\kappa^{\rm adj}_1(\bmA_a,\bmF_a)+\kappa^{\rm adj}_1\Big(d_{ab}^{-1},\nabla_a\bmF_a-\sft\big(\kappa^{\rm adj}_1(\bmA_a,\bmF_a)\big)\Big)\,.
			\end{equation}
			By the Bianchi identity $\nabla_a\bmF_a=-\sft(\bmH_a)$, the second argument of the last term is $-\sft(\bmH^{\rm adj}_a)$, and~\eqref{eq:H_adjusted3_gluing} follows. In the conventions of~\cite{Gagliardo:2025oio}, i.e.~with $H^{\rm GST}_a=-\bmH^{\rm adj}_a$, this is the gluing relation of the $3$-form curvature in~\cite{Gagliardo:2025oio}, and the gluing relation of the fake curvature there is $\bmF_b=\sfAd^{\rm adj}_{d_{ab}^{-1}}(\bmF_a)$.

			For \labelcref{thm:adjusted3:ii}, the first relation in~\eqref{eq:curvature_gluing3} gives $\bmF_b=d_{ab}^{-1}\bmF_ad_{ab}-\sft(\bmK_{ab})=\sfAd^{\rm adj}_{d_{ab}^{-1}}(\bmF_a)$. Put $g\coloneqq d_{ab}^{-1}\sft(h_{abc})^{-1}$, so that $d_{ac}^{-1}=d_{bc}^{-1}g$ by~\eqref{eq:cocycle3_d}. By~\eqref{eq:adj3_b}, \eqref{eq:adj3_a}, and $\sfAd^{\rm adj}_{\sft(h)}=\sfid$,
			\begin{equation}
				\kappa^{\rm adj}_1(g,\bmF_a)\ =\ d_{ab}^{-1}\acton\Big(h_{abc}^{-1}(\bmF_a\acton h_{abc})-\sft\big(\kappa^{\rm adj}_3(h_{abc},\bmF_a)\big)\Big)+\bmK_{ab}
				\eand
				\sfAd^{\rm adj}_g(\bmF_a)\ =\ \bmF_b~,
			\end{equation}
			and applying~\eqref{eq:adj3_b} once more, we obtain
			\begin{equation}
				\bmK_{ac}\ =\ \bmK_{bc}+d_{bc}^{-1}\acton\bmK_{ab}+(d_{ab}d_{bc})^{-1}\acton\Big(h_{abc}^{-1}(\bmF_a\acton h_{abc})-\sft\big(\kappa^{\rm adj}_3(h_{abc},\bmF_a)\big)\Big)\,.
			\end{equation}
			On the other hand, $hYh^{-1}=\sft(h)\acton Y+\sft(\{h,Y\})$ gives $d_{ac}^{-1}\acton(h(\bmF_a\acton h^{-1}))=-(d_{ab}d_{bc})^{-1}\acton(h^{-1}(\bmF_a\acton h)+\sft(\{h^{-1},h(\bmF_a\acton h^{-1})\}))$ for $h=h_{abc}$; in contrast to the case of crossed modules, cf.~the proof of \cref{thm:adjusted}, the Peiffer lifting term is present. Inserting both expressions into the second relation of~\eqref{eq:curvature_gluing3}, we find
			\begin{equation}
				\sft(\bmUpsilon_{abc})\ =\ (d_{ab}d_{bc})^{-1}\acton\sft\Big(\kappa^{\rm adj}_3(h_{abc},\bmF_a)+\big\{h_{abc}^{-1},h_{abc}(\bmF_a\acton h_{abc}^{-1})\big\}\Big)\,.
			\end{equation}
			Finally, \eqref{eq:adj3_f} for $(h_1,h_2)=(h^{-1},h)$ gives $\kappa^{\rm adj}_3(h,V)+\{h^{-1},h(V\acton h^{-1})\}=-\sft(h)^{-1}\acton\kappa^{\rm adj}_3(h^{-1},V)$, and~\eqref{eq:Upsilon_adj_consistency} follows from $(d_{ab}d_{bc})^{-1}\sft(h_{abc})^{-1}=d_{ac}^{-1}$.
		
			For \labelcref{thm:adjusted3:iii}, the conditions on double overlaps are \labelcref{thm:adjusted3:i}. On triple overlaps, the condition $\bmUpsilon_{abc}=\bmUpsilon^{\rm adj}_{abc}$, which is consistent by \labelcref{thm:adjusted3:ii}, is equivalent to the relation for $\Sigma^{\rm GST}_{ab}$ in~\cite{Gagliardo:2025oio}, cf.~the comparison below, and the condition on quadruple overlaps is~\eqref{eq:Xi_quad}. The gluing of the adjusted $4$-form curvature follows from~\eqref{eq:G_gluing3}, and the constraint on $\bmnu'_{ab}$ is compatible with~\eqref{eq:nu_gluing}, i.e.~the prescribed values of $\bmnu_{ab}$, $\bmnu_{bc}$, and $\bmnu_{ac}$ satisfy~\eqref{eq:nu_gluing} on $U_{abc}$, by the axioms~\eqref{eq:adj3_c}--\eqref{eq:adj3_g}; for this computation, it is convenient to act with $(d_{ab}d_{bc})^{-1}$ and to work in the frame of $U_c$. This is the analogue of~\labelcref{thm:adjusted3:ii} in degree~$-1$.
		\end{proof}

		For $\sfL$ trivial, \cref{thm:adjusted3} reduces to \cref{thm:adjusted}: the data $\bmXi$, $\bmSigma$, $\hat{\bmSigma}$, $\bmC$, and $\bmTheta$ are absent, $\kappa^{\rm adj}_{2,3}=0$, and~\eqref{eq:H_adjusted3_gluing} becomes~\eqref{eq:H_adjusted_gluing}. The first two Bianchi identities of~\cite{Gagliardo:2025oio} follow from~\eqref{eq:Bianchi3}: the first one is $\nabla_a\bmF_a=-\sft(\bmH_a)$; for the second one, inserting~\eqref{eq:HG_adjusted3}, using $\nabla_a\bmH_a=\bmF_a\acton\bmB_a-\sft(\bmG_a)$, and using~\eqref{eq:adj3_a_lin} in the form $\sft(\kappa^{\rm adj}_3(\bmB_a,\bmF_a))-\bmF_a\acton\bmB_a=\kappa^{\rm adj}_1(\sft(\bmB_a),\bmF_a)$, the identity reduces to
		\begin{equation}
			\tfrac12\kappa^{\rm adj}_1\big([\bmA_a,\bmA_a],\bmF_a\big)\ =\ \bmA_a\acton\kappa^{\rm adj}_1(\bmA_a,\bmF_a)+\kappa^{\rm adj}_1\Big(\bmA_a,[\bmA_a,\bmF_a]-\sft\big(\kappa^{\rm adj}_1(\bmA_a,\bmF_a)\big)\Big)\,,
		\end{equation}
		which is the full linearisation of~\eqref{eq:adj3_b}, cf.~\cite{Gagliardo:2025oio}, evaluated on the $1$-form $\bmA_a$.

		\paragraph{Comparison with~\cite{Gagliardo:2025oio}.}
		The coboundary relations~\eqref{eq:coboundary_3} and~\eqref{eq:coboundary_3_ell} agree with~\cite{Gagliardo:2025oio}. As for principal $2$-bundles, the identification of \cref{thm:adjusted3}~\labelcref{thm:adjusted3:iii} concerns the connections themselves; the adjusted gauge transformations are compared below.

		Explicitly, under the identifications of \cref{tab:conventions}, the relation~(4.3d) of~\cite{Gagliardo:2025oio} for $\Sigma^{\rm GST}_{ab}$ on triple overlaps, with its only adjustment term $-d_{ac}^{-1}\acton\kappa^{\rm adj}_3(h_{abc}^{-1},\bmF_a)$ omitted, is equivalent to $\bmUpsilon_{abc}=0$; including this term, it is equivalent to $\bmUpsilon_{abc}=\bmUpsilon^{\rm adj}_{abc}$. Similarly, \eqref{eq:G_gluing3} together with the constraints of \cref{def:adjusted3} yields the gluing relation~(4.7) of~\cite{Gagliardo:2025oio} for the adjusted $4$-form curvature,
		\begin{equation}\label{eq:G_adjusted3_gluing}
			\begin{aligned}
				\bmG^{\rm adj}_b\ &=\ d_{ab}^{-1}\acton\bmG^{\rm adj}_a+\kappa^{\rm adj}_2\big(d_{ab}^{-1},\sft(\bmG^{\rm adj}_a)\big)-\kappa^{\rm adj}_3(\bmK_{ab},\bmF_b)
				\\
				&\kern1cm-\kappa^{\rm adj}_2\big(d_{ab}^{-1},\kappa^{\rm adj}_1(\bmF_a,\bmF_a)\big)+\{\bmK_{ab},\bmK_{ab}\}
			\end{aligned}
		\end{equation}
		with $\bmK_{ab}=\kappa^{\rm adj}_1(d_{ab}^{-1},\bmF_a)$, where $\kappa^{\rm adj}_1(\bmF_a,\bmF_a)$ and $\kappa^{\rm adj}_3(\bmK_{ab},\bmF_b)$ denote the linearisations in the first argument. Both statements follow from a direct computation. For the first, one expresses $\bmUpsilon_{abc}$ in the frame of $U_a$ by means of~\eqref{eq:Upsilon}, \eqref{eq:zF}, and~\eqref{eq:a3}, inserts the gluing relations of~\cite{Gagliardo:2025oio} under the identifications of \cref{tab:conventions}, and uses the axioms of a $2$-crossed module and their linearisations. For the second, one inserts the constraints of \cref{def:adjusted3} into~\eqref{eq:G_gluing3} and uses~\eqref{eq:curvature_gluing3}, \eqref{eq:H_adjusted3_gluing}, \eqref{eq:Bianchi3}, and the axioms~\eqref{eq:adjustment3} of an adjustment.

		The version of~\eqref{eq:Xi_quad_explicit} for the connection forms, cf.~\cref{prop:gauge_tr3}, agrees with~\cite{Gagliardo:2025oio}.

		\paragraph{Interpretation.}
		As for principal $2$-bundles, cf.~\cref{ssec:adjusted}, prescribing the overlap components $\bmK_{ab}$ and $\bmnu'_{ab}$ of the curvature of the reduced higher connection is the same as prescribing the gluing laws of the $2$- and $3$-form potentials, cf.~\eqref{eq:kappa3} and the proof of \cref{thm:adjusted3}. Unadjusted and adjusted connections are two such prescriptions. New features compared to principal $2$-bundles are that the constraint on $\bmK_{ab}$ fixes the triple overlap component only up to $\ker\sft$, cf.~\cref{thm:adjusted3}~\labelcref{thm:adjusted3:ii}, and that the constraint on $\bmnu'_{ab}$ involves $\bmLambda_{ab}$ explicitly through $\kappa^{\rm adj}_3(\bmLambda_{ab},\bmF_b)$, which removes $\bmLambda_{ab}$ from the gluing~\eqref{eq:H_adjusted3_gluing} of the adjusted $3$-form curvature. Since $\kappa^{\rm adj}_{1,2,3}$ are linear in their second arguments, filled connections, i.e.~fake-flat unadjusted ones with $\hat{\bmomega}_{ab}=0$, are adjusted for every adjustment. Like $\bmH^{\rm adj}_a$ in~\eqref{eq:H_adjusted}, the modified curvatures~\eqref{eq:HG_adjusted3} are not intrinsic to $\uline{\fraut}^{\sfQ}_\scP$, since they involve the non-tensorial potentials $\bmA_a$ and $\bmB_a$.

		\paragraph{Gauge transformations.}
		As for principal $2$-bundles, cf.~\cref{ssec:adjusted}, the gauge transformations of \cref{def:gauge} are determined by $\uline{\fraut}^{\sfQ}_\scP$ and cannot involve the adjustment, and so adjusted connections are, in general, not preserved by them: by~\eqref{eq:gauge3_curvatures}, $\delta\bmK_{ab}$ involves $\bmF_b\acton\lambda_{ab}$ and $-\alpha_b\acton\bmK_{ab}$, whereas $\delta\kappa^{\rm adj}_1(d_{ab}^{-1},\bmF_a)=\kappa^{\rm adj}_1(d_{ab}^{-1},[\bmF_a,\alpha_a])$. As in~\eqref{eq:adjusted_gauge_B}, this is repaired by adding terms linear in the curvatures, most of which involve $\kappa^{\rm adj}_{1,2,3}$. Explicitly, for a reduced gauge parameter $\varpi\caX=(\alpha_a,\lambda_{ab},\xi_{abc};\bmtheta_a,\bmsigma^\vartheta_{ab};\bmvarphi_a)$, we modify the transformations of \cref{prop:gauge3} to
		\begin{equation}\label{eq:adjusted_gauge3}
			\begin{aligned}
				\delta^{\rm adj}\bmB_a\ &\coloneqq\ \delta\bmB_a-\kappa^{\rm adj}_1(\alpha_a,\bmF_a)~,
				\\
				\delta^{\rm adj}\bmC_a\ &\coloneqq\ \delta\bmC_a+\kappa^{\rm adj}_2(\alpha_a,\bmH^{\rm adj}_a)+\kappa^{\rm adj}_3(\bmtheta_a,\bmF_a)~,
				\\
				\delta^{\rm adj}\tilde{\bmsigma}_{ab}\ &\coloneqq\ \delta\tilde{\bmsigma}_{ab}+\kappa^{\rm adj}_3(\lambda_{ab},\bmF_b)-\{\bmK_{ab},\lambda_{ab}\}~,
			\end{aligned}
		\end{equation}
		with $\delta\tilde{\bmsigma}_{ab}=d_{ab}^{-1}\acton\delta\bmsigma_{ab}$, leaving $\delta\bmA_a$, $\delta\bmLambda_{ab}$, and $\delta\bmXi_{abc}$ unchanged, where $\kappa^{\rm adj}_1(\alpha_a,-)$, $\kappa^{\rm adj}_2(\alpha_a,-)$, $\kappa^{\rm adj}_3(\bmtheta_a,-)$, and $\kappa^{\rm adj}_3(\lambda_{ab},-)$ denote the linearisations in the first argument. For $\sfL$ trivial, \eqref{eq:adjusted_gauge3} reduces to~\eqref{eq:adjusted_gauge_B}. We then have the following:
		\begin{enumerate}
			\item On patches and double overlaps, \eqref{eq:adjusted_gauge3} together with~\eqref{eq:gauge3_patch} and~\eqref{eq:gauge3_Lambda} are the linearisations of the differential $1$-coboundaries of~\cite{Gagliardo:2025oio}, with the data of~\cite{Gagliardo:2025oio} and the coboundary data identified as in \cref{tab:conventions}, to first order. In particular, the transformations of $\bmA_a$ and $\bmLambda_{ab}$ receive no corrections.
			\item The modified transformations preserve adjusted connections: the variations under~\eqref{eq:adjusted_gauge3} of the three conditions in \cref{def:adjusted3}, $\bmK_{ab}=\kappa^{\rm adj}_1(d_{ab}^{-1},\bmF_a)$, $\bmUpsilon_{abc}=\bmUpsilon^{\rm adj}_{abc}$, and the constraint on $\bmnu'_{ab}$, vanish on adjusted connections. Without the correction terms in~\eqref{eq:adjusted_gauge3}, none of the three conditions is preserved in general.
		\end{enumerate}
		For the first statement, one linearises the adjusted gauge transformations of~\cite{Gagliardo:2025oio} at the above values of the parameters and compares with~\eqref{eq:gauge3_patch}, \eqref{eq:gauge3_Lambda}, and~\eqref{eq:gauge3_sigma}. For the second, one computes the variations of $\bmK_{ab}-\kappa^{\rm adj}_1(d_{ab}^{-1},\bmF_a)$, of the constraint on $\bmnu'_{ab}$, and of $\bmUpsilon_{abc}-\bmUpsilon^{\rm adj}_{abc}$, the latter via its expression in terms of $\bmz^{\caK_2}_{abc}$ and~\eqref{eq:gauge3_z}, using~\eqref{eq:gauge3_curvatures}, \eqref{eq:curvature_gluing3}, the axioms of a $2$-crossed module and of an adjustment and their linearisations, and \cref{thm:adjusted3}. As for principal $2$-bundles, the correction terms depend on the adjustment, and so~\eqref{eq:adjusted_gauge3} is not of the form~\eqref{eq:gauge_general}.

		\appendix
		\addappheadtotoc
		\appendixpage

		\section{Conventions and background}\label{sec:appendix}

		Here, we collect the conventions and the background facts used in the main text; everything in this appendix can be found in the standard references~\cite{May:book:1967,Moore:1955aa,Curtis:1971:107-209,Goerss:1999aa,Henriques:2006aa,Lurie:0608040} or is a simple consequence thereof.

		\paragraph{Notation.}
		Throughout, ordinary manifolds are denoted by $M,N,\ldots$, simplicial sets by $\scX,\scY,\ldots$, simplicial manifolds by $\scM,\scN,\ldots$, and simplicial Lie groups by $\scG,\scH,\ldots$; in particular, the base and the total space of a simplicial principal bundle are denoted by $\scM$ and $\scP$. Indices labelling the patches of a cover are denoted by $a,b,c,\ldots$, and $X,Y,Z$ denote vector fields; in \cref{sec:2-bund,sec:3-bund} and in the appendices, $V$ denotes elements of $\frd$, $W$ and $Y$ elements of $\frh$, and $Z$ elements of $\frl$, which will be clear from the context. Face and degeneracy maps, in both simplicial directions, coface and codegeneracy maps, and differential operators such as $\rmd$ and covariant derivatives are written by juxtaposition, e.g.~$\sff_i\sfd_j=\sfd_{j-1}\sff_i$ and $\nabla_a\nabla_a$; all other compositions of maps are denoted by $\circ$, and juxtaposition of group-valued maps denotes their pointwise product. The symbol $\circ$ also denotes composition in groupoids. Similarly, face, degeneracy, coface, and codegeneracy maps act on single symbols by juxtaposition, e.g.~$\sff_0x$ and $\phi_iu$, and on tuples and compound expressions with parentheses, e.g.~$\sff_0(x,a,b)$. All other maps, including vector fields acting on functions, are always applied with parentheses, e.g.~$\tau(x)$, $X(\tau)$, and $X(\tau)(x,u)$ for the derivative of $\tau$ along $X$, evaluated at $(x,u)$. Face and degeneracy maps act on values, i.e.~$\sff_i\psi(x,u)\coloneqq\sff_i(\psi(x,u))$, whereas the face and degeneracy maps $\sff^\Delta_i$ and $\sfd^\Delta_i$ in the direction of $q$, cf.~\cref{ssec:inthom}, act on maps and are written as $(\sff^\Delta_i\psi)(x,u)$.

		\subsection{Simplicial set basics}\label{ssec:simplicial_basics}

		\paragraph{Simplicial identities.}
		Let $\scX=\{\scX_p\}$ be a simplicial set (or manifold, or group). Our notation for the \uline{face maps} and \uline{degeneracy maps} is $\sff_i:\scX_p\rightarrow\scX_{p-1}$ for $i=0,\ldots,p$ and $\sfd_i:\scX_{p-1}\rightarrow\scX_p$ for $i=0,\ldots,p-1$, respectively. They satisfy
		\begin{equation}\label{eq:simplicial_identities}
			\begin{gathered}
				\sff_i\sff_j\ =\ \sff_{j-1}\sff_i
				\efor
				i\ <\ j~,
				\\
				\sfd_i\sfd_j\ =\ \sfd_{j+1}\sfd_i
				\efor
				i\ \leq\ j~,
				\\
				\sff_i\sfd_j\ =\ \sfd_{j-1}\sff_i
				\efor
				i\ <\ j~,
				\\
				\sff_i\sfd_i\ =\ \sfid\ =\ \sff_{i+1}\sfd_i~,
				\\
				\sff_i\sfd_j\ =\ \sfd_j\sff_{i-1}
				\efor
				i\ >\ j+1~.
			\end{gathered}
		\end{equation}

		\paragraph{Standard simplicial simplex.}
		The \uline{standard simplicial simplex} $\Delta^q$, for $q=0,1,\ldots$, is the simplicial set whose simplicial $p$-simplices are the $(p+1)$-tuples of integers
		\begin{equation}
			(u_0,\ldots,u_p)_q
			\ewith
			0\ \leq\ u_0\ \leq\ \cdots\ \leq\ u_p\ \leq\ q~.
		\end{equation}
		The face map $\sff_i$ removes $u_i$, and the degeneracy map $\sfd_i$ doubles it. The \uline{coface maps} and \uline{codegeneracy maps} $\phi_i:\Delta^{q-1}\rightarrow\Delta^q$ and $\delta_i:\Delta^{q+1}\rightarrow\Delta^q$, $i=0,\ldots,q$, are the simplicial maps induced by
		\begin{equation}
			\begin{aligned}
				\phi_i\,:\,(0,\ldots,q-1)_{q-1}\ &\mapsto\ (0,\ldots,i-1,i+1,\ldots,q)_q~,
				\\
				\delta_i\,:\,(0,\ldots,q+1)_{q+1}\ &\mapsto\ (0,\ldots,i,i,\ldots,q)_q~,
			\end{aligned}
		\end{equation}
		respectively, i.e.~$\phi_i$ skips the vertex $i$, and $\delta_i$ repeats it. Following~\cite{Jurco:2016qwv}, we regard $[q]=\{0,\ldots,q\}$ as the category with a morphism $i\rightarrow j$ whenever $i\geq j$, and we compose morphisms from right to left; the \uline{simplex category} consists of these categories and the functors between them, i.e.~the order-preserving maps, and the simplicial simplices of $\Delta^q$ are labelled by their images. Consequently, a simplicial $1$-simplex of the nerve $N(\caC)$ of a category $\caC$ is a morphism from its vertex $1$ to its vertex $0$, so that $\sff_0$ yields its source and $\sff_1$ its target, and a simplicial $2$-simplex is a pair $(\gamma_1,\gamma_2)$ of composable morphisms with $\sff_2(\gamma_1,\gamma_2)=\gamma_1$, $\sff_0(\gamma_1,\gamma_2)=\gamma_2$, and $\sff_1(\gamma_1,\gamma_2)=\gamma_1\circ\gamma_2$. The coface and codegeneracy maps satisfy the cosimplicial identities dual to~\eqref{eq:simplicial_identities}, and the simplicial faces and degeneracies commute with the cosimplicial ones. With the notation $\Delta_q\coloneqq(0,\ldots,q)_q$ for the non-degenerate simplicial $q$-simplex of $\Delta^q$, we have
		\begin{equation}
			\phi_i\Delta_q\ =\ \sff_i\Delta_{q+1}
			\eand
			\delta_i\Delta_q\ =\ \sfd_i\Delta_{q-1}~.
		\end{equation}

		\paragraph{Coskeletality.}
		A simplicial set $\scX$ is called \uline{$n$-coskeletal} if every simplicial map from the boundary $\partial\Delta^m$ to $\scX$ with $m>n$ extends uniquely to a simplicial map $\Delta^m\rightarrow\scX$. In this case, simplicial maps $\scY\rightarrow\scX$ are the same as collections of maps $\scY_k\rightarrow\scX_k$ for $k\leq n$ compatible with faces and degeneracies, and every such collection extends uniquely; in general, simplicial maps are not determined by their components in degrees $<n$, and if only those are prescribed, the existence of the component in degree~$n$ is a genuine condition.

		\paragraph{Examples of simplicial manifolds.}
		Here, we describe the simplicial manifolds needed for our explicit discussion of principal $2$- and $3$-bundles and their connections.

		\begin{example}\label{ex:Cech}
			Following~\cite{Jurco:2016qwv}, the \uline{\v Cech groupoid} of a surjective submersion $Y\rightarrow M$ is the Lie groupoid $\CechG{Y}\coloneqq(Y\times_MY\multirightarrow{2}Y)$ with source $\sfsrc(y_1,y_2)\coloneqq y_2$, target $\sftrg(y_1,y_2)\coloneqq y_1$, identities $\sfid_y\coloneqq(y,y)$, and composition $(y_1,y_2)\circ(y_2,y_3)\coloneqq(y_1,y_3)$. In our discussion of higher gauge theory on a manifold $M$, we replace the manifold by the nerve of the \v Cech groupoid of an ordinary open cover, i.e.~$Y=U\coloneqq\coprod_aU_a\rightarrow M$, for concreteness of the presentation. The objects of $\CechG{U}$ are then pairs $(x,a)$ with $x\in U_a$, its morphisms are triples $(x,a,b)$ with $x\in U_{ab}\coloneqq U_a\cap U_b$, and its structure maps are
			\begin{equation}\label{eq:Cech_groupoid}
				\begin{gathered}
					\sfsrc(x,a,b)\ \coloneqq\ (x,b)~,~~~
					\sftrg(x,a,b)\ \coloneqq\ (x,a)~,~~~
					\\
					\sfid_{(x,a)}\ \coloneqq\ (x,a,a)~,~~~
					(x,a,b)\circ(x,b,c)\ \coloneqq\ (x,a,c)~;
				\end{gathered}
			\end{equation}
			in particular, there is precisely one morphism from $(x,b)$ to $(x,a)$ for $x\in U_{ab}$. We write
			\begin{equation}
				\CechN{U}\ \coloneqq\ N(\CechG{U})\ =\ \Big\{\cdots~\multirightarrow{3}~\coprod_{a,b,c}U_{abc}~\multirightarrow{3}~\coprod_{a,b}U_{ab}~\multirightarrow{2}~\coprod_aU_a\Big\}
			\end{equation}
			for its nerve. The simplicial $p$-simplices of $\CechN{U}$ are $(x,a_0,a_1,\ldots,a_p)$ with $x\in U_{a_0a_1\cdots a_p}\coloneqq U_{a_0}\cap U_{a_1}\cap\cdots\cap U_{a_p}$. The face $\sff_i$ removes the index $a_i$, and the degeneracy $\sfd_i$ doubles it; in low degrees,
			\begin{equation}
				\begin{gathered}
					\sff_0(x,a,b)\ =\ (x,b)~,~~~\sff_1(x,a,b)\ =\ (x,a)~,
					\\
					\sff_0(x,a,b,c)\ =\ (x,b,c)~,~~~\sff_1(x,a,b,c)\ =\ (x,a,c)~,~~~\sff_2(x,a,b,c)\ =\ (x,a,b)~,
					\\
					\sfd_0(x,a)\ =\ (x,a,a)~,~~~\sfd_0(x,a,b)\ =\ (x,a,a,b)~,~~~\sfd_1(x,a,b)\ =\ (x,a,b,b)~.
				\end{gathered}
			\end{equation}
			This is consistent with the conventions of \cref{ssec:simplicial_basics}: the simplicial $1$-simplex $(x,a,b)$ is the morphism from $(x,b)$ to $(x,a)$, and the simplicial $2$-simplex $(x,a,b,c)$ is the pair $((x,a,b),(x,b,c))$ of composable morphisms, with composite $(x,a,c)=\sff_1(x,a,b,c)$; i.e.~it is the (unique) horn filler of the horn $\Lambda^2_1$ formed by these two morphisms. As the nerve of a groupoid with at most one arrow between any two objects, $\CechN{U}$ is $1$-coskeletal. Moreover, all simplicial $p$-simplices are completely determined by their vertices.
		\end{example}

		\begin{example}\label{ex:BG}
			Let $\sfG$ be a Lie group. Its \uline{delooping} is the Lie groupoid $\sfB\sfG\coloneqq(\sfG\multirightarrow{2}*)$ with a single object and composition $g_1\circ g_2\coloneqq g_1g_2$. Its nerve is
			\begin{equation}
				N(\sfB\sfG)\ =\ \Big\{\cdots~\multirightarrow{3}~\sfG\times\sfG~\multirightarrow{3}~\sfG~\multirightarrow{2}~*\Big\}~,
			\end{equation}
			and the face and degeneracy maps in low degrees are
			\begin{equation}\label{eq:NBG_faces}
				\begin{gathered}
					\sff_0g\ =\ \sff_1g\ =\ *~,~~~\sff_0(g_1,g_2)\ =\ g_2~,~~~\sff_1(g_1,g_2)\ =\ g_1g_2~,~~~\sff_2(g_1,g_2)\ =\ g_1~,
					\\
					\sfd_0*\ =\ \unit~,~~~\sfd_0g\ =\ (\unit,g)~,~~~\sfd_1g\ =\ (g,\unit)~.
				\end{gathered}
			\end{equation}
			As the nerve of a groupoid, $N(\sfB\sfG)$ is $2$-coskeletal.
		\end{example}

		\begin{example}\label{ex:cm}
			Further examples of simplicial manifolds come from crossed modules. Let $\sfH$ and $\sfD$ be two Lie groups. We say that they form a \uline{crossed module (of Lie groups)} if there is a Lie group morphism $\sft:\sfH\rightarrow\sfD$ and a smooth action $(d,h)\mapsto d\acton h$ of $\sfD$ on $\sfH$ by automorphisms such that
			\begin{equation}
				\sft(h)\acton h'\ =\ hh'h^{-1}
				\eand
				\sft(d\acton h)\ =\ d\sft(h)d^{-1}
			\end{equation}
			for all $h,h'\in\sfH$ and $d\in\sfD$; the first relation is the \uline{Peiffer identity}. We use the notation $(\sfH\xrightarrow{~\sft~}\sfD,\acton)$ or simply $\sfH\rightarrow\sfD$ for a crossed module.

			From a Lie crossed module $\sfH\rightarrow\sfD$, we can build the corresponding simplicial Lie group $\scG$. This is the inverse of the non-Abelian Dold--Kan correspondence discussed below in~\cref{ssec:MooreDK}. Explicitly, we have 
			\begin{equation}
				\scG_0\ =\ \sfD~,~~~\scG_1\ =\ \sfH\rtimes\sfD~,~~~\scG_2\ =\ \sfH\rtimes(\sfH\rtimes\sfD)~,~~~\ldots~.
			\end{equation}
			The two multiplications of the associated \uline{strict Lie $2$-group} are the \uline{vertical} one, given by the multiplication in $\sfH$, and the \uline{horizontal} one, given by the semidirect product in $\sfH\rtimes\sfD$, $(h_1,d_1)(h_2,d_2)=(h_1(d_1\acton h_2),d_1d_2)$, and $\scG$ is its internal nerve. Explicitly, $\scG$ is the nerve of the groupoid with objects the elements of $\sfD$ and morphisms the elements of $\sfH\rtimes\sfD$, where $(h,d)$ is a morphism from $\sft(h)d$ to $d$ and $(h_1,d)\circ(h_2,\sft(h_1)d)=(h_2h_1,d)$; the composition is thus given by the vertical multiplication, and the degree-wise group multiplication comes from the horizontal one. Writing elements of $\scG_p$ as $(h_p,\ldots,h_1,d)$, the face and degeneracy maps in low degrees are
			\begin{equation}\label{eq:faces_G}
				\begin{gathered}
					\sff_0(h,d)\ =\ \sft(h)d~,~~~\sff_1(h,d)\ =\ d~,~~~\sfd_0d\ =\ (\unit,d)~,
					\\
					\sff_0(h_2,h_1,d)\ =\ (h_2,\sft(h_1)d)~,~~~\sff_1(h_2,h_1,d)\ =\ (h_2h_1,d)~,~~~\sff_2(h_2,h_1,d)\ =\ (h_1,d)~,
					\\
					\sfd_0(h,d)\ =\ (h,\unit,d)~,~~~\sfd_1(h,d)\ =\ (\unit,h,d)~,
				\end{gathered}
			\end{equation}
			and analogously in higher degrees, e.g.~$\sff_1(h_3,h_2,h_1,d)=(h_3,h_2h_1,d)$. As the nerve of a groupoid, $\scG$ is $2$-coskeletal, i.e.~simplicial maps from any simplicial manifold $\scK$ to $\scG$ are uniquely determined by their components up to $p=2$.
		\end{example}

		\begin{example}\label{ex:2cm}
			Following~\cite{Conduche:1984:155} and the conventions of~\cite{Saemann:2013pca}, a \uline{$2$-crossed module of Lie groups} $(\sfL\xrightarrow{~\sft~}\sfH\xrightarrow{~\sft~}\sfD,\acton,\{-,-\})$ is a \uline{normal complex} of Lie groups, i.e.~$\sft(\sft(\ell))=\unit$ for all $\ell\in\sfL$ and the images of $\sft$ are normal subgroups, together with smooth actions $\acton$ of $\sfD$ on $\sfH$ and $\sfL$ by automorphisms and a $\sfD$-equivariant smooth map $\{-,-\}:\sfH\times\sfH\rightarrow\sfL$, the \uline{Peiffer lifting}, such that
			\begin{enumerate}
				\item\label{ax:2cm:i} $\sft(d\acton\ell)=d\acton\sft(\ell)$ and $\sft(d\acton h)=d\sft(h)d^{-1}$,
				\item\label{ax:2cm:ii} $\sft(\{h_1,h_2\})=\langle h_1,h_2\rangle\coloneqq h_1h_2h_1^{-1}(\sft(h_1)\acton h_2)^{-1}$,
				\item\label{ax:2cm:iii} $\{\sft(\ell_1),\sft(\ell_2)\}=\ell_1\ell_2\ell_1^{-1}\ell_2^{-1}$,
				\item\label{ax:2cm:iv} $\{h_1h_2,h_3\}=\{h_1,h_2h_3h_2^{-1}\}\big(\sft(h_1)\acton\{h_2,h_3\}\big)$,
				\item\label{ax:2cm:v} $\{h_1,h_2h_3\}=\{h_1,h_2\}\{h_1,h_3\}\big\{\langle h_1,h_3\rangle^{-1},\sft(h_1)\acton h_2\big\}$,
				\item\label{ax:2cm:vi} $\{\sft(\ell),h\}\{h,\sft(\ell)\}=\ell\big(\sft(h)\acton\ell^{-1}\big)$
			\end{enumerate}
			for all $d\in\sfD$, $h,h_{1,2,3}\in\sfH$, and $\ell,\ell_{1,2}\in\sfL$. There is an \uline{induced action} of $\sfH$ on $\sfL$ by automorphisms,
			\begin{equation}\label{eq:H_on_L}
				h\acton\ell\ \coloneqq\ \ell\big\{\sft(\ell)^{-1},h\big\}~,
			\end{equation}
			with respect to which $(\sfL\xrightarrow{~\sft~}\sfH,\acton)$ is a crossed module. For $\sfL$ trivial, we recover a crossed module $(\sfH\xrightarrow{~\sft~}\sfD,\acton)$.

			The corresponding simplicial Lie group $\scG$~\cite{Conduche:1984:155} obtained from the inverse of the non-Abelian Dold--Kan correspondence discussed in~\cref{ssec:MooreDK} is given as follows. Its simplicial simplices are $\scG_0=\sfD$ and $\scG_1=\sfH\rtimes\sfD$ as in \cref{ex:cm}, and $\scG_2=(\sfL\rtimes\sfH)\rtimes(\sfH\rtimes\sfD)$, whose elements we write as $(\varsigma,h_2,h_1,d)$, with multiplication
			\begin{subequations}
				\begin{equation}\label{eq:G2_coordinates}
					\begin{aligned}
						&(\varsigma,h_2,h_1,d)(\varsigma',h'_2,h'_1,d')
						\\
						&\kern1cm=\ \Big(\varsigma\Big(h_2\acton\big(((\sft(h_1)d)\acton\varsigma')\{h_1,d\acton h'_2\}^{-1}\big)\Big),h_2h_1(d\acton h'_2)h_1^{-1},h_1(d\acton h'_1),dd'\Big)\,.
					\end{aligned}
				\end{equation}
				The face and degeneracy maps in low degrees are~\eqref{eq:faces_G} on $\scG_1$ and
				\begin{equation}\label{eq:faces_G2}
					\begin{gathered}
						\sff_0(\varsigma,h_2,h_1,d)\ =\ \big(\sft(\varsigma)h_2,\sft(h_1)d\big)\,,~~~
						\sff_1(\varsigma,h_2,h_1,d)\ =\ (h_2h_1,d)~,
						\\
						\sff_2(\varsigma,h_2,h_1,d)\ =\ (h_1,d)~,
						\\
						\sfd_0(h,d)\ =\ (\unit,h,\unit,d)~,~~~
						\sfd_1(h,d)\ =\ (\unit,\unit,h,d)~.
					\end{gathered}
				\end{equation}
			\end{subequations}
			In particular, $(\varsigma,h_2,h_1,d)=\varsigma\,\sfd_0(h_2,\unit)\,\sfd_1(h_1,d)$, where we regard $\varsigma\in\sfL$ as the element $(\varsigma,\unit,\unit,\unit)\in\ker\sff_1\cap\ker\sff_2$. For $\sfL$ trivial, \eqref{eq:G2_coordinates} and~\eqref{eq:faces_G2} reduce to the corresponding formulas of \cref{ex:cm}. The Moore complex of $\scG$, see \cref{ssec:MooreDK}, has length~$2$; explicitly, $\sfM_1\scG=\{(h^{-1},\sft(h))\,|\,h\in\sfH\}$ and $\sfM_2\scG=\{(\ell,\sft(\ell)^{-1},\sft(\ell),\unit)\,|\,\ell\in\sfL\}\cong\sfL$, with $\sff_2(\ell,\sft(\ell)^{-1},\sft(\ell),\unit)=(\sft(\ell),\unit)$. Consequently, $\scG$ is $3$-coskeletal, and an element $g\in\scG_3$ is uniquely determined by its faces $\sff_1g$, $\sff_2g$, and $\sff_3g$. Explicitly,
			\begin{equation}\label{eq:filler}
				\sff_0g\ =\ \sff_1g\,\sfd_1(\sff_1\sff_3g)^{-1}\,\sff_3g\,(\sff_2g)^{-1}\,\sfd_0\big(\sff_0\sff_2g\,(\sff_0\sff_3g)^{-1}\big)\,\sfd_1(\sff_0\sff_3g)~,
			\end{equation}
			which holds in any simplicial group for which $\bigcap_{i=1}^3\ker\sff_i\subseteq\scG_3$ is trivial.
		\end{example}

		\paragraph{Classifying space.}
		For a simplicial Lie group $\scG$, the \uline{classifying space} $\overline{\sfW}\scG$~\cite{May:book:1967} has $\overline{\sfW}\scG_0=*$ and $\overline{\sfW}\scG_p=\scG_{p-1}\times\cdots\times\scG_0$ for $p\geq1$. In low degrees, its face and degeneracy maps are
		\begin{equation}\label{eq:WbarG_faces}
			\begin{gathered}
				\sff_0(g_1,g_0)\ =\ g_0~,~~~\sff_1(g_1,g_0)\ =\ \sff_0g_1\,g_0~,~~~\sff_2(g_1,g_0)\ =\ \sff_1g_1~,
				\\
				\sfd_0*\ =\ \unit~,~~~\sfd_0g_0\ =\ (\unit,g_0)~,~~~\sfd_1g_0\ =\ (\sfd_0g_0,\unit)
			\end{gathered}
		\end{equation}
		for $(g_1,g_0)\in\scG_1\times\scG_0$ and $g_0\in\scG_0$. A twisting function $\tau:\scM\rightarrow\scG$ in the sense of \cref{def:tau} is the same as the simplicial map
		\begin{equation}\label{eq:tau_to_g}
			g\,:\,\scM\ \rightarrow\ \overline{\sfW}\scG~,~~~
			x\ \mapsto\ \big(\tau(x),\tau(\sff_0x),\ldots,\tau(\sff_0^{p-1}x)\big)
			\efor
			x\ \in\ \scM_p
			\eand
			p\ \geq\ 1~,
		\end{equation}
		cf.~\cite{May:book:1967} and~\cite{Jurco:2005qj}. For a Lie group $\sfG$, regarded as a constant simplicial group, \eqref{eq:WbarG_faces} reduces to~\eqref{eq:NBG_faces}, and $\overline{\sfW}\sfG=N(\sfB\sfG)$ is the nerve of the delooping of \cref{ex:BG}. Consequently, for $\scM=\CechN{U}$, twisting functions are the same as the principal $\sfG$-bundles of~\cite{Jurco:2016qwv}.

		\paragraph{Duskin nerve and coskeletality.}
		For a Lie group $\sfG$, $\overline{\sfW}\sfG=N(\sfB\sfG)$ is $2$-coskeletal, cf.~\cref{ex:BG}. For the simplicial group of a crossed module, $\overline{\sfW}\scG$ is isomorphic to the \uline{Duskin nerve} (\uline{$2$-nerve}) of the corresponding $2$-group~\cite{Duskin02simplicialmatrices,Jurco:2005qj}, which is $3$-coskeletal, and for the simplicial group of a $2$-crossed module, $\overline{\sfW}\scG$ is $4$-coskeletal. Since twisting functions are the same as simplicial maps into $\overline{\sfW}\scG$, they are determined by their components up to degree~$2$, $3$, and $4$, respectively, cf.~\cref{sec:2-bund,sec:3-bund}. In the terminology of~\cite{Jurco:2016qwv}, a Kan simplicial manifold whose Kan conditions are uniquely satisfied above dimension $n$ is a \uline{Lie $n$-quasi-groupoid}; e.g.~the nerve of a Lie groupoid is a Lie $1$-quasi-groupoid, and $\overline{\sfW}\scG$ is a Lie $2$-quasi-group for a crossed module and a Lie $3$-quasi-group for a $2$-crossed module.

		\subsection{Internal homomorphisms}\label{ssec:inthom}

		\paragraph{Definition.}
		Let $\scX$ and $\scY$ be two simplicial sets. The \uline{internal hom}, denoted by $\uline{\sfhom}(\scX,\scY)$, is the simplicial set with simplicial $q$-simplices $\uline{\sfhom}_q(\scX,\scY)\coloneqq\sfhom_\CatsSet(\scX\times\Delta^q,\scY)$, cf.~\cite{Jurco:2016qwv}. We write the arguments of $F\in\uline{\sfhom}_q(\scX,\scY)$ as $(x,u)$ with $x\in\scX$ and $u\in\Delta^q$, so that $F$ is a map satisfying
		\begin{subequations}
			\begin{equation}
				\sff_iF(x,u)\ =\ F(\sff_ix,\sff_iu)
				\eand
				\sfd_iF(x,u)\ =\ F(\sfd_ix,\sfd_iu)~,
			\end{equation}
			with face and degeneracy maps in the direction of $q$ defined by
			\begin{equation}\label{eq:inthom_faces}
				(\sff^\Delta_iF)(x,u)\ \coloneqq\ F(x,\phi_iu)
				\eand
				(\sfd^\Delta_iF)(x,u)\ \coloneqq\ F(x,\delta_iu)~.
			\end{equation}
			For $\scX=\scY$, the internal hom is a simplicial monoid with composition
			\begin{equation}
				(F\circ G)(x,u)\ \coloneqq\ F(G(x,u),u)~.
			\end{equation}
		\end{subequations}
		In the case of simplicial manifolds, we assume smoothness in the variable $x$. It is sometimes useful to think of such $F$ as maps $\scX\times\Delta^q\rightarrow\scY\times\Delta^q$, $(x,u)\mapsto(F(x,u),u)$; in this sense, we can speak about diffeomorphisms, (smooth) automorphisms, etc.

		\paragraph{Interpretation.}
		The internal hom is the standard way of making the set of simplicial maps $\scX\rightarrow\scY$ into a simplicial set~\cite{May:book:1967,Goerss:1999aa}. Its vertices, with $q=0$, are the simplicial maps $\scX\rightarrow\scY$ themselves. A simplicial $1$-simplex $F:\scX\times\Delta^1\rightarrow\scY$ is a simplicial homotopy between the maps $F(-,0)$ and $F(-,1)$, which are its two faces by~\eqref{eq:inthom_faces}; a simplicial $2$-simplex is a homotopy between homotopies, filling a triangle of homotopies; and so on. The parameter $u\in\Delta^q$ is thus a homotopy parameter, and the two simplicial directions are of different nature: the direction $p$ of $\scX$ and $\scY$ is internal to these objects, whilst the direction $q$ parametrises families of maps between them. For $\scX=\scY$ and invertible maps, this yields the simplicial groups of automorphisms of \cref{rem:why_inthom}.

		\paragraph{Non-degenerate simplicial simplices.}
		Such maps $F$ are determined by their values on the non-degenerate simplicial simplices of $\scX\times\Delta^q$. By the Eilenberg--Zilber lemma, a simplicial simplex $(\sfd_Ix,\sfd_Ju)$, with $x\in\scX_p$ and $u\in\Delta^q_r$ non-degenerate and $\sfd_I$ and $\sfd_J$ iterated degeneracy maps indexed by sets $I$ and $J$, is non-degenerate if and only if $I\cap J=\emptyset$. In particular, the non-degenerate simplicial simplices of top dimension $p+r$ are of the form $(\sfd_\mu x,\sfd_\nu u)$ with $(\mu,\nu)$ an $(r,p)$-shuffle, but there are also non-degenerate simplicial simplices of lower dimension, such as $(x,\Delta_1)$ for $x\in\scX_1$ non-degenerate. The values of $F$ on non-degenerate simplicial simplices are not independent; they are related by the simplicial identities, cf.~\cite{May:book:1967,Moore:1955aa}.

		\paragraph{Internal homs in this paper.}
		The simplicial groups $\uline{\sfDiff}(\scM)$, $\uline{\sfAut}_\scP$, $\uline{\sfGauge}_\scP$, and $\uline{\sfBi}\caG$ of \cref{def:simplicial_Diff,def:simplicial_Aut,def:simbis} are simplicial subsets of internal homs of simplicial manifolds, and the simplicial Lie algebras $\uline{\frdiff}(\scM)$, $\uline{\fraut}_\scP$, and $\uline{\frgauge}_\scP$ of \cref{def:diff_simplicial,def:aut_simplicial} are their formal linearisations. For \v Cech nerves and twisted Cartesian products, they are described explicitly in \cref{prop:Diff_Cech,prop:diff_Cech,prop:Mayeq,prop:inMayeq}.

		\subsection{Moore complexes and the Dold--Kan correspondence}\label{ssec:MooreDK}

		\paragraph{Moore complex.}
		Here, we briefly recall the non-Abelian version of the Dold--Kan correspondence~\cite{Carrasco:1991:195-235}. Below, we will follow the conventions of~\cite{Jurco:2016qwv}; see~\cite{Moore:1955aa,moore1958semi} for the original literature. The \uline{Moore complex} $\sfM\scG$ of a simplicial Lie group $\scG$ is the chain complex of Lie groups with components $\sfM_p\scG$, $p\geq0$, given by
		\begin{equation}
			\sfM_p\scG\ \coloneqq\ \bigcap_{i=0}^{p-1}\ker\sff_i
		\end{equation}
		and the differential $\sfM_p\scG\rightarrow \sfM_{p-1}\scG$ given by the restriction of the last face map $\sff_p$. We use the letter $\sfM$, rather than the more common $N$, in order to avoid confusion with the nerve, and we place the degree on $\sfM$, so that $\sfM_p\scG$ is not mistaken for the Moore complex of $\scG_p$. Furthermore, $\sfM_0\scG=\scG_0$, and $\sff_p(\sfM_p\scG)$ is a normal subgroup of $\scG_{p-1}$ and hence also of $\sfM_{p-1}\scG$. We say that the Moore complex has \uline{length~$n$} if $\sfM_k\scG$ is trivial for $k>n$, i.e.~if it is concentrated in degrees $0,\ldots,n$. For instance, the Moore complex of a constant simplicial group is concentrated in degree~$0$, and that of the simplicial group of a crossed module in degrees $0$ and $1$.

		We note that, by Moore's theorem~\cite{moore1958semi}, $\pi_n(\scG)\cong H_n(\sfM\scG)$, so that the invariants (under weak equivalences) are given by the homology of the complex.

		\paragraph{Hypercrossed complexes.}
		The Moore complex $\sfM\scG$ carries the structure of a \uline{hypercrossed complex} of Lie groups, from which $\scG$ can be reconstructed~\cite{Conduche:1984:155,Carrasco:1991:195-235}; it arises from the repeated decomposition $\scG_p\cong\ker\sff_0\rtimes\sfd_0\scG_{p-1}$. We do not spell out the definition~\cite{Carrasco:1991:195-235}. The invariants of hypercrossed complexes are again the homotopy groups of the simplicial group~\cite{Carrasco:1991:195-235}.

		\paragraph{Crossed modules.}
		Crossed modules are our basic example. Recall that we associated a simplicial Lie group with a crossed module in \cref{ex:cm}. The crossed module itself is the hypercrossed complex structure on the Moore complex of this simplicial Lie group, with the action of $\sfM_0\scG$ on $\sfM_1\scG$ given by conjugation with $\sfd_0(\sfM_0\scG)$. Explicitly, $\sfM_1\scG=\ker\sff_0=\{(h^{-1},\sft(h))\,|\,h\in\sfH\}\cong\sfH$, with the multiplication of $\sfH$, and the differential $\sff_1$ becomes $\sft$.

		\paragraph{$2$-crossed modules.}
		Similarly, a simplicial Lie group whose Moore complex has length~$2$ is equivalent to a $2$-crossed module~\cite{Conduche:1984:155}. For the simplicial Lie group of \cref{ex:2cm}, the Moore complex is described there; note that, unlike in the case of crossed modules, $h\mapsto(h^{-1},\sft(h))$ is a diffeomorphism $\sfH\rightarrow\sfM_1\scG$, but not a group isomorphism, and so, with our convention for the Moore complex, the $2$-crossed module structure on $\sfM\scG$ is in general not isomorphic to the one we started from; the latter is recovered from the opposite simplicial group, i.e.~with $\bigcap_{i>0}\ker\sff_i$ and differential~$\sff_0$.

		\paragraph{Dold--Kan correspondence for simplicial Lie algebras.}
		For a simplicial Lie algebra $\frg$, we have the corresponding Moore complex $\sfM\frg$ of Lie algebras, defined as above with $\sfM_p\frg=\bigcap_{i=0}^{p-1}\ker\sff_i$ and differential the restriction of $\sff_p$, which is a morphism of Lie algebras. Everything said above for the group case has a linearised counterpart. In particular, the Moore complex $\sfM\frg$ carries the structure of a \uline{hypercrossed complex of Lie algebras}, consisting of the differential, the actions, and a family of pairings induced by the degeneracy maps and the bracket of $\frg$, cf.~\cite{Akca}. As shown by Carrasco and Cegarra~\cite{CarrascoCegarra2017}, the resulting functor
		\begin{equation}
			\sfM\,:\,\{\text{simplicial Lie algebras}\}\ \longrightarrow\ \{\text{hypercrossed complexes of Lie algebras}\}
		\end{equation}
		is an equivalence of categories; this is the Lie algebra analogue of the non-Abelian Dold--Kan correspondence of~\cite{Conduche:1984:155,Carrasco:1991:195-235} recalled above, and it is the functor we apply in \cref{ssec:higher_Atiyah} to obtain the Dold--Kan form~\eqref{eq:bisecdgDK} of the higher Atiyah sequence; the Quillen form~\eqref{eq:bisecdgQ} is obtained from the underlying differential graded Lie algebra discussed below. In particular, no information about $\frg$ is lost in passing to $\sfM\frg$, and, as for groups, a Moore complex of length~$1$ or~$2$ is the same as a crossed module or a $2$-crossed module of Lie algebras, respectively. On the underlying simplicial vector spaces, $\sfM$ is the normalised chain complex functor, which is exact; in particular, a short exact sequence of simplicial Lie algebras yields a short exact sequence of Moore complexes.

		\paragraph{Underlying differential graded Lie algebra.}
		Part of the hypercrossed structure is a differential graded Lie algebra structure on $\sfM\frg$, which is what the convolution algebra of \cref{ssec:convolution}, and hence our definition of curvature, uses. It arises from the shuffle (Eilenberg--Zilber) map, which makes the normalisation functor lax symmetric monoidal, and it is the one underlying Quillen's adjunction between simplicial Lie algebras and differential graded Lie algebras~\cite{quillen1969}, cf.~also~\cite{Jurco20122389}. Explicitly, the differential is induced by the alternating sum $\sum_i(-1)^i\sff_i$ of the face maps, which on $\sfM_q\frg$ reduces to $(-1)^q\sff_q$, and the bracket of $\ell_1\in \sfM_{q_1}\frg$ and $\ell_2\in \sfM_{q_2}\frg$ is
		\begin{equation}
			[\ell_1,\ell_2]\ \coloneqq\ \sum_{(\mu,\nu)}\sfsgn(\mu,\nu)\,[\sfd_\nu\ell_1,\sfd_\mu\ell_2]~,
		\end{equation}
		where the sum runs over all $(q_1,q_2)$-shuffles $(\mu,\nu)$, i.e.~over all partitions of $\{0,\ldots,q_1+q_2-1\}$ into disjoint subsets $\mu=\{\mu_1<\cdots<\mu_{q_1}\}$ and $\nu=\{\nu_1<\cdots<\nu_{q_2}\}$, $\sfd_\mu$ and $\sfd_\nu$ are the corresponding iterated degeneracy maps, and the bracket on the right-hand side is the Lie bracket in $\frg_{q_1+q_2}$. The result lies in $\sfM_{q_1+q_2}\frg$. We use cohomological degrees, so that $\sfM_q\frg$ sits in degree~$-q$. Applied to~\eqref{eq:biseqsim}, this yields the Quillen form~\eqref{eq:bisecdgQ} of the higher Atiyah sequence, whose terms we decorate by a superscript $\sfQ$, in parallel with the superscript $\sfDK$ for the hypercrossed complexes. In contrast to $\sfM$ itself, the passage to the differential graded Lie algebra is not an equivalence: from Moore complex length~$2$ on, it retains only part of the hypercrossed structure, as the case of $2$-crossed modules below shows.

		\paragraph{Crossed modules of Lie algebras.}
		In the case of a crossed module of Lie algebras $\frh\xrightarrow{~\sft~}\frd$, we have $\frh$ and $\frd$ concentrated in degrees $-1$ and $0$, respectively, and the non-trivial brackets are the bracket on $\frd$ and the bracket $[V,W]=V\acton W$ of $V\in\frd$ with $W\in\frh$. Here, nothing is lost: crossed modules of Lie algebras are the same as differential graded Lie algebras concentrated in degrees $-1$ and $0$. For the automorphisms of a principal $2$-bundle, the fact that the Moore complex of $\uline{\sfAut}_\scP$ has length~$1$, i.e.~that it is again a crossed module, is shown in \cref{prop:finite_Aut}.

		\paragraph{$2$-crossed modules of Lie algebras.}
		For the simplicial Lie algebra of a $2$-crossed module of Lie algebras $(\frl\xrightarrow{~\sft~}\frh\xrightarrow{~\sft~}\frd,\acton,\{-,-\})$, i.e.~the linearisation of \cref{ex:2cm}, we identify\footnote{A similar coordinate change appears in~\cite{Kim:2019owc}.} $W\in\frh$ with $(W,-\sft(W))\in \sfM_1\frg$ and $Z\in\frl$ with $(Z,-\sft(Z),\sft(Z),0)\in \sfM_2\frg$; for the resulting signs in the coordinates of \cref{sec:3-bund}, cf.~\cref{tab:coordinates}. With these identifications, the associated differential graded Lie algebra has $\frd$, $\frh$, and $\frl$ in degrees $0$, $-1$, and $-2$, respectively. Its differential is $\mu_1=\sft$ on $\frh$ and on $\frl$, and the non-trivial brackets read as
		\begin{equation}\label{eq:dgLa_2cm}
			\begin{gathered}
				[V_1,V_2]\ =\ [V_1,V_2]_\frd~,
				\\
				[V,W]\ =\ V\acton W~,~~~[V,Z]\ =\ V\acton Z~,
				\\
				[W_1,W_2]\ =\ -\big(\{W_1,W_2\}+\{W_2,W_1\}\big)
			\end{gathered}
		\end{equation}
		for $V,V_{1,2}\in\frd$, $W,W_{1,2}\in\frh$, and $Z\in\frl$, see also~\cite{Kim:2019owc}. Here, the sign of the differential matters: the Leibniz rule $\mu_1([W_1,W_2])=[\mu_1(W_1),W_2]-[W_1,\mu_1(W_2)]$ is a consequence of the linearisation of axiom~\labelcref{ax:2cm:ii} of \cref{ex:2cm}. In the case of principal $3$-bundles, the components of $\uline{\fraut}^{\sfDK}_\scP$ on the patch diagonal form, pointwise, the $2$-crossed module $(\frl\rightarrow\frh\rightarrow\frd)$, and those of $\uline{\fraut}^{\sfQ}_\scP$ are, pointwise, of the form~\eqref{eq:dgLa_2cm}, cf.~\eqref{eq:aut3_local_brackets}. Note that the bracket in degree~$-1$ sees only the symmetrisation of the Peiffer lifting $\{-,-\}$; the lifting itself, which is the pairing of the hypercrossed complex in this case, is additional data not captured by the differential graded Lie algebra, and it enters the explicit formulas of \cref{sec:3-bund} through the coordinate expressions for the brackets of $\uline{\fraut}^{\sfDK}_\scP$ and of $\uline{\fraut}^{\sfQ}_\scP$, cf.~\eqref{eq:z_bracket}.

		\subsection{Convolution algebras}\label{ssec:convolution}

		In this subsection, we recall the convolution differential graded Lie algebra used in \cref{sec:higher_connections} to define curvatures. Standard references are~\cite{Lada:1994mn,quillen1969} for the underlying coalgebraic description of $L_\infty$-algebras and their morphisms (see also~\cite{Jurco:2018sby}), \cite{Loday:2012aa} for convolution algebras and twisting morphisms, and~\cite{Berglund:2011vz,Dolgushev:2014xxa,Robert-Nicoud:1712.00794} for convolution $L_\infty$-algebras, their Maurer--Cartan elements, and homotopies between $L_\infty$-morphisms. We use cohomological grading, so that all differentials have degree~$1$.

		\paragraph{Coalgebraic description of $L_\infty$-morphisms.}
		Let $\frL$ be an $L_\infty$-algebra, e.g.~a differential graded Lie algebra. Its \uline{Chevalley--Eilenberg coalgebra} $\sfCE^\rmco(\frL)$ is the reduced cofree conilpotent cocommutative coalgebra 
		\begin{equation}
			\bigodot\nolimits^\bullet_0 \frL[1]\ \coloneqq\ \frL[1] \oplus (\frL[1]\odot \frL[1]) \oplus~ \cdots\ =\ \bigoplus_{k\geq1}\bigodot\nolimits^k \frL[1]
		\end{equation}
		with the shuffle coproduct $\bar\Delta$, endowed with the codifferential $D$ that encodes the higher brackets of $\frL$; conversely, every codifferential on $\odot^\bullet_0 \frL[1]$ defines an $L_\infty$-structure on $\frL$~\cite{Lada:1994mn}. For a Lie algebra $\frL$ concentrated in degree~$0$, such as $\Gamma(TM)$, the codifferential $D$ is the dual of the Chevalley--Eilenberg differential and is given by
		\begin{equation}\label{eq:CE_codifferential}
			D(X_1\wedge\ldots\wedge X_k)\ =\ \sum_{1\leq i<j\leq k}(-1)^{i+j}[X_i,X_j]\wedge X_1\wedge\ldots\wedge\widehat{X_i}\wedge\ldots\wedge\widehat{X_j}\wedge\ldots\wedge X_k~,
		\end{equation}
		where we write $X_i$ for $X_i[1]$ and $\wedge$ for $\odot$. Throughout, for $\frL$ concentrated in degree~$0$, we identify graded antisymmetric multilinear maps $\varphi_k:\frL^{\times k}\rightarrow\frL'$ with linear maps $\hat\varphi_k:\odot^k\frL[1]\rightarrow\frL'$ via $\varphi_k(X_1,\ldots,X_k)=(-1)^{k(k+1)/2}\hat\varphi_k(X_1[1]\odot\cdots\odot X_k[1])$, and we use the Koszul rule $(f\otimes g)(a\otimes b)=(-1)^{|g||a|}f(a)\otimes g(b)$. An $L_\infty$-morphism $\frL\rightarrow\frL'$ is a morphism of differential graded coalgebras $\sfCE^\rmco(\frL)\rightarrow\sfCE^\rmco(\frL')$. Since $\sfCE^\rmco(\frL')$ is cofree, such a morphism is determined by its corestriction to $\frL'[1]$, i.e.~by a collection of graded antisymmetric multilinear maps $\sfs_k:\frL^{\times k}\rightarrow\frL'$ of degree~$1-k$, for $k\geq1$, and the compatibility with the codifferentials becomes a sequence of polynomial conditions on the $\sfs_k$.

		\paragraph{Convolution algebra.}
		Let $(C,\Delta,D)$ be a conilpotent differential graded cocommutative coalgebra and $(\frL',\mu'_1,[-,-]')$ a differential graded Lie algebra. The graded vector space $\sfHom(C,\frL')$ of linear maps is a differential graded Lie algebra, the \uline{convolution algebra}, with differential and bracket
		\begin{equation}\label{eq:convolution}
			\sfd_\rmconv f\ \coloneqq\ \mu'_1\circ f-(-1)^{|f|}f\circ D
			\eand
			[f,g]\ \coloneqq\ [-,-]'\circ(f\otimes g)\circ\Delta~,
		\end{equation}
		cf.~\cite{Loday:2012aa}. The Maurer--Cartan elements of $\sfHom(C,\frL')$, i.e.~the elements $\alpha$ of degree~$1$ with
		\begin{equation}\label{eq:MC_convolution}
			\sfd_\rmconv\alpha+\tfrac12[\alpha,\alpha]\ =\ 0~,
		\end{equation}
		are called \uline{twisting morphisms}, and they are in bijection with morphisms of differential graded coalgebras $C\rightarrow\sfCE^\rmco(\frL')$~\cite{quillen1969,Loday:2012aa}. For $C=\sfCE^\rmco(\frL)$, we write $\sfConv(\frL,\frL')\coloneqq\sfHom(\sfCE^\rmco(\frL),\frL')$, whose elements are collections $(\varphi_k)_{k\geq1}$ of graded antisymmetric multilinear maps $\varphi_k:\frL^{\times k}\rightarrow\frL'$, where $\varphi_k$ has degree~$|\varphi|-k$ as a multilinear map. Hence, the Maurer--Cartan elements of $\sfConv(\frL,\frL')$ are precisely the $L_\infty$-morphisms $\frL\rightarrow\frL'$, with components $\sfs_k$ of degree~$1-k$. The component of arity $k$ of the Maurer--Cartan equation~\eqref{eq:MC_convolution} involves only the $\sfs_j$ with $j\leq k$, so that it can be solved arity by arity. If $\frL'$ is only an $L_\infty$-algebra, then $\sfConv(\frL,\frL')$ is an $L_\infty$-algebra whose Maurer--Cartan elements are again the $L_\infty$-morphisms~\cite{Berglund:2011vz,Robert-Nicoud:1712.00794}; we shall not need this generalisation.

		\paragraph{Curvature.}
		For an element $\sfs\in\sfConv(\frL,\frL')$ of degree~$1$ that is not a Maurer--Cartan element, we call
		\begin{equation}\label{eq:MC_curvature}
			\caK\ \coloneqq\ \sfd_\rmconv\sfs+\tfrac12[\sfs,\sfs]
		\end{equation}
		its curvature. It is an element of degree~$2$, i.e.~its arity-$k$ component $\caK_k$ is a graded antisymmetric multilinear map of degree~$2-k$. Let $\frL$ be concentrated in degree~$0$, as for $\frL=\Gamma(TM)$. Then the arity-$k$ component of $\sfd_\rmconv\sfs$ consists of $\mu'_1(\sfs_k)$, coming from the first term in~\eqref{eq:convolution}, and of the terms $\sfs_{k-1}([X_i,X_j],\ldots)$, coming from the second term and~\eqref{eq:CE_codifferential}; the arity-$k$ component of $\tfrac12[\sfs,\sfs]$ comes from the coproduct $\bar\Delta$, which splits $X_1\wedge\cdots\wedge X_k$ along all $(j;k)$-unshuffles $\sigma\in\overline{\sfSh}(j;k)$, $1\leq j\leq k-1$, cf.~\cref{def:curvature}, and it is $\tfrac12$ times the corresponding sum of the brackets $\big[\sfs_j\big(X_{\sigma(1)},\ldots,X_{\sigma(j)}\big),\sfs_{k-j}\big(X_{\sigma(j+1)},\ldots,X_{\sigma(k)}\big)\big]'$, with the signs of~\eqref{eq:curvatureKi}. In particular,
		\begin{equation}
			\caK_2(X_1,X_2)\ =\ [\sfs_1(X_1),\sfs_1(X_2)]'-\sfs_1([X_1,X_2])+\mu'_1(\sfs_2(X_1,X_2))~,
		\end{equation}
		and, for $\frL'=\uline{\fraut}^{\sfQ}_\scP$ and $\frL=\Gamma(TM)$, the components $\caK_k$ are those of \cref{def:curvature}, with the identification of multilinear maps and linear maps on $\odot^\bullet_0\frL[1]$ stated above. Since $\sfConv(\frL,\frL')$ is a differential graded Lie algebra, every element $\sfs$ of degree~$1$ satisfies the Bianchi identity
		\begin{equation}\label{eq:Bianchi_convolution}
			\sfd_\rmconv\caK+[\sfs,\caK]\ =\ 0~,
		\end{equation}
		which follows from $\sfd_\rmconv^2=0$, the Leibniz rule, and the Jacobi identity $[\sfs,[\sfs,\sfs]]=0$. In the local description of \cref{thm:curvature_local}, \eqref{eq:Bianchi_convolution} becomes $(\rmd+\mu_1)\caK+[\caA,\caK]=0$ for $\caK=\rmd\caA+\mu_1(\caA)+\tfrac12[\caA,\caA]$, and, with the identification~\eqref{eq:map_form} of multilinear maps and forms, its patch components are the Bianchi identities~\eqref{eq:Bianchi2} and~\eqref{eq:Bianchi3}.

		\paragraph{Anchors and $\scC^\infty(M)$-multilinearity.}
		The convolution algebra is defined over $\IR$, and for $\frL=\Gamma(TM)$ and $\frL'=\uline{\fraut}^{\sfQ}_\scP$, the $\scC^\infty(M)$-multilinear maps do not form a differential graded Lie subalgebra: the terms $\sfs_{k-1}([X_i,X_j],\ldots)$ and the brackets $[\sfs_1(X_i),\ldots]'$ both differentiate coefficient functions, since $\sfs_1(X)$ has anchor $X$. For a higher connection, these derivative terms cancel in pairs, cf.~the proof of \cref{thm:curvature_local_tensorial}, and so do those of the twisted differential $\sfd_\rmconv+[\sfs,-]$, which therefore preserves the $\scC^\infty(M)$-multilinear maps with values in $\uline{\frgauge}^{\sfQ}_\scP$.

		\paragraph{Homotopies.}
		Two $L_\infty$-morphisms are homotopic if and only if the corresponding Maurer--Cartan elements of the convolution algebra are gauge equivalent, where infinitesimal gauge transformations are given by $\delta_\caX\sfs=\sfd_\rmconv\caX+[\sfs,\caX]$ for $\caX$ of degree~$0$~\cite{Dolgushev:2014xxa,Robert-Nicoud:1712.00794}. For higher connections, the gauge parameters have to include elements of arity~$0$, i.e.~infinitesimal automorphisms of the target. We therefore replace $\sfCE^\rmco(\frL)$ by the counital coalgebra $\odot^\bullet \frL[1]\coloneqq \IR\oplus \odot^\bullet_0 \frL[1]$ with $D$ extended by zero to the summand $\IR$ and with the counital extension of $\bar\Delta$; then 
		\begin{equation}\label{eq:Conv_plus}
			\sfConv_+(\frL,\frL')\ \coloneqq\ \sfHom(\odot^\bullet \frL[1],\frL')
		\end{equation}
		is again a differential graded Lie algebra by~\eqref{eq:convolution}, with elements $(\varphi_k)_{k\geq0}$, and it contains $\sfConv(\frL,\frL')$ as the subalgebra of elements with vanishing arity-$0$ component. For $\frL=\Gamma(TM)$ and $\frL'=\uline{\fraut}^{\sfQ}_\scP$, this is the algebra $\frC$ of \cref{ssec:higher_connections}.

		\section{Overview of local data}\label{sec:overview}

		For orientation, \cref{tab:overview} lists the local data that appear in \cref{sec:2-bund,sec:3-bund}: the non-Abelian \v Cech cocycles, the connection forms, the components of the curvature, the gauge parameters, and the higher gauge parameters, together with the equations in which they are defined or in which their gluing or transformation rules are given. For principal $3$-bundles, we list the data of the reduced higher connection, i.e.~after splitting off the contractible part of \cref{prop:contraction}. Apart from the cocycles, all entries are components of elements of the graded Lie algebra $\frG$ of \cref{def:frG}, or, for the connection forms and the curvatures, of the corresponding elements of degree~$1$ and~$2$ of the convolution algebra $\frC$.

		\paragraph{Degree rule.}
		The form degrees, supports, and values of these data follow a simple rule: a component of an element of degree~$n$ that is a $p$-form on $(k+1)$-fold overlaps takes values in $\frd$, $\frh$, or $\frl$ for $n-p-k=0$, $-1$, or $-2$, respectively. For instance, the connection forms have $n=1$, so that the $1$-forms $\bmA_a$, $\bmLambda_{ab}$, and $\bmXi_{abc}$ on patches, double overlaps, and triple overlaps take values in $\frd$, $\frh$, and $\frl$.
		\begin{table}[!hbp]
			\centering
			\footnotesize
			\renewcommand{\arraystretch}{1.05}
			\begin{tabular}{|c|c|c|c|c|c|}
				\hline
				datum & form degree & domain & values & principal $2$-bundle & principal $3$-bundle
				\\
				\hline
				\multicolumn{6}{|l|}{\textit{non-Abelian \v Cech cocycle}}
				\\
				\hline
				$d_{ab}$ & -- & $U_{ab}$ & $\sfD$ & \eqref{eq:cocycle_d} & \eqref{eq:cocycle3_d}
				\\
				$h_{abc}$ & -- & $U_{abc}$ & $\sfH$ & \eqref{eq:cocycle_h} & \eqref{eq:cocycle3_h}
				\\
				$\ell_{abcd}$ & -- & $U_{abcd}$ & $\sfL$ & -- & \eqref{eq:cocycle3_l}
				\\
				\hline
				\multicolumn{6}{|l|}{\textit{connection forms ($n=1$)}}
				\\
				\hline
				$\bmA_a$ & $1$ & $U_a$ & $\frd$ & \eqref{eq:gauge_tr_A} & \eqref{eq:gauge_tr3}
				\\
				$\bmLambda_{ab}$ & $1$ & $U_{ab}$ & $\frh$ & \eqref{eq:gauge_tr_a} & \eqref{eq:gauge_tr3}
				\\
				$\bmXi_{abc}$ & $1$ & $U_{abc}$ & $\frl$ & -- & \eqref{eq:Xi_quad}
				\\
				$\bmB_a$ & $2$ & $U_a$ & $\frh$ & \eqref{eq:kappa}, \eqref{eq:unadjusted_trafos} & \eqref{eq:kappa3}, \eqref{eq:B_gluing3}
				\\
				$\bmsigma_{ab}=\bmSigma_{ab}-\hat{\bmSigma}_{ab}$ & $2$ & $U_{ab}$ & $\frl$ & -- & \eqref{eq:kappa3}, \eqref{eq:omega_diff}
				\\
				$\bmC_a$ & $3$ & $U_a$ & $\frl$ & -- & \eqref{eq:omega3}, \eqref{eq:C_gluing3}
				\\
				\hline
				\multicolumn{6}{|l|}{\textit{curvature ($n=2$)}}
				\\
				\hline
				$\bmF_a$ & $2$ & $U_a$ & $\frd$ & \eqref{eq:F} & \eqref{eq:curvatures3}
				\\
				$\bmK_{ab}$ & $2$ & $U_{ab}$ & $\frh$ & \eqref{eq:kappa} & \eqref{eq:kappa3}
				\\
				$\bmUpsilon_{abc}$ & $2$ & $U_{abc}$ & $\frl$ & -- & \eqref{eq:Upsilon}
				\\
				$\bmH_a$ & $3$ & $U_a$ & $\frh$ & \eqref{eq:H} & \eqref{eq:curvatures3}
				\\
				$\bmnu_{ab}=d_{ab}^{-1}\acton(\bmomega_{ab}-\hat{\bmomega}_{ab})$ & $3$ & $U_{ab}$ & $\frl$ & -- & \eqref{eq:omega3}, \eqref{eq:nu_sigmatilde}
				\\
				$\bmG_a$ & $4$ & $U_a$ & $\frl$ & -- & \eqref{eq:curvatures3}
				\\
				\hline
				\multicolumn{6}{|l|}{\textit{gauge parameters ($n=0$)}}
				\\
				\hline
				$\alpha_a$ & $0$ & $U_a$ & $\frd$ & \eqref{eq:gauge2} & \eqref{eq:gauge3_patch}
				\\
				$\lambda_{ab}$ & $0$ & $U_{ab}$ & $\frh$ & \eqref{eq:gauge2} & \eqref{eq:gauge3_overlap}
				\\
				$\xi_{abc}$ & $0$ & $U_{abc}$ & $\frl$ & -- & \eqref{eq:gauge3_z}
				\\
				$\bmtheta_a$ & $1$ & $U_a$ & $\frh$ & \eqref{eq:gauge2} & \eqref{eq:gauge3_patch}
				\\
				$\bmsigma^\vartheta_{ab}=\bmvartheta_{ab}-\hat\bmvartheta_{ab}$ & $1$ & $U_{ab}$ & $\frl$ & -- & \eqref{eq:gauge3_overlap}
				\\
				$\bmvarphi_a$ & $2$ & $U_a$ & $\frl$ & -- & \eqref{eq:gauge3_patch}
				\\
				\hline
				\multicolumn{6}{|l|}{\textit{higher gauge parameters of order~$1$ ($n=-1$)}}
				\\
				\hline
				$\beta_a$ & $0$ & $U_a$ & $\frh$ & \eqref{eq:higher_gauge2} & \eqref{eq:higher_gauge3_1}
				\\
				$\upsilon_{ab}$ & $0$ & $U_{ab}$ & $\frl$ & -- & \eqref{eq:higher_gauge3_1}
				\\
				$\bmgamma_a$ & $1$ & $U_a$ & $\frl$ & -- & \eqref{eq:higher_gauge3_1}
				\\
				\hline
				\multicolumn{6}{|l|}{\textit{higher gauge parameters of order~$2$ ($n=-2$)}}
				\\
				\hline
				$\rho_a$ & $0$ & $U_a$ & $\frl$ & -- & \eqref{eq:higher_gauge3_2}
				\\
				\hline
			\end{tabular}
			\caption{Local data of principal $2$- and $3$-bundles with connection, where $n$ denotes the total degree, i.e.~the degree in the convolution algebra $\frC$, cf.~\cref{tab:signs} and \cref{def:higher_gauge}. The last two columns give the equations or statements in which each datum is defined or in which its gluing or transformation is given; a dash indicates that the datum is absent. For principal $3$-bundles, the data are those of the reduced higher connection, cf.~\cref{prop:contraction}.}\label{tab:overview}
		\end{table}

		\paragraph{Coordinates and signs.}
		For the reader's convenience, we collect in \cref{tab:coordinates} the group-level parameters of the Moore complex of $\uline{\sfAut}_\scP$ used in \cref{sec:2-bund,sec:3-bund}, their linearisations~\eqref{eq:expansion} and~\eqref{eq:expansion3}, and, for the patch components, their relation to the coordinates $(V,W,Z)$ of~\eqref{eq:dgLa_2cm}, cf.~also \cref{ssec:MooreDK}. Since $h\mapsto(h^{-1},\sft(h))$ and $h^1_a=\unit+B_a+\cdots$, we have $B_a=-W$, and since $\ell\mapsto(\ell,\sft(\ell)^{-1},\sft(\ell),\unit)$ and $\ell^2_a=\unit-C_a+\cdots$, we have $C_a=-Z$. Consequently, $\mu_1(B)$ has $\frd$-component $-\sft(B_a)$, $\mu_1(C)$ has $\frh$-component $+\sft(C_a)$, and $[B,B']_a=\{B_a,B'_a\}+\{B'_a,B_a\}$, which, together with the signs in~\eqref{eq:curvature_local}, leads to the signs in~\eqref{eq:curvatures3}.
		\begin{table}[ht]
			\centering
			\renewcommand{\arraystretch}{1.2}
			\begin{tabular}{|l|c|c|c|}
				\hline
				component & parameter & linearisation & relation to~\eqref{eq:dgLa_2cm}
				\\
				\hline
				$\sfM_0$, patches & $d^0_a$ & $\unit+A_a$ & $A_a=V$
				\\
				$\sfM_0$, double overlaps & $h^0_{ab}$ & $\unit+d_{ab}\acton\Lambda_{ab}$ & --
				\\
				$\sfM_0$, triple overlaps & $\ell^0_{abc}$ & $\unit+\zeta_{abc}$ & --
				\\
				$\sfM_1$, patches & $h^1_a$ & $\unit+B_a$ & $B_a=-W$
				\\
				$\sfM_1$, double overlaps & $\ell^1_{ab}$, $\hat\ell^1_{ab}$ & $\unit+\Sigma_{ab}$, $\unit+\hat\Sigma_{ab}$ & --
				\\
				$\sfM_2$, patches & $\ell^2_a$ & $\unit-C_a$ & $C_a=-Z$
				\\
				$\sfM_2$, double overlaps & $\ell^2_{ab}$ & $\unit-\Theta_{ab}$ & --
				\\
				\hline
			\end{tabular}
			\caption{Parameters of the Moore complex of $\uline{\sfAut}_\scP$ for a principal $3$-bundle; for a principal $2$-bundle, only $d^0_a$, $h^0_{ab}$, and $h^1_a$ are present.}\label{tab:coordinates}
		\end{table}
		\begin{table}[ht]
			\centering
			\renewcommand{\arraystretch}{1.25}
			\begin{tabular}{|l|l|}
				\hline
				data & relation to our conventions
				\\
				\hline\hline
				\multicolumn{2}{|l|}{SW~\cite{Saemann:2013pca}}
				\\
				\hline
				$2$-form gluing datum & $\Sigma^{\rm SW}_{ab}=\bmSigma^{\rm SW}_{ab}=-\{\bmLambda_{ab},\bmLambda_{ab}\}-\tilde{\bmsigma}_{ab}$, cf.~\eqref{eq:B_gluing3}
				\\
				gauge parameters & $\Lambda^{\rm SW}_a=-\bmtheta_a$, $\Sigma^{\rm SW}_a=-\bmvarphi_a$
				\\
				\hline\hline
				\multicolumn{2}{|l|}{RSW~\cite{Rist:2022hci}}
				\\
				\hline
				cocycle & $(g^{\rm RSW}_{ab},h^{\rm RSW}_{abc})=(d_{ab},h_{abc})$
				\\
				potentials & $A^{\rm RSW}_a=\bmA_a$, $\Lambda^{\rm RSW}_{ab}=\bmLambda_{ab}$, $B^{\rm RSW}_a=-\bmB_a$
				\\
				curvatures & $F^{\rm RSW}_a=\bmF_a$
				\\
				\hline\hline
				\multicolumn{2}{|l|}{GST~\cite{Gagliardo:2025oio}}
				\\
				\hline
				cocycle & $(g^{\rm GST}_{ab},h^{\rm GST}_{abc},\ell^{\rm GST}_{abcd})=(d_{ab},h_{abc},\ell_{abcd})$
				\\
				potentials & $A^{\rm GST}_a=\bmA_a$, $B^{\rm GST}_a=-\bmB_a$, $C^{\rm GST}_a=\bmC_a$, $\Lambda^{\rm GST}_{ab}=\bmLambda_{ab}$,
				\\
				& $\Sigma^{\rm GST}_{ab}=\tilde{\bmsigma}_{ab}+\{\bmLambda_{ab},\bmLambda_{ab}\}=-\bmSigma^{\rm SW}_{ab}$, $\Xi^{\rm GST}_{abc}=-d_{ac}\acton\bmXi_{abc}$
				\\
				curvatures & $F^{\rm GST}_a=\bmF_a$, $H^{\rm GST}_a=-\bmH^{\rm adj}_a$, $G^{\rm GST}_a=\bmG^{\rm adj}_a$, cf.~\eqref{eq:HG_adjusted3}
				\\
				gauge parameters & $g^{\rm GST}_a=\unit+\alpha_a$, $h^{\rm GST}_{ab}=\unit+\eta^\alpha_{ab}$, $\Lambda^{\rm GST}_a=-\bmtheta_a$, $\Sigma^{\rm GST}_a=\bmvarphi_a$,
				\\
				& $d_{ab}^{-1}\acton\Xi^{\rm GST}_{ab}=d_{ab}^{-1}\acton\bmsigma^\vartheta_{ab}+\{\lambda_{ab},\bmLambda_{ab}\}$
				\\
				\hline
			\end{tabular}
			\caption{Relation between the conventions of~\cite{Saemann:2013pca}, \cite{Rist:2022hci}, and~\cite{Gagliardo:2025oio}, indicated by the superscripts SW, RSW, and GST, respectively, and ours. For~\cite{Gagliardo:2025oio}, only the data of the reduced higher connection have counterparts, cf.~\cref{prop:contraction}, and the gauge parameters are those of the linearised differential $1$-coboundaries, cf.~\cref{ssec:adjusted3}.}\label{tab:conventions}
		\end{table}

		\section{Further explicit formulas for principal \texorpdfstring{$3$}{3}-bundles}\label{sec:coboundary3}

		Here, we collect explicit formulas used in \cref{sec:3-bund}: the Lie algebra of the simplicial Lie group $\scG$ of a $2$-crossed module in degree~$2$, the coboundary relation for the cocycle components $\ell_{abcd}$, and the values entering the $\Theta$-component of the $4$-form curvature.

		\paragraph{Lie algebra of $\scG_2$.}
		Let $\scG$ be the simplicial Lie group of a $2$-crossed module, cf.~\cref{ex:2cm}. The Lie algebra of $\scG_2$ is $\frl\oplus\frh\oplus\frh\oplus\frd$, with elements $(Z,W_2,W_1,V)$ corresponding to $Z+\sfd_0(W_2,0)+\sfd_1(W_1,V)$, and we denote by $\pi_\frl$ the projection onto $\frl$. For $g=(\varsigma,h_2,h_1,d)\in\scG_2$ and $v=(Z,W_2,W_1,V)$, a direct computation using~\eqref{eq:G2_coordinates} gives
		\begin{subequations}\label{eq:piAd}
			\begin{equation}
				\pi_\frl(\Ad_gv)\ =\ \varsigma\Big(h_2\acton\big(\tilde Z-\{\tilde W_1,h_2^{-1}\}\big)\Big)\varsigma^{-1}-(\tilde W_2\acton\varsigma)\varsigma^{-1}-\big((\sft(\tilde W_1)+\tilde V)\acton\varsigma\big)\varsigma^{-1}~,
			\end{equation}
			where
			\begin{equation}
				\begin{gathered}
					\tilde V\ \coloneqq\ dVd^{-1}~,~~~
					\tilde W_1\ \coloneqq\ h_1(d\acton W_1)h_1^{-1}+h_1(\tilde V\acton h_1^{-1})~,
					\\
					\tilde Z\ \coloneqq\ (\sft(h_1)d)\acton Z-\{h_1,d\acton W_2\}~,
					\\
					\tilde W_2\ \coloneqq\ (h_2h_1)(d\acton W_2)(h_2h_1)^{-1}-\tilde W_1+h_2\tilde W_1h_2^{-1}+h_2(\tilde V\acton h_2^{-1})~.
				\end{gathered}
			\end{equation}
		\end{subequations}
		Here, $(W\acton\varsigma)\varsigma^{-1}\coloneqq\left.\tfrac{\rmd}{\rmd s}\right|_{s=0}(\exp(sW)\acton\varsigma)\varsigma^{-1}$, and similarly for the infinitesimal actions on $\sfH$, and $\{W,h\}\coloneqq\left.\tfrac{\rmd}{\rmd s}\right|_{s=0}\{\exp(sW),h\}$. Likewise, for a vector field $X$ and a map $g=(\varsigma,h_2,h_1,d)$ into $\scG_2$, the $\frl$-component of the \uline{right logarithmic derivative} is
		\begin{equation}\label{eq:pilog}
			\pi_\frl\big(X(g)g^{-1}\big)\ =\ X(\varsigma)\varsigma^{-1}-\varsigma\big(h_2\acton\{\hat W_1,h_2^{-1}\}\big)\varsigma^{-1}-(\hat W_2\acton\varsigma)\varsigma^{-1}-\big((\sft(\hat W_1)+\hat V)\acton\varsigma\big)\varsigma^{-1}~,
		\end{equation}
		with $\hat V\coloneqq X(d)d^{-1}$, $\hat W_1\coloneqq X(h_1)h_1^{-1}+h_1(\hat V\acton h_1^{-1})$, and $\hat W_2\coloneqq X(h_2)h_2^{-1}-\hat W_1+h_2\hat W_1h_2^{-1}+h_2(\hat V\acton h_2^{-1})$. Differentiating~\eqref{eq:piAd} at $g=\unit$, we obtain the $\frl$-component of the Lie bracket of the Lie algebra of $\scG_2$,
		\begin{equation}\label{eq:pil_bracket}
			\begin{aligned}
				\pi_\frl\big[(Z,W_2,W_1,V),(Z',W'_2,W'_1,V')\big]\ &=\ [Z,Z']+\big(\sft(W_1)+V\big)\acton Z'-\big(\sft(W'_1)+V'\big)\acton Z
				\\
				&\kern1cm+W_2\acton Z'-W'_2\acton Z-\{W_1,W'_2\}+\{W'_1,W_2\}~,
			\end{aligned}
		\end{equation}
		where $W\acton Z$ for $W\in\frh$ and $Z\in\frl$ denotes the linearisation of the induced action~\eqref{eq:H_on_L}, and $\{-,-\}$ the bilinear linearisation of the Peiffer lifting.

		\paragraph{Coboundary relation.}
		We derive the relation~\eqref{eq:coboundary_3_ell} of \cref{sec:3-bund} between the cocycle components $\ell_{abcd}$ and $\tilde\ell_{abcd}$ of equivalent twisting functions $\tau$ and $\tilde\tau$, with the notation used there. It is most conveniently written in terms of the $\sfL$-components $\varsigma_{abcd}$ and $\tilde\varsigma_{abcd}$ of $\tau_{abcd}$ and $\tilde \tau_{abcd}$, which are related to $\ell_{abcd}$ and $\tilde\ell_{abcd}$ by~\eqref{eq:lambda_ell}, and of the $\sfL$-components $\varsigma_{abc}$ of $\psi$, which are related to $\ell_{abc}$ by~\eqref{eq:lambda_ell_3}. On the simplicial $3$-simplex $y=(x,a,b,c,d)$, the condition reads $\tau(y)=\sff_0\psi(y)\,\tilde \tau(y)\,\psi(\sff_0y)^{-1}$, where $\sff_0\psi(y)$ is given by~\eqref{eq:filler} in terms of $\psi(\sff_1y)$, $\psi(\sff_2y)$, and $\psi(\sff_3y)$. Writing out the resulting product of eight elements of $\scG_2$ with~\eqref{eq:G2_coordinates}, the $\sfL$-components of $\psi(\sff_1y)$, $\psi(\sff_3y)$, $\psi(\sff_2y)^{-1}$, $\tilde \tau(y)$, and $\psi(\sff_0y)^{-1}$ contribute one factor each, the remaining factors are Peiffer liftings, and the partial products in $\sfH$ and $\sfD$ simplify by~\eqref{eq:cocycle3_d} and~\eqref{eq:coboundary_3}. We obtain
		\begin{equation}\label{eq:coboundary_3_l}
			\begin{aligned}
				\varsigma_{abcd}\ &=\ \varsigma_{acd}\,\Big((h_{ad}^{-1}h_{ac})\acton\Big(\big((\sft(h_{ac})^{-1}g_a)\acton\tilde\varsigma_{abcd}\big)\big\{h_{ac}^{-1}h_{ab},k_{abcd}\big\}^{-1}\big(\hat k_{abcd}\acton\varsigma_{abc}\big)\Big)\Big)\,\varsigma_{abd}^{-1}
				\\
				&\kern1cm\times v_{abcd}\acton\Big(\Big((\sft(h_{abc})d_{ab})\acton\Big(\big((h_{bc}^{-1}h_{bd})\acton\varsigma_{bcd}^{-1}\big)\big\{h_{bc}^{-1},h_{bd}h_{bc}^{-1}\big\}\Big)\Big)
				\\
				&\kern3cm\times\big\{h_{abc}(d_{ab}\acton h_{bc}^{-1}),d_{ab}\acton(h_{bd}h_{bc}^{-1})\big\}^{-1}\Big)
			\end{aligned}
		\end{equation}
		on $U_{abcd}$, where
		\begin{equation}
			\begin{gathered}
				k_{abcd}\ \coloneqq\ (\sft(h_{ab})^{-1}g_a)\acton(\tilde h_{abd}\tilde h_{abc}^{-1})~,~~~
				\hat k_{abcd}\ \coloneqq\ h_{ac}^{-1}h_{ab}k_{abcd}h_{ab}^{-1}h_{ac}~,
				\\
				v_{abcd}\ \coloneqq\ h_{abd}\big(d_{ab}\acton(h_{bd}^{-1}h_{bc})\big)h_{abc}^{-1}~,
			\end{gathered}
		\end{equation}
		and where $\sfH$ acts on $\sfL$ by the induced action~\eqref{eq:H_on_L}. Here, $\varsigma_{abc}$, $\varsigma_{abd}$, $\varsigma_{acd}$, and $\varsigma_{bcd}$ with three indices and $h_{ab}$ with two indices are the components of the $1$-coboundary, whereas $\varsigma_{abcd}$, $h_{abc}$, and $d_{ab}$ belong to the cocycle of $\tau$, and $\tilde\varsigma_{abcd}$ and $\tilde h_{abc}$ to that of $\tilde \tau$. Inserting~\eqref{eq:lambda_ell} for $\varsigma_{abcd}$ and $\tilde\varsigma_{abcd}$ and~\eqref{eq:lambda_ell_3} for $\varsigma_{abc}$, \eqref{eq:coboundary_3_l} becomes an explicit relation between $\ell_{abcd}$, $\tilde\ell_{abcd}$, and the components $(g_a,h_{ab},\ell_{abc})$ of the $1$-coboundary. Solved for $\tilde\ell_{abcd}$, this is~\eqref{eq:coboundary_3_ell}.

		\paragraph{$\Theta$-component of the $4$-form curvature.}
		The $\Theta$-component of $\caK_4$ is computed from the values at the simplex $((x,a,b,b),(0,1,2))$. By~\eqref{eq:psi_values3}, \eqref{eq:def_h1_3}, \eqref{eq:def_l2}, and~\eqref{eq:lambda_ell_3}, the relevant values, in the coordinates of the Lie algebra of $\scG_2$, are $(0,0,-\bmeta_{ab},\bmA_a)$ for $\sfs_1$ (by degeneracy), $(0,0,-\bmB_a-\sft(\bmSigma_{ab}),\sft(\bmB_a))$ at $((x,a,b,b),(0,1,1))$ and $(\hat{\bmSigma}_{ab},-\sft(\hat{\bmSigma}_{ab})-d_{ab}\acton\bmB_b,-\bmB_a-\sft(\bmsigma_{ab})+d_{ab}\acton\bmB_b,\sft(\bmB_a))$ at $((x,a,b,b),(0,0,1))$ for $\sfs_2$, with $\bmsigma_{ab}$ as in~\eqref{eq:kappa3}, and $(-\bmTheta_{ab},\sft(\bmTheta_{ab}),-\sft(\bmTheta_{ab}),0)$ for $\sfs_3$. Using~\eqref{eq:curvature_local}, the shuffle bracket of \cref{ssec:MooreDK}, and~\eqref{eq:pil_bracket}, we obtain the relation~\eqref{eq:GTheta} of \cref{sec:3-bund}.

	\end{body}

\end{document}